\documentclass[journal,twocolumn]{IEEEtran}
\usepackage{graphicx}

\usepackage{amsmath,amsfonts,amsthm,mathrsfs,amssymb}
\allowdisplaybreaks
\usepackage{enumitem}

\usepackage[backend=biber, style=ieee, sorting=none, doi=false, url=false]{biblatex}
\usepackage{mathabx}

\usepackage{xcolor}
\usepackage{tikz}
 \usetikzlibrary{calc}
\usetikzlibrary{shapes.symbols}
\DeclareMathOperator{\diag}{diag}
\DeclareMathOperator{\tr}{tr}
\DeclareMathOperator{\etr}{etr}

\DeclareMathOperator{\rank}{rank}
\DeclareMathOperator{\Var}{Var}

\newcommand\Rank[1]{\mathscr{R}_\mathbf{#1}}

\usepackage{array}
\makeatletter
\input{ZTexStuff/TikzNetworkText}
\makeatother

\usepackage{tabularx}

\newcommand{\rankFinal}{{\tilde{N}}}

\newcommand{\dv}[1]{{\boldsymbol{#1}}}
\newcommand{\dmt}[1]{\MakeUppercase{\boldsymbol{#1}}}
\newcommand{\rs}[1]{ \mathsf{#1}}
\newcommand{\rv}[1]{\boldsymbol{{\mathsf{#1}}} }
\newcommand{\rmt}[1]{\boldsymbol{\MakeUppercase{\mathsf{#1}}}}

\newcommand{\expect}[1]{\mathbb{E}\left[ #1 \right]}
\newcommand{\prob}[1]{\mathbb{P}\left[ #1 \right]}

\newcommand{\real}[1]{\mathcal{R}\left({#1}\right)}

\newcommand{\reals}[1]{\mathbb{R}^{#1}}
\newcommand{\complexs}[1]{\mathbb{C}^{#1}}

\newtheorem{proposition}{Proposition}

\theoremstyle{definition}
\newtheorem{openProblem}{Open Problem}
\theoremstyle{remark}
\newtheorem{remark}{Remark}
\theoremstyle{plain}
\usepackage[unicode,colorlinks=true,linkcolor=blue,citecolor=blue,urlcolor=blue,hypertexnames=false]{hyperref}
\usepackage[capitalise]{cleveref}
\crefname{openProblem}{open problem}{open problems}
\Crefname{openProblem}{Open Problem}{Open Problems}
\crefformat{openProblem}{open problem~#2#1#3}
\Crefformat{openProblem}{Open Problem~#2#1#3}

\usetikzlibrary{shapes}
\usetikzlibrary{arrows}
\usetikzlibrary{calc,positioning}

\usepackage{needspace}
\usepackage{booktabs}

\AtEveryBibitem{
  \clearfield{issn}
  \clearfield{doi}
  \clearfield{isbn}
  \clearfield{eprint}
  \clearfield{eprinttype}
  \clearfield{pubstate}
}
\AtBeginBibliography{\fontsize{8}{8.9}\selectfont}
\title{Quadratic Forms in Gaussian Random Variables: Computational Methods and Recent Trends}

\author{Mohanad~Ahmed,
        Mahmoud~Ghazal,
        Maaz~Mahadi,
        and~Tareq~Y.~Al-Naffouri,~\IEEEmembership{Senior Member,~IEEE}%
\thanks{M. Ahmed is with the Electrical Engineering Department, California Institute of Technology, Pasadena, CA 91125 USA.}%
\thanks{M. Ghazal, M. Mahadi, and T.~Y. Al-Naffouri are with the Computer, Electrical and Mathematical Sciences and Engineering (CEMSE) Division, King Abdullah University of Science and Technology (KAUST), Thuwal 23955, Saudi Arabia.}%
}

\hypersetup{
  pdftitle={Quadratic Forms in Gaussian Random Variables: Computational Methods and Recent Trends},
  pdfauthor={Mohanad Ahmed, Mahmoud Ghazal, Maaz Mahadi, and Tareq Y. Al-Naffouri}
}

\begin{document}
\maketitle

 \begin{abstract}
 Quadratic forms in Gaussian random variables (QFGRVs) find wide applications across various fields, with extensive literature addressing their cumulative distribution functions (CDF), probability density functions (PDF), moments and other statistical properties. However, despite the wealth of knowledge available, the theoretical results tend to be scattered throughout the literature, making them challenging for researchers to access and utilize effectively. Since the comprehensive work of Mathai and Provost on QFGRV in 1992, there have been a few limited-scope surveys that compile and organize these results. Consequently, there is a need for a consolidated resource that synthesizes recent findings in this area.

 With a focus on actually computing the statistical quantities of the quadratic form, this paper provides a unified overview of analytic, non-Monte Carlo numerical and approximate methods for quadratic forms in real and proper complex Gaussian random variables. We distinguish between single quadratic forms, for which reasonably mature computational algorithms and implementations are available and quadratic multiforms, which are still developing. We observe trends in the application literature towards larger numbers of Gaussian random variables and larger quadratic forms. We focus on how to derive the main results in each part. Finally we present some open problems related to QFGRVs.
 \end{abstract}

\section{Introduction}

\IEEEPARstart{Q}{uadratic Forms} in Gaussian Random Variables (QFGRVs) appear frequently in many applications in signal processing, communications, statistics, reliability and performance engineering, genetics and econometrics. \Cref{tab:applicationsOfQFGRVsInLiterature} enumerates a select list of applications from various fields and venues and indicates the probabilistic Quantity of Interest of the QFGRV. Beyond applications, QFGRVs play an important role in theoretical probability and statistics. A notable example is Royen's proof of the Gaussian correlation inequality \cite{royen2014simpleproofgaussiancorrelation}, which primarily builds upon results in multi-chi-squares.

The frequent appearance of QFGRVs in applications can be attributed to three main reasons. First, the Gaussian assumption is ubiquitous in applications either directly or asymptotically. Second, quadratic functions constitute the natural second order extension of linear models and arise, for example from second order Taylor expansions of complicated nonlinear functions. Third, many statistical hypothesis tests, employ test statistics that are exactly or asymptotically QFGRVs.

The principal quantities of interest associated with a quadratic form are its probability density function (PDF), cumulative distribution function (CDF), and moments. Their derivation and computation frequently rely on intermediate quantities such as the moment-generating function (MGF), characteristic function (CF), cumulants, and cumulant-generating function (CGF). As illustrated by \Cref{tab:applicationsOfQFGRVsInLiterature}, the CDF—and particularly tail probabilities—is the quantity required most frequently in applications. Accordingly, this overview places greater emphasis on methods for evaluating the CDF, while also reviewing corresponding PDF and moment results where appropriate.

Mathai and Provost in 1992 \cite{mathaiQuadraticFormsRandom1992} wrote an extensive treatment of QFGRVs. Since then substantial literature has developed. Two directions that have received particular attention are (a) QFGRV involving high dimensional gaussians and (b) joint distributions of multiple quadratic forms; including mult-chi-squares. Limited scope surveys appeared such as \cite{dickhausSurveyMultivariateChisquare2015} which in Appendix A  surveys low-dimensional ($\leq 4$) central multi-chi-squares (since it is motivated by multiple hypothesis testing). Moment-matching methods for central positive definite single forms are surveyed and compared in \cite{2016-Bodenham-ComparisonofEfficientApproximationsForWeightedSum}. Special cases of single forms and other special cases that can be expressed in ``closed form'' appear in \cite{simonProbabilityDistributionsInvolving2006}. The developments in the literature after \cite{mathaiQuadraticFormsRandom1992} thus remain dispersed across different disciplines and publication venues, with results expressed in different formulations, hence appearing unrelated despite addressing the same distributional problems. The objective of this article is thus to collect these dispersed results in a more unified manner, with a focus on computations and further analysis.

\emph{Scope:} In this article, we are mainly interested in analytical, numerical, and approximate results that allow non-Monte Carlo direct computation of finite dimensional distributional quantities of interest (PDF, CDF moments) of quadratic forms in real and proper complex Gaussian random variables. QFGRVs have a long and deep history and as such it is difficult in limited space to give proper coverage. With an eye to computation analysis we exclude a few topics. \emph{Exclusions:} (a) QFGRVs trace their origin to statistical modeling literature and the various analysis of variance methods. Interested readers are referred to: \cite{christensen2020PlaneAnswersComplex,LinVarianceComponentTesting1997} and the references therein. (b) Matrix Valued Quadratic Forms also known as Generalized Quadratic Forms. These are a special case of the QFGRV definition in \Cref{eq:QMFGRV}. Interested readers are referred to \cite[Ch. 6]{mathaiQuadraticFormsRandom1992},\cite[Ch. 5]{mathaiBilinearFormsZonal1995} (c) concentration inequalities, large-deviation bounds, and related asymptotic tail bounds. Refer to \cite[Ch. 6]{vershyninIntroductionApplicationsData}, \cite{rudelson2013HansonWrightInequalitySubgaussian}, \cite{laurent2000AdaptiveEstimationQuadratic} and for a systematic treatment of asymptotics see \cite[\S 5.8]{mathaiBilinearFormsZonal1995}. Saddlepoint methods although they are asymptotic in nature are also very good approximations and are thus included.

\emph{Contributions}:
    (1) Compilation of wide array of results in unified form/notation.  This allows identifying which results apply to which cases and also allows identifying which results are identical \Cref{tab:MultiQuadraticFormsParameterTable,tab:moment_matching_compact} \& \Cref{subsec:missingConnections}
    (2) summarized derivation tactics of select results in the literature. We attempt to identify common tactics that can be applied to a context wider than where they originate. \Cref{subsec:jointPDFCDFMultiChiSquares}.[a-c], \Cref{ssec:pdfCdfRatios}, \Cref{sssec:Seq-RVs}
    (3) Numerical implementation of select methods and benchmarking examples: \href{https://github.com/moaazhaj/QuadFormsCompute}{GitHub}\footnote{\url{https://github.com/moaazhaj/QuadFormsCompute}}.
    (4) A handbook-style collection of formulae in the \hyperref[subsec:FormulaList]{appendix}. %

\emph{Organization}: \Cref{subsec:Definitions} and \Cref{subsec:RepresenationOfQuadraticForms} introduce and review basic definitions and background material about quadratic forms. \Cref{sec:applications} discusses very briefly some of the applications in which quadratic forms appear. \Cref{sec:SingleQuadraticForms} and \Cref{sec:MultiQF} are the bulk of this paper. In \Cref{sec:SingleQuadraticForms} we discuss several results from the literature that allow one to compute PDF/CDF and moments of Single Quadratic Forms. Since Single Quadratic Forms and Ratios of quadratic forms are closely connected we also briefly discuss some results related to ratios. We provide some computational recommendations and insights throughout and in particular in \Cref{subsec:SQFcomputationalConcerns}. In \Cref{sec:MultiQF} we discuss multiforms starting from the easier special cases and proceeding to the more complex forms. Unlike the single-quadratic forms, there are no mature general purpose computational algorithms for multi-quadratic forms. The bulk of this section concerns multi-chi-squares since these have seen the most development, not included in previous surveys. \Cref{sec:MultiQF} closes by discussing a few methods that can be used to evaluate general quadratic multiforms and noting that they all have bad computational properties. Finally, in \Cref{sec:OpenProblems} we present a few open problems that are useful for computation of QFGRVs distributions.

\label{sec:Introduction}

\begin{table*}[t]
    \centering
    \caption{Applications of Quadratic Forms in the Literature}
    \label{tab:applicationsOfQFGRVsInLiterature}
    \begin{tabular}{p{2.5cm}p{6cm}p{5cm}p{1.5cm}}
     Field/Venue & Applications/Methods & Ref. & QoI \\
     \midrule

     Signal Processing & Direction of Arrival & \cite{athleyThresholdRegionPerformance2005} Eq 15. (single source) Eq. 34 (multi source) & CDF \\
     \midrule

     & Transient Analysis in adaptive filters & \cite[Table 1]{al-naffouriMeansquareAnalysisNLMS2021} & Moments \\
     \midrule

     & Spectral Analysis \& Periodograms & \cite{gerkmannStatisticsSprctralAmplitudes2009} Eq. 15 \cite{gismallaPeriodogramEnergyDetection2011,gismallaPerformanceEnergyDetectionBartlett2012} Eq. 8 & PDF, CDF  \\
     \midrule
     & Spectrum Sensing & \cite{raghavanFalseAlarm2018} Sec. 3,4 & CDF \\
     \midrule
     & Adaptive Matched Filters & \cite{bessonAnalysisSNRLossDistribution2020} Eq. 22 & PDF \\
     \midrule

     & Differential Modulation & \cite{zhaoDifferentialModulation2007} App. II & CDF \\
     \midrule

     & Matched Field Processing & \cite{gallMatchedField2014} Eq. (many) & CDF \\ \midrule

     Communications & MIMO Combining Techniques (SNR of MRC, SC, EGC) &
     \cite{beaulieuNovelSimpleRepresentations2011}
     \cite{ropokisQuadraticFormsNormal2008}
     \cite{peppasTrivariateNakagamimDistribution2009}
     \cite{morales-jimenezDiagonalDistributionComplex2011}
     \cite{bithasNovelResultsMultivariate2019}
     & CDF, PDF \\
     \midrule

     & Beamforming &
     \cite{hassanPerformancePerformanceAnalysisOfBeamforming2017}
     \cite[Eq. 4]{kimSINRRandomBeamforming2013}
     \cite[Sec. 2, Eq. 10]{schlegelErrorProbabilityMultibeam1996}
     & CDF \\ \midrule

     & BER, SER, Capacity and Outage (SISO and MIMO) &
     \cite{raphaeliDistributionNoncentralIndefinite1996} %
     \cite{al-naffouriDistributionIndefiniteQuadratic2016}
     \cite{wiegandSeriesApproximationsRayleigh2019}
     \cite[Sec III.C]{khammassiNewAnalyticalApproximation2022}
     \cite{simonDifferenceTwoChisquare2001}
     \cite{beaulieuNovelRepresentationsBivariate2011}
     \cite{beaulieuNovelSimpleRepresentations2011}
     \cite[App. B]{proakisDigitalCommunications2008} %
     \cite{tekinayMomentsQuadrivariateRayleigh2020} %
     \cite{dharmawansaNewSeriesRepresentation2009}  %
     & CDF, PDF \\ \midrule
     Statistics & Goodness of Fit Tests (for different models)  &  \cite[Sec. 7.2 -- 7.5]{mathaiQuadraticFormsRandom1992}  & CDF \\ \midrule

     & Multivariate Goodness of Fit Tests & \cite[Sec 2]{dickhausSurveyMultivariateChisquare2015} & CDF\\ \midrule

     & Distribution of Empirical Quantities: Mean \& Variance, linear regressors, sampled autocovariances, Mahalanobis distance)  & \cite[Eq. 3,4]{schoneJointDistributionQuadratic2000}, \cite{blacherMultivariateQuadraticForms2003}, \cite{andersonMomentsSampleAutocovariances1990} \cite{royenMultivariateGammaDistributions1991}& PDF, CDF, Moments\\ \midrule
     Genetics & Association Tests (Genome Wide, Phenome, Sequence Kernel ... etc.) &
     \cite[Eq. 3]{tongEfficientCalculation2010}
     \cite[Ch. 3]{xiongBigDataInOmicsAndImagingAssociationAnalysis2017}
     \cite[Eq. 3]{wuRarevariantAssociationTestingForSequencing2011}
     \cite{zhouEfficientlyControllingGenetic2018}
     \cite{crawfordDetectingEpistasisGenetic2017} \cite[Sec. 4]{dickhausSurveyMultivariateChisquare2015} & CDF \\
     \midrule
     Other & Vibration and Frequency Response & \cite[Sec 3.2 ]{maoModelQuantifyingUncertainty2012} \cite[Sec 3]{yanCircularlysymmetricComplexNormal2016} \cite[Sec 2]{yanUnifiedSchemeSolving2020} & PDF \\
     &  Reliability & \cite[Sec 7.4]{duProbabilisticEngineeringDesign2005} \cite[Sec 3]{huangAnewDirectSecondOrder2018} & CDF \\
     & Econometrics () & \cite{BaoAmanUllahExpectation2010} \cite[Sec 1.4.2]{studerStochasticTaylorExpansions2001} \cite{hull2022OptionsFuturesOther} & Moments, CDF \\
     \bottomrule
    \end{tabular}
\end{table*}

\section{Preliminaries}
\emph{Notaion: }
        In this work, we adopt the following notation: for random quantities, we use (non-italic) Sans Serif font, e.g. $\rs{Q}, \rv{v}, \rmt{A}$, are random scalar, vector and matrix respectively; while for the deterministic quantities, we use the (italic) normal font, e.g. $a, \dv{v}, \dmt{A}$ are deterministic scalar, vector and matrix respectively. Vectors and matrices are in boldface.
\subsection{Definitions}
\label{subsec:Definitions}

We consider quadratic forms in real and complex Gaussian random variables. In the real case, let
\(\rv{x}\sim\mathcal{N}_N(\dv{\mu},\dmt{\Sigma})\), where
\(\dv{\mu}\in\mathbb{R}^N\) and \(\dmt{\Sigma}\in\mathbb{R}^{N\times N}\). For
\(m=1,\ldots,M\), let \(\dmt{A}_m=\dmt{A}_m^T\), \(\dv{b}_m\in\mathbb{R}^N\), and \(c_m\in\mathbb{R}\). When \(M=1\), the subscript \(m\) is omitted.

We define \emph{ A single real quadratic form} is
\begin{equation}
    \rs{Q}
    =
    \rv{x}^T\dmt{A}\rv{x}
    +
    \dv{b}^T\rv{x}
    +
    c .
    \label{eq:QFGRV}
    \tag{QF}
\end{equation}
Strictly speaking, this is a quadratic polynomial. A quadratic form should have $\boldsymbol{b} = \boldsymbol{0}$ and $c = 0.$ We use the term quadratic form to include both as many of the methods we discuss cover both.  We make the distinction when necessary.
The assumption \(\dmt{A}=\dmt{A}^T\) is without loss of generality, since only the symmetric part of \(\dmt{A}\) contributes to \(\dv{x}^T\dmt{A}\dv{x}\).

\emph{A real quadratic multiform} is the vector of forms
\begin{equation}
    \rs{Q}_m
    =
    \rv{x}^T\dmt{A}_m\rv{x}
    +
    \dv{b}_m^T\rv{x}
    +
    c_m,
    \qquad m=1,\ldots,M.
    \label{eq:QMFGRV}
    \tag{MultiQF}
\end{equation}
Here, \(N\) denotes the number of Gaussian variables and \(M\) denotes the number of forms. A \emph{ratio of real quadratic forms} is
\begin{equation}
    \rs{R}
    =
    \frac{\rv{x}^T\dmt{A}\rv{x}}
    {\rv{x}^T\dmt{B}\rv{x}},
    \label{eq:RQFGRV}
    \tag{QFRatio}
\end{equation}
where \(\dmt{A}\) and \(\dmt{B}\) may again be taken symmetric.

In the complex case, unless stated otherwise, we assume that
\(\rv{x}\sim\mathcal{CN}_N(\dv{\mu},\dmt{\Sigma})\) is proper. Thus,
\[
    \mathbb{E}\!\left[
    (\rv{x}-\dv{\mu})(\rv{x}-\dv{\mu})^T
    \right]
    =
    \dmt{0}.
\]
For Hermitian matrices \(\dmt{A}_m=\dmt{A}_m^H\), vectors \(\dv{b}_m\in\mathbb{C}^N\), and real constants \(c_m\), the corresponding \emph{complex quadratic form and multiform}, respectively, are
\begin{equation}
    \rs{Q}
    =
    \rv{x}^H\dmt{A}\rv{x}
    +
    \real{\dv{b}^H\rv{x}}
    +
    c,
    \label{eq:QFCGRV}
    \tag{CQF}
\end{equation}
and
\begin{equation}
    \rs{Q}_m
    =
    \rv{x}^H\dmt{A}_m\rv{x}
    +
    \real{\dv{b}_m^H\rv{x}}
    +
    c_m,
    \qquad m=1,\ldots,M.
    \label{eq:QMFCGRV}
    \tag{MultiCQF}
\end{equation}
The Hermitian assumption guarantees that the quadratic term is real-valued. The \emph {ratio of Hermitian quadratic forms} is
\begin{equation}
    \rs{R}
    =
    \frac{\rv{x}^H\dmt{A}\rv{x}}
    {\rv{x}^H\dmt{B}\rv{x}},
    \label{eq:RQFCGRV}
    \tag{CQFRatio}
\end{equation}
where \(\dmt{A}\) and \(\dmt{B}\) are Hermitian.

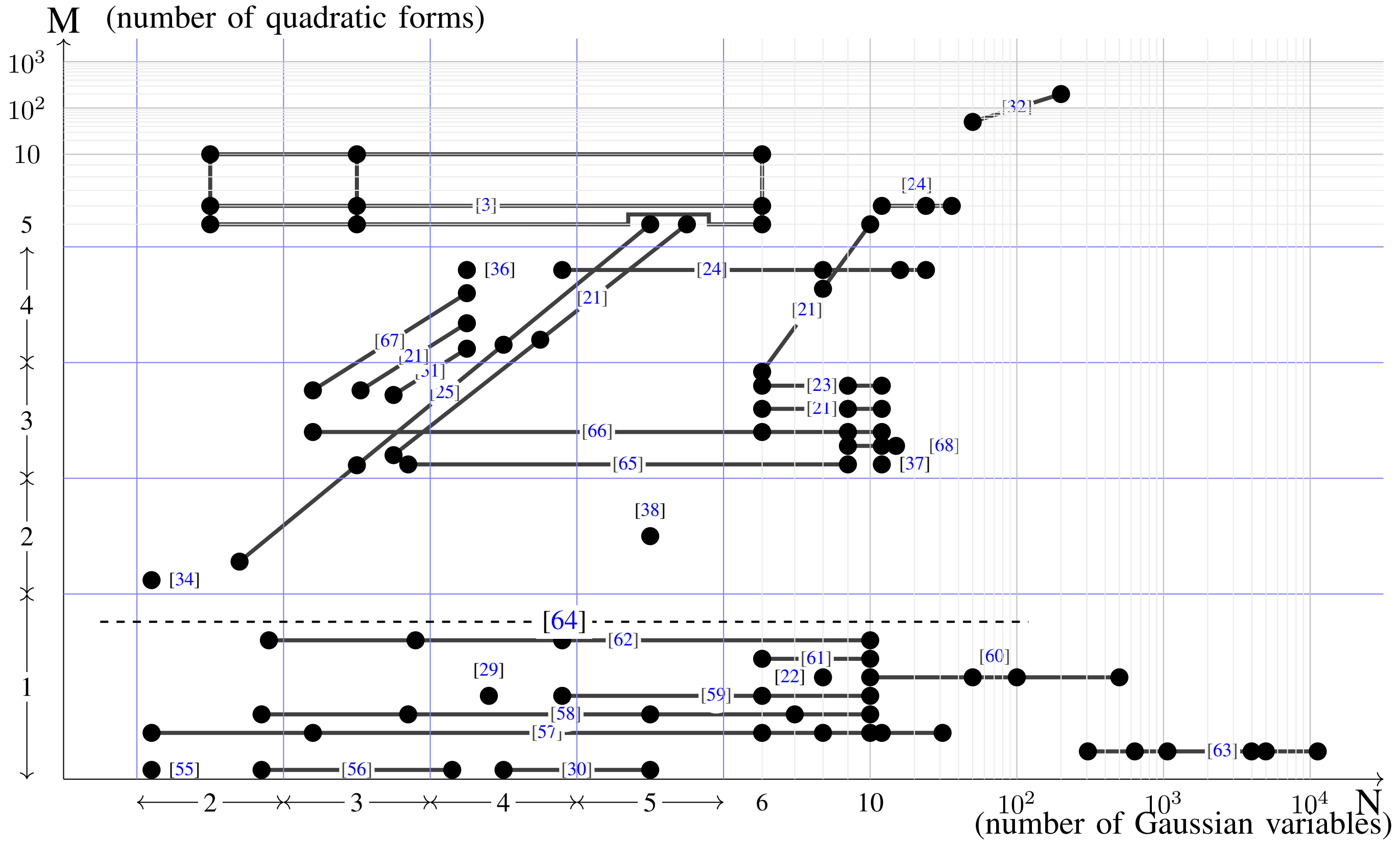
\begin{figure*}
    \centering

\begin{tikzpicture}[xscale=0.95,yscale=0.6]
    \draw[->] (0,0) -- (18,0);
    \draw[->] (0,0) -- (0,16);
    \Text[x=17.8,y=-0.5,fontsize=\Large]{N}
    \Text[x=18.2,y=-1,fontsize=\large,anchor=east]{(number of Gaussian variables)}
    \Text[x=0,y=16.4,fontsize=\Large]{M}
    \Text[x=0.5,y=16.4,fontsize=\large,anchor=west]{(number of quadratic forms)}

    \draw[<->] (1,-0.5) -- (3,-0.5);
    \Text[x=2,y=-0.5,style={fill=white}]{2}
    \draw[<->] (3,-0.5) -- (5,-0.5);
    \Text[x=4,y=-0.5,style={fill=white}]{3}
    \draw[<->] (5,-0.5) -- (7,-0.5);
    \Text[x=6,y=-0.5,style={fill=white}]{4}
    \draw[<->] (7,-0.5) -- (9,-0.5);
    \Text[x=8,y=-0.5,style={fill=white}]{5}

    \Text[x=11,y=-0.5]{10}
    \Text[x=13,y=-0.5]{$10^2$}
    \Text[x=15,y=-0.5]{$10^3$}
    \Text[x=17,y=-0.5]{$10^4$}

    \draw[<->] (-0.5,0) -- (-0.5,4);
    \Text[x=-0.5,y=2,style={fill=white}]{1}
    \draw[<->] (-0.5,4) -- (-0.5,6.5);
    \Text[x=-0.5,y=5.25,style={fill=white}]{2}
    \draw[<->] (-0.5,6.5) -- (-0.5,9);
    \Text[x=-0.5,y=7.75,style={fill=white}]{3}
    \draw[<->] (-0.5,9) -- (-0.5,11.5);
    \Text[x=-0.5,y=10.25,style={fill=white}]{4}

    \Text[x=-0.5,y=11.9871,fontsize=\small]{5}
    \Text[x=-0.5,y=13.5]{$10$}
    \Text[x=-0.5,y=14.5]{$10^2$}
    \Text[x=-0.5,y=15.5]{$10^3$}

    \draw[blue!50] (1,0) -- (1,16);
    \draw[blue!50] (3,0) -- (3,16);
    \draw[blue!50] (5,0) -- (5,16);
    \draw[blue!50] (7,0) -- (7,16);
    \draw[blue!50] (9,0) -- (9,16);

    \draw[blue!50] (0,4) -- (18,4);
    \draw[blue!50] (0,6.5) -- (18,6.5);
    \draw[blue!50] (0,9) -- (18,9);
    \draw[blue!50] (0,11.5) -- (18,11.5);
    \draw[gray!50] (0,13.5) -- (18,13.5);

    \draw[gray!15] (0,11.9871) -- (18,11.9871);
    \draw[gray!15] (0,12.3850) -- (18,12.3850);
    \draw[gray!15] (0,12.7215) -- (18,12.7215);
    \draw[gray!15] (0,13.0129) -- (18,13.0129);
    \draw[gray!15] (0,13.27) -- (18,13.27);

    \draw[gray!15] (0,13.8010) -- (18,13.8010);
    \draw[gray!15] (0,13.9771) -- (18,13.9771);
    \draw[gray!15] (0,14.1021) -- (18,14.1021);
    \draw[gray!15] (0,14.1990) -- (18,14.1990);
    \draw[gray!15] (0,14.2782) -- (18,14.2782);
    \draw[gray!15] (0,14.3451) -- (18,14.3451);
    \draw[gray!15] (0,14.4031) -- (18,14.4031);
    \draw[gray!15] (0,14.4542) -- (18,14.4542);
    \draw[gray!50] (0,14.5000) -- (18,14.5000);

    \draw[gray!15] (0,14.8010) -- (18,14.8010);
    \draw[gray!15] (0,14.9771) -- (18,14.9771);
    \draw[gray!15] (0,15.1021) -- (18,15.1021);
    \draw[gray!15] (0,15.1990) -- (18,15.1990);
    \draw[gray!15] (0,15.2782) -- (18,15.2782);
    \draw[gray!15] (0,15.3451) -- (18,15.3451);
    \draw[gray!15] (0,15.4031) -- (18,15.4031);
    \draw[gray!15] (0,15.4542) -- (18,15.4542);
    \draw[gray!50] (0,15.5000) -- (18,15.5000);

    \draw[gray!15] (9.5261,0) -- (9.5261,16);
    \draw[gray!15] (9.9709,0) -- (9.9709,16);
    \draw[gray!15] (10.3561,0) -- (10.3561,16);
    \draw[gray!15] (10.6960,0) -- (10.6960,16);

    \Text[x=9.5261,y=-0.5,fontsize=\small]{6}

    \draw[gray!15] (11.6021,0) -- (11.6021,16);
    \draw[gray!15] (11.9542,0) -- (11.9542,16);
    \draw[gray!15] (12.2041,0) -- (12.2041,16);
    \draw[gray!15] (12.3979,0) -- (12.3979,16);
    \draw[gray!15] (12.5563,0) -- (12.5563,16);
    \draw[gray!15] (12.6902,0) -- (12.6902,16);
    \draw[gray!15] (12.8062,0) -- (12.8062,16);
    \draw[gray!15] (12.9085,0) -- (12.9085,16);

    \draw[gray!15] (13.6021,0) -- (13.6021,16);
    \draw[gray!15] (13.9542,0) -- (13.9542,16);
    \draw[gray!15] (16.2041,0) -- (16.2041,16);
    \draw[gray!15] (14.3979,0) -- (14.3979,16);
    \draw[gray!15] (14.5563,0) -- (14.5563,16);
    \draw[gray!15] (14.6902,0) -- (14.6902,16);
    \draw[gray!15] (14.8062,0) -- (14.8062,16);
    \draw[gray!15] (14.9085,0) -- (14.9085,16);

    \draw[gray!15] (13.6021,0) -- (13.6021,16);
    \draw[gray!15] (13.9542,0) -- (13.9542,16);
    \draw[gray!15] (14.2041,0) -- (14.2041,16);
    \draw[gray!15] (14.3979,0) -- (14.3979,16);
    \draw[gray!15] (14.5563,0) -- (14.5563,16);
    \draw[gray!15] (14.6902,0) -- (14.6902,16);
    \draw[gray!15] (14.8062,0) -- (14.8062,16);
    \draw[gray!15] (14.9085,0) -- (14.9085,16);

    \draw[gray!15] (15.6021,0) -- (15.6021,16);
    \draw[gray!15] (15.9542,0) -- (15.9542,16);
    \draw[gray!15] (16.2041,0) -- (16.2041,16);
    \draw[gray!15] (16.3979,0) -- (16.3979,16);
    \draw[gray!15] (16.5563,0) -- (16.5563,16);
    \draw[gray!15] (16.6902,0) -- (16.6902,16);
    \draw[gray!15] (16.8062,0) -- (16.8062,16);
    \draw[gray!15] (16.9085,0) -- (16.9085,16);

    \draw[gray!50] (11,0) -- (11,16);
    \draw[gray!50] (13,0) -- (13,16);
    \draw[gray!50] (15,0) -- (15,16);
    \draw[gray!50] (17,0) -- (17,16);

    \Vertex[x=1.2,y=0.2,size=.06,color=black,label=\cite{cuiExactDistributionProduct2016},position=right]{Cui}
    \Vertex[x=2.7,y=0.2,size=.06,color=black]{Ramirez1}
    \Vertex[x=5.3,y=0.2,size=.06,color=black]{Ramirez2}
    \Edge[label=\cite{ramirez-espinosaNewApproachStatistical2019}](Ramirez1)(Ramirez2)

    \Vertex[x=6,y=0.2,size=.06,color=black]{Naffouri1}
    \Vertex[x=8,y=0.2,size=.06,color=black]{Naffouri2}
    \Edge[label=\cite{al-naffouriDistributionIndefiniteQuadratic2016}](Naffouri1)(Naffouri2)

    \Vertex[x=1.2,y=1,size=.06,color=black]{Gardini1}
    \Vertex[x=3.4,y=1,size=.06,color=black]{Gardini2}
    \Vertex[x=9.5261,y=1,size=.06,color=black]{Gardini3}
    \Vertex[x=10.3561,y=1,size=.06,color=black]{Gardini4}
    \Vertex[x=11,y=1,size=.06,color=black]{Gardini5}
    \Vertex[x=11.1584,y=1,size=.06,color=black]{Gardini6}
    \Vertex[x=11.987,y=1,size=.06,color=black]{Gardini6}
    \Edge[label=\cite{gardiniMellinTransformManage2022}](Gardini1)(Gardini6)

    \Vertex[x=2.7,y=1.4,size=.06,color=black]{Kuonen1}
    \Vertex[x=4.7,y=1.4,size=.06,color=black]{Kuonen2}
    \Vertex[x=8,y=1.4,size=.06,color=black]{Kuonen3}
    \Vertex[x=9.9709,y=1.4,size=.06,color=black]{Kuonen4}
    \Vertex[x=11,y=1.4,size=.06,color=black]{Kuonen5}
    \Edge[label=\cite{kuonenSaddlepointApproximationsDistributions1999}](Kuonen1)(Kuonen5)

    \Vertex[x=6.8,y=1.8,size=.06,color=black]{Ha1}
    \Vertex[x=9.5261,y=1.8,size=.06,color=black]{Ha2}
    \Vertex[x=11,y=1.8,size=.06,color=black]{Ha3}
    \Edge[label=\cite{haAccurateApproximationDistribution2013}](Ha1)(Ha3)

    \Vertex[x=5.8,y=1.8,size=.06,color=black,label=\cite{raphaeliDistributionNoncentralIndefinite1996},position=above]{raphaelli}

    \Vertex[x=11,y=2.2,size=.06,color=black]{Zhang1}
    \Vertex[x=12.3979,y=2.2,size=.06,color=black]{Zhang2}
    \Vertex[x=13,y=2.2,size=.06,color=black]{Zhang3}
    \Vertex[x=14.3979,y=2.2,size=.06,color=black]{Zhang4}
    \Edge[label=\cite{zhangEfficientAccurateApproximation2020},position=above](Zhang1)(Zhang4)

    \Vertex[x=9.5261,y=2.6,size=.06,color=black]{Lindsay1}
    \Vertex[x=11,y=2.6,size=.06,color=black]{Lindsay2}
    \Edge[label=\cite{lindsayMomentBasedApproximationsDistributions2000}](Lindsay1)(Lindsay2)

    \Vertex[x=2.8,y=3,size=.06,color=black]{Liu1}
    \Vertex[x=4.8,y=3,size=.06,color=black]{Liu2}
    \Vertex[x=6.8,y=3,size=.06,color=black]{Liu3}
    \Vertex[x=11,y=3,size=.06,color=black]{Liu4}
    \Edge[label=\cite{liuNewChisquareApproximation2009},distance=0.6](Liu1)(Liu4)

    \Vertex[x=10.3561,y=2.2,size=.06,color=black,,label=\cite{ropokisQuadraticFormsNormal2008},position=left]{Ropokis}

    \Vertex[x=13.9686,y=0.6,size=.06,color=black]{Chen1}
    \Vertex[x=14.6083,y=0.6,size=.06,color=black]{Chen2}
    \Vertex[x=15.0531,y=0.6,size=.06,color=black]{Chen3}
    \Vertex[x=16.2009,y=0.6,size=.06,color=black]{Chen4}
    \Vertex[x=16.3952,y=0.6,size=.06,color=black]{Chen5}
    \Vertex[x=17.1030,y=0.6,size=.06,color=black]{Chen6}
    \Edge[label=\cite{chenNumericalEvaluationMethods2019},distance=0.6](Chen1)(Chen6)

    \draw[dashed,thick] (0.5,3.4) -- (13.15836249,3.4);
    \Text[x=6.829181246,y=3.4,style={fill=white}]{\cite{ramirez-espinosaNewApproximationDistribution2019}}

    \Vertex[x=1.2,y=4.3,color=black,size=0.06,label=\cite{beaulieuNovelRepresentationsBivariate2011},position=right]{BeaulieuBiv}
    \Vertex[x=2.4,y=4.7,color=black,size=0.06]{Bithas1}
    \Vertex[x=4,y=6.7820,color=black,size=0.06]{Bithas2}
    \Vertex[x=6,y=9.3846,color=black,size=0.06]{Bithas2}
    \Vertex[x=8,y=11.9871,color=black,size=0.06]
    {Bithas4}
    \Edge[label=\cite{bithasNovelResultsMultivariate2019}](Bithas1)(Bithas4)

    \Vertex[x=4.5,y=7,color=black,size=0.06]{Beaulieu1}
    \Vertex[x=6.5,y= 9.4935,color=black,size=0.06]{Beaulieu2}
    \Vertex[x=8.5,y=11.9871,color=black,size=0.06]{Beaulieu3}
    \Edge[label=\cite{beaulieuNovelSimpleRepresentations2011},distance=0.7](Beaulieu1)(Beaulieu3)

    \Vertex[x=11.15836249,y=6.8,label=\cite{dharmawansaNewSeriesRepresentation2009},color=black,size=0.06,position=right]{DharwamansaReal}

    \Vertex[x=4.7,y=6.8,color=black,size=0.06]{Dharmawansa1}
    \Vertex[x=10.6960,y=6.8,color=black,size=0.06]{Dharmawansa2}
    \Edge[label=\cite{dharmawansaDiagonalDistributionComplex2009}](Dharmawansa1)(Dharmawansa2)

    \Vertex[x=3.4,y=7.5,color=black,size=0.06]{Hagedorn1}
    \Vertex[x=11.15836249,y=7.5,color=black,size=0.06]{Hagedorn4}
    \Vertex[x=10.6960,y=7.5,color=black,size=0.06]{Hagedorn3}
    \Vertex[x=9.5261,y=7.5,color=black,size=0.06]{Hagedorn2}
    \Edge[label=\cite{hagedornTrivariateChisquaredDistribution2006}](Hagedorn1)(Hagedorn4)

    \Vertex[x=4.5,y=8.3,color=black,size=0.06]{Wiegand1}
    \Vertex[x=5.5,y=9.3,color=black,size=0.06]{Wiegand2}
    \Edge[label=\cite{wiegandSeriesApproximationsRayleigh2019}](Wiegand1)(Wiegand2)

    \Vertex[x=4.05,y=8.4,color=black,size=0.06]{BeaulieuDiag1}
    \Vertex[x=5.5,y=9.85,color=black,size=0.06]{BeaulieuDiag2}
    \Edge[label=\cite{beaulieuNovelSimpleRepresentations2011}](BeaulieuDiag1)(BeaulieuDiag2)

    \Vertex[x=3.4,y=8.4,color=black,size=0.06]{Chen1}
    \Vertex[x=5.5,y=10.5,color=black,size=0.06]{Chen2}
    \Edge[label=\cite{chenInfiniteSeriesRepresentations2005}](Chen1)(Chen2)
    \Vertex[x=5.5,y=11,label=\cite{tekinayMomentsQuadrivariateRayleigh2020},color=black,size=0.06,position=right]{Tekinay}

    \Vertex[x=9.5261,y=8,color=black,size=0.06]{BeaulieuHoriz1}
    \Vertex[x=10.6960,y=8,color=black,size=0.06]{BeaulieuHoriz2}
    \Vertex[x=11.15836249,y=8,color=black,size=0.06]{BeaulieuHoriz3}
    \Edge[label=\cite{beaulieuNovelSimpleRepresentations2011}](BeaulieuHoriz1)(BeaulieuHoriz3)

    \Vertex[x=9.5261,y=8.5,color=black,size=0.06]{Peppas1}
    \Vertex[x=10.6960,y=8.5,color=black,size=0.06]{Peppas2}
    \Vertex[x=11.15836249,y=8.5,color=black,size=0.06]{Peppas3}
    \Edge[label=\cite{peppasTrivariateNakagamimDistribution2009}](Peppas1)(Peppas3)

    \Vertex[x=9.5261,y=8.8,color=black,size=0.06]{BeaulieuDD1}
    \Vertex[x=10.3561,y=10.5948,color=black,size=0.06]{BeaulieuDD2}
    \Vertex[x=11,y=11.9871,color=black,size=0.06]{BeaulieuDD3}
    \Edge[label=\cite{beaulieuNovelSimpleRepresentations2011},distance=0.4](BeaulieuDD1)(BeaulieuDD3)

    \Vertex[x=6.8,y=11,color=black,size=0.06]{Morales1}
    \Vertex[x=10.3561,y=11,color=black,size=0.06]{Morales2}
    \Vertex[x=11.40823997,y=11,color=black,size=0.06]{Morales3}
    \Vertex[x=11.76042248,y=11,color=black,size=0.06]{Morales4}

    \Edge[label=\cite{morales-jimenezDiagonalDistributionComplex2011},distance=0.4](Morales1)(Morales4)

    \Vertex[x=11.15836249,y=12.3850,color=black,size=0.06]{MoralesS1}
    \Vertex[x=11.76042248,y=12.3850,color=black,size=0.06]{MoralesS2}
    \Vertex[x=12.112605,y=12.3850,color=black,size=0.06]{MoralesS3}
    \Edge[label=\cite{morales-jimenezDiagonalDistributionComplex2011},position=above](MoralesS1)(MoralesS3)

    \Vertex[x=2,y=11.9871,color=black,size=0.06]{1Dickhaus1}
    \Vertex[x=2,y=12.3850,color=black,size=0.06]{2Dickhaus1}
    \Vertex[x=2,y=13.5,color=black,size=0.06]{3Dickhaus1}

    \Vertex[x=4,y=11.9871,color=black,size=0.06]{1Dickhaus2}
    \Vertex[x=4,y=12.3850,color=black,size=0.06]{2Dickhaus2}
    \Vertex[x=4,y=13.5,color=black,size=0.06]{3Dickhaus2}

    \Vertex[x=9.5261,y=11.9871,color=black,size=0.06]{1Dickhaus3}
    \Vertex[x=9.5261,y=12.3850,color=black,size=0.06]{2Dickhaus3}
    \Vertex[x=9.5261,y=13.5,color=black,size=0.06]{3Dickhaus3}

    \Edge[path={{7.7,11.9871},{7.7,12.2},{8.8,12.2},{8.8,11.9871}}](1Dickhaus1)(1Dickhaus3)
    \Edge[label=\cite{dickhausSurveyMultivariateChisquare2015}](2Dickhaus1)(2Dickhaus3)
    \Edge (3Dickhaus1)(3Dickhaus3)
    \Edge (3Dickhaus1)(1Dickhaus1)
    \Edge (3Dickhaus2)(1Dickhaus2)
    \Edge (3Dickhaus3)(1Dickhaus3)

    \Vertex[x=12.3979,y=14.1990,color=black,size=0.06]{Khammassi1}
    \Vertex[x=13.6021,y=14.8010,color=black,size=0.06]{Khammassi2}
    \Edge[label=\cite{khammassiNewAnalyticalApproximation2022}](Khammassi1)(Khammassi2)

    \Vertex[x=8,y=5.25,color=black,size=0.06,label=\cite{schoneJointDistributionQuadratic2000},position=above]{Schone}

    \Vertex[x=11.15836249,y=7.2,color=black,size=0.06]{Hemachandra2}
    \Vertex[x=10.6960,y=7.2,color=black,size=0.06]{Hemachandra1}
    \Vertex[x=11.35218252,y=7.2,color=black,size=0.06]{Hemachandra3}
    \Edge[label=\cite{hemachandraNovelRepresentationsEquicorrelated2011},distance=1.9](Hemachandra1)(Hemachandra3)
\end{tikzpicture}%

    \caption{Representative references on quadratic forms indexed by the number of Gaussian variables $N$ and the number of quadratic forms $M$ considered. Points with $M=1$ correspond to single quadratic-form results, whereas points with $M>1$ correspond to multiform or joint-distribution settings. The figure illustrates the range of problem sizes and highlights the distinction between single-form methods and genuinely multivariate quadratic-form problems.}
    \label{fig:MvsN}
\end{figure*}

\paragraph{Typical values of $M$, $N$}: In \Cref{fig:MvsN} we consider a representative set of references from the literature that have provided computations of CDF/PDF of quadratic forms and plot the number of quadratic forms $M$ (y-axis) and the number of Gaussians $N$ (x-axis). Quadratic forms appear with as large as $M \approx 200$ (simulation of MIMO Fluid antenna system) and $N \approx 12000$ (12000 genetic bases). Although not apparent in \Cref{fig:MvsN}, this trend is also occurring with time, larger numbers of quadratic forms and larger number of Gaussian variables.

\subsection{Representation of Quadratic Forms}
\label{subsec:RepresenationOfQuadraticForms}

The distributional analysis of a single QF usually begins by reducing it to independent chi-square components. Consider the real form
\[
    \rs{Q}
    =
    \rv{x}^T\dmt{A}\rv{x}
    +
    \dv{b}^T\rv{x}
    +
    c,
    \qquad
    \rv{x}\sim\mathcal{N}_N(\dv{\mu},\dmt{\Sigma}).
\]
Let \(\dmt{\Sigma}=\dmt{B}\dmt{B}^T\), with
\(\dmt{B}\in\mathbb{R}^{N\times \Rank{\dmt{\Sigma}}}\) and \(\Rank{\dmt{\Sigma}}=\rank(\dmt{\Sigma})\), and write
\(\rv{x}\stackrel{d}{=}\dv{\mu}+\dmt{B}\rv{u}\), where
\(\rv{u}\sim\mathcal{N}_{\Rank{\dmt{\Sigma}}}(\dv{0},\dmt{I}_{\Rank{\dmt{\Sigma}}})\). Then
\begin{equation}
\begin{aligned}
    \rs{Q}
    \stackrel{d}{=}
    \rv{u}^T\dmt{B}^T\dmt{A}\dmt{B}\rv{u}
    +
    (2\dmt{A}\dv{\mu}+\dv{b})^T\dmt{B}\rv{u}
    +
    c',
\end{aligned}
\label{eq:B^TAB}
\end{equation}
where
\[
    c'
    =
    \dv{\mu}^T\dmt{A}\dv{\mu}
    +
    \dv{b}^T\dv{\mu}
    +
    c .
\]
Diagonalize
\[
    \dmt{B}^T\dmt{A}\dmt{B}
    =
    \dmt{P}\dmt{\Lambda}\dmt{P}^T,
    \qquad
    \dmt{\Lambda}=\diag(\lambda_1,\ldots,\lambda_{\Rank{\dmt{\Sigma}}}),
\]
and define
\[
    \rv{z}=\dmt{P}^T\rv{u},
    \qquad
    \dv{d}
    =
    \dmt{P}^T\dmt{B}^T(2\dmt{A}\dv{\mu}+\dv{b}).
\]
Since \(\rv{z}\sim\mathcal{N}_{\Rank{\dmt{\Sigma}}}(\dv{0},\dmt{I}_{\Rank{\dmt{\Sigma}}})\),
\begin{equation}
    \rs{Q}
    \stackrel{d}{=}
    \sum_{i=1}^{r}\lambda_i\rs{z}_i^2
    +
    \sum_{i=1}^{r}d_i\rs{z}_i
    +
    c'.
    \label{RawDecomposition}
\end{equation}
For each nonzero \(\lambda_i\), completing the square gives
\[
    \lambda_i\rs{z}_i^2+d_i\rs{z}_i
    =
    \lambda_i(\rs{z}_i+h_i)^2
    -
    \lambda_i h_i^2,
    \qquad
    h_i=\frac{d_i}{2\lambda_i}.
\]
Thus, after separating the zero and nonzero eigenvalue directions,
\begin{align}
    \rs{Q}
    &\stackrel{d}{=}
    \sum_{i=1}^{\rankFinal}
    \lambda_i(\rs{z}_i+h_i)^2
    +
    \sum_{i=\rankFinal+1}^{\Rank{\dmt{\Sigma}}}
    d_i\rs{z}_i
    +
    c''                          \nonumber            \\
    &\sim
    \sum_{i=1}^{\rankFinal}
    \lambda_i\chi_1^2(h_i^2)
    +
    \sigma\mathcal{N}(0,1)
    +
    c'',
\label{eqn:QF_rep1}
\tag{QFa}
\end{align}
where \(\rankFinal=\rank(\dmt{B}^T\dmt{A}\dmt{B})\),
\[
    c''
    =
    c'
    -
    \sum_{i=1}^{r_A}\lambda_i h_i^2,
    \qquad
    \sigma^2
    =
    \sum_{i=r_A+1}^{r}d_i^2 .
\]
Note that the Gaussian term vanishes if and only if
$ d_i=0$ for every $i$ such that $\lambda_i=0$.

\begin{proposition}[Diagonal representation of a real QF]
A real quadratic form in Gaussian random variables can be represented as (i) a linear combination of independent noncentral chi-square variables, plus (ii) an independent Gaussian term and (iii) a constant. If \(d_i=0\) for all zero-eigenvalue directions, then the Gaussian term vanishes and the form reduces to a shifted linear combination of independent noncentral chi-square variables.
\end{proposition}

A \textbf{central quadratic form} is one whose diagonal representation contains only central chi-square variables. A QF is called \textbf{positive definite}, \textbf{negative definite}, or \textbf{ indefinite } according to the signs of its nonzero eigenvalues. Zero eigenvalues affect the distribution only through possible residual linear terms.

A Hermitian complex quadratic form can be converted into a real QF in \(2N\) variables. Write
\[
    \rv{x}=\rv{x}_R+i\rv{x}_I,\quad
    \dmt{A}=\dmt{A}_R+i\dmt{A}_I,\quad
    \dv{b}=\dv{b}_R+i\dv{b}_I,
\]
and define
\[
    \widetilde{\rv{x}}
    =
    \begin{bmatrix}
    \rv{x}_R\\
    \rv{x}_I
    \end{bmatrix},
    \qquad
    \widetilde{\dv{b}}
    =
    \begin{bmatrix}
    \dv{b}_R\\
    \dv{b}_I
    \end{bmatrix},
    \qquad
    \widetilde{\dmt{A}}
    =
    \begin{bmatrix}
    \dmt{A}_R & -\dmt{A}_I\\
    \dmt{A}_I & \dmt{A}_R
    \end{bmatrix}.
\]
Since \(\dmt{A}=\dmt{A}^H\), the matrix \(\widetilde{\dmt{A}}\) is real symmetric, and
\[
    \rs{Q}
    =
    \widetilde{\rv{x}}^T
    \widetilde{\dmt{A}}
    \widetilde{\rv{x}}
    +
    \widetilde{\dv{b}}^T
    \widetilde{\rv{x}}
    +
    c .
\]
Therefore, the real diagonal representation above also applies to Hermitian complex forms after real embedding.

Repeated eigenvalues can be collected. If the distinct nonzero eigenvalues are
\(\omega_1,\ldots,\omega_L\), with multiplicities \(\nu_1,\ldots,\nu_L\), then the same distribution may be written as
\begin{equation}
    \rs{Q}
    \stackrel{d}{=}
    \sum_{\ell=1}^{L}
    \omega_\ell
    \chi_{\nu_\ell}^2(\delta_\ell^2)
    +
    \sigma\mathcal{N}(0,1)
    +
    c'',
    \label{eqn:QF_rep_multiplicity}
\end{equation}
where \(\delta_\ell^2\) is the sum of the squared shifts associated with the eigenspace of \(\lambda_\ell\).

Thus, a single QF may be described either by its \emph{raw parameters}
\((\dmt{A},\dv{b},c,\dv{\mu},\dmt{\Sigma})\), by its \emph{effective parameters}
\((\lambda_i,h_i)\), or by the \emph{reduced effective parameters}
\((\omega_\ell,\nu_\ell,\delta_\ell^2)\). These representations are equivalent for a single QF and lead directly to its MGF. For multiforms and ratios, however, diagonalizing one form is generally not enough: unless the matrices are jointly diagonalizable, the different forms cannot be expressed using the same independent chi-square components.

\section{Applications}
\label{sec:Applications}
\label{sec:applications}
In this section, we provide a brief overview of how QFGRVs arise in some applications. Due to space limitations, the treatment is simplified and presented in as concise a model as possible to illustrate how the Gaussian assumption appears and how the problem is formulated into a quadratic form.

\paragraph{Value-at-Risk of Financial Portfolios}
A financial portfolio consists of asset positions whose values depend on market factors such as interest rates, exchange rates, commodity prices, inflation, and stock prices. Let \(\rv{x}\in\mathbb{R}^N\) denote the random vector of market factors, and let \(\rs{V}(\rv{x})\) denote the portfolio value. If \(V_0=V(\dv{x}_0)\) is the current value at the current market point \(\dv{x}_0\), then a typical value-at-risk question asks for
\[
    \mathbb{P}\{\rs{V}(\rv{x})\le (1-\alpha)V_0\}.
\]
For moderate market fluctuations, write \(\Delta\rv{x}=\rv{x}-\dv{x}_0\) and approximate \(\rs{V}(\rv{x})\) by its second-order Taylor expansion:
\[
    \rs{V}(\rv{x})
    \approx
    V_0
    +
    \nabla V(\dv{x}_0)^T\Delta\rv{x}
    +
    \frac{1}{2}
    \Delta\rv{x}^T
    \nabla^2 V(\dv{x}_0)
    \Delta\rv{x}.
\]
Hence, the approximated portfolio value has the QF representation is $
    \rs{Q}
    =
    \Delta\rv{x}^T\dmt{A}\Delta\rv{x}
    +
    \dv{b}^T\Delta\rv{x}
    +
    c,
$ where $
    \dmt{A}=\frac{1}{2}\nabla^2 V(\dv{x}_0),\quad
    \dv{b}=\nabla V(\dv{x}_0),\quad
    c=V_0 .
$
If \(\Delta\rv{x}\) is modeled as Gaussian, then \(\rs{Q}\) is a QFGRV and the value-at-risk probability is approximated by
\[
    \mathbb{P}\{\rs{Q}\le (1-\alpha)V_0\}.
\]
Thus, value-at-risk leads to a CDF calculation, while related quantities such as expected shortfall involve tail moments. Further exposition can be found in \cite[Sec. 22]{hull2022OptionsFuturesOther} and references therein.

\paragraph{System Probability of Failure}
Quadratic forms also arise in reliability engineering, where uncertain component, material, or operating parameters may cause a system to violate design requirements. Let \(\rs{g}_m(\rv{x})\), \(m=1,\ldots,M\), denote limit-state functions arranged so that the \(m\)th failure event occurs when \(\rs{g}_m(\rv{x})>0\). The system failure probability is
\[
\begin{aligned}
 P_f &= \mathbb{P}\left\{\bigcup_{m=1}^{M} \rs{g}_m(\rv{x})>0\right\}\\
     &= 1-\mathbb{P}\{\rs{g}_1(\rv{x})\le0,\ldots,\rs{g}_M(\rv{x})\le0\}.
\end{aligned}
\]
Around a nominal design point \(\dv{x}_0\), with \(\Delta\rv{x}=\rv{x}-\dv{x}_0\), each limit-state function may be approximated by
\[
    \rs{g}_m(\rv{x})
    \approx
    g_m(\dv{x}_0)
    +
    \nabla g_m(\dv{x}_0)^T\Delta\rv{x}
    +
    \frac{1}{2}
    \Delta\rv{x}^T\nabla^2 g_m(\dv{x}_0)\Delta\rv{x}.
\]
Thus,
\[
    \rs{Q}_m
    =
    \Delta\rv{x}^T\dmt{A}_m\Delta\rv{x}
    +
    \dv{b}_m^T\Delta\rv{x}
    +
    c_m,
\]
where
\[
    \dmt{A}_m=\frac{1}{2}\nabla^2 g_m(\dv{x}_0),
    \quad
    \dv{b}_m=\nabla g_m(\dv{x}_0),
    \quad
    c_m=g_m(\dv{x}_0).
\]
If \(\Delta\rv{x}\) is Gaussian, then \((\rs{Q}_1,\ldots,\rs{Q}_M)\) is a quadratic multiform and
\[
    P_f
    \approx
    1-
    \mathbb{P}\{\rs{Q}_1\le0,\ldots,\rs{Q}_M\le0\}.
\]
Unlike value-at-risk, reliability analysis naturally leads to joint CDFs of multiple quadratic forms. Since such probabilities may be evaluated repeatedly inside design optimization loops, computational efficiency is important \cite{duProbabilisticEngineeringDesign2005,hu2021Second-orderreliabilitymethodsareview}. Simplified numerical examples can be found in \cite[Sec. 4]{hu2021Second-orderreliabilitymethodsareview}

\paragraph{MIMO Antenna Systems}
In MIMO systems, the channel between transmit and receive antennas is commonly modeled by a random matrix
\[
    \rmt{H}=\dmt{R}_R^{1/2}\rmt{G}\dmt{R}_T^{1/2},
\]
where \(\dmt{R}_R\) and \(\dmt{R}_T\) describe receive and transmit correlations and \(\rmt{G}\) has complex Gaussian entries. For a short block, the received vector is
\[
    \rv{y}=\rmt{H}\dv{x}+\rv{w}.
\]
In maximum-ratio combining (MRC), the receiver forms a weighted sum of the received signals using weights matched to the channel. For a single transmitted stream with channel vector \(\rv{h}\), the output SNR is proportional to
\[
    \sum_i |\rs{h}_i|^2
    =
    \rv{h}^H\rv{h},
\]
which is a single Hermitian quadratic form. Thus, MRC leads to a single QF distribution for the output SNR.

In selection combining (SC), the receiver chooses the branch with the largest SNR. If \(\rs{SNR}_i\) denotes the SNR of branch \(i\), then
\[
    \mathbb{P}\{\rs{SNR}<q\}
    =
    \mathbb{P}\{\rs{SNR}_1<q,\ldots,\rs{SNR}_M<q\}.
\]
Hence SC requires the joint CDF of several correlated quadratic forms, often a multivariate chi-square distribution. More elaborate combining schemes may lead to joint distributions of quadratic forms that are not reducible to standard multi-chi-square models \cite{dharmawansaDiagonalDistributionComplex2009}.

\paragraph{Localization}: Estimation problems in Localization  such as Direction of Arrival \cite{athleySpaceTime2003,athleyThresholdRegionPerformance2005} or Time of Flight problems \cite{alsharif2017ZadoffChuCodedUltrasonicSignals} quite often lead to quadratic forms. For concreteness, consider an ultrasonic system such as those in \cite{alsharif2017ZadoffChuCodedUltrasonicSignals}. The transmitted carrier is modulated with some digital sequence, that alllows easy correlation and recovery of time of flight at the receiver side. The transmitted signal $x(t)$ is affected by some delay $t_0$ and gain, such that at the receive side it is represented as; $y = \alpha x(t -t_0) + w(t)$. The equivalent discretized model is $y = \alpha x_{\tau_0} + w$. The receiver correlated the sampled received signal $y$ with its local replica $x_\tau$ for various values of $\tau$. The peak of this correlation signal gives an estimate of the time of flight. Denote by $\circledast$ the correlation operation then the estimate of the time of flight is given by: $$\hat \tau = \arg \max_{\tau} x_\tau \circledast y = \arg \max_{\tau} |x_\tau \circledast y|^2 = \arg\max_{\tau} |z|^2,$$
where $z_\tau = x_\tau \circledast y$. Since correlation is a linear operation, $z$ is also a complex Gaussian variable. Thus, its absolute squared is a non-central chi-square of two degrees of freedom. Note that the $z_\tau$ for various values of $\tau$ are correlated since they are linear combinations of the same Gaussian variables.
The probability of estimating the correct time of flight is the probability that $\prob{|z_{\tau_0}|^2 > |z_\tau|^2 \; \forall \tau \neq \tau_0}$. This requires evaluating the joint distribution of correlated chi-squares of degree 2. Alternatively, we can express the problem as $\prob{|z_\tau|^2 - |z_{\tau_0}|^2 \leq 0 \; \forall \tau \neq \tau_0}$. Although the domain of evaluation becomes easier (the negative orthant), the quadratic forms become more complicated.

\paragraph{Statistical Hypothesis Testing}
Many inference problems are formulated as statistical hypothesis tests. At their core is a test statistic whose null distribution is needed to compute a threshold or \(p\)-value. In some cases, the statistic is exactly a quadratic form in Gaussian data; in others, it is asymptotically a quadratic form because estimators, scores, or residuals become Gaussian under large-sample approximations.

Classical examples include Wald, Rao score, Wilks likelihood-ratio, and Neyman \(C(\alpha)\) tests \cite[Ch. 11]{liAGraduateCourseOnStatisticalInference2019}. In genetics, variance-component and kernel-based association tests also produce quadratic-form statistics, especially when quasilikelihood or score-test constructions are used \cite{LinVarianceComponentTesting1997,wuRarevariantAssociationTestingForSequencing2011,lumleyFastSKATSequenceKernel2018}. In these applications the main quantity of interest is typically a CDF or CCDF, such as
\[
    \mathbb{P}\{\rs{T}\ge t_{\mathrm{obs}}\},
\]
where \(\rs{T}\) is the test statistic. Thus, accurate evaluation of quadratic-form tail probabilities is central to hypothesis testing in statistics, genetics, and signal processing.

\section{Single Quadratic Forms}
\label{sec:SingleQuadraticForms}

Single quadratic forms are the most developed class of quadratic forms in Gaussian random variables. Many well-known distributions such as chi-square, noncentral chi-square, Rayleigh, Rician, Nakagami-m, and generalized Rice are in fact single quadratic forms in Gaussian random variables, or directly derivable from SQF. After diagonalization, their MGF, CF, CGF, moments, and cumulants are available in closed form. The main difficulty is therefore the recovery of the PDF and CDF from these transforms.

The available methods may be broadly classified into three groups, which we will cover in this section. First, analytical inversion methods attempt to invert the MGF or CF explicitly. These methods lead to finite closed-form formulas in special cases, such as central forms with even multiplicities or central Hermitian complex forms, and to infinite-series representations in more general definite or noncentral cases. Second, numerical inversion methods evaluate transform inversion formulas directly, usually through one-dimensional oscillatory integrals; the methods of Imhof and Davies are the most prominent examples for general SQFs. Third, approximate methods replace the quadratic form, or its transform, by a simpler surrogate. This class includes moment-matching approximations, approximation by sequences of random variables whose transforms converge to the target transform, and saddlepoint approximations. Finally, we treat ratios of quadratic forms, separately, because their CDFs can often be reduced to CDF evaluations of indefinite quadratic forms whose matrix depends on the evaluation point.

\subsection{MGF, CF, Moments and Cumulants}
\label{ssec:MGF_CF_Moments_Cumulants}
    The MGF, CF, CGF, moments and cumulants for a SQF are available in closed forms.
    Recall from \Cref{subsec:RepresenationOfQuadraticForms} that a real SQF can be represented as
    \begin{align}
        \rs{Q}&\stackrel{d}{=}\sum_{\ell=1}^{L}\omega_\ell\chi_1^2(\delta_\ell^2)+\sigma\mathcal{N}(0,1)+c'', \label{eqn:QF_rep2} \tag{QFb}
    \end{align}

    The MGF is defined as $M_{\rs{Q}}(t) := \mathbb{E}[e^{t\rs{Q}}]$ and given by \cite{daviesNumericalInversionCharacteristic1973}:
    \begin{equation}
        \label{eqn:MGF_SQF}
            M_{\rs{Q}}(t) = \exp\left(\dfrac{\sigma^2t^2}{2} + c''t \right)
            \prod_{\ell=1}^L \frac{\exp\left(  \frac{\delta_\ell^2\omega_\ell t}{1-2\omega_\ell t} \right)}{(1-2\omega_\ell t)^{\frac{\nu_\ell}{2}} }
    \end{equation}
    The region of convergence of the MGF is determined by the first positive and negative poles. Thus the MGF is valid for $t$ between \begin{equation}
    \frac{1}{2\displaystyle\min_{\omega_\ell<0}\omega_\ell}<t<\frac{1}{2\displaystyle\max_{\omega_\ell>0}\omega_\ell}\end{equation}
    For the positive definite forms, MGF is defined for $t \in (-\infty, ({2\max\omega_\ell})^{-1}] $ and reverse for negative forms. Thus, the MGF is always defined in a neighborhood of the origin and can be inverted.

    The MGF $M_{\rs{Q}}(t)$ can be analytically continued to an infinite complex strip around the origin. Denote the analytically continued function, $\Psi_{\rs{Q}}(z)$, $z = \gamma + i\beta$. The \emph{characteristic function} is obtained by restricting this analytic continuation to the imaginary axis, i.e., $\phi_{\rs{Q}}(\beta) = \mathbb{E}[e^{i \beta \rs{Q}}] = \Psi_{\rs{Q}}(i\beta), \forall \beta \in \mathbb{R}$. It is well-known that the Laplace transform of a random variable's density function $L_{\rs{Q}}(s)$ is closely related to the MGF.
    In fact, if the QF is positive definite (supported on the positive real line), then: $$ L_\rs{Q}(s) = \int_0^\infty f_\rs{Q}(q) e^{-sq} dq =\Psi_\rs{Q}(-s). $$ If the QF is indefinite (takes both positive and negative values), the Laplace transform (unilateral) misses information on the negative line.

    The CGF is defined by $K_\rs{Q}(t) = \ln M_\rs{Q}(t)$. Therefore,
    \begin{equation}
        \label{eq:CGF}
        K_\rs{Q}(t) = \dfrac{\sigma^2t^2}{2}+c^{\prime\prime}t - \dfrac{1}{2}\sum_{\ell=1}^L \nu_\ell\ln{(1-2\omega_\ell t)} + \sum_{\ell=1}^L \frac{\delta_\ell^2\omega_\ell t}{1-2\omega_\ell t}
    \end{equation}
     The $k$th \emph{moment} of a SQF is $\mu_k := \mathbb{E}[\rs{Q}^k]$, and can be obtained from the MGF via
    \begin{equation}
        \mu_k = \mathbb{E}[\rs{Q}^k] = \dfrac{d^k}{dt^k} M_\rs{Q}(t) |_{t=0}.
    \end{equation}
    The CGF can be expanded into $K_\rs{Q}(t) = \sum_{n=0}^\infty \kappa_n \frac{t^n}{n!}$. The coefficients of the CGF are known as the \emph{cumulants}. They are related to the moments through
     \begin{equation}
        \mu_k =  \sum_{\ell=0}^{k-1}\binom{k-1}{\ell}\expect{\rs{Q}^\ell}\kappa_{k-\ell} \label{eq:Moments-from-Cumulants}
    \end{equation}
    The following special cases are very useful:
    \begin{align}
        \kappa_1&=\mathbb{E}[\rs{Q}]=\sum_{\ell=1}^L\omega_\ell(\nu_\ell+\delta_\ell^2) + c'', \label{eq:cumulant1}\\
        \kappa_2&=\Var[\rs{Q}]=2\sum_{\ell=1}^L\omega_\ell^2(\nu_\ell+2\delta_\ell^2)+\sigma^2, \label{eq:cumulant2}\\
        \kappa_j&=2^{j-1}(j-1) ! \sum_{n=1}^L \omega_\ell^j\left(\nu_\ell + j \delta_\ell^2\right), \qquad j\geq 3. \label{eq:cumulants}
    \end{align}
    Using \Cref{eq:Moments-from-Cumulants,eq:cumulant1,eq:cumulant2,eq:cumulants}, any cumulant (and hence any moment) can be computed recursively.
    \subsection{PDF/CDF: Analytical Inversion of the MGF/CF}
    \label{ssec:pdfcdf:analytical}

    To tackle the problem of obtaining the CDF/PDF of any SQF, one has two options. \footnote{In fact, it can be shown that they are equivalent. See Appendix~\ref{subsec:MahmoudsProof} for the proof }: \begin{enumerate}[label=(\alph*)]
    \item Integrate (marginalize) the underlying Gaussian
    \begin{align}
        F_\rs{Q}(q)   &= \mathbb{P}[\rs{Q}<q] = \int_{\rs{Q}(\dv{x}) \le q} f_{\rv{x}} (\dv{x}) d \dv{x} \\
        f_{\rs{Q}}(q) &= \frac{d}{dq}\int_{\rs{Q}(\dv{x}) \le q} f_{\rv{x}} (\dv{x}) d \dv{x}
    \end{align}
    \item Invert MGF or CF through Fourier/Laplace inversion theorem:
    \begin{equation}
        f_\rs{Q}(q) = \dfrac{1}{2\pi i}\int_{\gamma -i\infty}^{\gamma + i\infty} M_\rs{Q}(t) e^{-qt} dt.
    \end{equation}
\end{enumerate}
Depending on the particular problem, one of these might be more tractable than the other(s). Generally, the MGF inversion path is more commonly used (more tractable). Note that the invertibility of the MGF is equivalent to the invertibility of the two-sided Laplace transform, not the unilateral one.

Referring to \Cref{eqn:QF_rep1,eqn:QF_rep_multiplicity}, we want to invert the MGF and obtain expressions of the PDF and CDF for any $\lambda_n$  (or $\omega_\ell$), $\rankFinal$ (or $L$), $h^2_n$ (or $\delta_\ell^2$), $\nu_\ell$. However, inverting the MGF analytically is difficult because of the square roots and exponentials. This difficulty is simplified when considering central forms with even degrees of freedom (\cref{sssec:CentralFormswithEvenMultiplicities}), Central hermitian and definite forms (\cref{sssec:DefiniteRealForms}). Note that the following discussion is valid for $c^{\prime\prime} = \sigma = 0$.
\subsubsection{Central Forms with Even degrees of freedom}
\label{sssec:CentralFormswithEvenMultiplicities}
    Recall that a central form has noncentrality parameter $\delta^2_\ell =0,~\forall \ell$. As an immediate result, the exponential term in the MGF \cref{eqn:MGF_SQF} ($c^{\prime\prime} = \sigma = 0$) disappears giving
        $$
            M_{\rs{Q}}(t)=\prod_{\ell=1}^L\dfrac{1}{(1-2\omega_\ell t)^{\nu_\ell/2}}.
        $$
    The MGF, as it stands in the expression above, is still not tractable. Had the square roots not been there, we could have decomposed it into partial fractions. If all eigenvalues occur in pairs, i.e., the multiplicities $\nu_\ell$ are even for $\ell=1,2,\ldots,L$. In this case, we can perform partial fraction decomposition as follows:
        $$
            M_{\rs{Q}}(t)= \prod_{\ell=1}^L\dfrac{1}{(1-2\omega_\ell t)^{\nu_\ell/2}}= \sum_{\ell=1}^L\sum_{k=1}^{\nu_\ell/2}\dfrac{A_{\ell k}}{(1-2\omega_\ell t)^k}.
        $$
     Since the inverse Laplace transform is linear, we can now invert the MGF. Indeed, each term corresponds to a scaled chi-square, and the CDF is then, \cite[Sec 4.3]{mathaiQuadraticFormsRandom1992}:
        \begin{equation}
            F_{\rs{Q}}(q)=\sum_{\ell=1}^L\sum_{k=1}^{\nu_\ell/2}A_{\ell k}F_{\chi_{2k}^2}\left(\dfrac{q}{\omega_\ell}\right).
        \label{eq:Mathai_Central_evenMultip_CDF}
    \end{equation}

    Hermitian forms are complex forms. They can be unfolded into real form with even degrees of freedom. Even degrees of freedom clear the square root in \eqref{eqn:MGF_SQF}, i.e., rationalize the MGF. If the form is also central, we recover the previous case with closed-form solutions. In  \cite[Eq. 30]{al-naffouriDistributionIndefiniteQuadratic2016}, the following result for complex Hermitian forms is derived:
  \begin{equation}
        F_{\rs{Q}}(q)=u(q)+\sum_{\ell=1}^L\sum_{k=1}^{\nu_\ell/2}\alpha_{\ell k}\dfrac{ q^{k-1}e^{-\frac{q}{\tilde{\omega}_\ell}}u\left(\frac{q}{\tilde{\omega}_\ell}\right)}{(k-1)!|\tilde{\omega}_\ell|^k}\label{eq:Naffouri-Central-CDF}
   \end{equation}
   The result is similar to that of \Cref{eq:Mathai_Central_evenMultip_CDF}, but using different terms. The coefficients, $A_{\ell k}$ and $\alpha_{\ell k}$ can be derived from each other
   (Appendix~\ref{subsec:MathaiNaffouriCoeffs}). Since both involve partial fraction decomposition, which is of complexity $O(L^3)$ together with diagonalization ($O(N^3)$), both methods scale cubically with the size of the problem. Thus, even if they are closed-form, they may be computationally prohibitive at large sizes. In this case, approximate methods may be more appropriate, see \Cref{subsec:SQFcomputationalConcerns}.

    Evenness of degrees of freedom, even without centrality, i.e., rational denominators of the MGF, facilitates inversion \cite{ramirez-espinosaNewApproachStatistical2019} as we shall see in \cref{sssec:Seq-RVs}.

    Note that for central with even degrees of freedom forms, the PDF and CDF can be computed for any $L$. If the centrality and the evenness degrees of freedom, or one of them, are violated, formulae of the PDF and the CDF become complicated. Consider the following special cases where $L=2$ (linear combinations of two chi-squares). Examples include Simon's expressions for certain differences of two chi-square variables \cite{simonProbabilityDistributionsInvolving2006}, which involve Modified Bessel functions and infinite series. The second example is Joarder and Omar's distribution of a sum of two correlated chi-square variables, which uses hypergeometric functions and infinite series of gamma functions \cite{joarderExactDistributionSum2013}. A final example is Cui et al.'s density for the product of two correlated normal variables \cite{cuiExactDistributionProduct2016} which involves double infinite series of Bessel functions. (see Appendix~\ref{subsec:SimonCuiJoarder}).  The previous three examples, together with the next three subsections, illustrate the central limitation of analytical inversion. Even when the quadratic form involves only two chi-square components, without evenness of degrees of freedom or centrality, explicit PDF/CDF expressions are complicated. %

\subsubsection{Definite Forms and Series Expansions}
    \label{sssec:DefiniteRealForms}
    To see where definiteness helps in analytic inversion, recall that the MGF is also the Laplace transform of the PDF (with $t =-s$). Consider now an expansion of the LT/MGF as an infinite sum of a sequence of functions $\hat{h}_k(s)$,
        \begin{equation}
            \hat{f}_\rs{Q}(s) = \sum_k c_k \hat{h}_k(s)
        \end{equation}
    These functions must be selected carefully so as to be easily invertible, e.g., $(x^k \leftrightarrow \frac{1}{s^{k+1}}), f_{\chi^2_{m}}(x) \leftrightarrow \frac{1}{(1 + 2s)^{k/2}})$. Applying the inverse transform we find
        \begin{equation}
        \label{eqn:inversionOfPositiveDefiniteMGF}
            f_\rs{Q}(q) = \int f_\rs{Q}(s) e^{sq}ds = \int  \sum_k c_k \hat{h}_k(s) e^{sq} ds
        \end{equation}
    What we wish to do is to invert the series term by term. This requires interchanging the sum and integral. Here, the conditions of the dominated convergence theorem (DCT) must be satisfied. As $ \sum_k c_k \hat{h}_k(s) e^{sq}$ is not yet known, we apply DCT to first equality of \cref{eqn:inversionOfPositiveDefiniteMGF},
        \begin{equation}
            \hat{f}(s) = \exp\left( \sum_{n=1}^\rankFinal -\frac{h_n^2\lambda_ns}{(1+2\lambda_n s)^{1/2}}\right)\times\prod_{n=1}^\rankFinal (1+2\lambda_n s)^{-\frac{1}{2}}.
        \end{equation}
    An easy choice for the dominating function is $e^{\alpha s}$. This will however not work if any of the $\lambda_i$'s are negative since the exponential would grow indefinitely as $s$  increases. A positive definite quadratic form allows us to dominate this function with $e^{\alpha s}$. Mathai \cite[Sec 4.2, page 91]{mathaiQuadraticFormsRandom1992} provides a similar argument for the PDF. These arguments are equivalent. Note negative definite forms can also be dominated by pulling out a minus sign. It is indefinite forms that fail, and cannot be dominated on both sides by an exponential.

    In Mathai \cite[\S 4.2]{mathaiQuadraticFormsRandom1992}, several series expansions based on this approach are presented. The simplest to understand is the power series $x^k \leftrightarrow \frac{1}{s^k}$. There are also Laguerre series and chi-square expansions. Expansions in the gamma function have been used in \cite{moschopoulosDistributionFunctionLinear1984} and \cite{royenMultivariateGammaDistributions1991}. The chi-squares and gamma expansions are particularly useful. For example, the chi-squares expansion originally developed by Ruben in \cite{rubenProbabilityContentRegions1962} has been developed in an algorithm \cite{farebrotherAlgorithm204Distribution1984} and then the R package \href{https://cran.r-project.org/web/packages/CompQuadForm/index.html}{CompQuadForm} \footnote{\url{https://cran.r-project.org/web/packages/CompQuadForm/index.html}}. %

    We will discuss only the chi-squares expansion. It is the basis for deriving indefinite forms formulae in \cite{provostExactDistributionIndefinite1996}, quantiles of ratios in \cite{gardiniMellinTransformManage2022} and others. Convergence analysis for this expansion was carried out in \cite{rubenProbabilityContentRegions1962}. A simpler error bound for even numbers of terms is provided in \cite{ropokisQuadraticFormsNormal2008}. Note that Ruben's original derivation does not use MGF/LT but rather a more involved argument. Ruben \cite{rubenProbabilityContentRegions1962} expands the distribution functions of a positive definite quadratic form in chi-square densities. It entails an arbitrary positive parameter $\beta$. The PDF and the CDF are given by  \cite [Sec 4.2d]{mathaiQuadraticFormsRandom1992}\cite{rubenProbabilityContentRegions1962}:
    \begin{equation}
        f_{\rs{Q}}(q)=\sum_{k=0}^\infty c_k f_{\eta}(q),
         \quad F_{\rs{Q}}(q)=\sum_{k=0}^\infty c_k F_{\eta}(q)  \label{eq:Chi-square Expansion}
    \end{equation}
    where $f_{\eta}(.)$ and $F_{\eta }(.)$ are the PDF and CDF of the scaled central chi-square variable \(\eta\sim\beta \chi_{N+2k}^2\),  \(\beta\) is an arbitrary parameter, and
    \begin{align*}
        c_0&=\exp\left(-\dfrac{1}{2}\sum_{j=1}^Nh_j^2\right)\prod_{j=1}^N\left(\frac{\beta}{\lambda_j}\right)^{\frac12},\,
          c_k=\frac{1}{2k}\sum_{r=0}^{k-1}d_{k-r}c_r\\
      d_k&=\sum_{j=1}^N(1-\beta/\lambda_j)^k+k\beta \sum_{j=1}^N(h_j^2/\lambda_j)(1-\beta/\lambda_j)^{k-1}
    \end{align*}
        Ruben \cite{rubenProbabilityContentRegions1962} recommends using the harmonic mean of the maximum and minimum eigenvalues for \(\beta = (2/\lambda_{max}^{-1} + 2/\lambda_{min}^{-1})^{-1}\).

\subsubsection{Indefinite Complex Forms}
\label{sssec:IndefiniteComplexForms}
    Raphaeli \cite{raphaeliDistributionNoncentralIndefinite1996} derives the PDF and the CDF of a complex quadratic form \eqref{eq:QFCGRV}. Examining the form of the MGF provided in \cite{raphaeliDistributionNoncentralIndefinite1996}, we notice that in the noncentral case, there are essential singularities (unremovable poles) at every point where the exponential becomes infinite. In particular, these points are where $s=1/\lambda_j$. Raphaeli's derivation is based on recognizing that an essential singularity is equivalent to an infinite number of poles which can be obtained through Laurent expansion. Raphalei's derivation consists of successively relocating every pole to the origin, expanding the essential singularity part of the function as a Laurent series and the analytic part as a Taylor series. Then, applying the residue theorem repeatedly. Raphaeli derived the following series expansion for the PDF of an indefinite \eqref{eq:QFCGRV}:
    \begin{equation}
            \label{eqn:PDF_Raphalei}
            \begin{aligned}
    		f(y)=&-\exp \left\{-\dfrac{1}{2}\sum_jh_k^2\right\}\sum_{\lambda_k >0} \left[\dfrac{1}{(-\lambda_k)^{\nu_k}}\exp(-\lambda_k^{-1}y)\right.\\
    		&\left.\times\sum_{n=\nu_k-1}^\infty g_k^{(n)}(0,y)\dfrac{(-\beta_k)^{n-\nu_k+1}}{n!(n-\nu_k+1)!}\right]
            \end{aligned}
    \end{equation}
    	where $\beta_k = h_k^2/(2\lambda_k)$, and $g_k^{(n)}$ (expressed explicitly in \cite[Eq. 21]{raphaeliDistributionNoncentralIndefinite1996}) is the $n$th derivative of:
        \[
            g_k(s,y)=\exp\left(\frac{1}{2}\sum_{j\neq k}\dfrac{\tilde{h}_j^2}{\alpha_{kj}-\lambda_js}-sy\right)\prod_{j\neq k}\dfrac{1}{(\alpha_{kj}-\lambda_js)^{\nu_j}}
        \]
        where $\alpha_{kj} = 1-\lambda_j/\lambda_k.$
        A similar expression is available for the CCDF in \cite[Eq. (32)]{raphaeliDistributionNoncentralIndefinite1996}.

        It is reported in \cite{al-naffouriDistributionIndefiniteQuadratic2016} that implementation of Raphaeli's method does not perform well near tail values. However, we found that a direct implementation of the CCDF provided in \cite[Eq. 32]{raphaeliDistributionNoncentralIndefinite1996} performs well (Appendix~\ref{subsec:RaphaelliNotBadAtTail} for more details).   The computational complexity however is considerably high. %
        Notice that in \Cref{eqn:PDF_Raphalei}, the $n$th derivative in $s$ term $g_k^{(n)}(0, y)$ has a number of terms that grows quickly with the order $n$.

\subsubsection{Indefinite Real Forms}
\label{sssec:IndefiniteRealForms}
        An indefinite real form is of course the most general form in SQF, i.e., we consider the CDF/PDF for any linear combination of chi-squares without restriction on parameters. There are series expansion methods \cite[\S 4.2i]{mathaiQuadraticFormsRandom1992} that can be used for expressing the CDF/PDF of indefinite quadratic forms. However, they are not practical. Later contributions also have the same issue: e.g., \cite[Pg. 386]{provostExactDistributionIndefinite1996}, where Ruben's expansion is used to obtain two infinite sums of the Whittaker-W function and provides lengthy expressions for the CDF/PDF. The Whittaker-W function itself is difficult to compute, and is not available in numerically efficient form in common packages. Of course, an infinite sum of Whittaker-W is even more difficult to compute, making it impractical for most applications. For numerical evaluation of indefinite forms see \Cref{ssec:NumericalInversionCF} and for analytical manipulations see \Cref{sssec:Seq-RVs}.
\subsection{PDF/CDF: Numerical Inversion of the MGF/CF}
\label{ssec:NumericalInversionCF}
  The direct inversion formulas of the PDF/CDF provided earlier are not convenient for numerical evaluation since they involve a two-sided complex oscillatory integral. Instead, a formula which became the basis for numerical inversion methods was derived by Gil-Pelaez \cite{gil-pelaezNoteInversionTheorem1951}. Gil-Pelaez shows that:
        \begin{equation}
            F(x) = \frac{1}{2} - \frac{1}{\pi} \int_{0}^{\infty} \frac{\text{Im}\left[ e^{-itx} \phi(t) \right]}{t} \, dt.
        \end{equation}

   \subsubsection{ Imhof's Method}
        The work by Imhof \cite{imhofComputingDistributionQuadratic1961}, one of the most popular methods, applies Gil-Pelaez's formula on the quadratic form \Cref{eqn:QF_rep1}(with $\sigma = c^{\prime\prime} = 0$) and shows that the CDF is given by
            \begin{equation}
                \label{eqn:Imhof_CDF}
                F_{\rs{Q}}(q)=\dfrac{1}{2}-\dfrac{1}{\pi}\int_0^{\infty}\dfrac{\sin \theta(u)}{u \rho(u)}du,
            \end{equation}
            and the PDF is
            \begin{equation}
                \label{eqn:Imhof_PDF}
                f_{\rs{Q}}(q)=\dfrac{1}{2\pi}\int_0^\infty [\rho(u)]^{-1}\cos[\theta(u)]du,
            \end{equation}
            where
            \begin{align*}
                \theta(u)&=\dfrac{1}{2}\sum_{j=1}^L\left[ \nu_j\tan^{-1}(\omega_ju)+\delta_j^2\omega_ju(1+\omega_j^2u^2)^{-1} \right]-\dfrac{uq}{2}\\
                \rho(u)&=\prod_{j=1}^L(1+\omega_j^2u^2)^{\frac{\nu_j}{4}}\exp\left[\dfrac{1}{2}\sum_{j=1}^L(\delta_j\omega_ju)^2/(1+\omega_j^2u^2)\right].
            \end{align*}
        As pointed out by Imhof, two sources of error arise when evaluating \cref{eqn:Imhof_CDF,eqn:Imhof_PDF} numerically. First, the integration must be truncated at some point, \( U \), introducing \emph{truncation error}, which can be bounded above for the CDF as shown in \cite{imhofComputingDistributionQuadratic1961}. Second, numerical integration requires discretizing the range \([0, U]\) into small intervals, leading to \emph{integration error}.
         \subsubsection{ Davies' Method}
        The work of Davies \cite{daviesNumericalInversionCharacteristic1973} on finding the distribution of \Cref{eqn:QF_rep1} (with $c^{\prime\prime} = 0$) follows Imhof's method and provides a procedure for controlling integration error \cite{daviesAlgorithm155Distribution1980}. Although both truncation error and integration error can be controlled, they come at a cost of numerical error. The algorithm provided in \cite{daviesAlgorithm155Distribution1980} is implemented in modern packages \footnote{\url{https://cran.r-project.org/web/packages/CompQuadForm/refman/CompQuadForm.html\#davies}}.

        Despite the oscillatory nature of the integrand, it usually converges quickly, especially for the CDF, and this does not require extreme computation. The main advantage of Imhof and Davies implementations is their conceptual simplicity and applicability to cover all SQF. In fact, they are used as ground truth in comparison papers \cite{duchesneComputingDistributionQuadratic2010,chenNumericalEvaluationMethods2019}. They have stood the test of time for the past decades. %

        \subsubsection{Gardini's Method} A more recent contribution to numerical inversion that applies only positive definite forms is the method in \cite{gardiniMellinTransformManage2022}. The method is based on writing the Chi-square expansion of the CDF/PDF, Mellin transforming the result and then numerically evaluating the Inverse Mellin transform at the desired evaluation point $q$. The method has an advantage when we need to evaluate the CDF or PDF at many different values of $q$ as many of the computations are shared, or to compute quantiles, i.e. ``For given $c$ find $q$ such that $F_Q(q) = c$''.

\subsection{Approximate Methods}
\label{ssec:approximate}
\subsubsection{Moment Matching Methods}

Moment-matching methods approximate a quadratic form by a simpler random variable whose first few moments, or equivalently cumulants, agree with those of the target form. In general, one selects a tractable surrogate \(\rs{Z}\) and constants \(a,b\) such that
\[
    \rs{Q}\approx a\rs{Z}+b,
\]
with the parameters chosen by matching the first \(m\) moments or cumulants of both sides. Since the moments and cumulants of a SQF are available explicitly from \Cref{ssec:MGF_CF_Moments_Cumulants}, these approximations are usually inexpensive once the eigenvalue representation has been obtained.

\begin{table*}[t]
\centering
\caption{Selected moment- and cumulant-based approximations for
\(\rs{Q}\), where \(\kappa_j\equiv\kappa_j^{\rs{Q}}\).}
\label{tab:moment_matching_compact}
\scriptsize
\setlength{\tabcolsep}{1.8pt}
\renewcommand{\arraystretch}{1.04}

\begin{tabularx}{\textwidth}{
@{}
>{\raggedright\arraybackslash}p{0.1\textwidth}|
>{\centering\arraybackslash}p{0.10\textwidth}|
>{\centering\arraybackslash}p{0.095\textwidth}|
>{\raggedright\arraybackslash}X|
>{\centering\arraybackslash}p{0.225\textwidth}
@{}}
\toprule
Method & Approx. & Match & Parameters & \(F_{\rs{Q}}(q)\) \\
\midrule

Satterthwaite \cite{satterthwaiteApproximateDistributionEstimates1946}
& \(a\chi_b^2\)
& \(\kappa_1,\kappa_2\)
& \(\displaystyle
a=\frac{\kappa_2}{2\kappa_1},\quad
b=\frac{2\kappa_1^2}{\kappa_2}\)
& \(\displaystyle
F_{\chi_b^2}\!\left(\frac{q}{a}\right)\)
\\
\hline
Pearson \cite{pearsonNoteApproximationDistribution1959}
& \(a\chi_b^2+c\)
& \(\kappa_1,\kappa_2,\kappa_3\)
& \(\displaystyle
a=\frac{\kappa_3}{4\kappa_2},\quad
b=\frac{8\kappa_2^3}{\kappa_3^2},\quad
c=\kappa_1-\frac{2\kappa_2^2}{\kappa_3}\)
& \(\displaystyle
F_{\chi_b^2}\!\left(
b+\sqrt{2b}\,
\frac{q-\kappa_1}{\sqrt{\kappa_2}}
\right)\)
\\
\hline
HBE \cite{buckleyApproximationDistributionQuadratic1988}
& std.\ \(\chi_b^2\)
& std.\ mean, var., skew.
& \(\displaystyle b=\frac{8\kappa_2^3}{\kappa_3^2}\)
& \(\displaystyle F_{\chi_b^2}\!\left(b+\sqrt{2b}\,\frac{q-\kappa_1}{\sqrt{\kappa_2}}\right)\)
\\
\hline
Wood \cite{woodApproximationDistributionLinear1989}
& Corrected \(F\)
& \(\kappa_1,\kappa_2,\kappa_3\)
&
\(\displaystyle
\begin{gathered}
r_1=4\kappa_1\kappa_2^2+
\kappa_3(\kappa_2-\kappa_1^2),\quad
r_2=\kappa_1\kappa_3-2\kappa_2^2,\quad \beta={r_1}/{r_2}\\
\alpha_1=
{2\kappa_1
(\kappa_1\kappa_3+\kappa_1^2\kappa_2-\kappa_2^2)}
/{r_1},\,
\alpha_2=
3+{2\kappa_2(\kappa_2+\kappa_1^2)}/{r_2}
\end{gathered}\)
&
\(\displaystyle
F_{F(2\alpha_1,2\alpha_2)}
\!\left(
\frac{\alpha_2 q}{\alpha_1\beta}
\right)\)
\\
\hline
Liu et al. \cite{liuNewChisquareApproximation2009}
& Std. \(\chi_l^2(\delta)\)
& Skew.; kurt.
&
\(\begin{aligned}
&s_1={\kappa_3}/{(\sqrt{8}\,\kappa_2^{3/2})},
\,
s_2={\kappa_4}/{(12\kappa_2^2)} \\
s_1^2>s_2&:\quad
    a = (s_1 - \sqrt{s_1^2-s_2})^{-1},\, \delta = s_1a^3-a^2,\, l = a^2 - 2\delta\\
s_1^2\le s_2&:\quad
a={1}/{s_1},\,
\delta=0,\,
l={1}/{s_1^2}
\end{aligned}
\)
&
\(\displaystyle
F_{\chi_l^2(\delta)}
\!\left(
l+\delta+
\sqrt{2}\,a
\frac{q-\kappa_1}{\sqrt{\kappa_2}}
\right)\)
\\
\hline
Zhang \cite{zhangFastAccurateApproximation2022}
& $a\Gamma(\alpha,1)+b$
&  mean, var.; skew./excess-kurt. ratio
& \(\displaystyle \alpha=\frac{8\kappa_2^3}{\kappa_3^2}\)
& \(\displaystyle F_{\chi_b^2}\!\left(b+\sqrt{2b}\,\frac{q-\kappa_1}{\sqrt{\kappa_2}}\right)\)
\\

\bottomrule
\end{tabularx}
\end{table*}

The earliest and simplest example is Satterthwaite's approximation, which replaces a positive weighted sum of central chi-square variables by a scaled central chi-square distribution after matching the mean and variance. Pearson's method (via Imhoff \cite[Tab. 1]{imhofComputingDistributionQuadratic1961} and Mathai \cite[\S 4.6a.2]{mathaiQuadraticFormsRandom1992}) extends this idea by using a noncentral chi-square surrogate and matching three moments, while later methods use four moments or more flexible approximating families. Liu et al. \cite{liuNewChisquareApproximation2009}, for example, use a shifted and scaled noncentral chi-square approximation designed to improve upper-tail accuracy for noncentral positive quadratic forms. A comparative discussion of several of the foregoing approximations is given in \cite{2016-Bodenham-ComparisonofEfficientApproximationsForWeightedSum}. A brief summary of moment matching methods and the parameters they match is shown in \Cref{tab:moment_matching_compact}. Although the methods of Pearson and Hall-Buckley-Eagleson (HBE) in \Cref{tab:moment_matching_compact}, are separated by about 30 years, they are in fact identical! The difference is in the derivation tactic employed in HBE \cite{buckleyApproximationDistributionQuadratic1988}, which is based on the Edgeworth expansion of  central positive definite forms, and provides an explicit error bound. Since the final formula of Pearson and HBE's methods are identical the error bound applies to both. %

Lindsay et al. \cite{lindsayMomentBasedApproximationsDistributions2000} provide a higher-order approach (which can match an arbitrary number of moments) using a finite mixtures of gamma distributions. For further information, see \cite{2016-Bodenham-ComparisonofEfficientApproximationsForWeightedSum} for a more accessible description, or a summarized description in Appendix~\ref{subsec:LindsayviaBondenham}. %

The main advantage of moment matching is computational speed: after the required moments are computed, evaluating the approximate CDF or PDF reduces to evaluating well-known distributions. Its main limitation is that it provides no guarantees on accuracy, especially in the tails.

\subsubsection{Sequences of Random Variables}
\label{sssec:Seq-RVs}

Another approximation strategy is to replace the quadratic form by a sequence of random variables whose transforms converge to the target transform. This differs from ordinary moment matching: instead of matching only finitely many derivatives of the MGF at the origin, the goal is to construct \(\rs{Q}_m\) such that
\[
    M_{\rs{Q}_m}(t)\to M_{\rs{Q}}(t)
\]
in a neighborhood of the origin. Ramirez-Espinoza et al. call this convergence of MGFs \emph{confluence} \cite{ramirez-espinosaNewApproachStatistical2019}. Since convergence of MGFs in a neighborhood of zero implies convergence in distribution, confluence gives
\[
    \rs{Q}_m \xrightarrow{d} \rs{Q}.
\]
Weak convergence implies convergence of expectations for bounded continuous functions,
\[
    \mathbb{E}\{g(\rs{Q}_m)\}\to \mathbb{E}\{g(\rs{Q})\},
\]
which is useful when performance metrics are functions of an SNR modeled as a quadratic form. In general, weak convergence does not by itself imply PDF convergence; additional regularity, such as boundedness and equicontinuity of the approximating densities, is needed. Also, confluence is stronger than weak convergence, since weak convergence need not imply MGF convergence \cite{GengMGF}.

\paragraph{Hermitian Forms}

Consider the Hermitian complex quadratic form
\[
    \rs{Q}
    =
    (\rv{z}+\dv{h})^H\dmt{\Lambda}(\rv{z}+\dv{h})
    =
    \sum_{j=1}^{N}\lambda_j|\rs{z}_j+h_j|^2,
\]
where \(\rv{z}\sim\mathcal{CN}_N(\dv{0},\dmt{I})\) and
\(\dmt{\Lambda}=\diag(\lambda_1,\ldots,\lambda_N)\). Ramirez-Espinoza et al. \cite{ramirez-espinosaNewApproachStatistical2019} construct an approximating sequence $\rs{Q}_m$ using gamma variate vectors $\rmt{D}_{\xi}=\diag(\xi_{m,1},\ldots,\xi_{m,N})$ as:
\[
    \rs{Q}_m
    =
    (\rv{z}+\rmt{D}_{\xi}\dv{h})^H
    \dmt{\Lambda}
    (\rv{z}+\rmt{D}_{\xi}\dv{h}),
    \quad
    \label{eqn:RamirezEspinoza_PropesedRVQm}
\]
where \(\xi_{m,j}^2\sim\Gamma(m,1/m)\), with shape \(m\) and scale \(1/m\). Thus
\(\xi_{m,j}^2\to1\) as \(m\to\infty\). This choice of $\rv{\xi}_m$ makes the MGF very close to the exponential. In fact, MGF of \(\rs{Q}_m\) is  \cite{ramirez-espinosaNewApproachStatistical2019}
\[
    M_{\rs{Q}_m}(t)
    =
    \prod_{j=1}^{N}
    \frac{
    \left(
    1-\dfrac{\lambda_j |h_j|^2 t}
    {m(1-\lambda_j t)}
    \right)^{-m}
    }
    {1-\lambda_j t},
    \label{eqn:mgfofRamirezEspinozaConfluent}
\]
and therefore
\[
    M_{\rs{Q}_m}(t)
    \xrightarrow[m\to\infty]{}
    \prod_{j=1}^{N}
    (1-\lambda_j t)^{-1}
    \exp\!\left(
    \frac{\lambda_j |h_j|^2t}{1-\lambda_j t}
    \right)
    =
    M_{\rs{Q}}(t).
\]
Hence \(\rs{Q}_m\) is confluent to \(\rs{Q}\). The advantage of the construction is that \(M_{\rs{Q}_m}(t)\) is rational for each finite \(m\), so the PDF can be obtained by partial-fraction decomposition and written as a finite linear combination of Gamma and reflected-Gamma densities. The authors also show that the approximation converges in \(L^2\) \cite[Lemma 2]{ramirez-espinosaNewApproachStatistical2019}; in particular, the mean-square error vanishes as \(m\to\infty\). Thus, by increasing \(m\), one obtains an analytically invertible approximation that can be made arbitrarily close to the original Hermitian form.

\paragraph{Positive Definite Forms}

A related construction is given in \cite{ramirez-espinosaNewApproximationDistribution2019} for positive definite quadratic forms. There, the approximating variable is taken as
\[
    \rs{Q}_m=\frac{\rs{Q}}{\xi_m},
\]
where \(\xi_m\) is a gamma variable chosen so that \(\xi_m\to1\). The special gamma choice leads to CDF and PDF expressions involving derivatives of the MGF of \(\rs{Q}\). The truncation parameter \(m\) controls the approximation accuracy; numerical implementations typically use moderately large values of \(m\). See Formula~\ref{fml:re1} for formulae

\paragraph{Indefinite Forms}

    Ha and Provost \cite{haAccurateApproximationDistribution2013} approximate an indefinite quadratic form by writing it as the difference of two positive definite quadratic forms. $\rs{Q} = \rs{Q}_1 - \rs{Q}_2$. We then approximate each of $\rs{Q}_1,\rs{Q}_2$ by $\rs{Q}_1^{(d)},\rs{Q}_2^{(d)}$ with $d \in \mathbb{N}$. The variables $\rs{Q}_i^{(d)}$ are defined to have a density which is the product of a gamma variate density and a polynomial, i.e.:
    \[
    f_{\rs{Q}_i^{(d)}}(q) = f_{\gamma(\nu_i^{(d)},\, \beta_i^{(d)})}(q) \sum_{k=0}^d \xi^{(d)}_{i,k} (q / \beta_i^{(d)})^k
    \]
    where $f_\gamma$ is the density of a gamma variable. The constants $\nu_i^{(d)}, \beta_i^{(d)}, \xi^{(d)}_{i,k}$  are evaluated for the selected $d$ to equate the first $d$ moments of $Q_i$ with $\rs{Q}_i^{(d)}$. It is clear that as $d$ increases, the MGF of $\rs{Q}_1^{(d)} - \rs{Q}_2^{(d)}$ approaches that of $\rs{Q}$. The authors provide methods to compute the needed constants. To obtain $f_{Q^{(d)}}$, we convolve the densities  $f_{Q_1^{(d)}}$, $f_{Q_2^{(d)}}$. The resulting formulae are computationally involved and grow quickly with the selected truncation order.

            \subsubsection{Saddlepoint Approximation} \label{sssec:Saddlepoint-Approx}

        Saddlepoint approximation provides an accurate and computationally efficient way to approximate the density and distribution functions of quadratic forms by working directly with their CGF. We are interested in the incomplete form, e.g., \eqref{eqn:QF_rep2},
            \begin{equation*}
                \rs{Q}\sim \sum_{\ell=1}^L \omega_\ell \chi_{\nu_\ell}^2(\delta_\ell^2) + \sigma \mathcal{N}(0,1) + c^{\prime\prime}.
            \end{equation*}
        The saddlepoint method was originally introduced by Daniels in 1954 as an asymptotic approximation technique for the density of the sample mean \cite{1954-Daniels-SaddlepointApproximationsInStatistics}, but it can be applied more generally to random variables that admit a CGF. For quadratic forms in Gaussian random variables, this approach has been studied in detail in \cite{2001-Kuonen-ComputerintensiveStatisticalMethodsSaddlepointApproximations,2007-Butler-saddlepointAapproximationsWithApplicationst}.
        Let $K_{\rs{Q}}(t)=\ln M_{\rs{Q}}(t)$ denote the CGF of $\rs{Q}$. Provided that $M_{\rs{Q}}(t)$ exists in a strip around the imaginary axis, the density of $\rs{Q}$ can be written through the inverse transform as
        \begin{equation}
        \label{eqn:pdf_saddle}
        f_{\rs{Q}}(q)=\frac{1}{2\pi i}\int_{-i\infty}^{i\infty} e^{K_{\rs{Q}}(t)-tq}\,dt, \qquad t\in\mathbb{C}.
        \end{equation}
        Using Cauchy's theorem, the contour can be deformed to a path of steepest descent passing through the point $t_o$ satisfying
        \begin{equation}
        \label{eqn:saddlepoint}
        K_{\rs{Q}}'(t_o)-q=0.
        \end{equation}
        The point $t_o$ is called the \emph{saddlepoint}. By expanding the exponent locally around $t_o$ and retaining the leading term, one obtains the saddlepoint approximation to the density
        \begin{equation}
        \label{eq:QF_SPA_PDF}
        f_{\rs{Q}}(q)\approx \left[\frac{1}{2\pi K_{\rs{Q}}''(t_o)}\right]^{\frac{1}{2}}
        \exp\!\bigl(K_{\rs{Q}}(t_o)-t_oq\bigr),
        \end{equation}
    where $t_o$ is the root of \eqref{eqn:saddlepoint}. The terminology ``saddlepoint'' refers to the local behaviour of the real part of the exponent at $t_o$: it is a local minimum in one direction and a local maximum in the orthogonal direction. The same approximation can also be derived from a tilted, or indirect Edgeworth expansion \cite{kolassaSeriesapproximationmethodsinstatistics2006}.

    For the CDF, the inversion formula becomes
    \begin{equation}
    \mathbb{P}[\rs{Q}<q]
    =
    \frac{1}{2\pi i}\int e^{K_{\rs{Q}}(t)-tq}\,\frac{dt}{t}.
    \label{eqn:saddlepointCDFPole}
    \end{equation}
    Unlike the density case, the factor $1/t$ introduces a singularity at $t=0$. Consequently, the steepest-descent and tilted-expansion derivations no longer lead to the same tail approximation.

\begin{enumerate}[label=\textit{(\roman*)}]
        \item Lugannani and Rice
        \cite{1980-Lugannani-SaddlepointApproximationForTheDistributionOfTheSum}: handle this singularity by separating the singular part before applying the saddlepoint expansion (See Appendix~\ref{sssec:SaddlepointPolesLuggannani}). For $\rs{Q}$, it gives
    \begin{equation}
    \label{eq:QF_SPA_CDF_LR}
    F_{\rs{Q}}(q)\approx
    \Phi(w)+\phi(w)\left(\frac{1}{w}-\frac{1}{v}\right),
    \end{equation}
    where
    \[
    w=\operatorname{sgn}(t_o)\sqrt{2\bigl(t_oq-K_{\rs{Q}}(t_o)\bigr)},
    \qquad
    v=t_o\sqrt{K_{\rs{Q}}''(t_o)}.
    \]
    At $t_o=0$, we have $w=v=0$, so the second term in \eqref{eq:QF_SPA_CDF_LR} is not defined. It can be shown that as $q\to\mu$, where $\mu=\mathbb{E}[\rs{Q}]$ and $t_o\to 0$, the limiting value is \cite{2007-Butler-saddlepointAapproximationsWithApplicationst}
    \begin{equation}
    F_{\rs{Q}}(\mu)\approx
    \frac{1}{2}
    +
    \frac{K_{\rs{Q}}'''(0)}{6\sqrt{2\pi}\,K_{\rs{Q}}''(0)^{3/2}}.
    \end{equation}
    \item Barndorf-Nielsen / Kuonen \cite{kuonenSaddlepointApproximationsDistributions1999}:
    \begin{equation}
        F_{\rs{Q}}(q) = \Phi\left(w + \frac1w\log{\frac v w}\right)
    \end{equation}
    where $w,v$ are the same as those in Lugannani and Rice.
    This method is comparable in error performance to Lugannani and Rice.

    \item Al-Naffouri \cite{al-naffouriDistributionIndefiniteQuadratic2016}: the saddlepoint equation solved is slightly different than \Cref{eqn:saddlepoint}. It is given by:
    \begin{equation}
    K_{\rs Q}'(\tau_0) - q - \frac{1}{\tau_0} = 0 . \tag{SP}
    \end{equation}
    Note the extra term $1/\tau_0$. This is a result of absorbing the pole $1/t$, \Cref{eqn:saddlepointCDFPole}, into the exponential (eventually into the saddlepoint equation see derivation in Appendix~\ref{sssec:SaddlepointPolesNaffouri}). The CDF is then given by:
    \begin{equation}
         F_{\rs{Q}, H}(q)\approx\frac{\exp(\widehat{K}(\tau_0))}{\sqrt{2\pi \widehat{K}''(\tau_0) }},
         F_{\rs{Q}, T}(q)\approx 1 - \frac{\exp(\widecheck{K}(\tau_0))}{\sqrt{2\pi \widecheck{K}''(\tau_0) }}
         \label{eq:naffouri-real-sp}
    \end{equation}
    where $\widehat{K}(t) = K(t) - qt - \log t$ and $\widecheck{K}(t) = K(t) - qt - \log (-t)$.
\end{enumerate}

  The CDFs in \Cref{eq:naffouri-real-sp} in $F_{\rs{Q}, H}, F_{\rs{Q}, T}$ refer to the CDF at head and tail respectively. The head and tail are low and high probability regions. Depending on the definiteness of the Quadratic form applying \cite{al-naffouriDistributionIndefiniteQuadratic2016} boils down to three cases: \textit{(a)} Positive Definite Head:  ($\lambda_i>0\ \forall i$). Search for the root of \emph{(SP)} in
    \(
    \tau_0\in(-\infty,\,0),
    \) and use $F_{\rs{Q}, H}$
\textit{(b)} Indefinite, Head (some $\lambda_{i}<0$). Let $\lambda_m:=\operatorname*{argmin}_{\lambda_i<0}|\lambda_i|$. Search for the root of \emph{(SP)} in
    \(
    \tau_0\in\Big(\frac1{\lambda_m},\,0\Big),
    \)
    and use $F_{\rs{Q}, H}$
\textit{(c)} Tail: (some $\lambda_i>0$). Let $\lambda_{\max}:=\max_{\lambda_i>0}\lambda_i$. Search for the root of \emph{(SP)} in
    \(
\tau_0\in\Big(0,\,\frac1{\lambda_{\max}}\Big),
    \)
    and use $F_{\rs{Q}, T}$.
Note that we did not consider the case of a negative definite form as it can be reformulated in terms of a positive definite form by pulling out a sign.

    For approximating the upper tail probability $1-F_{\rs{Q}}(q)$, the term $1-\Phi(\cdot)$ may lead to numerical instability when the tail probability is extremely small, as noted by Daniels \cite[p.~45]{1987-Daniels-TailProbabilityApproximations}. However, Kuonen reported that such instabilities were not encountered in his numerical experiments \cite{2001-Kuonen-ComputerintensiveStatisticalMethodsSaddlepointApproximations}. Chen and Lumley \cite{chenNumericalEvaluationMethods2019} further showed that the saddlepoint approximation reproduces the correct exponential tail behaviour of a linear combination of chi-square random variables in the sense of Berman's result \cite{1992-Berman-TheTailofTheConvolutionofDensitiesAndItsApplication}.

        \Cref{tab:sample_SQF_methods} summarizes the results presented in \Cref{ssec:pdfcdf:analytical,ssec:NumericalInversionCF,ssec:approximate}.

\begin{table*}[t]
\centering
\caption{Summary of selected methods for single quadratic forms.}
\label{tab:sample_SQF_methods}
\scriptsize
\setlength{\tabcolsep}{2.2pt}
\renewcommand{\arraystretch}{1.15}

\let\oldcite\cite
\newcounter{sqfno}
\setcounter{sqfno}{1}
\renewcommand{\cite}[1]{\thesqfno\refstepcounter{sqfno}&\Citeauthor*{#1}~\oldcite{#1}}

\begin{tabular}{@{}c p{0.18\textwidth}|c|c|c|c|c|c|c}
\toprule
No. & Ref. & $L$ & $\omega_\ell$ & $\nu_\ell$ & $\delta_\ell^2$ & $\sigma$ & Quantity & Eq. No. \\
\midrule

\multicolumn{9}{c}{SQF: Analytical inversion of the CF/MGF} \\
\midrule

\cite{mathaiQuadraticFormsRandom1992,al-naffouriDistributionIndefiniteQuadratic2016}
& any
& any
& even
& 0
& 0
& CDF
& \eqref{eq:Mathai_Central_evenMultip_CDF}\\

\cite{simonProbabilityDistributionsInvolving2006}
& 2
& $\omega_1>0,\omega_2<0$
& $\nu_1=\nu_2$ (odd)
& $0,0$
& $0$
& PDF
& \eqref{eqn:Simon.4.10}\\

\cite{joarderExactDistributionSum2013}
& 2
& $(1+\rho)$,$(1-\rho)$
& any
& $0,0$
& $0$
& PDF, CDF
& \eqref{eq:Joarder-PDF},\eqref{Eqn:CDF_of_JoarderOmer}\\

\cite{cuiExactDistributionProduct2016}
& 2
& $\frac12(1+\rho)\sigma_1\sigma_2$,$-\frac12(1-\rho)\sigma_1\sigma_2$
& $(1,1)$
& $\frac{(\frac{\mu_1}{\sigma_1}+\frac{\mu_2}{\sigma_2})^2}{2(1+\rho)}$, $\frac{(\frac{\mu_1}{\sigma_1}-\frac{\mu_2}{\sigma_2})^2}{2(1-\rho)}$
& $0$
& PDF
& \eqref{eq:Cui}\\

\cite{mathaiQuadraticFormsRandom1992,rubenProbabilityContentRegions1962}
& any
& $>0$
& any
& any
& $0$
& PDF, CDF
& \eqref{eq:Chi-square Expansion}\\

 \cite{raphaeliDistributionNoncentralIndefinite1996}
& any
& any
& even
& any
& $0$
& PDF
& \eqref{eqn:PDF_Raphalei}\\

 \cite{provostExactDistributionIndefinite1996}
& any
& any
& any
& any
& $0$
& PDF, CDF
& \\

\midrule
\multicolumn{9}{c}{SQF: Numerical inversion of the CF/MGF} \\
\midrule

\cite{imhofComputingDistributionQuadratic1961}
& any
& any
& any
& any
& $0$
& CDF, PDF
&\eqref{eqn:Imhof_CDF}, \eqref{eqn:Imhof_PDF}  \\

\cite{daviesNumericalInversionCharacteristic1973}
& any
& any
& any
& any
& any
& CDF
& \\

\cite{gardiniMellinTransformManage2022}
& any
& $>0$
& any
& any
& $0$
& PDF, CDF
& \\

\midrule
\multicolumn{9}{c}{SQF: Approximate methods} \\
\midrule

\cite{ramirez-espinosaNewApproachStatistical2019}
& any
& any
& even
& any
& $0$
& PDF
& \ref{fml:re1} \\

\cite{ramirez-espinosaNewApproximationDistribution2019}
& any
& $>0$
& any
& any
& $0$
& PDF, CDF
& \ref{fml:re2}\\

\cite{haAccurateApproximationDistribution2013}
& any
& any
& any
& any
& $0$
& PDF, CDF
& \\

\cite{1980-Lugannani-SaddlepointApproximationForTheDistributionOfTheSum}
& any
& any
& any
& any
& any
& PDF, CDF
& \eqref{eq:QF_SPA_PDF}, \eqref{eq:QF_SPA_CDF_LR}\\

\bottomrule
\end{tabular}

\let\cite\oldcite
\end{table*}

    \subsection{Ratios of Quadratic Forms} \label{ssec:Ratios_of_QFs}
            In this part, we present useful results on moments and PDF/CDF of the ratio of quadratic forms.
\subsubsection{Moments of Ratios of QFs}

Unlike moments of a single quadratic form, moments of a ratio of quadratic forms need not exist. For example, the Cauchy distribution which can be expressed as a ratio of quadratic forms (chi-squares), does not have finite moments. Another example of this difficulty is the \(F\)-type variables (ratio of scaled chi-squares), for which only moments below a certain order are finite. Thus, before computing
\[
    \expect{\rs{R}^p},
    \qquad
    \rs{R}
    =
    \frac{\rv{x}^T\dmt{A}\rv{x}}
    {\rv{x}^T\dmt{B}\rv{x}},
\]
one must first check whether the moment exists. Bao and Kan \cite{baoMomentsRatiosQuadratic2013}, generalizing Roberts \cite{robertsExistenceMomentsRatios1995}, provide necessary and sufficient conditions for the existence of generalized fractional moments of ratios of quadratic forms.

For the positive-integer moments considered here, assume first that \(\dmt{B}\succeq\dmt{0}\). If \(\dmt{B}\succ\dmt{0}\), then the ratio $\rs{R}$ is bounded between:
\(
\lambda_{\min}(B^{-1/2}AB^{-1/2})
\) and
\(
\lambda_{\max}(B^{-1/2}AB^{-1/2})
\) ; hence, all positive moments exist. If \(\dmt{B}\) is singular, write its eigendecomposition as
\[
    \dmt{B}
    =
    \dmt{P}_1\dmt{D}_1\dmt{P}_1^T,
\]
where \(\dmt{D}_1\) contains the positive eigenvalues of \(\dmt{B}\), \(\dmt{P}_1\) spans the range of \(\dmt{B}\), and \(\dmt{P}_2\) spans its null space. Let \(r_B=\rank(\dmt{B})\). Then the existence of \(\mu_{R,p} = \expect{\rs{R}^p}\) depends on how the numerator behaves along the null space of the denominator:
\[\mu_{R,p}\text{ exists iff }
\begin{cases}
\dmt{P}_2^T\dmt{A}\dmt{P}_2\neq\dmt{0}, 2p<r_B
\\[2mm]
\dmt{P}_2^T\dmt{A}\dmt{P}_2=\dmt{0},\;
\dmt{P}_1^T\dmt{A}\dmt{P}_2\neq\dmt{0}, p<r_B
\\[2mm]
\dmt{P}_2^T\dmt{A}\dmt{P}_2=\dmt{0},\;
\dmt{P}_1^T\dmt{A}\dmt{P}_2=\dmt{0}
\end{cases}
\]
In brief, the possibility of having zero denominator, with non-zero numerator restricts the range of moments. The first case is the most restrictive because the numerator contains a nonzero quadratic component in directions where the denominator vanishes. The second case is less restrictive because only cross terms remain. In the final case, the numerator has no component in the null directions of \(\dmt{B}\), so the ratio behaves like a ratio with an effectively positive definite denominator.

Once existence is guaranteed, Bao and Kan \cite{baoMomentsRatiosQuadratic2013} provide two main computational routes for evaluating the moments: an infinite-series representation and an integral representation extending earlier work by Magnus \cite{magnusExactMomentsRatio1986} and Hillier et al. \cite{hillierGeneratingFunctionsMoments2014}. In the integral representation, the moment of the ratio is reduced to a one-dimensional integral whose integrand involves moments of an auxiliary quadratic form depending on the integration variable. These auxiliary moments can be computed recursively, for example using Brown's algorithm \cite{brownDistributionPositiveDefinite1986}. Thus, ratio moments are computable in principle, but they are substantially more delicate than moments of a single quadratic form because one must first verify existence and then handle an additional numerical integration or infinite-series truncation.

\subsubsection{PDF/CDF of Ratios}
\label{ssec:pdfCdfRatios}
\paragraph{Analytical Methods}
\textit{Transformation and Marginalization Approach}:
A common approach in the literature for deriving a simple ratio of quadratic forms is based on direct transformation. Consider $\rs{R} = \frac{\rv{x}^T\dmt{A}\rv{x}}{\rv{x}^T\dmt{B}\rv{x}} = \frac{\rs{Q}_N}{\rs{Q}_D}$. It can be shown with a simple transformation $(\rs{Q}_N,\rs{Q}_D) \rightarrow (\rs{R},\rs{T})$ where $\rs{T}=\rs{Q}_D$. It can be shown that the PDF and CDF are obtained by marginalizing the auxiliary random variable $\rs{T}$ \cite{brodaEvaluatingtheDensity2009} (assuming $ \rs{Q}_N \ge 0, \rs{Q}_D>0$)
\begin{equation}
    \label{eq:RatioPDFthroughTransform}
    f_\rs{R}(r) = \int_{0}^\infty t f_{\rs{Q}_N,\rs{Q}_D}(rt,t) dt, \quad r \ge 0
\end{equation}

\begin{equation}
\label{eq:RatioCDFthroughTransform}
F_\rs{R}(r) = \int_0^\infty\int_0^{rt} f_{\rs{Q}_N,\rs{Q}_D}(q,t)dqdt, \quad r \ge 0.
\end{equation}

The tractability of \Cref{eq:RatioPDFthroughTransform,eq:RatioCDFthroughTransform} depends on the availability and complexity of the joint PDF $f_{\rs{Q}_N,\rs{Q}_D}$. Therefore, relying on some assumptions, e.g., independence of $\rs{Q}_N$ and $\rs{Q}_D$, centrality of $\rs{Q}_N$ or $\rs{Q}_D$ or both, helps obtain analytical results. For the necessary and sufficient conditions, see \cite[Thm 5.4.9]{mathaiQuadraticFormsRandom1992}.  Furthermore, the PDF or CDF can also be obtained from functions of $\rs{R}$.

Consider the ratio of two moduli of two complex Gaussian random variables $\rs{x}_1$ and $\rs{x}_2$, $\rs{Z} = \frac{|\rs{x}_1|}{|\rs{x}_2|}$. The literature covers broad results for the PDF of $\rs{Z}$ under different assumptions. Taking $\rs{R} = \rs{Z}^2$, we see $\rs{R}$ is the ratio of two simple quadratic forms. Since $\rs{R}\ge 0$,  $f_\rs{R}(r) = f_\rs{Z}(\sqrt{r})/(2\sqrt{r})$ and $F_\rs{R} = F_{\rs{Z}}(\sqrt{r})$. Examples where the PDF is provided can be found in  \cite{nadarajahNoteRatioIndependent2018,nadimiRatioIndependentComplex2018,guQuotientCentralizedNoncentralized2020,yanCircularlysymmetricComplexNormal2016a}, see item 1C in \Cref{tab:QFRatio_real_complex_summary}. In a more complicated scenario, \cite{maoModelQuantifyingUncertainty2012} (item 2C) considers the ratio of sums of correlated squared moduli.

\textit{Equivalence with an indefinite form}: A more helpful treatment to handle more general quadratic forms is by establishing the equivalence between the ratio and an indefinite quadratic form. Given $\rs{Q}_D >0$, it is easy to show $F_\rs{R}(r) = \mathbb{P}[\rs{Q}_N-r\rs{Q}_D \le 0] = F_{\rs{Q_r}}(0)$, with $Q_r = Q_N - rQ_D$. Note that evaluation of the CDF at $r$ is equivalent to evaluating an indefinite quadratic form parametrized by $r$ at zero. Repeated evaluation for many values of $r$ will be computationally costly.

Analytical expressions for the PDF and CDF are provided by Forchini in \cite{ForchiniDistributionofRatioofQF2005}. Forchini derives an exact series PDF for $\rs{Q_r}$ \cite[Eq. 15]{ForchiniDistributionofRatioofQF2005}, and uses it get a CDF for the ratio of two generally dependent quadratic forms \cite[Eq. 19]{ForchiniDistributionofRatioofQF2005}. The CDF is a fourfold infinite series involving top-order invariant polynomials and a Gauss hypergeometric function. The formulae are obviously computationally demanding.

AlNaffouri \cite{al-naffouriDistributionIndefiniteQuadratic2016} (item 4C) provides analytical results of the central complex ratio. This allows using the previous PDF and CDF formulae provided in \Cref{sssec:CentralFormswithEvenMultiplicities}.
The problem formulation in \cite{simonDifferenceTwoChisquare2001} (item 3C) considers the difference between two noncentral chi-square variants, which can be expressed as a ratio of quadratic forms; hence, one can use the results in the paper to derive the CDF of the ratio $\rs{R}$.  Note that the equivalent quadratic form ratio has its numerator and denominator independent.

Simon et. al in \cite{simonDifferenceTwoChisquare2001} consider the difference between sums of non-central chi-squares with different non-centrality factors and even degrees of freedom. They evaluate the CDF at zero, which by the equivalence argument above, is the CDF of a ratio. For a detailed formulation see (item 3C).

\paragraph{Numerical Methods}
The equivalence of the ratio of quadratic forms to indefinite quadratic forms allows the use of numerical method presented earlier \cite{imhofComputingDistributionQuadratic1961} and \cite{daviesAlgorithm155Distribution1980} to evaluate the CDF of the ratio. A numerical inversion method to compute the PDF for any ratio is provided in \cite{brodaEvaluatingtheDensity2009}. Although the moments of a ratio might not exist, the joint CF(or MGF) of the numerator and denominator QFs always exists. Through some algebraic manipulation, it can be shown that the PDF can be obtained from this joint CF as:
\[
f_R(r) = \frac{1}{\pi}\int_0^\infty \Re\left[\frac{\partial \phi(t_1,t_2)}{\partial t_2}\Big|_{t_2 = -rt_1}\right]dt_1
\]
The formulae for $\phi(t_1, t_2)$ for two quadratic forms can be obtained easily from \Cref{eq:MGF-MultiQF} by replacing $s$ with $it$. The equation is provided explicitly in terms of eigenvalues and non-centrality parameters in \cite[Eq. 5]{brodaEvaluatingtheDensity2009} and further reduced to an explicit formula of an integral over a finite interval (without truncation). This method has been implemented in the \texttt{qfRatio} package and is reasonably efficient.
\paragraph{Approximate Methods} saddlepoint methods provide an approximate route for ratio distributions. Butler \cite{2007-Butler-saddlepointAapproximationsWithApplicationst} considers the ratio
\[
    \rs{R}
    =
    \frac{\rv{x}^T\dmt{A}\rv{x}}
    {\rv{x}^T\dmt{B}\rv{x}}
\]
by applying a saddlepoint approximation to
\[
    \rs{Q}_r
    =
    \rv{x}^T(\dmt{A}-r\dmt{B})\rv{x}.
\]
For each fixed \(r\), the CDF of \(\rs{R}\) is approximated through the CDF of the indefinite form \(\rs{Q}_r\) at zero, and the PDF can be obtained using a saddlepoint density formula that accounts for the dependence of \(\rs{Q}_r\) on \(r\). This approach is attractive for tail probabilities, but, as with the exact reduction, each evaluation point changes the underlying indefinite QF.

\begin{table*}[t]
\centering
\caption{Summary of PDF/CDF results for ratios of quadratic forms in real and complex Gaussian random variables.}
\label{tab:QFRatio_real_complex_summary}
\scriptsize
\setlength{\tabcolsep}{4pt}
\renewcommand{\arraystretch}{1.18}
\begin{tabular}{@{}p{0.485\textwidth}|p{0.485\textwidth}@{}}
\toprule
\textbf{\[\rs{R}
=
\frac{\rv{x}^H\dmt{A}\rv{x}}
     {\rv{x}^H\dmt{B}\rv{x}},
\qquad
\rv{x}\sim\mathcal{CN}_N(\dv{\mu},\dmt{\Sigma}),
\]}
&
\textbf{\[
\rs{R}
=
\frac{\rv{x}^T\dmt{A}\rv{x}}
     {\rv{x}^T\dmt{B}\rv{x}},
\qquad
\rv{x}\sim\mathcal{N}_N(\dv{\mu},\dmt{\Sigma}),
\]}
\\
\midrule

\textbf{1C. Ratio of squared moduli of two complex Gaussian variables $\rs{R}=\frac{|\rs{x}_1|^2}{|\rs{x}_2|^2}$.}
\[
\dmt{A}= \dmt{E}_{11} ,\quad \dmt{B}= \dmt{E}_{22} \quad \dv{\mu} = [\bar{\mu}_1, \bar{\mu}_2]^H \quad \dmt{\Sigma}=\left[\begin{smallmatrix} \sigma_1^2 & \rho\sigma_1\sigma_2 \\ \bar{\rho}\sigma_1\sigma_2 & \sigma_2^2 \end{smallmatrix}\right]
\]
\emph{References for PDF:}
For $\rho =0$ see \cite[Eq. 14]{nadimiRatioIndependentComplex2018},
and \cite[Eq. 7]{nadarajahNoteRatioIndependent2018}.
For $\rho = \mu_1 = 0 $ \cite[Eq. 7]{guQuotientCentralizedNoncentralized2020},
For $\mu_1 = \mu_2 = 0$ and $\rho \neq 0$ \cite{yanCircularlysymmetricComplexNormal2016}.

\vspace{0.5em}

\textbf{2C. Ratio of sums of squared moduli $\rs{R}
=
\frac{\sum_{i=1}^{N} |\rs{x}_i|^2}
     {\sum_{i=1}^{N} |\rs{y}_i|^2}$.}
\[
  \dmt{A}=\left[\begin{smallmatrix} \dmt{I}_{N}& \dmt{0} \\ \dmt{0} & \dmt{0} \end{smallmatrix}\right], \dmt{B}=\left[\begin{smallmatrix} \dmt{0} & \dmt{0} \\ \dmt{0} & \dmt{I}_{N} \end{smallmatrix}\right], \dmt{\Sigma}=2\left[\begin{smallmatrix} \sigma_x^2\dmt{I}_{N/2} & \rho \dmt{I}_{N} \\ \bar{\rho}\dmt{I}_{N} & \sigma_y^2 \dmt{I}_{N}\end{smallmatrix}\right]
\]

\emph{Reference for PDF:}
\cite[Eq. 16]{maoModelQuantifyingUncertainty2012}.

\vspace{0.5em}

\textbf{3C. Ratio of sums of squared moduli, $\rs{R}
=
\frac{\sum_{i=1}^{K} |\rs{x}_i|^2}
     {\sum_{i=1}^{L} |\rs{y}_i|^2}$.}
\[
  \dmt{A}=\left[\begin{smallmatrix} \dmt{I}_K& \dmt{0} \\ \dmt{0} & \dmt{0} \end{smallmatrix}\right], \dmt{B}=\left[\begin{smallmatrix} \dmt{0} & \dmt{0} \\ \dmt{0} & \dmt{I}_{L} \end{smallmatrix}\right], \dmt{\Sigma}=2\left[\begin{smallmatrix} \sigma_x^2\dmt{I}_K &  \dmt{0} \\ \dmt{0} & \sigma_y^2 \dmt{I}_L\end{smallmatrix}\right]
\]

\emph{Reference for CDF:}
\cite[Eqs. 4,8 and 9]{simonDifferenceTwoChisquare2001}.

\textbf{4C. Ratio of central Hermitian forms, $\rs{R}
=
\frac{\rv{x}^H\dmt{A}\rv{x}}
     {\rv{x}^H\dmt{B}\rv{x}},
$ }
\[
\dmt{B}\succeq\dmt{0},
\quad
\rv{x}\sim\mathcal{CN}_N(\dv{0},\dmt{\Sigma})
\]
\emph{References for PDF/CDF:}
\cite{al-naffouriDistributionIndefiniteQuadratic2016},

&
\textbf{1R. Ratio of real quadratic forms, $\rs{R}
=
\frac{\rv{x}^T\dmt{A}\rv{x}}
     {\rv{x}^T\dmt{B}\rv{x}},$ }
\[
\dmt{B}\succeq\dmt{0}.
\]

\emph{References for PDF/CDF:}
CDF \cite[Eq. 19]{ForchiniDistributionofRatioofQF2005} PDF \cite[Eq. 15]{ForchiniDistributionofRatioofQF2005}

\vspace{0.5em}

\textbf{2R. Ratio of real quadratic forms (numerical method), $\rs{R}
=
\frac{\rv{x}^T\dmt{A}\rv{x}}
     {\rv{x}^T\dmt{B}\rv{x}},$ }
\[
\dmt{B}\succeq\dmt{0},\quad \dmt{\Sigma}\succ\dmt{0}
\]

In this setting, specialized density formulas and numerical methods are available.

\emph{References for PDF:}
\cite[Eq. 5]{brodaEvaluatingtheDensity2009},

\vspace{0.5em}

\textbf{3R. Ratio of real quadratic forms (saddlepoint approximation), $\rs{R}
=
\frac{\rv{x}^T\dmt{A}\rv{x}}
     {\rv{x}^T\dmt{B}\rv{x}},$ }
\[
\dmt{B}\succeq\dmt{0}.
\]
The density is approximated by applying saddlepoint methods to the threshold-dependent indefinite quadratic form
\[
\rs{Q}_r=\rv{x}^T(\dmt{A}-r\dmt{B})\rv{x}.
\]

\emph{References for PDF/CDF:}
\cite{2007-Butler-saddlepointAapproximationsWithApplicationst},

\\

\bottomrule
\end{tabular}
\end{table*}

\subsection{Computational Concerns}
\label{subsec:SQFcomputationalConcerns}
An important question that arises in the context is: \textit{``given this particular quadratic form what method should I use to compute the CDF, PDF, and  moments of the quadratic form?''}. This of course is difficult to answer exactly and concisely.
A rough idea of the expected range of probabilities is required. Then, from our experimentation, the following two quick heuristics are useful: (1) For moderate values of probabilities, use the exact methods (Davies, Imhoff, Farebrother) or moment matching (2) For small values of probabilities (tail probabilities $< 10^{-8}$), use the saddlepoint approximation.

\begin{figure}[t]
    \centering
    \includegraphics[width=0.97\linewidth]{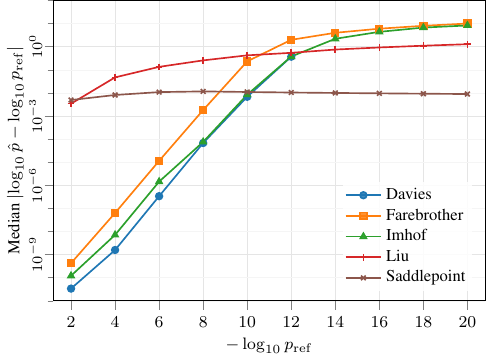}
    \caption{Median log-probability error for 5 methods: Davies, Imhoff, Liu, Farebrother, Saddlepoint}
    \label{fig:sqf_methodsComparison}
\end{figure}

Supporting evidence for these two heuristics can be found in \Cref{fig:sqf_methodsComparison}. We collect 35 quadratic forms from the literature and compare several methods across them. The y-axis shows the median difference of the logs computed probability form the log of the reference probability (values above 1 indicate an order of magnitude error). The reference probability is computed using an high precision method that combines saddlepoint tilting with numerical integration. All the compared methods are use IEEE-754 Double precision calculations. For numerical integration based methods this implies that they cannot do better than a certain ``floor'', which is around $10^{-10}$ for Davies and Imhoff as can be seen in \Cref{fig:sqf_methodsComparison}.     For further details of the benchmark see Section \ref{subsec:SimulationResults} in the appendix. Notice the saddlepoint method always has the correct order of magnitude. Note however that this graph does not account for ``failures'' of the method, e.g. when the method returns negative value or produces an error message.

 Consider the implementations in \verb|CompQuadForm| of the Davies, Imhoff, Farebrother and Moment Matching methods. For each method proposed there is a ``failure'' region. Note the first three methods are parameterized by accuracy parameters that the user needs to supply. These parameters may lead to inaccurate results. We have collected examples of failures in the repository \href{https://github.com/moaazhaj/QuadFormsCompute/tree/main}{\texttt{QuadFormsCompute}}. Consider the simple case of $Q = 1\chi^2_1(1) + 0.6^4 \chi^2_1(7)$. When computed using Imhoff's method, the CCDF at arguments of above 30 produce inaccurate vaules (exceeding 50\% error, and even negative sometimes!). Similar investigation for other methods has been carried out. Noteworthy is Davies's method, which typically produces accurate results (when it produces a result). The implementation in \texttt{CompQuadForm} requires parameters for the number of intervals of numerical integartion and required accuracy, and determining the correct combination of these is done by trial and error. Unintuitively, sometimes increasing accuracy value can lead  to the method failure.

 The moment matching methods are known not to produce accurate results in the tail regions (as expected theoretically). The saddlepoint method can produce inaccurate results in the bulk close to the mean but performs very well in the tail. Demonstartions of accurate tail behaviour can be seen in \cite[Table 3.1]{chenNumericalEvaluationMethods2019}

Consider a scenario where we want to compute the CDF/CCDF for a particular QF at many values. In series based methods such as Farebrother, the series coefficients can be computed once then repeat CDF/CCDF computations can be carried out many times. Numerical integartion methods however require full recomputation when the evaluation point of the CDF/CCDF is changed. In this regard the saddlepoint method's root depends on CDF/CCDF evaluation point and hence will require root recomputation. In general however root computation for  moderate numbers of eigenvalues requires much less computation than numerical integration and series calculations.

\paragraph{Diagonalization of Large Quadratic Forms}
A common cost associated with quadratic form computations is the calculation of the eigenvalues (diagonalization) and conversion to effective input. Then the QF can be diagonalized once and the computation repeated many times. Note eigendecomposition of matrices is cubic in the dimension of the matrix. As the dimension increases this can become computationally prohibitive. An example of this is genome wide association studies where the number of variables is the number of gene loci under study. For example, in \cite{chenNumericalEvaluationMethods2019}, Quadratic forms with up to 12000 variables are considered.

The approach taken in \cite{chenNumericalEvaluationMethods2019,lumleyFastSKATSequenceKernel2018}, is based on the heuristic that when there are many eigenvalues only the largest eigenvalues contribute significantly to the overall computation. These are extracted using randomized methods, \cite{halkoTropp2011FindingStructurewithRandom}. For example in \cite{chenNumericalEvaluationMethods2019}, the authors extract the top 200 eigenvalues out of about 12000 using a Randomized Fast Hadamard Transform (FHT). These are then used to evaluate the quadratic form CDF. It is observed that there is no loss in accuracy (see Fig \ref{fig:benchB_red} in the appendix).

There are a few packages that can be used to compute quadratic forms, including: in the R language CompQuadForm, survey, bigQF, in Python: chi2comb and others. For ratio computation the package \verb|qfRatio| provides computational methods for CDF, PDF and moments. It employs dedicated methods from \cite{baoMomentsRatiosQuadratic2013,smithExpectationRatioQuadratic1989, hillierGeneratingFunctionsMoments2014} for moments calculations, whilst the CDF is computed by the methods of Davies \cite{daviesAlgorithm155Distribution1980}, Imhoff \cite{imhofComputingDistributionQuadratic1961} and the saddlepoint point method (\cite{2007-Butler-saddlepointAapproximationsWithApplicationst}) after conversion into indefinite quadratic forms. The PDF is computed through the saddlepoint approximation, through Broda's method \cite{brodaEvaluatingtheDensity2009} or hiller's method.

\begingroup
\section{Quadratic Multi-Forms}
\label{sec:MultiQF}
A quadratic multiform in $N$ real Gaussian random variables can be represented mathematically as a vector, $\rv{Q} = [\rs{Q}_1, \rs{Q}_2, \ldots \rs{Q}_M]^T$, where $\rs{Q}_m$, $m = 1,2, \ldots M$ is given in \eqref{eq:QMFGRV} as
        \begin{equation*}
            \rs{Q}_m = \rv{x}^T\dmt{A}_m\rv{x}+\dv{b}_m^T\rv{x}+c_m.
        \end{equation*}
A similar description applies to a quadratic multiform in complex Gaussian random vectors given by \eqref{eq:QMFCGRV}.

As before, we are interested in evaluating different quantities of interest, including MGF, CGF, moments, PDF, CDF of the multiforms. The MGF and CGF are available in closed-forms. The joint PDF/CDF and product moments are difficult to compute except for limited cases.

Quadratic multiforms appear in applications where the dependence among several quadratic forms cannot be neglected. For example, the sample mean and variance of a Gaussian population may be dependent \cite{schoneJointDistributionQuadratic2000}. Quadratic multiforms are also very common in the performance analysis of communication systems, for example, when studying the joint distribution of channel SNRs under certain fading regimes \cite{beaulieuNewSimplestExact2017,khammassiNewAnalyticalApproximation2022}. In such problems, assuming independence between the forms is often too restrictive.

Many results have been reported in the literature, which can be considered special cases of \Cref{eq:QMFGRV,eq:QMFCGRV}. Due to space limitations we cannot comprehensively cover them. This section will present: several important subclasses: such as (a) Simultaneously diagonalizable multiforms (b) special bivariate multiforms (c) the large class of multi-chi-squares. Other cases in the literature such as generalized quadratic forms \cite[Ch. 6]{mathaiQuadraticFormsRandom1992}, convolutions of multi-chi-squares \cite{royenIntegralRepresentationsConvolutions2007} (a more general form of multi-chi-squares)  are not included, either because they are adequately covered in \cite{mathaiQuadraticFormsRandom1992} or have not appeared frequently in the literature.

\subsection{MGF, Moments, and Distribution Problem}
   The MGF of quadratic multiforms \eqref{eq:QMFGRV} is given by (when $\dmt{\Sigma} \succ 0$):
    \begin{equation}
        \begin{aligned}
            & M_{\rv{Q}}(\dv{s}) = \det\left(\dmt{I}_N - 2\dmt{S}_A\dmt{\Sigma} \right)^{-\tfrac{1}{2}}\exp \left[ -\tfrac{1}{2}\left(\dv{\mu}^T\dmt{\Sigma}^{-1}\dv{\mu} - 2s_c \right)\right. \\
            &+ \left.\tfrac{1}{2} \left( \dv{\mu}+\dmt{\Sigma}\dv{s}_b \right)^T \left( \dmt{I}_N - 2\dmt{S}_A\dmt{\Sigma} \right)^{-1} \dmt{\Sigma}^{-1}\left( \dv{\mu}+\dmt{\Sigma}\dv{s}_b \right) \right],
        \end{aligned} \label{eq:MGF-MultiQF}
    \end{equation}
    where $\dmt{S}_A (\dv{s}) = \dmt{S}_A \triangleq \sum_{m=1}^Ms_m\dmt{A}_m$, $\dv{s}_b (\dv{s})  = \dv{s}_b  \triangleq   \sum_{m=1}^Ms_m\dv{b}_m  $ and $ s_c (\dv{s}) = s_c  \triangleq   \sum_{m=1}^Ms_mc_m$
    Similarly, for \eqref{eq:QMFCGRV},
    \begin{equation}
        \begin{aligned}
            & M_{\rv{Q}}(\dv{s}) = \det\left(\dmt{I}_N - \dmt{S}_A\dmt{\Sigma} \right)^{-1}\exp \left[ -\left(\dv{\mu}^H\dmt{\Sigma}^{-1}\dv{\mu} - s_c \right)\right. \\
            &+ \left.\left( \dv{\mu}+\tfrac{1}{2} \dmt{\Sigma}\dv{s}_b \right)^H \left( \dmt{I}_N - \dmt{S}_A\dmt{\Sigma} \right)^{-1} \dmt{\Sigma}^{-1}\left( \dv{\mu}+\tfrac{1}{2} \dmt{\Sigma}\dv{s}_b \right) \right].
        \end{aligned} \label{eq:MGF-MultiCQF}
    \end{equation}
    Notice the determinant exponent changes from $-1/2$ to $-1$ and the factor $1/2$ multiplying $\dmt{\Sigma}\dv{s}_{\dv{b}}$ in the complex case. When $\dmt{\Sigma}$ is only positive semidefinite \Cref{eqn:MGF_MultiQF_PSD,eqn:MGF_MultiQF_PSD_Complex}

    Evaluation of the $k$th moment of the $m$th component, i.e., $\mathbb{E}[\rs{Q}_m^k]$, follows the same procedure presented earlier. However, the evaluation of product moment is trickier. In general,
    \begin{equation}
        \mathbb{E}\left[\prod_{m=1}^M \rs{Q}_m^{k_m}\right] = \dfrac{\partial^{\sum_{m=1}^Mk_m}}{\partial s_1^{k_1} \partial s_2^{k_2} \ldots \partial s_m^{k_m}} M_{\rv{Q}}(\dv{s})\Bigg|_{\dv{s}=\boldsymbol{0}}
    \end{equation}
    Explicit formulae for the important special case of the product moment $\mathbb{E}[\rs{Q}_1\rs{Q}_2]$ can be found in \cite[Thm 3.2d.3]{mathaiQuadraticFormsRandom1992}.

The distribution problem of \eqref{eq:QMFGRV} and \eqref{eq:QMFCGRV}, joint PDF/CDF, is analytically difficult without further structure. Therefore, we first consider some special cases of quadratic multiforms in which the joint PDF/CDF can be handled tractably.

\subsection{Some Special Cases of Quadratic Multiforms}
\label{ssec:StructuredMultiforms}

Before discussing multi-chi-square distributions, the largest class in the literature, we briefly review several structured multiform settings for which specialized analytical results are available. These settings are not fully general quadratic multiforms, but they illustrate how additional algebraic structure can simplify the joint distribution problem.

\paragraph{Simultaneously Diagonalizable Forms}

A particularly useful structure occurs when the matrices defining the quadratic forms are simultaneously diagonalizable after whitening. In the real case, this means that there exists an orthogonal matrix \(\dmt{P}\) such that
\[
    \dmt{P}^T
    \dmt{\Sigma}^{1/2}\dmt{A}_m\dmt{\Sigma}^{1/2}
    \dmt{P}
    =
    \diag(\lambda_{1m},\ldots,\lambda_{Nm}),
    \; m=1,\dots,M.
\]
In the central complex case, with a common unitary diagonalization, the representation is
\[
    \rs{Q}_m
    \stackrel{d}{=}
    \sum_{k=1}^N \lambda_{km}|\rs{z}_k|^2,
    \qquad
    \rs{z}_k\sim\mathcal{CN}(0,1),
\]
and the joint MGF becomes
\[
    M_{\rv{Q}}(\dv{s})
    =
    \prod_{k=1}^N
    \left(
    1-\sum_{m=1}^M s_m\lambda_{km}
    \right)^{-1}.
\]
Thus, simultaneous diagonalization converts a multiform into linear combinations of common independent chi-square components. This factorization enables partial-fraction decompositions and transform-inversion methods in low-dimensional settings. For example, Al-Naffouri et al. \cite{al-naffouriDistributionIndefiniteQuadratic2016} exploit this structure to derive the joint CDF of two central complex quadratic forms. However, the partial-fraction algebra becomes cumbersome as the number of forms, the dimension, or the number of distinct poles increases. In fact the order is $O(N^M)$.

The real case is not as straightforward as the complex case, requiring  further attention to the positions of $\lambda_{km}$. This is further discussed in Appendix~\ref{subsec:RealSimDiagCase}. Laverny et al. \cite{lavernyEstimationMultivariateGeneralized2021} provide a treatment of this setting through a Laguerre-polynomial expansion for multivariate gamma convolutions. Specializing their results to central positive semidefinite simultaneously diagonalizable forms of the type \footnote{In Laverny's terms, this corresponds to $\mathcal{G}_{M,N}(\dv{\alpha},\dmt{S})$ with $s_{ij}=2\lambda_{ji}$, $\alpha_i=1/2$}:
\[
    \rs{Q}_m
    \stackrel{d}{=}
    \sum_{k=1}^N \lambda_{km}\rs{z}_k^2,
    \qquad
    m=1,\ldots,M.
\]
The joint PDF is represented as a Laguerre expansion
\[
    f_{\rv{Q}}(\dv{q})
    =
    \sum_{\dv{k}\in\mathbb{N}^M}
    a_{\dv{k}}\,
    \varphi_{\dv{k}}(\dv{q}),
\]
where \(\varphi_{\dv{k}}\) is a product of univariate Laguerre basis functions and the coefficients \(a_{\dv{k}}\) are computed from shifted moments or cumulants, and $\dv{k}$ is a multi-index. This gives an analytical series representation, but practical use requires truncating the expansion and computing the coefficients stably. For detailed formulae for coefficient calculations, refer to appendix Formula~\ref{fml:laverny}.

\paragraph{Real and Imaginary Parts of Sums of Squared Complex Gaussians}

Another structured example appears in the work of Tavares and Tavares \cite{tavaresStatisticsSumSquared2007}, who study the distribution of sums of squared complex Gaussian random variables. Although the complex-valued sum itself is not a Hermitian scalar quadratic form, its real and imaginary parts can be written jointly as two real quadratic forms. If
\[
    \sum_{j=1}^n \rs{x}_j^2
    =
    \rs{Q}_1+i\rs{Q}_2,
\]
then, after stacking the real and imaginary parts of the complex variables into a real Gaussian vector \(\rv{x}\), one obtains
\[
    \rs{Q}_1
    =
    \rv{x}^T\dmt{A}_1\rv{x},
    \qquad
    \rs{Q}_2
    =
    \rv{x}^T\dmt{A}_2\rv{x},
\]
with
\[
    \dmt{A}_1=
    \begin{bmatrix}
        \dmt{I}_n & \dmt{0}\\
        \dmt{0} & -\dmt{I}_n
    \end{bmatrix},
    \qquad
    \dmt{A}_2=
    \begin{bmatrix}
        \dmt{0} & \dmt{I}_n\\
        \dmt{I}_n & \dmt{0}
    \end{bmatrix}.
\]
Thus, the problem becomes a bivariate real quadratic multiform. Tavares and Tavares derive the joint density by Fourier inversion of the characteristic function, resulting in a Bessel-integral representation. Their result was used to analyze non-data-aided Viterbi and Viterbi feedforward carrier phase estimators under BPSK signaling. %
Refer to the appendix for the joint PDF formula \ref{fml:tavares}.

\paragraph{Joint Distribution of a Quadratic and a Linear Form}

A linear form may be viewed as a degenerate quadratic form with a zero quadratic matrix. Schöne and Schmidt \cite{schoneJointDistributionQuadratic2000} study the joint distribution of $ \rs{Q}_1=\rv{x}^T\dmt{A}\rv{x},
    \rs{Q}_2=\dv{b}^T\rv{x},
$
where \(\dmt{A}=\frac{1}{N-1}[\dmt{I}-\frac{1}{N}\dv{1}\dv{1}^T] \), \(\dv{b} = \frac{1}{N}\dv{1} \), and
\(\rv{x}\sim\mathcal{N}_N(\dv{0},\dmt{\Sigma})\). This setting includes the joint behavior of sample-variance-type and sample-mean-type statistics. If $
    r=\rank(\dmt{\Sigma}^{1/2}\dmt{A}\dmt{\Sigma}^{1/2}),$
and \(\lambda_1,\ldots,\lambda_r\) are the nonzero eigenvalues of
\(\dmt{\Sigma}^{1/2}\dmt{A}\dmt{\Sigma}^{1/2}\), then the joint MGF can be derived directly from \Cref{eq:MGF-MultiQF}.%
~Starting from the MGF, Schöne and Schmidt derive series representations for the joint density and distribution using generalized Laguerre functions with recursively computable coefficients. The joint PDF and CDF formulae are provided in appendix Formula~\ref{fml:schone}.

\subsection{Multi-Chi Squares: A common Special Case of Quadratic Multiform}
Multi-chi-squares\footnote{We are using multi-chi-squares as a shorthand for what is more commonly called multivariate chi-squares.} are generalizations of the univariate chi-squares such that each component (marginal) of the multivariate vector is a chi-square. There are many ways to define such variables. Kotz in \cite[Ch. 48]{kotzContinuousMultivariateDistributions2000} surveys more than 14 different generalizations of the univariate chi-square! The definition we will use in this section (next paragraph) is perhaps one of the most general. %
The earliest such definition is perhaps that of Krishnamoorthy and Parasarathy \cite{krishnamoorthyMultivariateGammaTypeDistribution1951}, under the name of multivariate gamma. Although the multi-variate gamma distribution is closely related to the multi-chi-square distribution, the two are not identical. We will return to this distinction after defining the multi-chi-square.

A real multi-chi-square random vector can be viewed as a structured quadratic multiform. Let
$ \rv{y}_k\sim\mathcal{N}_M(\dv{\mu}_k,\dmt{R}), k=1,\ldots,K,$
be independent Gaussian vectors with common covariance matrix \(\dmt{R}\). Stack them as
\[
    \rv{x}
    =
    \begin{bmatrix}
    \rv{y}_1^T & \cdots & \rv{y}_K^T
    \end{bmatrix}^T
    \sim
    \mathcal{N}_{KM}(\dv{\mu},\dmt{I}_K\otimes\dmt{R}),
\]
where $\dv{\mu}    =
    \begin{bmatrix}
    \dv{\mu}_1^T & \cdots & \dv{\mu}_K^T
    \end{bmatrix}^T .$
The multi-chi-square vector
\(\rv{Q}=[\rs{Q}_1,\ldots,\rs{Q}_M]^T\) is then defined by
\begin{equation}
    \rs{Q}_m
    =
    \rv{x}^T
    \left(\dmt{I}_K\otimes\dmt{E}_{mm}\right)
    \rv{x},
    \qquad m=1,\ldots,M,
    \label{eq:MVChi2}
\end{equation}
where \(\dmt{E}_{mm}\) is the \(M\times M\) matrix whose only nonzero entry is a one in the \(m\)th diagonal position.

The distribution is parameterized by \(K\), \(\dmt{R}\), and the \emph{noncentrality matrix},
$ \dmt{\Delta}  = \sum_{k=1}^{K}\dv{\mu}_k\dv{\mu}_k^T$.
We write
\[
    \rv{Q}
    \sim
    \chi_K^2(M,\dmt{R},\dmt{\Delta}).
\]
For \(M=1\), the usual scaled noncentral chi-square distribution is recovered. Equivalent to \Cref{eq:MVChi2}, if $\dmt{Y}$ is the matrix $\rmt{Y} = [\rv{y}_1 \ldots \rv{y}_K]$, then $\rv{Q} = \diag[\rmt{Y}\rmt{Y}^T] \sim \chi_K^2(M,\dmt{R},\dmt{\Delta}).$

Since the multi-chi-square vector is a quadratic multiform, its MGF follows from the general multiform MGF. Let $
    \dmt{S}=\operatorname{diag}(s_1,\ldots,s_M),
    \quad
    p=\frac{K}{2}.
$
Then
\begin{equation}
    M_{\rv{Q}}(\dv{s})
    =
    \left|\dmt{I}_M-2\dmt{S}\dmt{R}\right|^{-p}
    \operatorname{etr}
    \left\{
    \dmt{S}
    \left(\dmt{I}_M-2\dmt{R}\dmt{S}\right)^{-1}
    \dmt{\Delta}
    \right\}.
    \label{eq:Royen-MGF}
\end{equation}
Thus, the distribution depends on the individual mean vectors
\(\{\dv{\mu}_k\}_{k=1}^{K}\) only through \(\dmt{\Delta}\). When
\(\dmt{\Delta}=\dmt{0}\), the vector is called a central multi-chi-square random vector.

\paragraph{Multivariate Gamma} Since $K$ is an integer, $p$ is either an integer or half integer. Allowing $p$ to take any arbitrary real values defines what is known as the \emph{multivariate gamma} distribution. However, not all values of $(p, \dmt{R}, \dmt{\Delta})$ are admissible (make \Cref{eq:Royen-MGF} a valid MGF). In \cite{royenNoteExistenceMultivariate2016}, multivariate gamma is shown to exist unconditionally for any  $2p > \lfloor(M - 1)/2\rfloor$ and with some conditions on $\dmt{R}$ for other values (with $p$ negative allowed!). In this sense, the multi-chi-square (multivariate chi-square) can be considered as a special case of the multi-variate gamma.

\paragraph{Marginal chi-squares do not necessarily imply a multi-chi-square distribution in the sense of \Cref{eq:MVChi2}} A necessary condition for a multi-chi-square in the sense of \eqref{eq:MVChi2}  is that all the marginals have the same number of degrees of freedom. But this condition is not sufficient. For example, consider the contrived random vector given by \(\rv{y}=[\rs{x}_1^2+\rs{x}_3^2,\rs{x}_2^2+\rs{x}_4^2]^T\), where \(\rv{x}=[\rs{x}_1,\rs{x}_2,\rs{x}_3,\rs{x}_4]^T\sim\mathcal{N}(\dv{0},\dmt{\Sigma})\), where \(\dmt{\Sigma}=\dmt{I}_4+\alpha (\dmt{E}_{34}+\dmt{E}_{43})\) with $0<\alpha<1$. Its MGF, using \Cref{eq:MGF-MultiQF}, is then: \begin{equation} \begin{aligned}M_{\rv{y}}(s_1,s_2)=&(1-2s_1)^{-\frac12}(1-2s_2)^{-\frac12}\\ &\times [(1-2s_1)(1-2s_2)-4\alpha^2s_1s_2]^{-\frac12}\end{aligned}\label{eqn:MarginalChiNotMultiChi}\end{equation} %
\Cref{eqn:MarginalChiNotMultiChi} cannot be made equal to \Cref{eq:Royen-MGF}. To prove this, we first note that $\Delta$ is forced to be zero. Then $M_Q = M_Y$ requires $M_Q^{-1} = M_Y^{-1}$, which is an equality of polynomials. This forces $p=1/2$. Equality of polynomials further requires $\alpha = 0$, which contradicts $\alpha > 0$.

Note that although $\rv{y}$ is not multi-chi-square, its components are still obviously QFGRVs. In fact, they can be considered a convolution of gamma distributions or chi squares  as defined in \cite{royenIntegralRepresentationsConvolutions2007} for which a complicated CDF is provided.

\paragraph{Complex Multi-Chi-Square}
The complex counterpart of multi-chi-square can be similarly defined.
We say $\rv{Q} $ follows a complex multi-chi-square distribution parameterized by $K$, $\dmt{R}$ and $\dmt{\Delta}=\mathbb{E}[\rmt{Y}]\mathbb{E}[\rmt{Y}]^H = \sum_{k=1}^K \dv{\mu}_k \dv{\mu}_k^H$.  Symbolically, we write
$$
     \rv{Q}  \sim \mathcal{C}\chi^2_K(M,\dmt{R}, \dmt{\Delta})
$$
As a \eqref{eq:QMFCGRV}, it can be written as \begin{equation}
    \rs{Q}_m=\rv{x}^H(\dmt{I}_K\otimes \dmt{E}_{mm})\rv{x},\quad m=1,\ldots,M \label{eq:ComplexMVChi2}
\end{equation} where $\rv{x}\sim \mathcal{CN}_{N}(\dv{\mu},\dmt{I}_K\otimes\dmt{R})$. Similarly, the MGF is given by \begin{equation}
    M_{\rv{Q}}(\dv{s})=|\dmt{I}_M-\dmt{SR}|^{-K}\etr\left\{\dmt{S}(\dmt{I}_M-\dmt{RS})^{-1}\dmt{\Delta}\right\} \label{eq:Royen-Complex-MGF}
\end{equation} with $\dmt{S}=\diag(s_1,s_2,\ldots,s_M)$. Note that in \Cref{eq:Royen-Complex-MGF} the power $K$ is an integer. %

\paragraph{Effective Parameters}

A real or complex multi-chi-square distribution is specified by $(M,K,\dmt{R},\dmt{\Delta}),$
where \(M\) is the number of components, \(K\) plays the role of the degrees of freedom, \(\dmt{R}\) is the covariance/scale matrix, and \(\dmt{\Delta}\) is the noncentrality matrix. This parallels the univariate noncentral chi-square \(\chi_\nu^2(h^2)\), where \(K\) corresponds to \(\nu\), \(\dmt{R}\) to the scale, and \(\dmt{\Delta}\) to \(h^2\). The literature is naturally organized according to two distinctions: central versus noncentral and real versus complex. For each of the four resulting classes, general formulas exist, but they are often computationally demanding unless additional structure is present. The two most common simplifying assumptions are low variate dimension, usually \(M=2,3,4\), and special covariance structure.

\paragraph{\(m\)-Factorial Covariance Matrices}

An \(M\times M\) covariance matrix \(\dmt{R}\) is called \(m\)-factorial if \(m\) is the smallest integer such that $ \dmt{R}=\dmt{D}+\dmt{A}\dmt{A}^T,$
where \(\dmt{D}>0\) is diagonal and \(\dmt{A}\in\mathbb{R}^{M\times m}\) has rank \(m\). Any covariance matrix is at most \((M-1)\)-factorial: if \(\lambda_{\min}\) is the smallest eigenvalue of \(\dmt{R}\), then
\[
    \dmt{R}
    =
    \lambda_{\min}\dmt{I}_M
    +
    \dmt{A}\dmt{A}^T,
\]
where \(\dmt{A}\dmt{A}^T=\dmt{R}-\lambda_{\min}\dmt{I}_M\) has rank at most \(M-1\). In the real-factor case, this representation gives the component model
\[
    \rs{x}_j
    =
    d_j^{1/2}\rs{U}_j
    +
    \sum_{k=1}^{m}a_{jk}\rs{Z}_k,
\]
where \(\rs{U}_j\) and \(\rs{Z}_k\) are independent standard normal variables. Thus, the \(m\) columns of \(\dmt{A}\) represent \(m\) common factors shared by the components.

The one-factorial case is especially important and has been studied in several works, including \cite{royenMultivariateGammaDistributions1991,beaulieuNovelSimpleRepresentations2011,bithasNovelResultsMultivariate2019}. For a correlation matrix \(\dmt{R}\), it is characterized by one of the following forms:
\begin{align}
    r_{ij} &= a_i a_j,
    \qquad |a_i|<1,\quad i\neq j, \label{eq:onefactor-positive}\\
    r_{ij} &= -a_i a_j,
    \qquad i\neq j,\quad \dmt{R}\succeq\dmt{0}. \label{eq:onefactor-negative}
\end{align}
Royen also uses a relaxed real \(m\)-factorial representation in which \(\dmt{D}\) is allowed to be any real diagonal matrix, not necessarily positive, while \(\dmt{A}\in\mathbb{R}^{M\times m}\) remains rank \(m\) \cite{royenIntegralRepresentationsApproximations2007,royenCENTRALNONCENTRALMULTIVARIATE1995}.

\paragraph{Tree-Type Structures}

Another useful simplification arises when the covariance matrix, or its inverse, has a sparse graph structure. Associate a graph with \(\dmt{R}\) by connecting nodes \(i\) and \(j\) whenever \(R_{ij}\neq0\). If this graph has no cycles, it is a tree; tridiagonal matrices correspond to chain graphs, and banded matrices give related sparse structures. Such patterns can simplify coefficient recursions and series representations. General tree-connected multivariate gamma structures were studied by Royen \cite{royenMultivariateGammadistributionsConnected1994}; tridiagonal structures appear in \cite{dharmawansaDiagonalDistributionComplex2009,dharmawansaNewSeriesRepresentation2009}, and a pentadiagonal inverse covariance structure is used in \cite{chenInfiniteSeriesRepresentations2005}. These structures are different from \(m\)-factorial matrices: low-factor covariance models need not be tree-like, and sparse tree-like matrices need not admit a low-factor representation.

In the results reproduced from the literature (below and in the appendix), care is needed when comparing formulas across papers, because some authors parameterize the distribution using covariance matrices while others use correlation matrices. This difference can change the apparent form of the coefficients even when the underlying distributional model is equivalent.

\subsection{The Joint PDF/CDF of Multi-Chi-Squares}
    From the literature, there are three main ways in which multi-chi-squares distributions have been derived: (a) Phase Marginalization (b) Deconditioning and (c) Inversion. We will try to highlight the main steps that are common to all derivations.

\label{subsec:jointPDFCDFMultiChiSquares}
\paragraph{Phase Marginalization}There are many examples of this approach in the literature, such as \cite{tekinayMomentsQuadrivariateRayleigh2020,hagedornTrivariateChisquaredDistribution2006,chenInfiniteSeriesRepresentations2005,dharmawansaDiagonalDistributionComplex2009,dharmawansaNewSeriesRepresentation2009,peppasTrivariateNakagamimDistribution2009,wiegandSeriesApproximationsRayleigh2019,wiegandSeriesRepresentationMultidimensional2018}. By definition, a chi-squared variable is a sum of squared Gaussian magnitudes. The marginalization approach starts by:
\begin{enumerate}
    \item  Replacing the Gaussians or the sum squared of Gaussians by a magnitude and direction (phase) quantity. \cite[Eq. 40]{tekinayMomentsQuadrivariateRayleigh2020}, \cite[Eq. 10]{hagedornTrivariateChisquaredDistribution2006}, \cite[Eq. 1]{chenInfiniteSeriesRepresentations2005}, \cite[Eq. 5]{dharmawansaDiagonalDistributionComplex2009} and \cite[Pg. 2]{wiegandSeriesRepresentationMultidimensional2018}.
    \item The Gaussian density is expressed in terms of these transformed variables and we then attempt to marginalize out the direction/phase quantities.
\end{enumerate}
The approach to marginalization differs now depending on the function and assumptions of the problem. For example, in the case of chi-square variables generated from single complex Gaussian random variables, assuming a real covariance structure, or equivalently no cross-correlation between the real and imaginary components, can lead to a density whose angular dependence contains exponentials of cosine functions. Since such functions are even in the phase variable, the exponential term can be expanded using the Fourier-Bessel series, which contains only cosines: $e^{A \cos \theta} = I_0(A) + 2\sum_{k=1}^\infty I_k(A) \cos k\theta$. The marginalization over the phase variable ($\theta$) can now be carried out by integrating term by term.

The result of this process, for example, in the trivariate case, is a density $f(q_1,q_2,q_3)$ which is usually an infinite sum of Bessel function products, i.e., $I_k(c_1\sqrt{q_1q_2})I_m(c_2\sqrt{q_2q_3})I_n(c_3\sqrt{q_1q_3})$. In the quadrivariate case, there are six Bessel products (every pair of $q_iq_j$). To obtain the CDF, the approach taken in \cite{tekinayMomentsQuadrivariateRayleigh2020,peppasTrivariateNakagamimDistribution2009,chenInfiniteSeriesRepresentations2005} is to expand the Bessel functions in power series form \cite[Eq. 8.445]{gradshteinTableIntegralsSeries2007}. We can then integrate with respect to $q_1, q_2, q_3$ to obtain the CDF. Note that each Bessel function expanded adds one more infinite series. For example, the quadrivariate CDF series in \cite[Eq. 5]{tekinayMomentsQuadrivariateRayleigh2020} has nine infinite sums. Discussions of the truncation error can be found in \cite[Sec II.B]{chenInfiniteSeriesRepresentations2005}, \cite[Eq. 12]{peppasTrivariateNakagamimDistribution2009}. Finally, discussions for the moments can be found in \cite[Sec II.C]{chenInfiniteSeriesRepresentations2005}\cite{tekinayMomentsQuadrivariateRayleigh2020}.

The integrals and series become more and more difficult as the number of variables increases. This approach has been applied to up to four variables ($M=4$) with various conditions on the covariance/inverse covariance matrices to make the process tractable. To the best of the authors' knowledge, this approach dates back to Miller 1958. In fact, Miller \cite{millerGeneralizedRayleighProcesses1958} proposes a more general procedure where marginalization is carried out over a surface of (all directions) rather than just a phase. This approach is used exactly in \cite{hagedornTrivariateChisquaredDistribution2006,chenInfiniteSeriesRepresentations2005,peppasTrivariateNakagamimDistribution2009}. It is worth mentioning that the result proposed in \cite{wiegandSeriesApproximationsRayleigh2019}, although in principle applicable to $M > 4$, the authors have only implemented it up to $M = 4$. The number of coefficients numbers expand combinatorially as the dimensions increase. Finally, we note that all the above methods are for central multi-chi-squares (generalized  multivariate Rayleigh). In \cite{dharmawansaDiagonalDistributionComplex2009,dharmawansaNewSeriesRepresentation2009} extensions to the non-central case but have been reported with the restriction of $(\Sigma^{-1})_{13} = 0$

\paragraph{Deconditioning} \label{para:DeconditioningMethod} If the underlying covariance structure admits an $m$-factorial representation ($\dmt{\Sigma} = \dmt{D} + \dmt{V}\dmt{V}^T, \dmt{D}: \text{ diagonal}, \dmt{V} \in \reals{N\times m}$) with $m$ a small number, the multi-chi-squares can be seen to depend on two types of Gaussian variables: $m$ ``shared'' variables associated with the factor $\dmt{V}$, and each chi-square depends separately on a Gaussian associated with the diagonal matrix $\dmt{D}$. Conditioning on the ``shared'' variables makes each chi-square independent. We then decondition for each of the shared variables, with each deconditioning step costing us one integration. Examples of works using this approach are: \cite{beaulieuNovelRepresentationsBivariate2011,beaulieuNovelSimpleRepresentations2011,hemachandraNovelRepresentationsEquicorrelated2011,bithasNovelResultsMultivariate2019,khammassiNewAnalyticalApproximation2022}.

The main difficulty in applying this method when the structure of $\dmt{\Sigma}$ is not predetermined to be $m$-factorial is finding the smallest $m$ and the factors $\dmt{D}$ and $\dmt{V}$. A pragmatic approach is taken in \cite{khammassiNewAnalyticalApproximation2022}, where an approximate $m$-factorial representation is obtained by using the eigendecomposition of the covariance model and then selecting a few dominant eigenvalues and their corresponding eigenvectors. Thus, if there are $m$ eigenvalues above $\epsilon$ we obtain an $m$-factorial representation.

\paragraph{Inversion} The connection between the MGF/CF/Laplace Transform and the PDF/CDF is straightforward, in principle. However, other than the simplest cases, the inversion is intractable in direct form. One must identify a suitable class of functions in which we are able to expand the MGF. Preferably, the class includes a function and its powers/derivatives. The most common examples are the Laguerre functions, gamma density and its derivatives, chi-square densities. The MGF is expanded in terms of this function and the coefficients are identified. We then utilize the linearity of the transforms to invert term by term. Note that exchanging the inversion (integral) with an infinite sum requires showing the convergence of the infinite sum.
This technique has been used in: \cite{krishnamoorthyMultivariateGammaTypeDistribution1951,royenExpansionsMultivariateChisquare1991,royenMultivariateGammaDistributions1991,royenCENTRALNONCENTRALMULTIVARIATE1995,royenIntegralRepresentationsApproximations2007,morales-jimenezDiagonalDistributionComplex2011}. Note this technique is not unique to multivariate chi-squares but rather has been used for single quadratic forms \cite[Sec 4.2abc]{mathaiQuadraticFormsRandom1992} and other multi-quadratic forms \cite{lavernyEstimationMultivariateGeneralized2021,schoneJointDistributionQuadratic2000,tavaresStatisticsSumSquared2007}.

Unlike the methods based on marginalization, inversion methods have produced analytical formulae for a general number of chi-squares, whether they are central or non-central.

We now present select results from each of the four categories: (1) Central Complex (2) Central Real (3) Non-central Real and (4) Non-central Complex. A summary table compiling the different  results is presented in \Cref{tab:MultiQuadraticFormsParameterTable}.

\subsubsection{Central Complex Multi-Chi-Squares}
Central Complex Multi-chi-squares appear frequently as models of non-line of sight models of multi-antenna communication channels \cite{morales-jimenezDiagonalDistributionComplex2011,chenInfiniteSeriesRepresentations2005,tekinayMomentsQuadrivariateRayleigh2020,peppasTrivariateNakagamimDistribution2009,beaulieuNovelSimpleRepresentations2011}. The general case ($\rv{Q} \sim \mathcal{C}\chi^2_K(M, \dmt{R}, \dmt{0})$ with $K, M, \dmt{R}$ arbitrary) was considered by Morales-Jimenez et al. in \cite{morales-jimenezDiagonalDistributionComplex2011}, where a CDF is derived:

\renewcommand{\det}[1]{\left|#1\right|}
\begin{equation}
    F_{\rv{Q}}(\dv{q}) = \sum_{n=0}^\infty \sum_{(\dv{n})=n} c(\dv{n}) \prod_{i=1}^M {G^{(n_i)}_{K+n_i}(w_i^2q_i)} \label{eqn:MoralezJimenezFormula}
\end{equation}
where $G^{(n)}_{k+n}(x)$ is the $n$th derivative of the CDF of a Gamma random variable, $G_{k+n}(x)$, $w_j$ are scale factors chosen so that \(\|\dmt{I}-\dmt{WRW}\|<1\), with \(\dmt{W}=\diag(w_1,\ldots,w_M)\), $\sum_{(\dv{n})}$ a sum over partitions of the integer
$n$ where $\dv{n} = (n_1, \ldots, n_M)$ and $(\dv{n}) = n$ indicates $\sum_jn_j = n$. The coefficients $c(\dv{n})$,  are found from the polynomial equality:
\[\begin{gathered}
     \sum_{(n)}c(\dv{n})\prod_{j=1}^M u_j^{n_j}
     =\sum_{(\dv{\ell})_f \leq n}\dfrac{\Gamma(K+\sum_{j}\ell_j)}{\Gamma(K)}\prod_{j=1}^M\dfrac{(-D_j)^{\ell_j}}{\ell_j!} \\ D_j =(-1)^j\sum_{|S|=j}|\dmt{A}_S|\prod_{m\in S}u_m \end{gathered}\]
where $\dv{\ell}=(\ell_1, \ldots, \ell_M)$, $(\dv{\ell})_f \leq n$ indicates the frequency representation of the partition i.e. $\ell_1 + 2\ell_2 + \ldots + M\ell_M \leq n$,  \(u_j\) are indeterminates,  \(S\) is a non-empty subset of $\{1,2,\ldots,M\}$, \(|S|\) is its cardinality, and $\dmt{A}_S$ is the principal submatrix of \(\dmt{A}=\dmt{I}-\dmt{WRW}\) with rows and columns from the set $S$.

The derivation of \Cref{eqn:MoralezJimenezFormula} is based on earlier work by Royen \cite{royenExpansionsMultivariateChisquare1991} and Krishnamoorthy and Parasarathy \cite{krishnamoorthyMultivariateGammaTypeDistribution1951}. It clearly demonstrates the inversion approach we mentioned above. The process begins by simplifying the MGF \Cref{eq:Royen-Complex-MGF} with $\dmt{\Delta} = 0$ as $
\det{\dmt{I}_M - \dmt{R}\dmt{S}}^{-K} \label{eqn:mgfCentralComplexMChi2}$. The main trick is then rewriting the MGF as (algebraic manipulations): \begin{equation}
    \det{\dmt{I}_M - \dmt{R}\dmt{S}}^{-K} = \det{\dmt{I}_M - (\dmt{I}_M - \dmt{WRW})}^{-K}\det{\dmt{I} - \dmt{U}}^{K}
\end{equation} where $\dmt{U} = \diag{(u_1, \ldots, u_M)}$ and $u_j := 1 - \left(1 - i{s_j}/{w_j^2}\right)^{-1}$. Clearly, since $\dmt{I} - \dmt{U}$ is diagonal, the second determinant $\det{\dmt{I} - \dmt{U}}^K = \prod(1 - u_j)$. We now expand the first determinant in a Taylor expansion. Hence, the overall MGF is now: \begin{equation}
\left(\sum_{n=0}^\infty \sum_{(\dv{n})} c(\dv{n})\prod_{j=1}^Mu_j^{n_j}\right)\prod_{k=1}^M(1 - u_j)^K.\label{eqn:moralesLastShapeBeforeInversion}\end{equation}
Each term in this expression will be a monomial that is the product of terms of the form $u_j^{n_j}(1-u_j)^K$. This monomial term is invertible seperately in each $u_j$ variable as: $$\mathcal{L}^{-1}\{u_j^{n_j}(1-u_j)^K\} = wg_{K+n}^{(n)}(wq_j)$$ When \Cref{eqn:moralesLastShapeBeforeInversion} is inverted term by term we obtain \Cref{eqn:MoralezJimenezFormula}.

The main computational difficulty is the coefficient calculation. The coefficients \(c(\dv{n})\) are symbolic functions of the covariance structure, and their number grows combinatorially with both the truncation order and the dimension \(M\). Morales-Jimenez et al. provide a symbolic implementation, but a broadly efficient numerical coefficient-generation method is still not standard. Thus, while \eqref{eqn:MoralezJimenezFormula} is a general analytical CDF representation for central complex multi-chi-squares, its practical use is governed by truncation and coefficient-computation complexity.

There are many special cases of central complex multi-chi-square distributions in the literature; representative parameter regimes are summarized in \Cref{tab:MultiQuadraticFormsParameterTable}. We mention two examples because they illustrate two different analytical routes.

\paragraph{One-factorial covariance and deconditioning}

Beaulieu et al. \cite{beaulieuNovelSimpleRepresentations2011} consider correlated complex channel gains of the form
\[
    \rs{G}_k
    =
    \sigma_k\sqrt{1-\lambda_k^2}\,(\rs{X}_k+i\rs{Y}_k)
    +
    \lambda_k(\rs{X}_0+i\rs{Y}_0),
    \; k=1,\dots,M,
\]
where the real Gaussian variables are independent standard normals. The quantities of interest are the received powers
\[
    \rs{Q}_k=|\rs{G}_k|^2 .
\]
This gives a central complex multi-chi-square vector $\rv{Q}\sim \mathcal{C}\chi_1^2(M,\dmt{R},\dmt{0})$ ,
with the covariance matrix
\[
    R_{ij}
    =
    \sigma_i\sigma_j
    \left[
    \lambda_i\lambda_j
    +
    (1-\lambda_i\lambda_j)\delta_{ij}
    \right].
\]
Equivalently, $
    \dmt{R}=\dmt{D}+\dv{a}\dv{a}^T,
    \qquad
    D_i=\sigma_i^2(1-\lambda_i^2),
    \qquad
    a_i=\sigma_i\lambda_i$ .
In \cite[Eq. 15]{beaulieuNovelSimpleRepresentations2011}, the joint CDF is given as: \begin{equation}F_{\rv{Q}}(\dv{q}) = \int_{0}^\infty e^{-t}\prod_{k = 1}^M\Big[1 - \mathcal{Q}_1\Big(\frac{\sqrt{2t} \lambda_k }{\sqrt{1 - \lambda_k^2}}, \frac{q_k\sigma_k\sqrt{2} }{ \sqrt{1 - \lambda_k^2}}\Big) \Big]dt \label{Eqn:Beauliu2011_RayleighFormula}\end{equation}

Thus, this is a one-factor covariance model. Conditioning on the common Gaussian variables \(\rs{X}_0,\rs{Y}_0\) makes the components independent, and each conditional \(\rs{Q}_k\) becomes noncentral chi-square. Deconditioning then gives a one-dimensional integral representation of the joint CDF whose integrand is a product of Marcum-\(Q\) terms. This example shows that special covariance structure can reduce an \(M\)-dimensional joint distribution problem to a single integral.

\paragraph{Trivariate phase marginalization}

Hagedorn \cite{hagedornTrivariateChisquaredDistribution2006} studies the trivariate case
\[
    \rv{W}_i=(\rs{X}_i,\rs{Y}_i,\rs{Z}_i)^T
    \sim \mathcal{CN}_3(\dv{0},\dmt{R}),
    \qquad i=1,\ldots,K,
\]
with independent vectors \(\rv{W}_i\). The variables of interest are
\[
    \rs{Q}_1=\sum_{i=1}^K|\rs{X}_i|^2,
    \qquad
    \rs{Q}_2=\sum_{i=1}^K|\rs{Y}_i|^2,
    \qquad
    \rs{Q}_3=\sum_{i=1}^K|\rs{Z}_i|^2 .
\]
Instead of starting from the MGF, the derivation starts from the joint complex Gaussian density and integrates out the phase variables over hyperspheres corresponding to fixed magnitudes \(q_1,q_2,q_3\). Following the marginalization technique of Miller \cite{millerGeneralizedRayleighProcesses1958}, this produces a trivariate PDF expressed as a Bessel-function series with ultraspherical-polynomial coefficients:
\begin{equation}
    f_Q(q) = \alpha e^{-\sum_{i} a_iq_i} \sum_{k=K-1}^\infty \beta_k \prod_{\substack{i,j \in \\\{1,2,3\}}} I_k(d_{ij} \sqrt{q_i q_j})
\end{equation}
where $\alpha, a_i, \beta_k, d_{ij}$ are constants depeneding $\dmt{R}$ and their indices. Note that $\beta_k$ contains a Gegenbauer function.

Peppas and Sagias \cite{peppasTrivariateNakagamimDistribution2009} specialize this trivariate setting to a real covariance structure. Their PDF follows from Hagedorn's expression, and their CDF is obtained by expanding the Bessel functions into power series and integrating term by term. Although the resulting CDF is still an infinite series, its coefficients are more explicit than the general determinant-expansion coefficients in \Cref{eqn:MoralezJimenezFormula}. This allowed the authors to derive truncation-error bounds, although the bounds themselves are also expressed through infinite series.

These examples complement the Morales-Jimenez formula. The Morales-Jimenez representation is general for central complex multi-chi-squares but requires combinatorially growing symbolic coefficients. By contrast, special structures such as one-factor covariance or trivariate phase marginalization can lead to more explicit integral or series formulas. However, these simplifications are tied to the specific covariance structure or dimensionality and do not provide a general analytical solution for arbitrary complex multi-chi-square vectors.

\subsubsection{Central Real Multi-Chi-Squares}
The main contributions for formulae for Central Real Multi-chi-squares are due to Royen \cite{royenMultivariateGammaDistributions1991,royenExpansionsMultivariateChisquare1991,royenMultivariateGammadistributionsConnected1994}. The CDF is very similar to that in \Cref{eqn:MoralezJimenezFormula} since Moralez-Jimenez's work was based on \cite{royenMultivariateGammaDistributions1991}. The CDF is given by \cite[Eq. 2.1.13]{royenExpansionsMultivariateChisquare1991}, with $p = K/2$:
\begin{equation}
    F_{\rv{Q}}(\dv{q}) = \sum_{n=0}^\infty \sum_{(\dv{n})=n} c(\dv{n}) \prod_{i=1}^M {G^{(n_i)}_{p+n_i}(w_i^2q_i)}.\label{eqn:Royens1991Formula}
\end{equation}

The first difference in \Cref{eqn:Royens1991Formula} compared to \Cref{eqn:MoralezJimenezFormula} is the order of the Gamma function of $p + n_i = K/2 + n_i$ vs. $K + n_i$. Thus, we are always computing integer gamma functions in the complex case as compared to gamma functions with half-integer indices.  The second difference is the computation of the coefficients $c(\dv{n})$. In Royen's case, these result from the expansion of $\det{\dmt{I}_M - \dmt{RS}}^{-K/2}$ with \emph{real} matrix $\dmt{R}$ rather than $\det{\dmt{I}_M - \dmt{RS}}^{-K}$ with \emph{complex} $\dmt{R}$ which causes a few minor issues. The formula has similar computational issues as those in the complex case. The convergence condition is also $\|\dmt{I}_M - \dmt{WRW}\| < 1$ as in the complex case.

In addition to \Cref{eqn:Royens1991Formula} Royen provides two other expansions in \cite{royenExpansionsMultivariateChisquare1991}. The second uses just the gamma functions $G_{p +n_i}$ without the differentiation $(n_i)$ times. The third uses linear combinations of the gamma functions with combinatorial coefficients. Each of these two other expansions has different convergence conditions.

Royen in \cite[Thm 3.1]{royenMultivariateGammaDistributions1991} further provides special case CDF formulae when the correlation matrix has a 1-Factorial structure. It can be shown that the CDF \cite[Eq. 3.12]{royenMultivariateGammaDistributions1991} can be rewritten as:
 \begin{equation}
\int_0^{\infty} \frac{e^{-t} t^{p-1}}{\Gamma(p)}  \prod_{j=1}^M H_{p}\left(\frac{q_j / 2}{1-a_j^2} , \frac{a_j^2 t}{1-a_j^2}\right) d t,
 \label{onefactorialold}\end{equation}
where $H_{k}(x, y) = e^{-y}\sum_{n = 0}^\infty G_{k + n}(x) y^n/n!$. From our earlier discussion about \emph{deconditioning} to derive CDFs in $m$-factorial structures, we expect $M$-independent marginals (which should be non-central ``gamma'' variates represented by $H_p(.,.)$) weighted by the density of the shared variable $g_{p}(t) = e^{-t}t^{p-1}/\Gamma(p)$ in \Cref{onefactorialold} with one integral only.

The CDF of a central real-multi-chi-squares with covariance matrices that have a tree-type takes the form: \cite[Eq. 3.8]{royenMultivariateGammadistributionsConnected1994}:

\begin{align}
F_{\rv{Q}}&(\dv{q}) =\sum_{n=0}^\infty \sum_{(\dv{n})} c(\dv{n}) \prod_{i\in A}G_{p+n_i}^{(n_i)}(q_i) \prod_{i\in B}\int_0^\infty g_{p+n_i}(t_i)\nonumber\\
& \prod_{k\in L_i}H_{p}(q_k,-r_{ki}^2t_i)
(\sqrt{q_i/y_i})^{p} I_{p}(2\sqrt{q_it_i}) dt_i \label{eqn:RoyenTreeEquation}
\end{align}
The $M$ variables $\dv{q}$ are split into three disjoint sets: $A, B, L$. The variables in $L$ are nodes in the graph connected to only one other node. Set $A$ are nodes not connected to any in nodes in $L$. Set $B$ are nodes connected to a node in $L$. Taking the $i^{th}$ node in $B$, $L_i$ are the nodes in $L$ connected to $i$. Hence, $L = \bigcup_{i\in B} L_i$. Let the indices $(i,j)$ of the non-zero elements in $\dmt{R}$ be $\mathcal{R}$. Then the partition $(\dv{n})$ is $\sum_{(i,j)\in\mathcal{R}} n_{ij} = n$ is over the non-zero elements of the correlation matrix. The constant $c(\dv{n})$ depends only on $n_{ij}$ and $\dmt{R}$. Finally, $n_i = \sum_{j} n_{ij}$

The second line in \Cref{eqn:RoyenTreeEquation}, represents the conditional distribution of $L_i$ variables conditioned on the $i \in B$ variable. The integral in the first line ``deconditions'' this distribution, and finally the product over $A$ accounts for the ``unconnected'' variables. Utilizing the tree correlation structure of the covariance matrix represents another variant of the deconditioning approach. Note that \Cref{eqn:RoyenTreeEquation} has simpler equivalents \cite[Eq. 3.7, 3.9]{royenMultivariateGammadistributionsConnected1994}, but these hide the conditioning/deconditioning action.

\subsubsection{Non-central Real Multi-Chi-Squares}
The non-central cases have received less attention than the central cases. In wireless communications, for example, strong non-centrality indicates strong line-of-sight components (Rician fading). Of course, the presence of the non-central component $\dmt{\Delta}$ complicates the MGF as seen from \cref{eq:Royen-MGF,eq:Royen-Complex-MGF}.

The most general formulae for this case are given by \cite[Eq. 4.10]{royenNonCentralMultivariateChiSquare2016} which provides the CDF:
\begin{align}
    &F_{\rv{Q}}(\dv{q})=|\dmt{W R W}|^{-K/2}\etr(-\dmt{\Delta}\dmt{R}^{-1})(2\pi)^{-M}\times\nonumber\\
    &\int_{\mathcal{C}_M}\dfrac{\etr(\dmt{Z}^{-1}(\dmt{I}_M+\dmt{B}\dmt{Z}^{-1})^{-1}\dmt{D})}{|\dmt{I}_M+\dmt{B}\dmt{Z}^{-1}|^{K/2}}\prod_{j=1}^{M}\mathcal{G}_{2K}(w_j^2q_j/2,z_j)d\varphi_j  \label{Eqn:RoyenNon-CentralChi-Square}
\end{align}
where $\mathcal{G}_p(x, y) = \sum_{n = 0}^\infty G_{k + n}(x) y^n$, $\dmt{B} = \dmt{(W R W)}^{-1} - \dmt{I}_M$, $\dmt{W} = \text{diag}(w_1, \ldots, w_M)$, $\dmt{D} = (\dmt{WR\Delta R W})^{-1}$ , $w_j$ are arbitrary scale factor satisfying \(\|\dmt{B}\|\leq 1\), \(\dmt{Z}=\diag(z_1,\ldots,z_M)\), \(z_j=re^{i\varphi_j},r>\|\dmt{B}\|\), and \(\mathcal{C}_M=(-\pi,\pi]^M\)

The derivation of \Cref{Eqn:RoyenNon-CentralChi-Square} consists of differentiating \Cref{Eqn:RoyenNon-CentralChi-Square} writing it as ($C$ collects all terms before integral, and $b(\dmt{Z}^{-1})$ is the integrand  without the product):
\[
\frac{\partial^M F_{\rv{Q}}(\dv{q})}{\partial \dv{q}} = C\int_{\mathcal{C}_M} b(\dmt{Z}^{-1})\prod_{j=1}^M\frac{\partial }{\partial q_j} \mathcal{G}_{2K}(w_j^2q_j,z_j)d\varphi_j
\]
Recognizing that $b(\dmt{Z}^{-1})$ is analytic in $\dmt{Z}^{-1}$ we expand it in a taylor series. Carrying out the integrations algebraic manipulations show that we can rewrite it as:
\begin{equation}
\frac{\partial^M F_{\rv{Q}}(\dv{q})}{\partial \dv{q}} = C\sum_{n=0}^\infty\sum_{(\dv{n})=n}\beta(\dv{n})\prod_{j=1}^M w_j g_{\alpha+n_j}(w_jq_j)\label{Eqn:RoyenNC_Step2}
\end{equation}
where $\beta(\dv{n})$ are the coefficients of the Taylor expansion of $b(.)$. Similarly, starting from the MGF \Cref{eq:Royen-MGF} after (heavy) algebraic manipulations, we can write it as:
\begin{equation}
\hat{f}_{\rv{Q}}(\dv{s}) = C\sum_{n=0}\sum_{(\dv{n})=n}\beta(\dv{n})\prod_{j=1}^M u_j^{\alpha + n_j}\label{Eqn:RoyenNC_Step3}
\end{equation}
where $u_j = u_j(s_j) = (1 + w_js_j)^{-1}$. It can be shown that: $\mathcal{L}\left\{w_jg_{p}(w_jq_j)\right\} = u_j^p$. Thus inverting term-by-term \Cref{Eqn:RoyenNC_Step3} gives \Cref{Eqn:RoyenNC_Step2}. Since the MGF (defined in a neighborhood of zero) uniquely identifies a random variable and  its inverse is the PDF, then \Cref{Eqn:RoyenNC_Step2} must be the PDF of $\rv{Q}$. This implies that \Cref{Eqn:RoyenNon-CentralChi-Square} is the CDF.

The main computational challenge in evaluating \Cref{Eqn:RoyenNon-CentralChi-Square} arises from the two-argument gamma function  $\mathcal{G_\alpha(.\,,.)}$ with the second argument being complex, for which efficient numerical implementation is unavailable (see Open Problem 4).

\subsubsection{Non-central Complex Multi-chi-Squares}
For the non-central complex multi-chi-squares,  \cite[Sec. 6]{royenNonCentralMultivariateChiSquare2016} suggests that the approach taken to derive \Cref{Eqn:RoyenNon-CentralChi-Square} for the Non-central real is easily extended to the complex case. In fact, retracing the derivation produces a formula similar to \Cref{Eqn:RoyenNon-CentralChi-Square} with obvious minor changes (e.g. from $K/2$ to $K$, ... etc). Similar computational issues persist.

It could be argued that the non-central complex multi-chi-squares do not offer much simplification compared to the real case, since the exponential factor in the MGF would involve an infinite number of ``factors'' anyway even if the determinant square-root is not present. Special cases in this category include the works of \cite{bithasNovelResultsMultivariate2019,beaulieuNovelSimpleRepresentations2011}. In particular, restricting to Real 1-Factorial covariance matrices and ``1-Factorial'' non-centrality matrices offers more simplification. In \cite{bithasNovelResultsMultivariate2019}, although the mean seems to be restricted to take a certain structure related to the variance and factors of the covariance matrix $\dmt{R}$, it can be shown that the condition is superfluous.

\subsection{Missing Connections}
\label{subsec:missingConnections}
A few connecting comments are in order: although the four categories above seem to be ``mutually'' exclusive and results from one category should not apply to the others, this is in fact not the case. For example, the results of \cite{beaulieuNovelSimpleRepresentations2011} from 2011 quoted in \Cref{Eqn:Beauliu2011_RayleighFormula} can be easily obtained from that quoted in \Cref{onefactorialold} derived 20 years earlier in \cite{royenMultivariateGammaDistributions1991}. The main link is that the Marcum-Q function $\mathcal{Q(.\, , .)}$ and the two argument real gamma function $H_p(.\, ,.)$ are related via: $1 - \mathcal{Q}_{k/2}(\sqrt{a} ,\sqrt{b}) = H_k(a/2, b/2)$. The definition of $H_k$ and minor algebraic manipulations provide the rest.

Note that applying the real multi-chi-square formula of \cite{royenMultivariateGammaDistributions1991} to the complex multi-chi-square of \cite{beaulieuNovelSimpleRepresentations2011} is possible because \cite{beaulieuNovelSimpleRepresentations2011} requires a real covariance matrix. The relation between real and complex multi-chi-squares is explored next.
A complex multi-chi-square with a real covariance matrix offers considerable computational complexity reduction. For example, contrast formulae \cite[Eq. 19]{hagedornTrivariateChisquaredDistribution2006}, \cite[Eq 2, Eq 5]{chenInfiniteSeriesRepresentations2005} and \cite[Eq. 11]{peppasTrivariateNakagamimDistribution2009} which involve infinite series of Bessel functions with \cite[Eq 8]{beaulieuNewSimplestExact2017} which involves a single integral with exponentials.

\paragraph{Relation Between real and complex Multi-chi squares}
    \label{parag:RelationBetweenRealandComplexMulti-chisquares }
    The definition of the complex multi-chi-square distribution is quite straightforward. However, the relation with its real counterpart isn't. Neither every complex chi-square can be represented as a real chi-square, nor the converse holds true. %
    One could immediately verify that a complex chi-square with a real covariance matrix $\dmt{R}$ can be written as a (real) multi-chi-square. Starting with the definition as in Equation \eqref{eq:ComplexMVChi2}, let $\rv{\tilde{x}}\sim\mathcal{N}([\Re(\dv{\mu})^T,\Im(\dv{\mu})^T]^T,\dmt{I}_{2K}\otimes(\dmt{R}/2))$. Hence, we can rewrite the complex chi-square of \Cref{eq:ComplexMVChi2} can be rewritten as: $$\rv{Q}_m=\rv{\tilde{x}}^T(\dmt{I}_{2K}\otimes\dmt{E}_{mm})\rv{\tilde{x}}$$ The case of a non-real covariance is not as easy. Firstly, we will shift our focus to the central case, studying the MGFs of the real and complex distributions. Recall that the MGFs of the real and complex case are given by: \[
\begin{aligned}
 M_{\rs{Q}_R}(\dv{s})&=|\dmt{I}_M-2\dmt{S}\dmt{R}_R|^{-K_R/2},\\
 M_{\rs{Q}_C}(\dv{s})&=|\dmt{I}_M-\dmt{S}\dmt{R}_C|^{-K_C}.
\end{aligned}
\] The questions boil down to the search for $K_R$ and $\dmt{R}_R$ so that \begin{equation}M_{\rs{Q}_R}(\dv{s})=M_{\rs{Q}_C}(\dv{s})\label{Eqn:ConditionRealvsComplexMX2}\end{equation} for all $\dv{s}$ in a neighborhood of zero. Since the inverses of the left- and right-hand sides are polynomials, the equality holds for all $\dv{s}\in\mathbb{R}^M$ \cite{rongMultivariatePolynomials}, and it's attained if, and only if, the polynomials are identical: $$|\dmt{I}_M-2\dmt{S}\dmt{R}_R|^{K_R/2}=|\dmt{I}_M-\dmt{S}\dmt{R}_C|^{K_C}$$ Since the degrees of the left- and right-hand sides are $\dfrac{MK_R}{2}$ and $MK_C$ respectively, we deduce that $K_R=2K_C$. There remains to search for the covariance matrix $\dmt{R}_R$. One can find conditions that for small dimensions ($M=2,3,4$) on the elements of $\dmt{R}_R, \dmt{R}_C$ but the conditions grow with complexity as dimensions increase.

\begin{table*}[t]
    \centering
    \caption{A Summary of some quadratic multi-forms in the literature}
    \label{tab:MultiQuadraticFormsParameterTable}
    \let\oldcite\cite
    \newcounter{efno}
    \setcounter{efno}{1}
    \renewcommand{\cite}[1]{\theefno \refstepcounter{efno}& \Citeauthor*{#1} \oldcite{#1}}
    \begin{tabular}{cl|c|c|c|c}
     No. & Ref. & M & K & $\Sigma$ & Comment \\ \toprule
     \multicolumn{6}{c}{MV-$\chi^2$: Central Complex (Multivariate Rayleigh or Nakagami-m)} \\ \midrule
     \cite{morales-jimenezDiagonalDistributionComplex2011} & Any & Any & Any \\
     \cite{beaulieuNovelSimpleRepresentations2011} (Eq. 20) & Any & Any & $\reals{}$ 1-F \\
     \cite{beaulieuNovelSimpleRepresentations2011} (Eq. 14) & Any & 1 & $\reals{}$ 1-F\\
     \cite{khammassiNewAnalyticalApproximation2022} & Any & 1 & $\reals{}$ * \\
     \cite{wiegandSeriesApproximationsRayleigh2019} & Any & 1 & $\reals{}$ *\\
     \cite{wiegandSeriesRepresentationMultidimensional2018} & Any & 1 & $\reals{}$ *\\
     \cite{hagedornTrivariateChisquaredDistribution2006} (Eq. 16) & 3 & $>$ 1 & Any \\
     \cite{hagedornTrivariateChisquaredDistribution2006} (Eq. 19) & 3 & 1 & Any \\
     \cite{hagedornTrivariateChisquaredDistribution2006} (Eq. 26) & 2 & Any & Any & \\
     \cite{chenInfiniteSeriesRepresentations2005} (Eq. 5,6) & 3 & 1 & Any &  \\
     \cite{chenInfiniteSeriesRepresentations2005} (Eq. 16, 19) & 4 & 1 & $\Sigma^{-1}_{14} = 0$\\
     \cite{beaulieuNewSimplestExact2017} (Eq. 8+7ab) & 3 & 1 & $\reals{}$ & \\
     \cite{beaulieuNewSimplestExact2017} (Eq. 13) & 4 & 1 & $\reals{}$ *  \\
     \cite{peppasTrivariateNakagamimDistribution2009} (Eq. 11)& 3 & Any & $\reals{}$ \\
     \cite{tekinayMomentsQuadrivariateRayleigh2020} (Eq. 4-6 ) & 4 & 1 & $\reals{}$ Toeplitz\\
     \toprule
     \multicolumn{6}{c}{MV-$\chi^2$: Central Real} \\ \midrule
     \cite{royenExpansionsMultivariateChisquare1991} (Eq. 2.1.13) & Any & Any & Any \\
     \cite{royenCENTRALNONCENTRALMULTIVARIATE1995} (Eq. 3.6) & Any & Any & 2-F \\
     \cite{royenMultivariateGammadistributionsConnected1994} (Eq. 3.4) & Any & Any & Tree\footnotemark{}  \\
     \cite{royenMultivariateGammaDistributions1991} (Eq. 3.12) & Any & Any & 1-F  \\
     \toprule
     \multicolumn{6}{c}{MV-$\chi^2$: Non-Central Complex} \\ \midrule
     \cite{royenNonCentralMultivariateChiSquare2016} (\S 6) & Any & Any & Any \\
     \cite{beaulieuNovelSimpleRepresentations2011} (Eq. 18) & Any & 1 & $\reals{}$ 1-F & $\Delta = \alpha \dv{a}\dv{a}^T$\\
     \cite{beaulieuNovelSimpleRepresentations2011} (Eq. 22) & Any & Any & $\reals{}$ 1-F & $\Delta = \alpha \dv{a}\dv{a}^T$ \\
     \cite{dharmawansaDiagonalDistributionComplex2009} & 3 & Any & $\Sigma^{-1}_{13} = 0$\\
     \cite{bithasNovelResultsMultivariate2019} (Eq. 5,6,7) & Any & 1 & 1-F & (\footnote{Condition on mean is superfluous})\\
     \toprule
     \multicolumn{6}{c}{MV-$\chi^2$: Non-Central Real} \\
     \midrule
     \cite{royenNonCentralMultivariateChiSquare2016} (Eq. 4.10) & Any & Any & Any \\
     \cite{royenCENTRALNONCENTRALMULTIVARIATE1995} (Eq. 3.9) & Any & Any & 1-F \\
     \cite{royenCENTRALNONCENTRALMULTIVARIATE1995} (Eq. 3.13) & Any & Any & 1-F & $\rank{\Delta} = 1$\\
     \cite{dharmawansaNewSeriesRepresentation2009} (Eq. 12,17) & 3 & Any & $\Sigma_{13} = 0$\\
\cite{hemachandraNovelRepresentationsEquicorrelated2011} (Eq. 17,18) & Any & Any & 1-F \\
     \cite{beaulieuNovelRepresentationsBivariate2011} (Eq. 11) & 2 & 1 & 1-F & Any $\Sigma$ is 1-F for  M = 2 \\
     \toprule
     \multicolumn{6}{c}{Generic Multi-QFs (not MV-$\chi^2$)} \\ \midrule
     \cite{lasserreComputingGaussianExponential2017} (\S 2) & Any\textsuperscript{*} & \multicolumn{3}{l}{Semi-algebraic sets} \\
     \cite{shephardCharacteristicFunctionDistribution1991} (Eq. 10) & Any\textsuperscript{*} & \multicolumn{3}{l}{Inversion of CF} \\
     \cite{royenIntegralRepresentationsConvolutions2007} (Theorem 3) & Any & \multicolumn{3}{l}{Linear combinations of Multivariate Chi-squares analogue to SQF}\\
     \cite{lavernyEstimationMultivariateGeneralized2021} (Eq. 3) & Any* & \multicolumn{3}{l}{Central and Simultaneously diagonlizable QFs}\\
     \cite{tavaresStatisticsSumSquared2007} (Eq. 11) & 2 & \multicolumn{3}{l}{Joint Dist. of Real \& Imaginary Parts Sums of squares of complex gaussians} \\
     \cite{schoneJointDistributionQuadratic2000} (Theorem 2.1) & 2 & \multicolumn{3}{l}{Joint distribution of mean and variance}\\ \bottomrule
    \end{tabular}
    \let\cite\oldcite
    \footnotetext{Covariance matrix has tree like zero structure}
\end{table*}

\subsection{General Quadratic Multiforms}
\label{ssec:GeneralQuadraticForms}

In the Single Quadratic Forms section we presented three methods that where the most effective: (1) numerical inversion (Davies's method) (2) moment matching methods and (3) Saddlepoint approximation methods. Unlike in the SQF case, the counterparts of these methods in the multivariate case are either inefficient or not fully developed. We will present in this section a counterpart to each method to help the reader appreciate what is needed for each approach.

The methods we will present were not designed specifically to find the distributions of \Cref{eq:QMFGRV,eq:QMFCGRV}, but rather as more general methods. However, they present clear extensions of the ideas seen in the univariate case.

\paragraph{Shephard's Method} When a quadratic multiform \Cref{eq:QMFGRV} satisfies the conditions of Shephard's theorem \cite[Theorem 5]{shephardCharacteristicFunctionDistribution1991} we can apply Shephard's method. %

It can be shown that the $M$-variable CDF can be expressed as a combination of lower CDFs as follows:
\begin{equation}
    F_{\rv{Q}}(\dv{q}) = \frac{u^{\dagger}_{\rv{Q}}(\dv{q})}{2^M} + \sum_{\dv{b} \in B} \frac{(-1)^{M-|\dv{b}| + 1}}{2^{M - |\dv{b}|}} F_{\rv{Q}^{\dv{b}}}(\dv{q}^{\dv{b}})
    \label{eqn:ShephardMain}
\end{equation}
where $B=(b_1, b_2,\ldots,b_M) \in \{0,1\}^M \setminus \dv{1}_M$, are all binary combinations except the all ones, $|\dv{b}| = \sum_{i=1}^M b_i$ and $\rv{Q}^{\dv{b}} = (\rs{Q}_1^{b_1}, \rs{Q}_2^{b_2}, \ldots, \rs{Q}_M^{b_M})$, i.e. $\rv{Q}^{\dv{b}}$ is a random vector where elements corresponding to $b_i = 0$ are removed (ignored) and similar for $\dv{q}^{\dv{b}}$. Note the sum involves $M$ CDFs in $M-1$ variables, $M(M-1)/2$ CDFs in $M-2$ variables until we reach $M$ univariate CDFs. By convention, when $\dv{b} = \dv{0}$, $F_{\rv{Q}^{\dv{b}}}(\dv{q}^{\dv{b}}) = 1.$ The quantity $u^\dagger$ can be computed from the characteristic function as:
   \begin{equation}
        \begin{aligned}
       u_{\rv{Q}}^{\dagger}(\dv{q}) =&\frac{(-1)^M}{(\pi)^M} \lim _{n \rightarrow \infty} \int_0^n \cdots \int_0^n \prod_{j=1}^M\left[1-\frac{t_j}{n}\right] \\
       &\times \Delta_{t_1}\Delta_{t_2} \cdots \Delta_{t_M}\left[\frac{\phi(\dv{t}) e^{-\dv{q}^T \dv{t}}}{i t_1 i t_2 \cdots i t_M}\right] d \dv{t},
       \end{aligned}
       \label{eqn:ShephardUdagger}
    \end{equation}
        where $\phi(\dv{t})=\phi(t_1,\ldots,t_M)=M_{\rv{Q}}(i\dv{t})$ is the characteristic function, \(\Delta \eta_t(t)=\eta(t)+\eta(-t)\) for any function \(\eta\) of \(t\).
   When computing the lower ($<M$) CDFs i.e. $F_{\rv{Q}^{\dv{b}}}(\dv{q}^{\dv{b}})$, one needs the marginal characteristic function $\phi_{\rv{Q}^{\dv{b}}}$ when computing the quantity $u_{\rv{Q}^{\dv{b}}}(\dv{q}^\dv{b})$. It is easy to see that $\phi_{\rv{Q}^{\dv{b}}}$ can be obtained from the full characteristic function $\phi_{\rv{Q}}$ by substituting zero for the arguments of the marginalized variables. %

   One can verify that \Cref{eqn:ShephardMain,eqn:ShephardUdagger} together reduce to the numerical inversion formulae of Imhoff and Davies when $M = 1$. Obviously, as $M$ increases, the complexity expands combinatorially. In fact, one needs to compute $\mathcal{O}(2^M)$ separate numerical integrals. A smarter implementation can share the numerical quadrature points but that expands the space requirements. These factors make this method impractical beyond very small $M$ values. In contrast to FFT based schemes or even naive numerical integration, Shephard's method entails even more complexity. In fact typical inversion packages such as \href{https://cran.r-project.org/web/packages/fourierin/index.html}{fourierin} and many other similar packages in MATLAB and R stop at one or two variables.

\paragraph{Lassere's Method}\label{para:Lassere'sMethod}\cite{lasserreComputingGaussianExponential2017} Lassere's method is an attempt at moment matching-like method in the multivariate case. In the multivariate case, there are no convenient distributions to match moments to. Similar to \cite{lindsayMomentBasedApproximationsDistributions2000}, Lassere's method provides numerical scheme which matches the moments of to a truncated measure (not a probability measure) for a specific value of $\dv{q}$. The amount of moments to match is controlled by a parameter $d$, an input to the algorithm. As $d \to \infty$, more accurate values (in principle) are obtained.

The method sets up a semi-definite program (SDP) whos size is controlled by $d$. Let $\rs{Q}_m(\rv{x}), m=1\ldots M$ be the quadratic forms, with $\rv{x}\sim \mathcal{N}(\mu, \rmt{\Sigma})$. We standardize the gaussian to obtain $\rs{Q}_m(\rv{w})$ with $\rv{w}\sim \mathcal{N}(\dv{0}, \dmt{I}_N)$. Let $y_m(\rv{z}) =Q_m(\rv{z}) - q_m$. The desired probability is written as:
$F_{\rv{Q}}(\dv{q}) = \prob{\bigcap_{m=1}^M \{y_m(\rv{z}) \leq 0\}}$. A set that can be written as intersections and unions of polynomial inequalities is called semi-algebraic set. In our case, this set is: $B = \bigcap_{m=1}^M \{y_m(\rv{z}) \leq 0\}$.  Lasserre provides two pairs of sequences that sandwich and converge to the CDF. The first pair \(\underline{o}_d,\bar{o}_d\) which satisfies, \[\underline{o}_d\leq F_{\rv{Q}}(\dv{q}) \leq \bar{o}_d \text{ and } \lim_{d\to\infty}\underline{o}_d=\lim_{d\to\infty}\bar{o}_d=F_{\rv{Q}}(\dv{q})\]

Each of the quadratic polynomials $y_m(\rv{z})$ can be expressed as a sum of monomials: $g_m(\dv{z}) = \sum_{\gamma \in \mathbb{N}^N_2} y_{\gamma} \dv{z}^\gamma$. The set $\mathbb{N}_{d}^N =\{\dv{a} = (a_1,\ldots,a_N)\in\mathbb{N}^N:a_1+\ldots+a_N\leq d\}$. Note $\gamma \in \mathbb{N}^N_2$ since the highest terms in $y_m$ are of power 2. For a measure (not necessarily probability measure) the zeroth order moment is the total mass of the measure. Let $u_\gamma, v_\gamma: \gamma \in \mathbb{N}^N_{2d}$ be the moments up to order $2d$ of two measures $\mu, \nu$. Let $g$ be the standard gaussian measure with moments $g_\gamma$ Lasserre's method provides the program:
\begin{align}
    \text{P1: } \bar{o}_d = \sup_{ \dv{u},  \dv{v} } u_{\dv{0}} %
    \, \text{ s.t. } & u_\gamma + v_\gamma = g_\gamma\quad  \forall \gamma \in \mathbb{N}^N_{2d} \label{eqn:C1_addMoments}\tag{C1} \\
    & \dmt{M}_d(\dv{u}) \succcurlyeq 0, \dmt{M}_d(\dv{v}) \succcurlyeq 0 \label{eqn:C2_positiveMeasure} \tag{C2} \\
    &\dmt{L}_{d-d_m}(y_m,\dv{u}) \succcurlyeq 0 \label{eqn:C3_localizeSupport}\tag{C3}
\end{align}

The matrices $\dmt{M}_d(\dv{u})$ and $\dmt{L}_{d-d_m}(y_m, \dv{u})$ are called the \emph{moment} and \emph{localizing} matrices respectively.
The program above seeks to maximize the mass $u_\dv{0}$ of measure $\mu$, subject to three constraints: Condition \eqref{eqn:C3_localizeSupport} attempts to localize (restrict) the support of $\mu$ to the set $B$, Condition \eqref{eqn:C2_positiveMeasure} ensures that the first $2d$ moments respect the positivity of the measure and finally Condition \eqref{eqn:C1_addMoments} tries to make $\mu + \nu = g$ using only the first $2d$ moments. As $d$ becomes larger we match more moments $u_\gamma + v_\gamma$ to the standard Gaussian moments $g_\gamma$. Formally, the matrix $\dmt{M}_d(\dv{z})=(z_{\dv{\alpha}+\dv{\beta}})_{\dv{\alpha},\dv{\beta}\in\mathbb{N}_{d}^N}$ hence its size is $\binom{N+d}{d} \times \binom{N+d}{d}$. Further $d_m = \lceil \text{deg}[y_m]/2\rceil$ is ceiling of half the degree of $y_m$. Thus in our case (quadratic polynomials) $d_m = 1$. Finally, $\dmt{L}_{d-d_m}(y_m, \dv{u}) = \sum_{\gamma} y_\gamma u_{\dv{\alpha}+\dv{\beta}+\dv{\gamma}}$. The size of $\dmt{L}_{d-d_m}$ is of course $\binom{N+d-d_m}{d-d_m} \times \binom{N+d-d_m}{d-d_m}$.

The $\bar{o}_d$ program is always an overestimate of $F_{\rv{Q}}(\dv{q})$. The other program $\underline{o}_d$, starts by recognizing that overestimating the probability mass of the \emph{complement} set $B^C$ provides an \emph{underestimate} of the mass of set $B$. The complement of a semialgebraic set is also semialgebraic. Thus $\underline{o}_d$ is provided by P1 applied to $B^C$.

The obvious problem in P1 is that the size of the program (constraints) grows combinatorially as $d$ increases. A less obvious problem that appears under numerical testing is that the very quickly the matrices in the program become ill-conditioned and hence the numerical error swamps the desired result. Thus even for a single quadratic form ($M = 1$) with values of $d > 10$ the method is unusable! The author acknowledges some of these problems and suggests that they are due to use of monomials as ``basis'' and further suggests that a possible solution is to use the Hermite polyonmials as a basis. A final note is that author provides two other programs $\bar{\omega}_d, \underline{\omega}_d$ which ``converge'' faster. They also suffer similar issues.

\subsection{Multivariate Saddlepoint Approximation}
As an extension to the univariate saddlepoint approximation discussed previously, the multivariate saddlepoint approximation provides a powerful tool for approximating the joint PDF/CDF of random vectors. Consider a random vector $\rv{Q}$ of dimension $M$ has a joint density $f_{\rv{Q}}(\dv{q})$ and a multivariate CGF $K_{\rv{Q}}(\dv{s})$ with gradient $K_{\rv{Q}}^\prime(\dv{s})$ and Hessian $K_{\rv{Q}}^{\prime\prime}(\dv{s})$. The first-order saddlepoint approximation of the joint PDF is
\begin{equation}
\label{eqn:JointPDF_saddle}
f_{\rv{Q}}(\dv{q}) \approx (2\pi)^{-M/2} \det{K_{\rv{Q}}^{\prime\prime}(\tilde{\dv{s}})}^{-\frac{1}{2}} \exp[{K_{\rv{Q}}(\tilde{\dv{s}}) - \tilde{\dv{s}}^T\dv{q} ]},
\end{equation}
where $\tilde{\dv{s}}$ is the multivariate saddlepoint vector that satisfies $K_{\rv{Q}}^{\prime}(\tilde{\dv{s}}) = \dv{q}$. It can be verified from \eqref{eq:MGF-MultiQF} that the CGF ($K_{\rv{Q}}(\dv{s}) = \log M_{\rv{Q}}(\dv{s})$) is
\begin{equation*}
K_{\rv{Q}}(\dv{s}) = \left(-\log \det{ \dmt{Z}} -\dv{\mu}^T\dmt{\Sigma}^{-1}\dv{\mu}+ \dv{v}^T\dmt{Z}^{-1}\dmt{\Sigma}^{-1}\dv{v}\right)/2+s_c,
\end{equation*}
where $\dmt{Z}=\dmt{Z}(\dv{s}) \triangleq \dmt{I}_N - 2 \dmt{S}_A\dmt{\Sigma}$, and $\dv{v} = \dv{v}(\dv{s}) \triangleq  \dv{\mu}+\dmt{\Sigma}\dv{s}_b. $

Wang \cite{wangSaddlepointBivariate1990} derives the saddlepoint approximation for the joint CDF of the bivariate case ($M=2$). An implementation can be found in \cite[\S 5.2.2]{paolellaIntermediateProb2007}.
Kolassa \cite{kolassaMultivariateSaddlepointTailProbabilityApproximations2003, jixinLiKolassa2010MultivariateSaddlepoint} derives the tail distribution, $\mathbb{P}[\rs{Y}_i \ge q_i,i=1\ldots M]$ using the saddlepoint approximation for $M\geq2$. Practical implementation of these methods to quadratic forms with $M > 2$ are not available to the best of our knowledge.\footnote{We have tried to implemented the methods in \cite{jixinLiKolassa2010MultivariateSaddlepoint} however the in addition to a few typos the method is not very clear}

\endgroup

\section{Open Problems}
\label{sec:OpenProblems}
 \begin{openProblem} Let $\rv{Q}$ be multivariate quadratic form in $\rv{x} \sim \mathcal{N}(\mu, \Sigma)$, $x \in \reals{N}$ with $\rs{Q}_m = \rv{x}^T \dmt{A}_m \rv{x} + \dv{b}_m^T \rv{x} + c_m$. Define the set $\Omega = \cap_{m=1}^M \{Q_m(x) < q\}$. We seek the computational complexity of $\mathbb{P}{\Omega}$ in terms of the number of quadratic forms $M$ and the numbers of Gaussian variables $N$, for the general multivariate form and for some classes of quadratic forms: central forms, positive definite forms.

        \begin{remark}
        Even in the single case, the many complicated infinite series suggest that the problem is inherently complex. Which class of complexity does this problem fall into is the question we are asking. %
        \end{remark}

        \end{openProblem}

        \begin{openProblem} [Conditions for the equivalence between Real and complex Multi Chi-squares] Consider the real and complex multi-chi-square MGFs \Cref{eq:Royen-MGF} and \Cref{eq:Royen-Complex-MGF}. What conditions can be imposed on $R_R,K_r, R_C, K_C$ such that both forms are the same.
        \end{openProblem}
        \begin{remark}
            In the central case, the question is a linear algebraic question about when the polynomials from the determinants are equal $|I-2SR_R|^{K_R/2} = |I-SR_C|^{K_C}$. For the low dimensional cases $M = 2,3,4$ one can explicitly find the conditions as we mentioned in \Cref{subsec:missingConnections}. We seek ``simple'' expression(s) in the general case.
        \end{remark}

        \begin{openProblem} [Multivariate saddlepoint for Quadratic forms]
            \label{openProb:multivariateSaddlepoint}
            Let $\rv{Q} = \begin{bmatrix}\rs{Q}_1 & \rs{Q}_2 & \ldots \rs{Q}_M\end{bmatrix} $ be multivariate quadratic form in $\rv{x} \sim \mathcal{N}(\mu, \Sigma)$ with $\rs{Q}_m = \rv{x}^T \dmt{A}_m \rv{x} + \dv{b}_m^T \rv{x} + c_m$. Let $M_{\rv{Q}(\dv{s})}$ be the moment generating function (MGF) of $\rv{Q}$ and $K(s) = \log M_Q(s)$ the cumulant generating function (CGF). Let $s^*$ be a solution to $\nabla_sK_Q(s) = \dv{q} + \eta(s)$, where $\eta(\cdot)$ is some function to be defined by the solution. We seek functions: $F_{\text{spa}}(s^*, q), \bar F_{\text{spa}}(s^*, q)$,
            such that $F_Q(\dv{q})$ or $\bar F_Q(\dv{q})$ and $F_{\text{spa}}(s^*, \dv{q}), \bar F_{\text{spa}}(s^*, q)$ have the same tail decay rate in specified directions $\dv{u}$ with $\dv{q} = t \dv{u}$ as $t \to \infty$.
        \end{openProblem}

        \begin{remark}
            Note in \Cref{openProb:multivariateSaddlepoint} we avoided requiring an absolute error guarantee such as $|F_Q(q) - F_{\text{spa}}| \leq \epsilon$, since even in the univariate case the saddlepoint methods \emph{do not} satisfy such a requirement. In the literature as we have mentioned there are several attempts to produce multivariate saddlepoint methods. In particular, we refer the reader to \cite{2007-Butler-saddlepointAapproximationsWithApplicationst} for a textbook introduction to saddlepoint methods. We refer also to \cite{kolassaMultivariateSaddlepointTailProbabilityApproximations2003,jixinLiKolassa2010MultivariateSaddlepoint}, for derivations of multivariate saddlepoint methods. Finally a more detailed description of multivariate saddlepoint methods can be found \cite{kolassaSeriesapproximationmethodsinstatistics2006}
        \end{remark}
        \begin{remark}
            The saddlepoint PDF is available as a straightforward extension of the univariate case using the Hessian of the CGF: $$f_{Q}(q) \approx (2\pi)^{-M/2}\det{\nabla^2_sK(s^*)}^{-\frac{1}{2}}\exp{[K(s^*) - s^{*T}q]}$$
            However, integrating this approximate PDF does not well approximate the CDF.
        \end{remark}

        \begin{openProblem} \label{op:gamma-complex}
            Let $x \in \reals{}, y \in \complexs{}$ Consider the gamma function, $\mathcal{G}_\alpha(x,y) = \sum_{n=0}^\infty G_{\alpha + n}(x) y^n $ with $G_{a}(x) = \gamma(\alpha, x)/\Gamma(\alpha)$ being the normalized  lower incomplete gamma function. We seek an efficient evaluation method of $G_\alpha(\cdot, \cdot)$ when the second argument is not pure real.
        \end{openProblem}
        \begin{remark}
            This function, or closely related ones, appear in many of Thomas Royen's multivariate chi-squares papers. In \cite[Eq 2.14]{royenNonCentralMultivariateChiSquare2016} it is expressed as: $G_\alpha(x,y) = [G_\alpha(x) - y^{1-\alpha}e^{x(y-1)}G_\alpha(xy) ] / (1 - y)$. Thus, the problem reduces to evaluating the incomplete gamma function with complex argument. Unlike its real counterpart, to the best of our knowledge, there are no efficient widely known algorithms to evaluate it. For example MATLAB's implementation \href{https://www.mathworks.com/help/symbolic/sym.igamma.html}{igamma} is a symbolic. No software is listed in \cite[\href{https://dlmf.nist.gov/8.28}{DLMF (8.28)}]{NIST:DLMF}, for the complex argument incomplete gamma function. Efficient implementation of this function, would be a starting block for ``efficient'' methods for computing multivariate chi-squares.
        \end{remark}

        \begin{openProblem}[{Lasserre's method with Hermite polynomials}] Let $\gamma$ be the standard gaussian measure on $\reals{n}$. Let $\Omega \subset \reals{n}$ be a semi-algebraic set. Let $\mu, \nu$ be measures with $\mu$ restricted to $\Omega$. We seek to approximate the solution of the program: $\sup_{\mu,\nu} \mu(\Omega)\,\, \text{s.t.}\,\, \gamma = \mu + \nu$ by forming programs that moment match up to the $k^{th}$ order Hermite moments defined as: $h_{\alpha}(\mu) = \int_\Omega \text{He}(x) d\mu$, with $\alpha \in \mathbb{N}^{n}, \sum_i \alpha_i \leq k$.
        \end{openProblem}
        \begin{remark}
            In \cite{lasserreComputingGaussianExponential2017}, it is conjectured that using Hermite polynomials would have significantly better convergence and numerical properties compared to the standard monomial moments. This needs further study and validation. Note the univariate saddlepoint method in a sense accounts for the first Hermite moment and obtains extremely accurate results. To see this derivation of the saddlepoint approximation in terms of hermite polynomials see \cite{1954-Daniels-SaddlepointApproximationsInStatistics},\cite[Ch. 2]{2001-Kuonen-ComputerintensiveStatisticalMethodsSaddlepointApproximations}.
        \end{remark}

\printbibliography[heading=bibintoc]

\onecolumn
\appendix
\subsection{Equivalence of Alternative CDF Integral Representations}
\label{subsec:MahmoudsProof}
The uniqueness of the CDF guarantees that all paths to obtain it produce the same result. As such, the CDF obtained by integrating the density as in main-text Eq.~(12) and the one obtained by inverting the MGF as in main-text Eq.~(14) are the same. The following derivation shows how they coincide, and that the device used by Al-Naffouri et al.~\cite{al-naffouriDistributionIndefiniteQuadratic2016} connects them. For simplicity we will assume $Q$ has a density. Denote by $u(\cdot)$ the unit step function.
\begin{align}
    \nonumber
    F_Q(q) = \mathbb{P}[Q\le q] = \int_{-\infty}^{q} f_Q(x)\,dx
    &\overset{(a)}{=}
    \int_{-\infty}^{\infty} f_Q(x)\,u(q-x)\,dx \\\nonumber
    &\overset{(b)}{=}
    \int_{-\infty}^{\infty} f_Q(x) \left[ \frac{1}{2\pi\mathrm{i}}
    \int_{\sigma-\mathrm{i}\infty}^{\sigma+\mathrm{i}\infty}
    \frac{e^{z(q-x)}}{z}\,dz \right] dx \\\nonumber
    &\overset{(c)}{=}
    \frac{1}{2\pi\mathrm{i}} \int_{\sigma-\mathrm{i}\infty}^{\sigma+\mathrm{i}\infty} \frac{e^{zq}}{z} \left[ \int_{-\infty}^{\infty} f_Q(x)e^{-zx}\,dx   \right]dz \\\nonumber
    &\overset{(d)}{=}
    \frac{1}{2\pi\mathrm{i}}
    \int_{\sigma-\mathrm{i}\infty}^{\sigma+\mathrm{i}\infty}
    \frac{e^{zq}M_Q(-z)}{z}\,dz \\
    &\overset{(e)}{=}
    -\frac{1}{2\pi\mathrm{i}}
    \int_{-\sigma-\mathrm{i}\infty}^{-\sigma+\mathrm{i}\infty} \frac{M_Q(t)e^{-tq}}{t}\,dt
    \label{eq:cdf_second_route}
\end{align}

In (a) we replace the upper integration limit by the unit step (indicator function). In (b) we replace the unit step by its Bromwich integral representation:\begin{equation}
u(y)
=
\frac{1}{2\pi\mathrm{i}}
\int_{\sigma-\mathrm{i}\infty}^{\sigma+\mathrm{i}\infty}
\frac{e^{zy}}{z}\,dz,
\qquad
\sigma>0.
\label{eq:unit_step_inverse}
\end{equation}
Step (c) interchanges the order of integration, which requires the conditions of Fubini's theorem; we assume they hold. In (d) we recognize the inner integral as an expectation, which is the MGF by definition:
\begin{equation}
\int_{-\infty}^{\infty}
f_Q(x)e^{-zx}\,dx
=
\mathbb{E}[e^{-zQ}]
=
M_Q(-z).
\end{equation}
Finally, in (e) we substitute $t=-z$ ($dz=-dt$, $1/z=-1/t$) and account for the reversal of the contour orientation, which produces the leading minus sign. Hence \eqref{eq:cdf_second_route} is the CDF inversion integral of Formula~\ref{fml:mgf}, taken along a vertical line $\operatorname{Re}t=-\sigma<0$; any admissible line to the left of the origin gives the same value.

\subsection{Converting between Mathai's and Al-Naffouri's Coefficients for Central Forms with Even Degrees of Freedom}
\label{subsec:MathaiNaffouriCoeffs}
Central quadratic forms with even degrees of freedom have closed-form PDF and CDF formulae with finite sums. In \cite{mathaiQuadraticFormsRandom1992} and \cite{al-naffouriDistributionIndefiniteQuadratic2016} these CDF formulae are derived by very different methods, and the resulting partial-fraction coefficients differ. In this section we show that either set of coefficients can be obtained from the other by simple calculations. The conversion costs $O(N)$ operations in either direction ($N$ is the number of Gaussian variables).

Both expansions are written in the variable $z=-s$, i.e.\ for $R(z):=M_{\rs{Q}}(-z)=\prod_{\ell}(1+\lambda_\ell z)^{-m_\ell}$, since $F_{\rs{Q}}(q)=\frac{1}{2\pi\mathrm{i}}\int_{\sigma-\mathrm{i}\infty}^{\sigma+\mathrm{i}\infty}e^{zq}R(z)z^{-1}\,dz$, $\sigma>0$, by step (d) of \Cref{subsec:MahmoudsProof}. From Al-Naffouri et al.\ \cite[Eqs.~24, 25]{al-naffouriDistributionIndefiniteQuadratic2016} (their $z=j\omega+\beta$), we write:

\begin{equation}
    \frac{R(z)}{z}
    =
    \frac{1}{
        z\displaystyle\prod_{\ell=1}^{L}
        (1+\lambda_\ell z)^{m_\ell}
    }
    =
    \frac{1}{z}
    +
    \sum_{\ell=1}^{L}
    \sum_{k=1}^{m_\ell}
    \frac{\alpha_{\ell k}}
    {(1+\lambda_\ell z)^k}\label{eq:naffouri_pfd}
\end{equation}
We now recall Mathai's formula \cite[Eq.~4.3a.2]{mathaiQuadraticFormsRandom1992} for the complex central case (with slightly adapted notation). We divide by $z$ so that inversion yields the CDF.
\begin{align*}
    \frac{R(z)}{z}
    &=
    \sum_{\ell=1}^{L}
    \sum_{k=1}^{m_\ell}
    \frac{A_{\ell k}}
    {z(1+\lambda_\ell z)^k}\\
    &\overset{(a)}{=}
    \sum_{\ell=1}^{L}
    \sum_{k=1}^{m_\ell}
    A_{\ell k}
    \left[
        \frac{1}{z}
        -
        \lambda_\ell
        \sum_{r=1}^{k}
        \frac{1}{(1+\lambda_\ell z)^r}
    \right]
    \nonumber\\
    &=
    \frac{1}{z}
    \sum_{\ell=1}^{L}
    \sum_{k=1}^{m_\ell}
    A_{\ell k}
    -
    \sum_{\ell=1}^{L}
    \sum_{k=1}^{m_\ell}
    \lambda_\ell A_{\ell k}
    \sum_{r=1}^{k}
    \frac{1}{(1+\lambda_\ell z)^r} \\
    &\overset{(b)}{=}
    \frac{1}{z}
    -
    \sum_{\ell=1}^{L}
    \sum_{r=1}^{m_\ell}
    \lambda_\ell
    \left(
        \sum_{k=r}^{m_\ell}
        A_{\ell k}
    \right)
    \frac{1}{(1+\lambda_\ell z)^r} \tag{M1} \label{eq:mathai_compare_with_naffouri}
\end{align*}
In (a) we used the identity \eqref{eq:key-identity}, which follows by partial-fraction decomposition:
\begin{equation}
    \frac{1}{z(1+\lambda z)^k}
    =
    \frac{1}{z}
    -
    \lambda
    \sum_{r=1}^{k}
    \frac{1}{(1+\lambda z)^r}.
    \tag{R1}
    \label{eq:key-identity}
\end{equation}
In (b) we interchange the order of summation in the second term and use $R(0)=M_{\rs{Q}}(0)=1$:
\[
R(z) = \sum_{\ell=1}^{L}
    \sum_{k=1}^{m_\ell}
    \frac{A_{\ell k}}
    {(1+\lambda_\ell z)^k} \implies R(0) = \sum_{\ell=1}^{L}
    \sum_{k=1}^{m_\ell}
    A_{\ell k}=1
\]
Comparing \Cref{eq:mathai_compare_with_naffouri,eq:naffouri_pfd}:
\[
\frac{1}{z}
    +
    \sum_{\ell=1}^{L}
    \sum_{k=1}^{m_\ell}
    \frac{\alpha_{\ell k}}
    {(1+\lambda_\ell z)^k} =
    \frac{1}{z}
    -
    \sum_{\ell=1}^{L}
    \sum_{r=1}^{m_\ell}
    \lambda_\ell
    \left(
        \sum_{k=r}^{m_\ell}
        A_{\ell k}
    \right)
    \frac{1}{(1+\lambda_\ell z)^r}
\]
We deduce:
\[
    \alpha_{\ell,m_\ell}
    =
    -\lambda_\ell A_{\ell,m_\ell}\quad \text{ and }\quad
    \alpha_{\ell k}
    =
    -\lambda_\ell
    \sum_{r=k}^{m_\ell}
    A_{\ell r},
    \quad
    k=1,\ldots,m_\ell,
\]
or, in the reverse direction,
\[
    A_{\ell,m_\ell}
    =
    -\frac{
        \alpha_{\ell,m_\ell}
    }{
        \lambda_\ell
    }
    \quad \text{ and }\quad
    A_{\ell k}
    =
    \frac{
        \alpha_{\ell,k+1}-\alpha_{\ell k}
    }{
        \lambda_\ell
    },
    \qquad
    k=1,\ldots,m_\ell-1.
\]

\subsection{Two-Component (\texorpdfstring{$L=2$}{L=2}) Single Forms with Complicated Formulae: Simon's Difference, Joarder--Omar's Sum and Cui's Product}

\label{subsec:SimonCuiJoarder}

When the MGF of a quadratic form in Gaussian random variables is inverted analytically, only central forms with even degrees of freedom are known to give finite closed-form expressions. If either centrality or evenness of the degrees of freedom fails, the PDF and CDF formulae become complicated. Below are three examples in the simplest case $L=2$ that show the kind of complications that appear. The last two also show that some manipulation is needed to recognize the quadratic form in standard notation.
\paragraph{Difference of 2 Chi-Squares}
\label{sssec:LinearCombinationOf2ChiSquares}
    Consider the weighted difference of two independent central chi-squares, $\rs{Q} \sim \omega_1^2\chi^2_{\nu} - \omega_2^2\chi^2_{\nu}$, where $\omega_1,\omega_2 > 0$ and $\nu = 2m+1$. This formula often appears when studying the probability of error of some modulation schemes in digital communication, e.g., \cite[Section 4.5]{proakisDigitalCommunications2008}. The PDF of this difference, with odd degrees of freedom, is given in \cite[Eq. (4.10)]{simonProbabilityDistributionsInvolving2006},
        \begin{equation}
            \begin{aligned}
            \label{eqn:Simon.4.10}
            f_{\rs{Q}}(q) &= \dfrac{1}{2\sqrt{\pi} \omega_1 \omega_2 \Gamma(m+1/2)} \left( \dfrac{|q|}{2(\omega_1^2 + \omega_2^2)} \right)^m \\
            &\times \exp \left( -\dfrac{\omega_2^2 - \omega_1^2}{4\omega_1^2\omega_2^2}q\right) K_m \left( \dfrac{\omega_2^2 + \omega_1^2}{4\omega_1^2\omega_2^2} |q|\right).
            \end{aligned}
        \end{equation}
    with $K_m(\cdot)$ the modified Bessel function of the second kind. The CDF is not available in closed form.

\paragraph {Sum of Correlated Chi-Squares}
 \label{sssec:SumOfCorrelatedChiSquares}
Consider the form studied by Joarder and Omar \cite{joarderExactDistributionSum2013}: the sum of two correlated chi-squares, which arise as the sample variances of two correlated samples. Let sample 1 be $\rv{x}^{(1)} = [\rs{x}_1^{(1)}, \rs{x}_2^{(1)}, \ldots, \rs{x}_{n+1}^{(1)}]$ and sample 2 be $\rv{x}^{(2)} = [\rs{x}_1^{(2)}, \rs{x}_2^{(2)}, \ldots, \rs{x}_{n+1}^{(2)}]$. $\rs{x}_i^{(1)}$  is correlated with $\rs{x}_i^{(2)}$. Here $\rs{x}_i^{(1)}$ is independent of $\rs{x}_j^{(1)}$ for $i \neq j$, and similarly for sample 2. Also, $\rs{x}_i^{(1)}$ is independent of $\rs{x}_j^{(2)}, i \neq j$. The sample variances $S_1^2, S_2^2$ are given by: $$\rs{S}_1^2 = \dfrac{1}{n} \rv{x}^{(1)^T} \dmt{H} \rv{x}^{(1)} \text{ and } \rs{S}_2^2 = \dfrac{1}{n} \rv{x}^{(2)^T} \dmt{H}\rv{x}^{(2)},\qquad \text{ where } \dmt{H} = \dmt{I}_{n+1} - \frac{1}{n+1}\dv{1}\dv{1}^T.$$
Their scaled sum, $\rs{Z} = n\rs{S}_1^2/\sigma_1^2 + n\rs{S}_2^2/\sigma_2^2$ is important for the calculation of the \emph{confidence interval} of the common variance of the two samples if their correlation is unknown \cite[Pg. 2]{joarderExactDistributionSum2013}. It is interesting to note that we are starting with correlated chi-square random variables. Once we diagonalize the quadratic form the sum of the correlated chi-squares will be expressed as the sum of \emph{independent chi-squares}. To show this, note that $\rs{Z}$ can be expressed as $\rs{Z}= \rs{Q} = \rv{x}^T\dmt{A}\rv{x}$, where $\rv{x} = [\rv{x}^{(1)}, \rv{x}^{(2)}]$, with $\rv{x} \sim \mathcal{N}(0, \rmt{\Sigma})$ and $\rmt{A}, \rmt{\Sigma}$ defined as:
\[\dmt{A} = \left[\begin{array}{c|c}
\frac{\dmt{H}}{\sigma_1^2}         & \dmt{O}      \\ \hline
      \dmt{O}                     & \frac{\dmt{H}}{\sigma_2^2}
 \end{array}\right] = \left[\begin{array}{cc}
1/\sigma_1^2         & 0   \\
0                    & 1/\sigma_2^2
 \end{array}\right]\otimes \dmt{H},\qquad  \dmt{\Sigma} = \left[\begin{array}{c|c}
   \sigma_1^2                                & \rho\sigma_1\sigma_2      \\ \hline
        \rho\sigma_1\sigma_2                     & \sigma_2^2
\end{array}\right] \otimes \dmt{I}_{n+1}.\]
To diagonalize it we need to find the eigenvalues of the matrix $\dmt{A}\dmt{\Sigma}$ (equivalently, of $\dmt{\Sigma}^{1/2}\dmt{A}\dmt{\Sigma}^{1/2}$ or $\dmt{A}^{1/2}\dmt{\Sigma}\dmt{A}^{1/2}$). Since the form is central, the eigenvectors are not needed (they only multiply the noncentrality vector, which is zero). Recall that $(\dmt{A}\otimes\dmt{B})(\dmt{C}\otimes\dmt{D}) = \dmt{AC} \otimes \dmt{BD}$ and that the eigenvalues of $\dmt{A}\otimes\dmt{B}$ are the products $\lambda_i(\dmt{A})\lambda_j(\dmt{B})$. Thus \[\dmt{A\Sigma} = \begin{bmatrix}
    1 & \rho \sigma_2 / \sigma_1 \\ \rho \sigma_1 / \sigma_2 & 1
\end{bmatrix} \otimes \dmt{H} \qquad \implies \qquad \lambda_i(\dmt{A\Sigma)} = \begin{cases}
    1 + \rho \quad &i = 1 \ldots n \\ 1 - \rho \quad &i = (n+1) \ldots 2n \\ 0 &i = 2n+1, 2n+2
\end{cases}\]
Hence $\rs{Q} = \rs{Z} \sim (1+\rho)\chi^2_n + (1-\rho)\chi^2_n$, with independent components. Its distribution is, however, not simple. In \cite{joarderExactDistributionSum2013}, the PDF is expressed as
\begin{equation}
     \begin{aligned}
            f_{\rs{Q}}(q)&=\dfrac{(1-\rho^2)^{-n/2}}{2^n\Gamma(n)}q^{n-1}\exp\left(-\dfrac{q}{2-2\rho^2}\right)\times{}_0F_1\left(\dfrac{n+1}{2};\dfrac{\rho^2q^2}{(4-4\rho^2)^2}\right),\quad q>0 \label{eq:Joarder-PDF}
        \end{aligned}
\end{equation}
        and the CDF is
\begin{equation}
\label{Eqn:CDF_of_JoarderOmer}
 \begin{aligned}
    F_{\rs{Q}}(q)&=\dfrac{(1-\rho^2)^{n/2}}{\Gamma(n)}\sum_{k=0}^\infty \dfrac{\Gamma\left(\frac{n+1}{2}\right)}{\Gamma\left(k+\frac{n+1}{2}\right)k!}\left(\dfrac{\rho^2}{4}\right)^k
    \gamma\left(n+2k,\dfrac{q}{2-2\rho^2}\right)
 \end{aligned}
\end{equation}
where ${}_0F_1(\cdot;\cdot)$ is the confluent hypergeometric limit function and $\gamma(\cdot,\cdot)$ the lower incomplete gamma function. The complication arises for odd $n$: for even $n$ both components have even degrees of freedom and the finite-sum formula of Formula~\ref{fml:pfd} applies. In general the PDF requires the special function ${}_0F_1$, and the CDF an infinite sum of incomplete gamma functions.

\paragraph{Product of Two Normal Variables}
\label{sssec:ProductOfTwoCorrelatedNormalVariables}
Consider the product of two Gaussian random variables. This problem received early attention and has many applications, such as Brownian motion heat flow \cite{ColmenaresWorkAndHeatDistributionsOfAnInertialBrownianParticle2022} and the analysis of MIMO-RIS \cite{HeliotOnTheSumOfProductsOfIndependentComplexNormalVariables2024}. For further applications, see \cite{cuiExactDistributionProduct2016} and the references therein. Wishart and Bartlett in 1932 \cite{wishart1932DistributionSecondOrder} noticed the distribution is approximately proportional to a Bessel function of the second kind.

Let $x_1, x_2$ be jointly Gaussian random variables with correlation $\rho$, and consider the product $Q = x_1x_2 = (x_1x_2 + x_2x_1)/2$. It can be expressed as \(\rs{Q}=\rv{x}^T\dmt{A}\rv{x}\), \(\rv{x}\sim \mathcal{N}(\dv{\mu},\dmt{\Sigma})\), \(\dv{\mu}=[\mu_1,\mu_2]^T\),

 \[\dmt{\Sigma}=\begin{bmatrix}
                \sigma_1^2 & \rho\sigma_1\sigma_2\\
                \rho\sigma_1\sigma_2 & \sigma_2^2
            \end{bmatrix}\qquad \dmt{A}=\begin{bmatrix}
                0 & \frac12\\
                \frac12 & 0
        \end{bmatrix}.\]
To diagonalize $\rs{Q}$, we write $\dmt{\Sigma}^{1/2}\dmt{A}\dmt{\Sigma}^{1/2}=\dmt{P}\dmt{\Lambda}\dmt{P}^T$ and compute the noncentrality vector $\dv{\delta} = \begin{bmatrix}
    \delta_1 & \delta_2
\end{bmatrix}^T = \dmt{P}^T \dmt{\Sigma}^{-1/2}\dv{\mu}$. We find
\[
Q \sim \frac12(1 + \rho)\sigma_1\sigma_2 \chi_1^2(\delta_1^2) - \frac12(1 - \rho)\sigma_1\sigma_2 \chi_1^2(\delta_2^2)
\]
\[
\delta_1^2 = \frac{(\mu_1 / \sigma_1 + \mu_2 / \sigma_2)^2}{ 2(1 + \rho)}, \quad \delta_2^2 = \frac{(\mu_1 / \sigma_1 - \mu_2 / \sigma_2)^2}{ 2(1 - \rho)}
\] %
Since $|\rho| < 1$, $\rs{Q}$ is an indefinite quadratic form with eigenvalues $\frac12(1+\rho)\sigma_1\sigma_2>0$ and $-\frac12(1-\rho)\sigma_1\sigma_2<0$. The exact PDF given in \cite{cuiExactDistributionProduct2016} is
 \begin{equation}
    \begin{aligned}
    & f_{\rs{Q}}(q)=\exp \left\{-\frac{1}{2\left(1-\rho^2\right)}\left(\frac{\mu_1^2}{\sigma_1^2}+\frac{\mu_2^2}{\sigma_2^2}-\frac{2 \rho\left(q+\mu_1 \mu_2\right)}{\sigma_1 \sigma_2}\right)\right\} \\
    & \times \sum_{n=0}^{\infty} \sum_{m=0}^{2 n} \frac{q^{2 n-m}|q|^{m-n} \sigma_1^{m-n-1}}{\pi(2 n) !\left(1-\rho^2\right)^{2 n+1 / 2} \sigma_2^{m-n+1}}\binom{2n}{m}\\ &\left(\frac{\mu_1}{\sigma_1^2}-\frac{\rho \mu_2}{\sigma_1 \sigma_2}\right)^m
    \left(\frac{\mu_2}{\sigma_2^2}-\frac{\rho \mu_1}{\sigma_1 \sigma_2}\right)^{2 n-m} K_{m-n}\left(\frac{|q|}{\sigma_1\sigma_2\left(1-\rho^2\right)}\right)
    \end{aligned} \label{eq:Cui}
\end{equation} where $K_m(\cdot)$ is the modified Bessel function of the second kind of order $m$. In double-precision arithmetic the series fails to converge numerically when the means are large, and the CDF is not available in closed form.

\subsection{Lindsay's Method Following Bodenham's Description}
\label{subsec:LindsayviaBondenham}
Unlike most moment-matching methods in the main text, the method of Lindsay, Pilla and Basak \cite{lindsayMomentBasedApproximationsDistributions2000} can match an arbitrary, user-selected number of moments. Extensions of this idea become useful in higher dimensions. For example, \cite{lasserreComputingGaussianExponential2017} attempts this for polynomial functions of Gaussians; although the derivation is rigorous, it has had little computational success. We believe that borrowing ideas from Lindsay--Pilla--Basak may bring computational benefits. This section briefly describes their method \cite{lindsayMomentBasedApproximationsDistributions2000} and draws parallels with Lasserre's method.

\begin{align}
\text{Target Distribution:} \qquad \qquad &Q_N=\sum_{i=1}^{N}d_iW_i^2,
\qquad
d_i>0,
\qquad
W_i\overset{\mathrm{i.i.d.}}{\sim}\mathcal{N}(0,1) \label{eqn:Lindsay_targetDist} \\
\text{Surrogate Distribution:} \qquad \qquad
&F_{Q_N}(q)
\approx
\widehat F_{Q_N}(q)
=
\sum_{i=1}^{n}
\pi_i F_{\Gamma}(q;\lambda,\theta_i) \label{eqn:Lindsay_surrogateDist}
\end{align}

The main idea of Lindsay's method is to replace the distribution we wish to compute, the \emph{target distribution}, by an easily computed \emph{surrogate distribution} that matches the target in its \emph{first few moments}. Lindsay et al.\ take the central quadratic form as the target, \eqref{eqn:Lindsay_targetDist}, and a mixture of gamma distributions as the surrogate, \eqref{eqn:Lindsay_surrogateDist}. Each gamma CDF has two parameters: the dispersion $\lambda$, common to all components, and the mean $\theta_i$, which differs between components. Each CDF is weighted by $\pi_i$. Since $\sum_i \pi_i = 1$, there are exactly $2n$ parameters to compute.

To match the first $2n$ moments (and so fix the $2n$ parameters), Lindsay et al.\ avoid the nonlinear system obtained by directly equating target and surrogate moments, and proceed in stages. The first step is to compute the leading $2n$ moments of the target distribution, $m_r[Q_N]$, $r = 1, \ldots, 2n$, from the cumulants in main-text Eqs.~(10)--(11) (Formula~\ref{fml:mgf}). In the second step we solve for the dispersion parameter $\lambda$. In the third step we solve for the location parameters $\theta$ and finally for the weights of each distribution $\pi$.

The key idea that lets Lindsay et al.\ decouple the three sets of parameters $(\lambda, \theta, \pi)$ is the pseudomoment polynomial $\delta_r(x, \lambda) = \sum_{j=0}^r a_j(\lambda) x^j$, required to satisfy $$\mathbb{E}_{X \sim F_{\Gamma}(\cdot;\lambda,\theta_i)}[\delta_r(X, \lambda)] = \theta_i^r.$$ With such $\delta_r$, the pseudomoments (as functions of $\lambda$) are $$\delta_r^*(\lambda)=\mathbb{E}_{Y \sim Q_N }[\delta_r(Y, \lambda)] = \sum_{j=0}^r a_j(\lambda)\, m_j[Q_N].$$
It can be shown \cite[Thm.~3.1]{lindsayMomentBasedApproximationsDistributions2000} that the numbers $\delta_0^*(\lambda), \delta_1^*(\lambda), \ldots, \delta_{2p}^*(\lambda)$ are the moments of some $p$-point mixture if their Hankel matrix $\Delta_p(\lambda)$ is positive definite. Let $\lambda_p$ be the smallest value such that $\det[\Delta_p(\lambda_p)] = 0$. It can also be shown \cite[Lemma 3.2]{lindsayMomentBasedApproximationsDistributions2000} that $\Delta_p(\lambda)$ stays positive definite for $\lambda$ in the interval $[0, \lambda_p)$. This fact provides a way to search for $\lambda$: take the leading principal submatrices $\Delta_r(\lambda)$, $r = 1,\ldots, p-1$, of $\Delta_p(\lambda)$, and for each find the value $\lambda_r$ at which its determinant vanishes. Since each larger submatrix imposes more constraints, these values are nested: $\lambda_1 \geq \lambda_2 \geq \ldots \geq \lambda_p$.

To find the location parameters $\theta_i$, the authors invoke the method of moments. Replacing the last column (or row) of the $(p+1)\times(p+1)$ pseudomoment matrix $\Delta_p(\lambda_p)$ by $(1, t, t^2, \ldots, t^{p})$ and taking the determinant gives a polynomial $S_p(\lambda_p, t)$ of degree $p$ whose roots are the location parameters; see \cite[Thm. 3.2]{lindsayMomentBasedApproximationsDistributions2000}. For more information on the method of moments refer to \cite[Appendix B]{j.v.uspensky1937IntroductionMathematicalProbability}.
Once $\lambda$ and the $\theta_i$ are found, only the weights $\pi_i$ remain. Returning to the pseudomoment polynomial, under the mixture $\mathbb{E}_{X \sim \widehat F_{Q_N}}[\delta_r(X, \lambda_p)] = \sum_{j=1}^p \pi_j \theta_j^r$, and this must equal the target pseudomoment $\delta_r^*(\lambda_p)$. This is a linear system in the $\pi_j$ alone, \[
\dmt{V}\boldsymbol{\pi} = \boldsymbol{\delta}^*,\qquad V_{rj}=\theta_j^{\,r},\quad r=0,\ldots,p-1,
\]
which is solvable because $\dmt{V}$ is a Vandermonde matrix with distinct nodes $\theta_j$.

Lindsay et al.\ demonstrate this process with gamma mixture components. The choice of the gamma is explained by $\delta_r^*(\lambda)$: each $\delta_r^*$ is a linear combination of the moments $m_j$, $j = 0, \ldots, r$, with coefficients $a_j(\lambda)$, so moments and pseudomoments are related by a lower-triangular matrix. For the gamma this matrix is diagonal, i.e.\ $a_j(\lambda) = 0$ for $j = 0, \ldots, r-1$, which makes moving between moments and pseudomoments trivial.

Comparing this method with Lasserre's multidimensional method, we note the following. Both involve positive-definiteness constraints on Hankel-type moment matrices. This is expected, since both search for measures, whose moment matrices must be positive semidefinite. Lindsay's method, however, constrains itself much more by fixing the form of the distribution as a mixture of specific components. This yields a relatively straightforward procedure with no iteration or optimization. Both methods also take the moments of a known distribution as input and match a surrogate measure to them. The difference is that Lindsay's method achieves this matching almost by formula (through the method of moments), whereas Lasserre's leaves it to an optimization problem.

\subsection{Inversion Integral Pole Manipulations in Saddlepoint Methods}
\label{subsec:SaddlepointPoles}
Deriving the CDF of a random variable by inverting its MGF involves a pole in the inversion integral, and this also applies to saddlepoint methods. Two different ways to handle this pole are shown below from \cite{lugannaniDistributionRatioQuadratic1984} and \cite{al-naffouriDistributionIndefiniteQuadratic2016}. The method used in \cite{lugannaniDistributionRatioQuadratic1984} has been extended to the general multivariate case (any $M$) in \cite{kolassaMultivariateSaddlepointTailProbabilityApproximations2003,kolassaSeriesapproximationmethodsinstatistics2006,jixinLiKolassa2010MultivariateSaddlepoint}. The extension, however, becomes computationally demanding as the number of random variables $M$ increases; the authors of \cite{jixinLiKolassa2010MultivariateSaddlepoint} demonstrate it only for $M=2,3$.

Recall that the CDF of a random variable $\rs{Q}$ with CGF $K_{\rs{Q}}(t)$ is, for any $c<0$ in the domain of $K_{\rs{Q}}$ (Formula~\ref{fml:mgf}), %
\begin{equation}
    \mathbb{P}[\rs{Q}<q]
    =
    -\frac{1}{2\pi i}\int_{c-i\infty}^{c+i\infty} e^{K_{\rs{Q}}(t)-tq}\,\frac{dt}{t}.
    \label{eqn:saddlepointCDFPole_supp}
\end{equation}
The integral is a CDF and therefore lies between 0 and 1, so if it could be evaluated analytically there would be no difficulty. For series expansions (such as the saddlepoint methods below) or numerical approximations (such as Imhof's), however, the simple pole at $t=0$ must be treated explicitly.

\subsubsection{Lugannani--Rice Derivation of the Saddlepoint Approximation (as Presented by Daniels\texorpdfstring{~\cite{1987-Daniels-TailProbabilityApproximations}}{})}\label{sssec:SaddlepointPolesLuggannani}
Lugannani and Rice split the integrand into a ``pole'' part, which can be integrated analytically, and a ``regular'' part, which carries the difficulty and is approximated by the saddlepoint method. Following Daniels, we write the derivation for the mean $\bar x$ of $n$ i.i.d.\ variables with CGF $K$; for a single quadratic form set $n=1$, $\bar x=\rs{Q}$ and $x=q$. Consider the change of variables
\begin{equation}
    \frac{1}{2} W^2 - \widehat{W} W = K(t) - tx
\end{equation}
where $\widehat{W} = \operatorname{sgn}(\hat{t}) \sqrt{2[\hat{t}K^\prime(\hat{t}) - K(\hat{t})]}$ and $K'(\hat t)=x$.
This maps the exponent, whose shape depends on the underlying distribution, to a shifted quadratic, with $t = 0 \iff W=0$ and $t=\hat{t} \iff W=\widehat{W}$. Hence the integral becomes
\begin{align}
    \mathbb{P}[\rs{\bar{x}} \ge \bar{x}] &= \frac{1}{2\pi i} \int_{\mathcal{C}_W}  e^{n[\frac{1}{2} W^2 - \widehat{W}W] } \left( \frac{1}{t} \frac{d t}{d W} dW\right)   \\
    &= \frac{1}{2\pi i} \int_{\mathcal{C}_W}  \dfrac{e^{n[\frac{1}{2} W^2 - \widehat{W}W] }}{W} dW+ \frac{1}{2\pi i} \int_{\mathcal{C}_W}  e^{n[\frac{1}{2} W^2 - \widehat{W}W] } R(W) dW\\
    & = I_{\text{pole}}  + I_{\text{regular}},
\end{align}
 where $R(W) = \frac{1}{t} \frac{d t}{d W}  - \frac{1}{W} $ and we need that $R(W)$ be analytic near $W=0$. The pole part $I_{\text{pole}}$ can now be evaluated analytically and gives a Gaussian CDF $\Phi(\cdot)$.

Now consider the regular part $I_{\text{regular}}$. If $R(W)$ is analytic, it can be expanded in a series and integrated term by term to the desired accuracy. The steps are as follows:
\begin{enumerate}
    \item We show that $t = t(W)$ is analytic, with $t(0) = 0$. Hence $t(W) = a_0 + a_1 W + a_2W^2 + \ldots$, with $a_0 = 0$.
    \item We factor $t(W) = Wh(W)$, where $h(W)$ is clearly analytic. Substituting into $R(W)$ gives \[
    R(W) = \frac{1}{t}\frac{dt}{dW} - \frac1W = \frac{Wh'(W) + h(W)}{Wh(W)} - \frac1W = \frac{h'(W)}{h(W)} + \frac{1}{W} - \frac1W = \frac{h'(W)}{h(W)}
    \]
    \item Since $R(W) = h'(W) / h(W)$, a ratio of two analytic functions, it is also analytic around $W = 0$ if $h(0) \neq 0$. Thus we need to show that $a_1 \neq 0$.
\end{enumerate}

We now show that the transformation $t(W)$ is analytic. Define $G(t,W) = K(t) - xt -\frac{1}{2}W^2 + \widehat{W}W$.
\begin{enumerate}
    \item  $G(t,W)$ is analytic in a neighborhood of $(t_0,W_0)=(0,0)$, because it is analytic in $t$ and in $W$ (in $W$ it is in fact entire).
    \item  $G(t_0,W_0) = G(0,0) = 0$, because the transformation is the implicit equation $G(t,W) = 0$.
    \item $G_t(t_0,W_0)=G_t(0,0) = \dfrac{\partial G(t,W)}{\partial t}\Big|_{t=0,W=0} = \mu -x \neq 0$ (provided $x \neq \mu$, where $\mu=K'(0)$ is the mean)
\end{enumerate}

 Therefore, by the analytic implicit function theorem \cite[Thm 1.1]{millerAppliedAsymptoticAnalysis2006}, there is a unique analytic function $t=t(W)$ near $W=W_0=0$, satisfying $t(W_0) = t_0$ ($ t(0)=0$). Also, $\frac{dt}{dW} = - \frac{G_W(t,W)}{G_t(t,W)}$.
 Hence, $t(W)$ has a convergent Taylor expansion and can be expanded as $t(W) = a_0 + a_1 W + a_2 W^2 + \ldots. $ Because $t(0) = 0 \implies a_0 = 0$; hence, $ t(W) = a_1 W + a_2 W^2 + \ldots. $
To compute $a_1$, note that $\frac{dt}{dW} = \frac{W-\widehat{W}}{K^\prime(t)-x}$. At $W=0 \implies a_1 = \frac{-\widehat{W}}{\mu-x} \neq 0$. Hence, $t(W)$ has a simple zero at $W=0$.

\subsubsection{Al-Naffouri et al.'s Derivation of the Saddlepoint Approximation}
\label{sssec:SaddlepointPolesNaffouri}

Al-Naffouri et al.\ \cite{al-naffouriDistributionIndefiniteQuadratic2016} absorb the pole into the exponent. For $c<0$,
\begin{equation}
    \mathbb{P}[\rs{Q}<q]
    =
    -\frac{1}{2\pi i}\int_{c-i\infty}^{c+i\infty} e^{K_{\rs{Q}}(t)-tq}\,\frac{dt}{t} =
    \frac{1}{2\pi i}\int_{c-i\infty}^{c+i\infty} e^{K_{\rs{Q}}(t)-tq - \log(-t)}\,dt  =
    \frac{1}{2\pi i}\int_{c-i\infty}^{c+i\infty} e^{\widehat{K}(t)} dt,
\end{equation}

where $\widehat K(t)=K_{\rs{Q}}(t)-tq-\log(-t)$ is analytic for $\operatorname{Re}t<0$. Expanding $\widehat K$ to second order around its saddlepoint $\tau_0<0$, $\widehat K'(\tau_0)=0$, and integrating the resulting Gaussian gives the head approximation
\begin{equation}
     F_{\rs{Q}, H}(q)\approx\frac{\exp(\widehat{K}(\tau_0))}{\sqrt{2\pi \widehat{K}''(\tau_0) }},
\end{equation}

\subsection{Raphaeli's Method in the Tail: Comparison with Al-Naffouri et al.}
\label{subsec:RaphaelliNotBadAtTail}
\begin{figure}[htbp]
    \centering
    \includegraphics[width=0.5\linewidth]{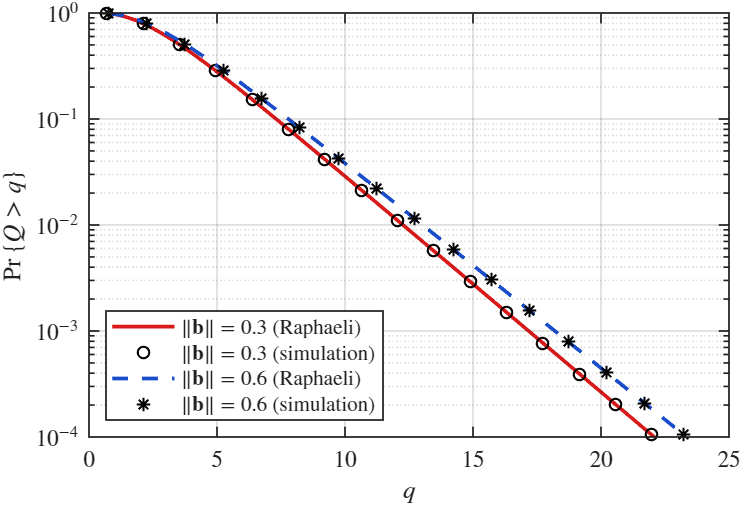}
    \caption{Reproducing two examples presented in \cite{al-naffouriDistributionIndefiniteQuadratic2016}. A direct implementation of Raphaeli's CCDF formula shows that the method performs well at the tail.  }
    \label{fig:raphaeli}
\end{figure}

In \cite[Fig.~2]{al-naffouriDistributionIndefiniteQuadratic2016}, the method of Raphaeli \cite{raphaelliNoncoherentCodedModulation1996} is used to compute the CCDF of a noncentral quadratic form, and the figure suggests that Raphaeli's method suffers from numerical problems in the tail. A direct implementation of Raphaeli's method does not suffer from these problems: as shown in \Cref{fig:raphaeli}, both compared cases achieve very good accuracy, also in the tail. The implementation code can be found at \href{https://github.com}{link to github}

\subsection{Benchmark Setup and Details}
\label{subsec:SimulationResults}
The benchmark consists of two experiments. The first evaluates the upper-tail probability $p(q)=\Pr(\mathsf Q>q)$ of 35 single quadratic forms in effective form (central and noncentral, positive and indefinite) at target levels $p=10^{-2},10^{-4},\dots,10^{-20}$, comparing Davies, Imhof, Farebrother AS204, Liu and the saddlepoint approximation; Farebrother and Liu are applied only to the 26 positive forms. The second takes the three high-dimensional central spectra $Q_1$, $Q_2$, $Q_6$ of Chen--Lumley~\cite{chenNumericalEvaluationMethods2019} ($n=305$, $637$, $11{,}259$) at levels down to $10^{-30}$, and compares the full-spectrum saddlepoint, the saddlepoint on the moment-corrected reduction that keeps the $k$ leading eigenvalues and replaces the remainder by $a_k\chi^2_{d_k}$ (Formula~\ref{fml:chenlumley}), and plain truncation as a control. In both experiments the reference is high-precision exponentially tilted Fourier inversion, cross-validated across integration grids and contours but not certified. Accuracy is measured by the relative error $|\hat p/p_{\mathrm{ref}}-1|$, with a returned zero counted as error $1$; the absolute error is not informative in the tail, since it shrinks with $p$ irrespective of the quality of $\hat p$. Runtimes are not compared in the first experiment, because the methods do not reach comparable accuracy there.

\begin{figure}[htbp]
\centering
\includegraphics[width=0.5\linewidth]{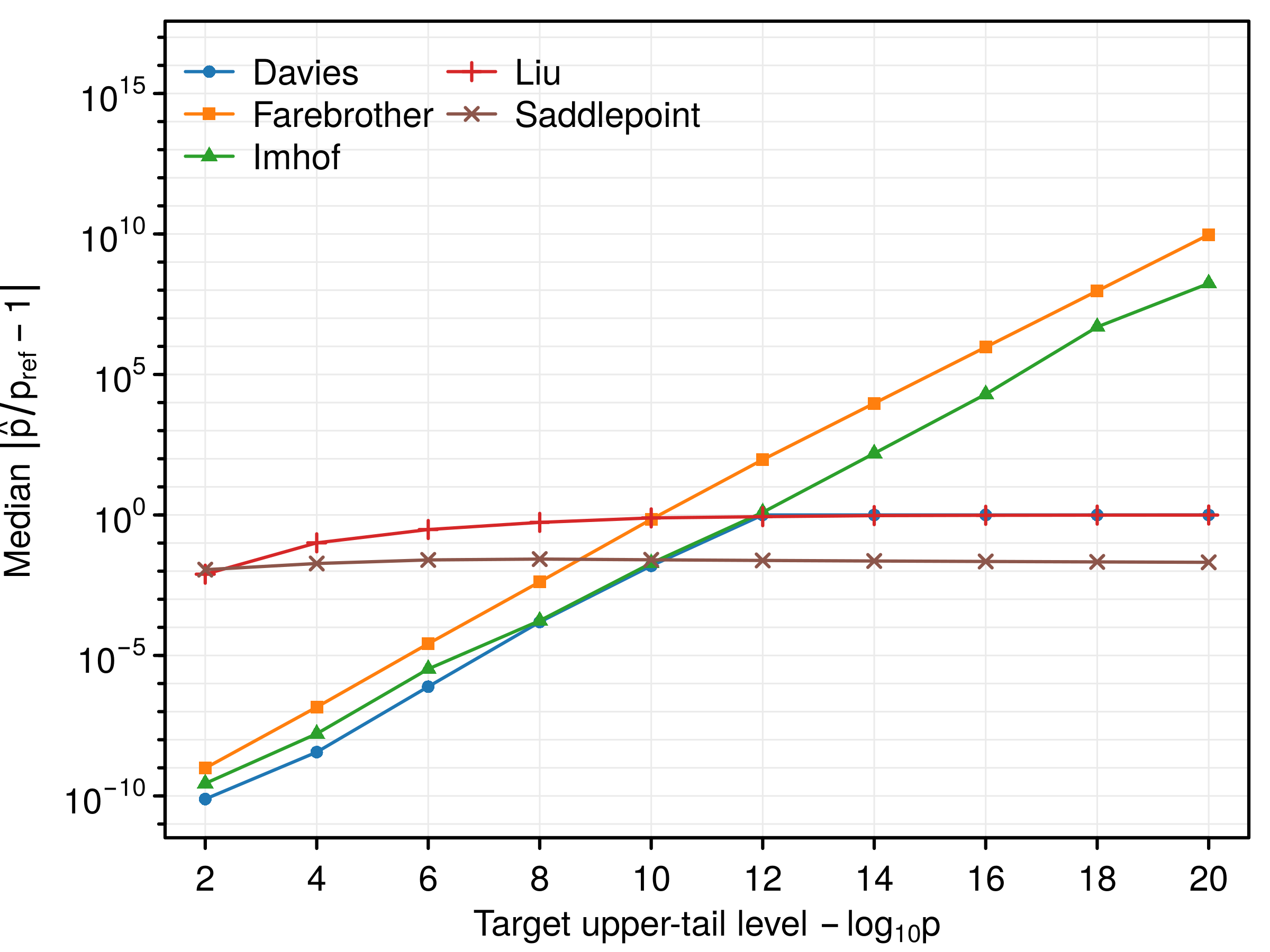}
\caption{First experiment: median relative error over all clean returns at each target level; a zero return counts as error $1$.}
\label{fig:benchA_rel}
\end{figure}

\begin{figure}[htbp]
\centering
\includegraphics[width=0.5\linewidth]{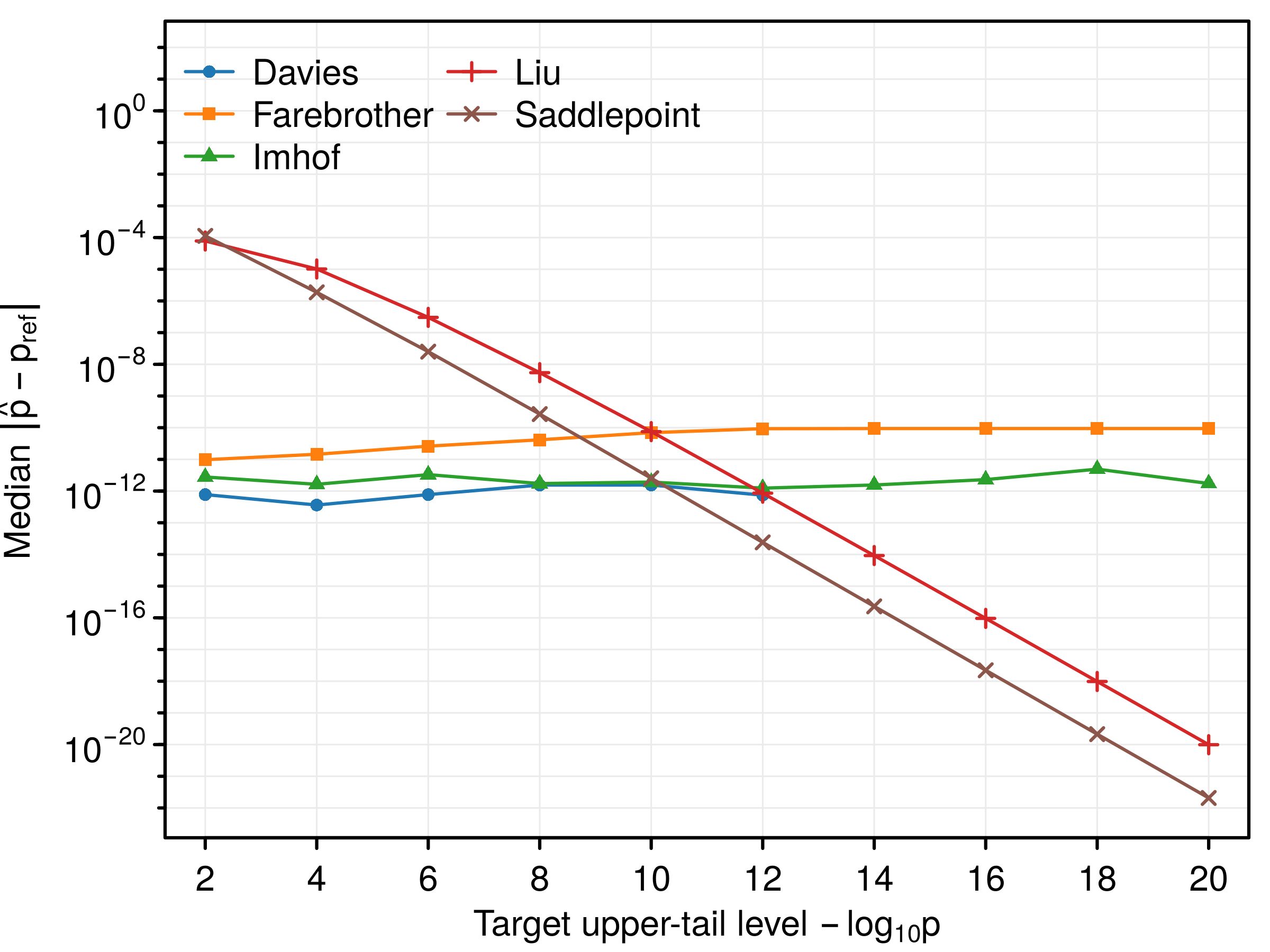}
\caption{First experiment: median absolute error $|\hat p-p_{\mathrm{ref}}|$ on clean, strictly positive returns. The near-constant floor of the inversion methods explains their relative-error growth in Fig.~\ref{fig:benchA_rel}.}
\label{fig:benchA_abs}
\end{figure}

In the first experiment (Figs.~\ref{fig:benchA_rel} and~\ref{fig:benchA_abs}), the inversion methods (Davies, Imhof, Farebrother) are extremely accurate at moderate levels, but their error is controlled in absolute terms: it settles at roughly $10^{-12}$ to $10^{-10}$ (Fig.~\ref{fig:benchA_abs}), so their relative error grows like that floor divided by $p$ and reaches order one near $p\approx10^{-10}$--$10^{-12}$ (Fig.~\ref{fig:benchA_rel}). Beyond that, Davies returns exactly zero for every form at $p\le10^{-14}$, while Imhof and Farebrother return positive values that are wrong by up to ten orders of magnitude. The tilted reference shows that the limitation lies in the untilted contour and the absolute tolerance, not in Fourier inversion as such. The saddlepoint approximation returned a valid positive value in every case, with a relative error of a few percent that does not grow with tail depth; it is therefore the method of choice below about $p\approx10^{-8}$--$10^{-10}$, while the inversion methods are preferable above it. Liu's moment matching does not resolve the tail, its relative error tending to one. A zero, or an estimate below an inversion routine's absolute tolerance, should be read as a failure, not as a small probability.

\begin{figure}[htbp]
\centering
\includegraphics[width=0.97\linewidth]{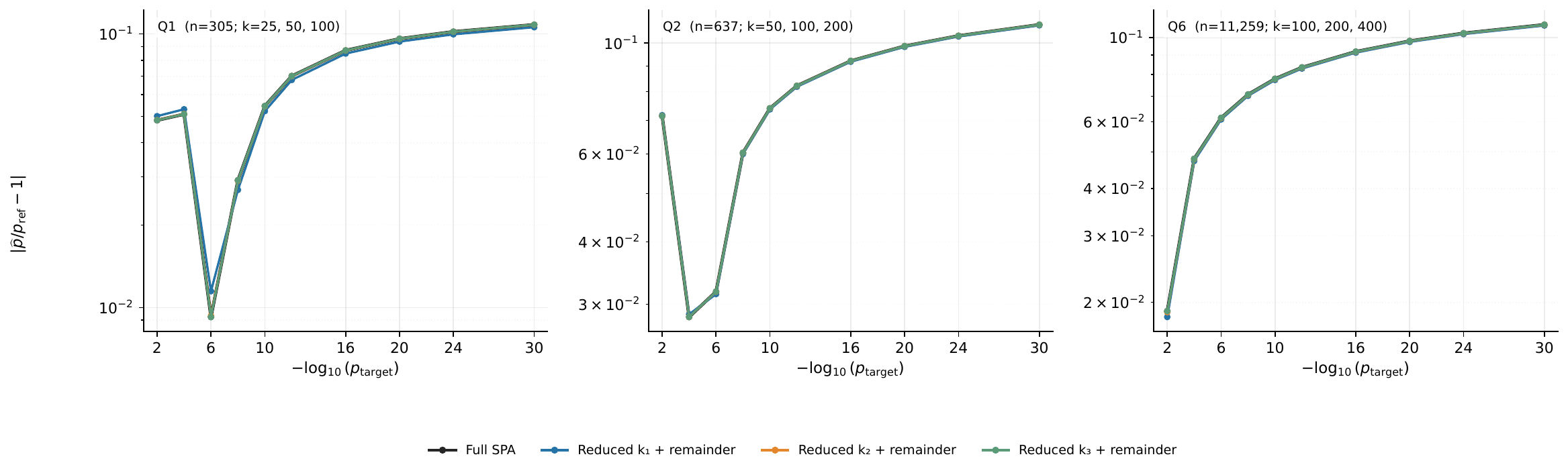}
\caption{Second experiment: relative error of the full and moment-corrected reduced saddlepoint against the tilted reference; the curves coincide.}
\label{fig:benchB_total}
\end{figure}

\begin{figure}[htbp]
\centering
\includegraphics[width=0.97\linewidth]{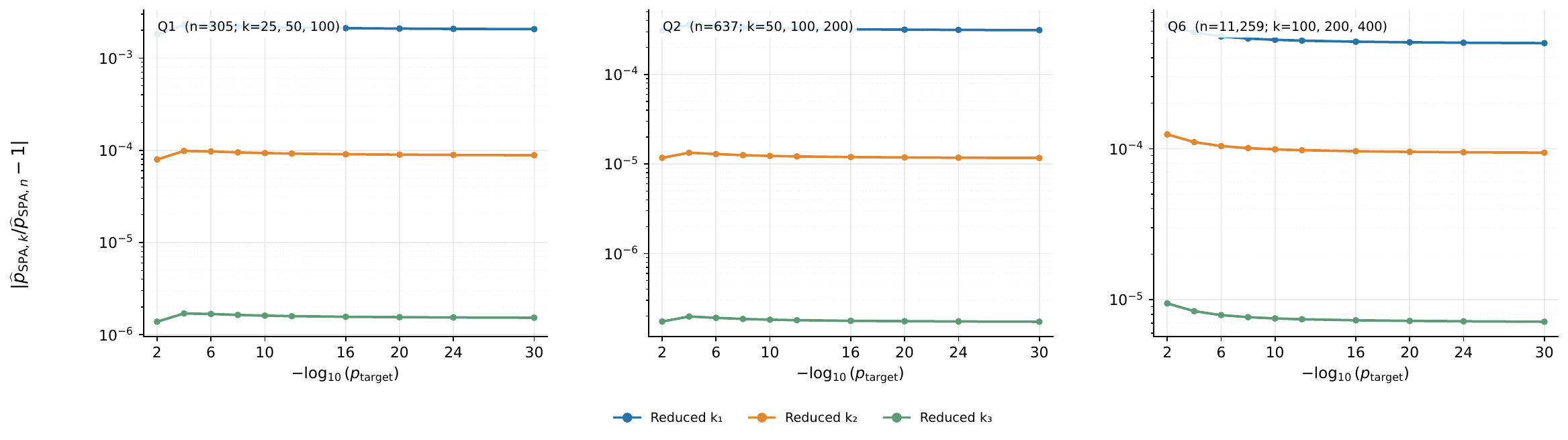}
\caption{Second experiment: relative difference between reduced and full-spectrum saddlepoint, for three retained lengths $k$ per spectrum (logarithmic scale).}
\label{fig:benchB_red}
\end{figure}

\begin{figure}[htbp]
\centering
\includegraphics[width=0.87\linewidth]{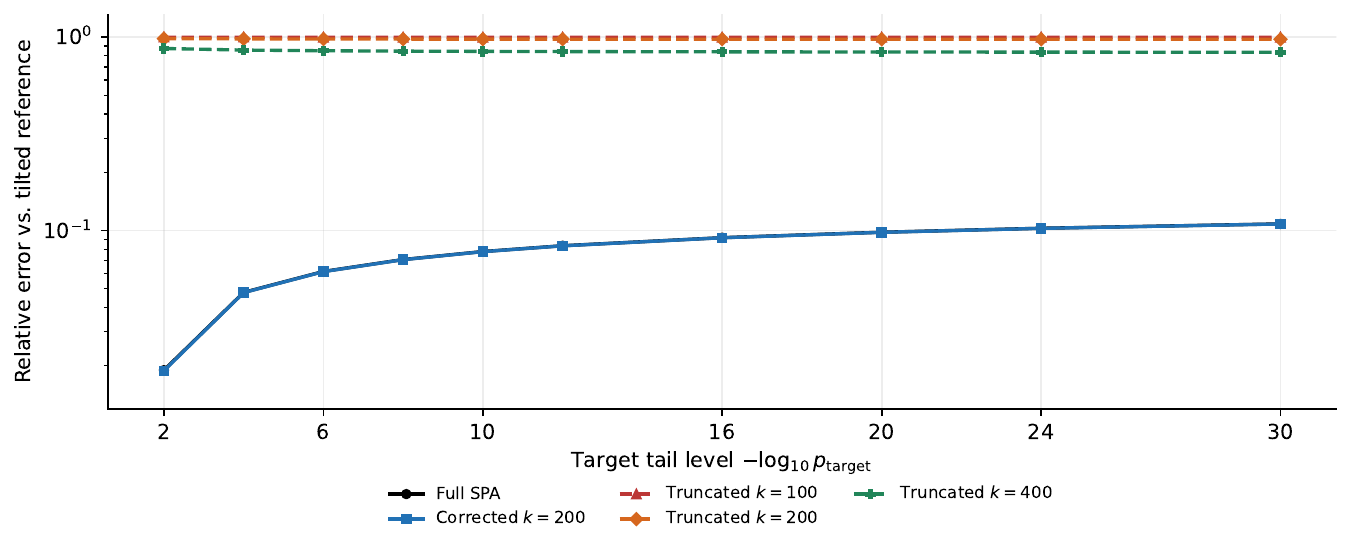}
\caption{Second experiment, $Q_6$: moment-corrected reduction ($k=200$) against plain truncation ($k=100,200,400$).}
\label{fig:benchB_trunc}
\end{figure}

In the second experiment, the moment-corrected reduction reproduces the full-spectrum saddlepoint almost exactly: for $Q_6$, keeping $k=200$ eigenvalues changes the result by at most $0.013\%$ over all levels, and this error decreases as $k$ grows (Fig.~\ref{fig:benchB_red}). The remaining error against the reference, a few percent rising to about $11\%$ at $10^{-30}$, belongs to the saddlepoint approximation itself, so keeping more eigenvalues cannot reduce it (Fig.~\ref{fig:benchB_total}). The correction term is essential: at $k=200$ the discarded eigenvalues carry about $36\%$ of the mean, and dropping them gives $98\%$ error at $p=10^{-6}$, against about $6\%$ for both the corrected and the full saddlepoint (Fig.~\ref{fig:benchB_trunc}). Because accuracy is matched here, a cost comparison is legitimate: per-call evaluation for $Q_6$ fell about fivefold, while for $Q_1$ and $Q_2$ the gain was marginal. The larger practical saving lies upstream, since the reduction needs only the $k$ leading eigenvalues and two traces rather than a full eigendecomposition; that cost was not measured.

\subsection{Real Simultaneously Diagonalizable Case}
\label{subsec:RealSimDiagCase}
For simultaneously diagonalizable central Hermitian forms, the joint MGF $M_{\rv{Q}}(\dv{s})$ is a rational function, which greatly facilitates inversion by partial-fraction decomposition. This is not true for simultaneously diagonalizable real forms. To see why, recall that the MGF of a real central simultaneously diagonalizable multiform is
\begin{equation}
     M_{\rv{Q}}(\dv{s})= \left|\dmt{I}_N - 2\sum_{m}s_m\dmt{\Lambda}_m \right|^{-\frac{1}{2}}
     = \prod_{n=1}^N\left( 1 - 2\sum_{m=1}^M s_m\lambda_{mn} \right)^{-\frac{1}{2}}
\end{equation}
Using vector notation,
\begin{equation}
     M_{\rv{Q}}(\dv{s})
     = \prod_{n=1}^N\left( 1 - 2 \dv{s}^T \dv{\lambda}_{n} \right)^{-\frac{1}{2}},
     \label{eqn:reducedRealSimDiag}
\end{equation}
where $\dv{s} = [s_1, s_2, \ldots s_M]^T$, and $\dv{\lambda}_n = [\lambda_{1n}, \lambda_{2n}, \ldots, \lambda_{Mn}]^T$. For the MGF to admit a partial-fraction decomposition, the \emph{eigenvalue vectors} $\dv{\lambda}_n$ must occur with even multiplicity. Consider two quadratic forms $Q_1, Q_2$ of a four-dimensional Gaussian vector ($M=2$, $N = 4$), with
$$ \operatorname{eig}(Q_1) = [\lambda_{11},\lambda_{12},\lambda_{13},\lambda_{14}], $$ $$ \operatorname{eig}(Q_2) = [\lambda_{21},\lambda_{22},\lambda_{23},\lambda_{24}]. $$
The eigenvalue vectors taken across the quadratic forms are
\begin{equation}
\dv{\lambda}_1
=
\begin{bmatrix}
\lambda_{11}\\
\lambda_{21}
\end{bmatrix},
\qquad
\dv{\lambda}_2
=
\begin{bmatrix}
\lambda_{12}\\
\lambda_{22}
\end{bmatrix},
\qquad
\dv{\lambda}_3
=
\begin{bmatrix}
\lambda_{13}\\
\lambda_{23}
\end{bmatrix},
\qquad
\dv{\lambda}_4
=
\begin{bmatrix}
\lambda_{14}\\
\lambda_{24}
\end{bmatrix}.
\end{equation}
We require these eigenvalue vectors, taken across the quadratic forms, to have even multiplicities as vectors. The square roots in \eqref{eqn:reducedRealSimDiag} then pair up and $M_{\rv{Q}}(\dv{s})$ becomes a rational function.

Even multiplicity of each eigenvalue within its own form is not enough. As a counterexample, consider
\begin{equation}
\text{eig}\begin{bmatrix}
Q_1 \\
Q_2 \\
Q_3
\end{bmatrix}
=
\begin{bmatrix}
1 & 1 & 0 & 0\\
0 & 1 & 1 & 0\\
0 & 1 & 0 & 1
\end{bmatrix}.
\end{equation}
Each of $Q_1$, $Q_2$ and $Q_3$ is a $\chi^2$ random variable with two degrees of freedom, but \emph{not} built from the same pair of Gaussian components. The four eigenvalue vectors $[1,0,0]^T$, $[1,1,1]^T$, $[0,1,0]^T$, $[0,0,1]^T$ are distinct, so each occurs once and the square roots in \eqref{eqn:reducedRealSimDiag} remain.

\subsection{General MGF Formula}
\label{sec:GeneralMGF}
Consider the quadratic multiform $\mathbf{Q}=[\mathsf Q_1,\dots,\mathsf Q_M]^T$ with
\begin{equation}
\label{eqn:MultiQF_def}
\begin{aligned}
\text{real:}\quad &\mathsf Q_m=\mathbf x^T\mathbf A_m\mathbf x+\mathbf b_m^T\mathbf x+c_m, &&\mathbf x\sim\mathcal N_N(\boldsymbol\mu,\boldsymbol\Sigma),\ \mathbf A_m=\mathbf A_m^T,\ \mathbf b_m\in\mathbb R^N,\\
\text{complex:}\quad &\mathsf Q_m=\mathbf x^H\mathbf A_m\mathbf x+\operatorname{Re}\{\mathbf b_m^H\mathbf x\}+c_m, &&\mathbf x\sim\mathcal{CN}_N(\boldsymbol\mu,\boldsymbol\Sigma)\ \text{proper},\ \mathbf A_m=\mathbf A_m^H,\ \mathbf b_m\in\mathbb C^N,
\end{aligned}
\end{equation}
$c_m\in\mathbb R$, $m=1,\dots,M$, and $\boldsymbol\Sigma\succeq\mathbf 0$ possibly singular. For $\mathbf s\in\mathbb R^M$ put
\[
\mathbf A(\mathbf s)=\sum_{m=1}^Ms_m\mathbf A_m,\qquad\mathbf b(\mathbf s)=\sum_{m=1}^Ms_m\mathbf b_m,\qquad c(\mathbf s)=\sum_{m=1}^Ms_mc_m,
\]
so that $\mathbf s^T\mathbf Q$ is a single form with matrix $\mathbf A(\mathbf s)$, linear term $\mathbf b(\mathbf s)$ and constant $c(\mathbf s)$, and $M_{\mathbf Q}(\mathbf s)=\mathbb E\,e^{\mathbf s^T\mathbf Q}$.
The formulas involving $\boldsymbol\Sigma^{-1}$ implicitly require a nonsingular covariance matrix. This restriction is avoided by parameterizing the Gaussian vector on the support of $\boldsymbol\Sigma$: with $r=\operatorname{rank}(\boldsymbol\Sigma)$, factor $\boldsymbol\Sigma=\mathbf B\mathbf B^T$ (resp.\ $\mathbf B\mathbf B^H$), $\mathbf B\in\mathbb R^{N\times r}$ (resp.\ $\mathbb C^{N\times r}$), and write $\mathbf x=\boldsymbol\mu+\mathbf B\mathbf z$ with $\mathbf z\sim\mathcal N(\mathbf 0,\mathbf I_r)$ (resp.\ $\mathcal{CN}(\mathbf 0,\mathbf I_r)$).

\textit{Derivation.} Substituting $\mathbf x=\boldsymbol\mu+\mathbf B\mathbf z$ turns $\mathbf s^T\mathbf Q$ into a quadratic polynomial in $\mathbf z$, with quadratic matrix $\mathbf P$, linear coefficient $\mathbf h$ and constant term $\mathbf s^T\mathbf Q|_{\mathbf x=\boldsymbol\mu}$, where
\[
\text{real: }\ \mathbf P=\mathbf B^T\mathbf A(\mathbf s)\mathbf B,\quad\mathbf h=\mathbf B^T\big[2\mathbf A(\mathbf s)\boldsymbol\mu+\mathbf b(\mathbf s)\big];\qquad
\text{complex: }\ \mathbf P=\mathbf B^H\mathbf A(\mathbf s)\mathbf B,\quad\mathbf h=\mathbf B^H\big[\mathbf A(\mathbf s)\boldsymbol\mu+\tfrac12\mathbf b(\mathbf s)\big].
\]
Combining this with the Gaussian density of $\mathbf z$ and completing the square leaves the standard Gaussian integrals
\[
\mathbb E\,e^{\mathbf z^T\mathbf P\mathbf z+\mathbf h^T\mathbf z}=|\mathbf I_r-2\mathbf P|^{-\frac12}e^{\frac12\mathbf h^T(\mathbf I_r-2\mathbf P)^{-1}\mathbf h},\qquad
\mathbb E\,e^{\mathbf z^H\mathbf P\mathbf z+2\operatorname{Re}\{\mathbf h^H\mathbf z\}}=|\mathbf I_r-\mathbf P|^{-1}e^{\mathbf h^H(\mathbf I_r-\mathbf P)^{-1}\mathbf h},
\]
which converge exactly when $\mathbf I_r-2\mathbf P\succ0$ (resp.\ $\mathbf I_r-\mathbf P\succ0$). Multiplying by the exponential of the constant term gives, for the real Gaussian case,
\begin{equation}
\label{eqn:MGF_MultiQF_PSD}
\begin{aligned}
M_{\mathbf{Q}}(\mathbf{s})
={}&
\det\left[\mathbf{I}_{r}-2\mathbf{B}^{T}\mathbf{A}(\mathbf{s})\mathbf{B}\right]^{-\frac12}
\exp\Bigg\{
\boldsymbol{\mu}^{T}\mathbf{A}(\mathbf{s})\boldsymbol{\mu}
+\mathbf{b}(\mathbf{s})^{T}\boldsymbol{\mu}
+c(\mathbf{s})
+\frac12\left[2\mathbf{A}(\mathbf{s})\boldsymbol{\mu}+\mathbf{b}(\mathbf{s})\right]^{T}\mathbf{B}
\\
&\times
\left[\mathbf{I}_{r}-2\mathbf{B}^{T}\mathbf{A}(\mathbf{s})\mathbf{B}\right]^{-1}
\mathbf{B}^{T}\left[2\mathbf{A}(\mathbf{s})\boldsymbol{\mu}+\mathbf{b}(\mathbf{s})\right]
\Bigg\},
\end{aligned}
\end{equation}
on the domain
\[
\mathcal{D}_{\mathrm{R}}=\left\{\mathbf{s}\in\mathbb{R}^{M}:\ \mathbf{I}_{r}-2\mathbf{B}^{T}\mathbf{A}(\mathbf{s})\mathbf{B}\succ0\right\},
\]
and for the proper complex Gaussian case,
\begin{equation}
\label{eqn:MGF_MultiQF_PSD_Complex}
\begin{aligned}
M_{\mathbf{Q}}(\mathbf{s})
={}&
\det\left[\mathbf{I}_{r}-\mathbf{B}^{H}\mathbf{A}(\mathbf{s})\mathbf{B}\right]^{-1}
\exp\Bigg\{
\boldsymbol{\mu}^{H}\mathbf{A}(\mathbf{s})\boldsymbol{\mu}
+\operatorname{Re}\left\{\mathbf{b}(\mathbf{s})^{H}\boldsymbol{\mu}\right\}
+c(\mathbf{s})
+\left[\mathbf{A}(\mathbf{s})\boldsymbol{\mu}+\tfrac12\mathbf{b}(\mathbf{s})\right]^{H}\mathbf{B}
\\
&\times
\left[\mathbf{I}_{r}-\mathbf{B}^{H}\mathbf{A}(\mathbf{s})\mathbf{B}\right]^{-1}
\mathbf{B}^{H}\left[\mathbf{A}(\mathbf{s})\boldsymbol{\mu}+\tfrac12\mathbf{b}(\mathbf{s})\right]
\Bigg\},
\end{aligned}
\end{equation}
on the domain
\[
\mathcal{D}_{\mathrm{C}}=\left\{\mathbf{s}\in\mathbb{R}^{M}:\ \mathbf{I}_{r}-\mathbf{B}^{H}\mathbf{A}(\mathbf{s})\mathbf{B}\succ0\right\}.
\]
If the linear term is instead written as $2\operatorname{Re}\{\mathbf b_m^H\mathbf x\}$, replace $\tfrac12\mathbf b(\mathbf s)$ by $\mathbf b(\mathbf s)$ and $\operatorname{Re}\{\mathbf b(\mathbf s)^H\boldsymbol\mu\}$ by $2\operatorname{Re}\{\mathbf b(\mathbf s)^H\boldsymbol\mu\}$.

Thus both the real and the proper-complex general quadratic multiforms can be treated without assuming that $\boldsymbol\Sigma$ is invertible: all determinants and inverses are taken in dimension $r=\operatorname{rank}(\boldsymbol\Sigma)$, the dimension of the effective Gaussian support. The MGF does not depend on the choice of factor $\mathbf B$, since $\mathbf B\to\mathbf B\mathbf U$ with $\mathbf U$ orthogonal (resp.\ unitary) leaves both expressions unchanged. When $r=N$ these expressions reduce to the corresponding full-rank formulas (main-text (35), (36)).

\clearpage

\makeatletter
\@ifundefined{c@formulaentry}{\newcounter{formulaentry}}{}
\makeatother
\renewcommand{\theformulaentry}{F\arabic{formulaentry}}
\providecommand{\fsrc}[1]{{\small\textcolor{blue}{#1}}}
\newcommand{\fentry}[3]{%
  \Needspace{6\baselineskip}\par\medskip
  \refstepcounter{formulaentry}\label{#3}\noindent
  {\bfseries\theformulaentry.\ #1}\hfill\fsrc{#2}\par\nobreak\smallskip\noindent}
\newcommand{\fgroup}[1]{%
  \Needspace{8\baselineskip}\par\bigskip\noindent\rule{\linewidth}{0.8pt}\par\nobreak\vspace{1pt}%
  \noindent{\large\bfseries #1}\par\nobreak\vspace{-2pt}\noindent\rule{\linewidth}{0.4pt}\par\nobreak}
\newcommand{\fpart}[1]{\Needspace{12\baselineskip}\par\bigskip\phantomsection\addcontentsline{toc}{subsubsection}{#1}\noindent{\Large\bfseries #1}\par\nobreak}
\newcommand{\fset}{\textit{Setting.}\ }
\newcommand{\fwhere}{\par\noindent\textit{where}\ }
\newcommand{\fnote}{\par\noindent\textit{Note.}\ }
\newcommand{\fsep}{\quad}
\newcommand{\Qs}{\mathsf{Q}}
\newcommand{\Qv}{\boldsymbol{\mathsf{Q}}}
\newcommand{\qv}{\mathbf{q}}
\newcommand{\E}{\mathbb{E}}
\newcommand{\Prb}{\mathbb{P}}
\newcommand{\dd}{\mathrm{d}}
\newcommand{\ii}{\mathrm{i}}

\newcommand{\sgn}{\operatorname{sgn}}
\newcommand{\one}{\mathbb{I}}

\subsection{Formulae List}\label{subsec:FormulaList}
The following section presents a collected list of formulae presented in the literature to compute CDF, PDF and moments of Quadratic Forms in Gaussian Random Variables. \textbf{AI Usage Acknowledgement:} The formula list was curated manually, and then Claude/ChatGPT were used to reformat and compress the list.

\emph{Conventions}
\emph{Single forms} are written only in reduced effective form (Section II-B of the main text):
\begin{gather*}
\text{real:}\ \ \Qs \overset{d}{=} \sum_{\ell=1}^{L}\omega_\ell\,\chi^2_{\nu_\ell}(\delta_\ell^2)+\sigma Z + c,
\quad\omega_\ell\neq0 \text{ distinct},\ Z\sim\mathcal N(0,1);\\
\text{Hermitian:}\ \ \Qs \overset{d}{=} \sum_{\ell=1}^{L}\lambda_\ell \sum_{i=1}^{m_\ell}|z_{\ell i}+h_{\ell i}|^2,
\quad z_{\ell i}\overset{\text{iid}}{\sim}\mathcal{CN}(0,1),
\end{gather*}
all components independent, with
\[
\delta_\ell:=\sum_{i=1}^{m_\ell}|h_{\ell i}|^2,\quad \bar\nu:=\sum_\ell\nu_\ell,\quad
\text{Hermitian}\equiv\text{real with }\ \omega_\ell=\tfrac{\lambda_\ell}2,\ \nu_\ell=2m_\ell,\ \delta_\ell^2\to2\delta_\ell .
\]
Unless stated otherwise $\sigma=c=0$. Throughout: $M(t)=\E e^{t\Qs}$, $K=\ln M$, $\varphi(u)=M(\ii u)$, cumulants $\kappa_j$ and moments $\mu_r=\E\Qs^r$ (all in \ref{fml:mgf});
\[
g_a(x)=\frac{x^{a-1}e^{-x}}{\Gamma(a)},\quad G_a(x)=\frac{\gamma(a,x)}{\Gamma(a)}\ (x>0),\quad G_a(x)=0\ (x\le0),\quad
G^{(n)}_a=\frac{\dd^nG_a}{\dd x^n},\quad g^{(n)}_a=\frac{\dd^ng_a}{\dd x^n}.
\]
$Q_k(a,b)$: generalized Marcum $Q$; $I_\nu,K_\nu,J_\nu$: Bessel functions; $U(a,b,x)$: Tricomi; $L^{(\alpha)}_n$: generalized Laguerre; $C^{(\lambda)}_n$: Gegenbauer; $(a)_n$: Pochhammer; $I_x(a,b)$: regularized incomplete beta; $\Phi,\phi$: standard normal CDF/PDF. $\sum_{|\mathbf n|=n}$ runs over $\mathbf n\in\mathbb N_0^M$ with $n_1+\dots+n_M=n$. Bracketed tags give the reference number and, where available, the location in that source. Every displayed formula was checked numerically (Monte Carlo or independent inversion) unless marked \emph{(transcribed)}.

\fpart{A.\texorpdfstring{\quad}{ }Single quadratic forms}
\fgroup{A.1\quad Transforms and inversion integrals}

\fentry{MGF, CGF, cumulants, moments, inversion integrals (Mathai--Provost, 1992)}{\cite{mathaiQuadraticFormsRandom1992}; main-text (4)--(14)}{fml:mgf}
\begin{align*}
M(t)&=\exp\!\Big(\tfrac{\sigma^2t^2}{2}+ct\Big)\prod_{\ell=1}^L(1-2\omega_\ell t)^{-\nu_\ell/2}\exp\!\Big(\frac{\delta_\ell^2\omega_\ell t}{1-2\omega_\ell t}\Big),
\quad t\in(t_{\min},t_{\max}),\\
K(t)&=\tfrac{\sigma^2t^2}{2}+ct-\tfrac12\sum_\ell\nu_\ell\ln(1-2\omega_\ell t)+\sum_\ell\frac{\delta_\ell^2\omega_\ell t}{1-2\omega_\ell t},
\end{align*}
\begin{gather*}
t_{\min}=\frac{1}{2\min_{\omega_\ell<0}\omega_\ell}\ (=-\infty\text{ if none}),\\
t_{\max}=\frac{1}{2\max_{\omega_\ell>0}\omega_\ell}\ (=+\infty\text{ if none});
\quad
\text{Hermitian: }M(t)=\prod_\ell(1-\lambda_\ell t)^{-m_\ell}\exp\!\Big(\frac{\delta_\ell\lambda_\ell t}{1-\lambda_\ell t}\Big).
\end{gather*}
\begin{gather*}
\kappa_1=\sum_\ell\omega_\ell(\nu_\ell+\delta_\ell^2)+c, \fsep \kappa_2=2\sum_\ell\omega_\ell^2(\nu_\ell+2\delta_\ell^2)+\sigma^2,\\
\kappa_j=2^{j-1}(j-1)!\sum_\ell\omega_\ell^j(\nu_\ell+j\delta_\ell^2)\ (j\ge3), \fsep \mu_r=\sum_{i=0}^{r-1}\binom{r-1}{i}\mu_i\,\kappa_{r-i},\ \mu_0=1.
\end{gather*}
For any $c\in(t_{\min},t_{\max})$, $c_-\in(t_{\min},0)$, $c_+\in(0,t_{\max})$:
\[
f(q)=\frac{1}{2\pi\ii}\int_{c-\ii\infty}^{c+\ii\infty}M(t)e^{-tq}\,\dd t,\fsep
F(q)=-\frac{1}{2\pi\ii}\int_{c_--\ii\infty}^{c_-+\ii\infty}\frac{M(t)e^{-tq}}{t}\,\dd t,\fsep
1-F(q)=\frac{1}{2\pi\ii}\int_{c_+-\ii\infty}^{c_++\ii\infty}\frac{M(t)e^{-tq}}{t}\,\dd t .
\]

\fgroup{A.2\quad Analytical inversion: exact formulae and series}

\fentry{Rational MGF: central even-d.o.f.\ / central Hermitian (Mathai--Provost, 1992; Al-Naffouri et al., 2016)}{\cite[Eq.~4.3a.2]{mathaiQuadraticFormsRandom1992}; \cite[Eq.~30]{al-naffouriDistributionIndefiniteQuadratic2016}}{fml:pfd}
\fset central; either Hermitian, or real with all $\nu_\ell$ even and then $\lambda_\ell:=2\omega_\ell$, $m_\ell:=\nu_\ell/2$. Partial fractions:
\[
M(t)=\prod_\ell(1-\lambda_\ell t)^{-m_\ell}=\sum_{\ell=1}^L\sum_{k=1}^{m_\ell}\frac{A_{\ell k}}{(1-\lambda_\ell t)^{k}},\quad
A_{\ell k}=\frac{1}{(m_\ell-k)!}\,\frac{\dd^{\,m_\ell-k}}{\dd w^{\,m_\ell-k}}\prod_{j\ne\ell}\Big(1-\tfrac{\lambda_j}{\lambda_\ell}(1-w)\Big)^{-m_j}\Big|_{w=0},
\]
\[
A_{\ell1}=\prod_{j\neq\ell}\Big(1-\frac{\lambda_j}{\lambda_\ell}\Big)^{-1}\ \text{ if all } m_j=1,\fsep \sum_{\ell,k}A_{\ell k}=1 .
\]
Mathai form ($G_k$ from Conventions):
\[
f(q)=\sum_{\ell,k}A_{\ell k}\,\frac{|q|^{k-1}e^{-q/\lambda_\ell}}{(k-1)!\,|\lambda_\ell|^k}\,\one\{q/\lambda_\ell>0\},\quad
F(q)=\sum_{\ell,k}A_{\ell k}\Big[\one\{\lambda_\ell<0\}+\sgn(\lambda_\ell)\,G_k(q/\lambda_\ell)\Big].
\]
Al-Naffouri form ($u$: unit step):
\[
F(q)=u(q)+\sum_{\ell,k}\alpha_{\ell k}\,\frac{|q|^{k-1}e^{-q/\lambda_\ell}}{(k-1)!\,|\lambda_\ell|^k}\,\one\{q/\lambda_\ell>0\},\quad
\alpha_{\ell k}=-\lambda_\ell\sum_{r=k}^{m_\ell}A_{\ell r},
\]
\[
A_{\ell m_\ell}=-\frac{\alpha_{\ell m_\ell}}{\lambda_\ell},\fsep A_{\ell k}=\frac{\alpha_{\ell,k+1}-\alpha_{\ell k}}{\lambda_\ell}\ \ (k<m_\ell)\quad(\text{Appendix~\ref{subsec:MathaiNaffouriCoeffs}}).
\]
For $\omega_\ell>0$, $G_k(q/\lambda_\ell)=F_{\chi^2_{2k}}(q/\omega_\ell)$, recovering main-text (15).

\fentry{Two components with equal d.o.f.: sum (Joarder--Omar, 2013) and difference (Simon, 2006)}{\cite[Eqs.~6,~8]{joarderExactDistributionSum2013}; \cite[Eq.~4.10]{simonProbabilityDistributionsInvolving2006}}{fml:twochi}
\fset $\Qs=\omega_1\chi^2_\nu+\omega_2\chi^2_\nu$, central.
\par\noindent(a) Sum, $\omega_1,\omega_2>0$, $q>0$:
\begin{align*}
f(q)&=\frac{q^{\nu-1}}{(4\omega_1\omega_2)^{\nu/2}\Gamma(\nu)}\exp\!\Big(-\frac{(\omega_1+\omega_2)q}{4\omega_1\omega_2}\Big)\,
{}_0F_1\!\Big(;\tfrac{\nu+1}{2};\frac{(\omega_1-\omega_2)^2q^2}{64\,\omega_1^2\omega_2^2}\Big),\\
F(q)&=\Big(\frac{4\omega_1\omega_2}{(\omega_1+\omega_2)^2}\Big)^{\nu/2}\frac{1}{\Gamma(\nu)}\sum_{k=0}^\infty
\frac{\Gamma(\frac{\nu+1}{2})}{\Gamma(k+\frac{\nu+1}{2})\,k!}\Big(\frac{\omega_1-\omega_2}{2(\omega_1+\omega_2)}\Big)^{2k}
\gamma\!\Big(\nu+2k,\frac{(\omega_1+\omega_2)q}{4\omega_1\omega_2}\Big).
\end{align*}
Joarder--Omar case $\omega_{1,2}=1\pm\rho$, $\nu=n$:
\[
F(q)=\frac{(1-\rho^2)^{n/2}}{\Gamma(n)}\sum_{k=0}^\infty\frac{\Gamma(\frac{n+1}{2})}{\Gamma(k+\frac{n+1}{2})\,k!}\Big(\frac{\rho^2}{4}\Big)^k\gamma\Big(n+2k,\frac{q}{2-2\rho^2}\Big).
\]
(b) Difference, $\omega_1>0>\omega_2$, $\bar\omega_2:=|\omega_2|$, $q\in\mathbb R$ (no closed-form CDF):
\[
f(q)=\frac{1}{\sqrt\pi\,\Gamma(\nu/2)(4\omega_1\bar\omega_2)^{\nu/2}}
\Big(\frac{2\omega_1\bar\omega_2|q|}{\omega_1+\bar\omega_2}\Big)^{\frac{\nu-1}{2}}
\exp\!\Big(\frac{(\omega_1-\bar\omega_2)q}{4\omega_1\bar\omega_2}\Big)
K_{\frac{\nu-1}{2}}\!\Big(\frac{(\omega_1+\bar\omega_2)|q|}{4\omega_1\bar\omega_2}\Big).
\]
Simon's form: $\nu=2m+1$, with $\omega_1=s_1^2$, $\bar\omega_2=s_2^2$.

\fentry{Product of two correlated Gaussians (Cui et al., 2016)}{\cite[Eq.~2]{cuiExactDistributionProduct2016}}{fml:cui}
\fset $\Qs=a\chi^2_1(\delta_1^2)-b\chi^2_1(\delta_2^2)$, $a,b>0$; no closed-form CDF. Define
\[
s=a+b,\fsep\rho=\frac{a-b}{a+b},\fsep
\mu_1=\tfrac12\Big(\delta_1\sqrt{2(1+\rho)}+\delta_2\sqrt{2(1-\rho)}\Big),\fsep
\mu_2=\tfrac12\Big(\delta_1\sqrt{2(1+\rho)}-\delta_2\sqrt{2(1-\rho)}\Big).
\]
Then $f(q)=s^{-1}f_{\mathsf U}(q/s)$ with
\[
f_{\mathsf U}(u)=e^{-\frac{\mu_1^2+\mu_2^2-2\rho(u+\mu_1\mu_2)}{2(1-\rho^2)}}
\sum_{n=0}^\infty\sum_{k=0}^{2n}\binom{2n}{k}
\frac{u^{2n-k}|u|^{k-n}(\mu_1-\rho\mu_2)^k(\mu_2-\rho\mu_1)^{2n-k}}{\pi\,(2n)!\,(1-\rho^2)^{2n+1/2}}
K_{k-n}\!\Big(\frac{|u|}{1-\rho^2}\Big).
\]
For $\Qs=x_1x_2$ with $(x_1,x_2)$ bivariate normal: $s=\sigma_1\sigma_2$ and $\mu_i\to\mu_i/\sigma_i$. Slow convergence for large $|\mu_i|$.

\fentry{Chi-square expansion (Ruben, 1962; Farebrother AS204, 1984)}{\cite{rubenProbabilityContentRegions1962}; \cite[\S4.2d]{mathaiQuadraticFormsRandom1992}; \cite{farebrotherAlgorithm204Distribution1984}}{fml:ruben}
\fset all $\omega_\ell>0$; $0<\beta<2\min_\ell\omega_\ell$.
\[
f(q)=\sum_{k=0}^\infty \frac{c_k}{\beta}\, f_{\chi^2_{\bar\nu+2k}}\!\Big(\frac q\beta\Big),\quad
F(q)=\sum_{k=0}^\infty c_k\,F_{\chi^2_{\bar\nu+2k}}\!\Big(\frac q\beta\Big),
\]
\fwhere
\[
c_0=e^{-\frac12\sum_\ell\delta_\ell^2}\prod_\ell\Big(\frac{\beta}{\omega_\ell}\Big)^{\nu_\ell/2},\fsep
c_k=\frac1{2k}\sum_{r=0}^{k-1}d_{k-r}c_r,\fsep
d_k=\sum_\ell\nu_\ell\Big(1-\frac\beta{\omega_\ell}\Big)^k+k\beta\sum_\ell\frac{\delta_\ell^2}{\omega_\ell}\Big(1-\frac\beta{\omega_\ell}\Big)^{k-1}.
\]
For $\beta\le\min\omega_\ell$: $c_k\ge0$, $\sum_kc_k=1$, and the truncation error of $F$ after $k=K$ is at most $1-\sum_{k\le K}c_k$. Ruben's choice: $\beta=2\omega_{\min}\omega_{\max}/(\omega_{\min}+\omega_{\max})$.

\fentry{Gamma-series expansion (Moschopoulos--Canada, 1984)}{\cite{moschopoulosDistributionFunctionLinear1984}}{fml:mosch}
\fset central, all $\omega_\ell>0$; $\omega_{\min}=\min_\ell\omega_\ell$, $\rho=\bar\nu/2$.
\[
F(q)=C\sum_{k=0}^\infty\eta_k\,G_{\rho+k}\!\Big(\frac{q}{2\omega_{\min}}\Big),\quad
f(q)=\frac{C}{2\omega_{\min}}\sum_{k=0}^\infty\eta_k\,g_{\rho+k}\!\Big(\frac{q}{2\omega_{\min}}\Big),
\]
\fwhere
\[
C=\prod_\ell\Big(\frac{\omega_{\min}}{\omega_\ell}\Big)^{\nu_\ell/2},\fsep
\gamma_k=\frac1k\sum_\ell\frac{\nu_\ell}{2}\Big(1-\frac{\omega_{\min}}{\omega_\ell}\Big)^k,\fsep
\eta_0=1,\fsep\eta_{k+1}=\frac{1}{k+1}\sum_{i=1}^{k+1}i\gamma_i\eta_{k+1-i}.
\]
Identical to \ref{fml:ruben} with $\beta=\omega_{\min}$, $\delta_\ell=0$.

\fentry{Indefinite noncentral Hermitian forms: residue series (Raphaeli, 1996)}{\cite[Eqs.~25,~32]{raphaeliDistributionNoncentralIndefinite1996}}{fml:raphaeli}
\fset Hermitian form (Conventions), $m_\ell\in\mathbb N$, $q>0$ (for $q<0$ apply to $-\Qs$).
\begin{align*}
f(q)&=-e^{-\sum_j\delta_j}\sum_{\ell:\lambda_\ell>0}(-\lambda_\ell)^{-m_\ell}e^{-q/\lambda_\ell}
\sum_{n=m_\ell-1}^\infty g_\ell^{(n)}(0;q)\,\frac{(-\beta_\ell)^{\,n-m_\ell+1}}{n!\,(n-m_\ell+1)!},\\
1-F(q)&=-e^{-\sum_j\delta_j}\sum_{\ell:\lambda_\ell>0}(-\lambda_\ell)^{-m_\ell}e^{-q/\lambda_\ell}
\sum_{n=m_\ell-1}^\infty \hat g_\ell^{(n)}(0;q)\,\frac{(-\beta_\ell)^{\,n-m_\ell+1}}{n!\,(n-m_\ell+1)!},
\end{align*}
\fwhere ($g^{(n)}$: $n$th derivative in $w$)
\[
\alpha_{\ell j}=1-\frac{\lambda_j}{\lambda_\ell},\fsep\beta_\ell=\frac{\delta_\ell}{\lambda_\ell},\fsep
g_\ell(w;q)=\exp\Big(-wq+\sum_{j\ne\ell}\frac{\delta_j}{\alpha_{\ell j}-\lambda_jw}\Big)\prod_{j\ne\ell}(\alpha_{\ell j}-\lambda_jw)^{-m_j},\fsep
\hat g_\ell(w;q)=\frac{\lambda_\ell\,g_\ell(w;q)}{1+\lambda_\ell w},
\]
computed recursively by
\begin{gather*}
g^{(n)}=\sum_{l=0}^{n-1}\binom{n-1}{l}g^{(l)}(\ln g)^{(n-l)}, \fsep (\ln g_\ell)^{(r)}(0)=-q\,\one\{r=1\}+\sum_{j\ne\ell}\Big[\frac{r!\,\lambda_j^r\delta_j}{\alpha_{\ell j}^{r+1}}+\frac{(r-1)!\,\lambda_j^r m_j}{\alpha_{\ell j}^r}\Big],\\
(\ln\hat g_\ell)^{(r)}(0)=(\ln g_\ell)^{(r)}(0)+(r-1)!(-\lambda_\ell)^r .
\end{gather*}
\fnote Raphaeli's components have variance $1/2$; the above is the same series for $z\sim\mathcal{CN}(0,1)$.

\fentry{Indefinite real forms (Provost--Rudiuk, 1996)}{\cite[Thms.~2.1--3.2]{provostExactDistributionIndefinite1996}}{fml:provost}
\fset $\Qs=\mathsf U-\mathsf V$ with $\mathsf U=\sum_{i=1}^{L_+}\lambda_i^+\chi^2_1(h_i^2)$, $\mathsf V=\sum_{j=1}^{L_-}\lambda_j^-\chi^2_1(g_j^2)$, $\lambda^\pm_i>0$ (repeat terms for $\nu>1$). Let $a_k^+$ ($a_v^-$) be the Ruben coefficients $c_k$ of \ref{fml:ruben} for $\mathsf U$ ($\mathsf V$) with parameter $\beta_+$ ($\beta_-$), and
\[
A_k=\frac{L_+}{2}+k,\fsep B_v=\frac{L_-}{2}+v,\fsep S=A_k+B_v,\fsep
\theta^+_k=\frac{a_k^+}{(2\beta_+)^{A_k}},\fsep\theta^-_v=\frac{a_v^-}{(2\beta_-)^{B_v}},\fsep
b=\frac1{2\beta_+}+\frac1{2\beta_-},\fsep\eta=\frac{\beta_-}{\beta_++\beta_-}.
\]
\begin{align*}
f(q)&=\sum_{k,v\ge0}\theta_k^+\theta_v^-\times
\begin{cases}\dfrac{q^{S-1}}{\Gamma(A_k)}e^{-q/(2\beta_+)}\,U(B_v,S,bq),& q>0,\\[2mm]
\dfrac{|q|^{S-1}}{\Gamma(B_v)}e^{-|q|/(2\beta_-)}\,U(A_k,S,b|q|),& q<0,\end{cases}\\
F(0)&=\sum_{k,v\ge0}a_k^+a_v^-\,I_{\eta}(A_k,B_v),\quad
F(q)=F(0)+\int_0^qf(x)\,\dd x .
\end{align*}
Provost--Rudiuk's Whittaker form follows from
\[
q^{S-1}e^{-q/(2\beta_+)}U(B,S,bq)=b^{-S/2}q^{S/2-1}e^{\gamma q}W_{\frac{A-B}2,\frac{S-1}2}(bq),\quad\gamma=\tfrac14\big(\beta_-^{-1}-\beta_+^{-1}\big).
\]

\fgroup{A.3\quad Numerical inversion}

\fentry{Gil-Pelaez inversion (1951); Imhof (1961)}{\cite{gil-pelaezNoteInversionTheorem1951}; \cite[Eqs.~3.2,~3.3]{imhofComputingDistributionQuadratic1961}}{fml:imhof}
\[
F(q)=\frac12-\frac1\pi\int_0^\infty\frac{\Im[e^{-\ii uq}\varphi(u)]}{u}\,\dd u\quad(\varphi\text{ from \ref{fml:mgf}}),\quad
F(q)=\frac12-\frac1\pi\int_0^\infty\frac{\sin\theta(u)}{u\,\rho(u)}\dd u,\quad
f(q)=\frac1{2\pi}\int_0^\infty\frac{\cos\theta(u)}{\rho(u)}\dd u,
\]
\fwhere
\[
\theta(u)=\frac12\sum_\ell\Big[\nu_\ell\arctan(\omega_\ell u)+\frac{\delta_\ell^2\omega_\ell u}{1+\omega_\ell^2u^2}\Big]-\frac{qu}2,\fsep
\rho(u)=\prod_\ell(1+\omega_\ell^2u^2)^{\nu_\ell/4}\exp\Big(\frac12\sum_\ell\frac{\delta_\ell^2\omega_\ell^2u^2}{1+\omega_\ell^2u^2}\Big).
\]

\fentry{Davies' algorithm (Davies, 1973; 1980)}{\cite{daviesNumericalInversionCharacteristic1973}; \cite{daviesAlgorithm155Distribution1980}}{fml:davies}
\fset general real form, including $\sigma Z$ and $c$; $\varphi$ from \ref{fml:mgf}. Numerical integration: midpoint rule with step $\Delta$ applied to Gil-Pelaez (\ref{fml:imhof}), truncated after $K$ terms:
\[
F(q)=\frac12-\sum_{k=0}^{K}\frac{\Im\big[\varphi\big((k+\frac12)\Delta\big)\,e^{-\ii(k+\frac12)\Delta q}\big]}{\pi(k+\frac12)}\;+\;e_D(\Delta)+e_T(K).
\]
Discretization error (exact aliasing identity of Davies, 1973) and its Chernoff bound, for any $t_-\in(t_{\min},0)$, $t_+\in(0,t_{\max})$:
\[
e_D=-\sum_{n\ge1}(-1)^n\Big[F\big(q-\tfrac{2\pi n}{\Delta}\big)-1+F\big(q+\tfrac{2\pi n}{\Delta}\big)\Big],\quad
|e_D|\le\frac{e^{K(t_-)-t_-q}\,e^{2\pi t_-/\Delta}}{1-e^{2\pi t_-/\Delta}}+\frac{e^{K(t_+)-t_+q}\,e^{-2\pi t_+/\Delta}}{1-e^{-2\pi t_+/\Delta}}.
\]
Truncation error, with $U=(K+\frac12)\Delta$ (since $|\varphi(u)|/u$ is decreasing):
\[
|e_T|\le\frac1\pi\int_U^\infty\frac{|\varphi(u)|}{u}\dd u
\le\frac{2}{\pi\bar\nu}\prod_\ell|2\omega_\ell U|^{-\nu_\ell/2}
\exp\Big(-\frac{\sigma^2U^2}{2}-\sum_\ell\frac{2\delta_\ell^2\omega_\ell^2U^2}{1+4\omega_\ell^2U^2}\Big).
\]
Davies chooses $\Delta$ to make $e_D$ negligible, then $K$ to make $e_T$ negligible; AS155 \cite{daviesAlgorithm155Distribution1980} uses sharper variants of the same two bounds.

\fentry{Mellin-transform inversion (Gardini et al., 2022)}{\cite[Eq.~9, Prop.~1]{gardiniMellinTransformManage2022}}{fml:gardini}
\fset all $\omega_\ell>0$; $c_k$ and $\beta$ as in \ref{fml:ruben}; $\alpha=\bar\nu/2$.
\[
\hat f(z)=(2\beta)^{z-1}\sum_{k=0}^\infty c_k\frac{\Gamma(z+\alpha+k-1)}{\Gamma(\alpha+k)}\ \ (\Re z>1-\alpha),\fsep
\hat F(z-1)=-\frac{\hat f(z)}{z-1},
\]
\[
f(q)\approx\frac{\Delta}{2\pi}\sum_{t=-T}^{T}q^{-z_t}\hat f_K(z_t),\fsep
F(q)\approx-\frac{\Delta}{2\pi}\sum_{t=-T}^{T}\frac{q^{1-z_t}\hat f_K(z_t)}{z_t-1},\fsep z_t=\gamma+\ii t\Delta,\ \ 1-\alpha<\gamma<1,
\]
$\hat f_K$: series truncated at $k=K$. The samples $\hat f_K(z_t)$ are reused for all $q$; truncation bounds: \cite[\S3]{gardiniMellinTransformManage2022}.

\fgroup{A.4\quad Approximations: moment matching, sequences of random variables, saddlepoint}

\fentry{Moment-matching surrogates (Satterthwaite, 1946; Pearson, 1959; Buckley--Eagleson, 1988; Wood, 1989; Liu et al., 2009; Zhang et al., 2022)}{\cite{satterthwaiteApproximateDistributionEstimates1946}; \cite{pearsonNoteApproximationDistribution1959}; \cite{buckleyApproximationDistributionQuadratic1988}; \cite{woodApproximationDistributionLinear1989}; \cite{liuNewChisquareApproximation2009}; \cite{zhangFastAccurateApproximation2022}}{fml:mm}
\fset $\omega_\ell>0$; $\kappa_j$ from \ref{fml:mgf}; independent $\mathsf G_i\sim\text{Gamma}(\alpha_i,1)$. Surrogate random variable $\Rightarrow$ CDF.
\begin{align*}
&\text{Satterthwaite:}&&\Qs\approx a\,\chi^2_b,
&&a=\frac{\kappa_2}{2\kappa_1},\ b=\frac{2\kappa_1^2}{\kappa_2},
&&F(q)\approx F_{\chi^2_b}\Big(\frac qa\Big).\\
&\text{Pearson}\equiv\text{HBE:}&&\Qs\approx\kappa_1+\sqrt{\kappa_2}\,\frac{\chi^2_b-b}{\sqrt{2b}},
&&b=\frac{8\kappa_2^3}{\kappa_3^2},
&&F(q)\approx F_{\chi^2_b}\Big(b+\sqrt{2b}\,\frac{q-\kappa_1}{\sqrt{\kappa_2}}\Big).\\
&\text{Wood:}&&\Qs\approx\beta\,\frac{\mathsf G_1}{\mathsf G_2},
&&\text{see below},
&&F(q)\approx F_{F(2\alpha_1,2\alpha_2)}\Big(\frac{\alpha_2q}{\alpha_1\beta}\Big).\\
&\text{Liu et al.:}&&\Qs\approx\kappa_1+\sqrt{\kappa_2}\,\frac{\chi^2_l(\delta)-l-\delta}{\sqrt2\,a},
&&\text{see below},
&&F(q)\approx F_{\chi^2_l(\delta)}\Big(l+\delta+\sqrt2\,a\,\frac{q-\kappa_1}{\sqrt{\kappa_2}}\Big).\\
&\text{Zhang et al.:}&&\Qs\approx\kappa_1+\sqrt{\kappa_2}\,\frac{\mathsf G-\alpha^*}{\sqrt{\alpha^*}},
&&\alpha^*=\frac{9\kappa_2\kappa_3^2}{\kappa_4^2},
&&F(q)\approx G_{\alpha^*}\Big(\alpha^*+\sqrt{\alpha^*}\,\frac{q-\kappa_1}{\sqrt{\kappa_2}}\Big).
\end{align*}
Wood:
\[
r_1=4\kappa_1\kappa_2^2+\kappa_3(\kappa_2-\kappa_1^2),\fsep r_2=\kappa_1\kappa_3-2\kappa_2^2,\fsep\beta=\frac{r_1}{r_2},\fsep
\alpha_1=\frac{2\kappa_1(\kappa_1\kappa_3+\kappa_1^2\kappa_2-\kappa_2^2)}{r_1},\fsep\alpha_2=3+\frac{2\kappa_2(\kappa_2+\kappa_1^2)}{r_2}.
\]
Liu et al.:
\begin{gather*}
s_1=\frac{\kappa_3}{\sqrt8\,\kappa_2^{3/2}},\fsep
s_2=\frac{\kappa_4}{12\kappa_2^2};\\
s_1^2>s_2:\ a=\big(s_1-\sqrt{s_1^2-s_2}\big)^{-1},\ \delta=s_1a^3-a^2,\ l=a^2-2\delta;\fsep
s_1^2\le s_2:\ a=s_1^{-1},\ \delta=0,\ l=s_1^{-2}.
\end{gather*}
In Zhang et al., $\mathsf G\sim\text{Gamma}(\alpha^*,1)$. Pearson in shifted form: $\Qs\approx a\chi^2_b+c$ with $a=\kappa_3/(4\kappa_2)$, $c=\kappa_1-2\kappa_2^2/\kappa_3$. Zhang's $\alpha^*$ makes the gamma surrogate match the ratio skewness/excess kurtosis of $\Qs$.

\fentry{Gamma-mixture moment matching (Lindsay--Pilla--Basak, 2000)}{\cite{lindsayMomentBasedApproximationsDistributions2000}; \cite{2016-Bodenham-ComparisonofEfficientApproximationsForWeightedSum}}{fml:lindsay}
\fset $\omega_\ell>0$; raw moments $\mu_r$, $r\le2p$, from \ref{fml:mgf}. Surrogate: $p$-component gamma mixture with common shape $1/\lambda$, component means $\theta_i$ (variance $\lambda\theta_i^2$):
\[
\Qs\approx\mathsf G_I,\quad\Prb(I=i)=\pi_i,\quad\mathsf G_i\sim\text{Gamma}\big(\tfrac1\lambda,\lambda\theta_i\big)
\quad\Rightarrow\quad F(q)\approx\sum_{i=1}^p\pi_i\,G_{1/\lambda}\Big(\frac{q}{\lambda\theta_i}\Big).
\]
\begin{enumerate}[nosep,leftmargin=*]
\item Pseudomoments and their Hankel matrix:
\[
\delta^*_r(\lambda)=\frac{\mu_r}{\prod_{j=0}^{r-1}(1+j\lambda)},\fsep\boldsymbol\Delta_p(\lambda)=\big[\delta^*_{i+j}(\lambda)\big]_{i,j=0}^{p}.
\]
\item $\hat\lambda$ = smallest positive root of $\det\boldsymbol\Delta_p(\lambda)=0$.
\item $\theta_1,\dots,\theta_p$ = roots in $t$ of $\det\boldsymbol\Delta_p(\hat\lambda)$ with its last row replaced by $(1,t,\dots,t^p)$.
\item $\boldsymbol\pi$ solves the Vandermonde system $\sum_{i=1}^p\pi_i\theta_i^r=\delta^*_r(\hat\lambda)$, $r=0,\dots,p-1$.
\end{enumerate}

\fentry{Confluent approximation, Hermitian forms (Ram\'irez-Espinosa et al., 2019)}{\cite[Eqs.~20,~24]{ramirez-espinosaNewApproachStatistical2019}}{fml:re1}
\fset Hermitian form with any multiplicities $m_\ell$ (Conventions). Rotating each eigenspace so that its noncentrality sits in one component, the confluent surrogate $\Qs_r\overset{d}{\to}\Qs$ ($r\to\infty$) has the rational MGF
\[
M_{\Qs_r}(t)=\prod_{\ell=1}^L(1-\lambda_\ell t)^{\,r-m_\ell}\,\big(1-\tilde\lambda_\ell t\big)^{-r},\quad\tilde\lambda_\ell=\lambda_\ell\Big(1+\frac{\delta_\ell}{r}\Big),
\]
since $[(1-\lambda t)/(1-\tilde\lambda t)]^r\to\exp\big(\lambda\delta t/(1-\lambda t)\big)$. Let $\beta_1,\dots,\beta_P$ be the distinct poles of $M_{\Qs_r}$, with orders $n_p$ ($\tilde\lambda_\ell$ has order $r$; $\lambda_\ell$ has order $m_\ell-r$ when $m_\ell>r$; equal values merge). Then
\[
M_{\Qs_r}(t)=\sum_{p=1}^P\sum_{k=1}^{n_p}\frac{B_{pk}}{(1-\beta_pt)^{k}},\quad
B_{pk}=\frac{1}{(n_p-k)!}\frac{\dd^{\,n_p-k}}{\dd w^{\,n_p-k}}\Big[w^{n_p}M_{\Qs_r}\Big(\frac{1-w}{\beta_p}\Big)\Big]_{w=0},
\]
and $f_{\Qs_r},F_{\Qs_r}$ are the formulae of \ref{fml:pfd} with $(A_{\ell k},\lambda_\ell,m_\ell)\to(B_{pk},\beta_p,n_p)$. Exact when all $\delta_\ell=0$.

\fentry{Gamma-scaled approximation, positive forms (Ram\'irez-Espinosa et al., 2019)}{\cite[Eqs.~16,~17]{ramirez-espinosaNewApproximationDistribution2019}}{fml:re2}
\fset $\omega_\ell>0$; surrogate $\Qs_m=\Qs/\xi_m$, $\xi_m\sim\text{Gamma}\big(m,\frac1{m-1}\big)$ independent of $\Qs$; $q>0$; $M$, $K$ from \ref{fml:mgf}.
\[
f(q)\approx\frac{(m-1)^m}{q^{m+1}\Gamma(m)}M\Big(\frac{1-m}{q}\Big)D_m\Big(\frac{1-m}{q}\Big),\quad
F(q)\approx M\Big(\frac{1-m}{q}\Big)\sum_{k=0}^{m-1}\frac{(m-1)^k}{q^k\,k!}D_k\Big(\frac{1-m}{q}\Big),
\]
\fwhere $D_k=M^{(k)}/M$, computed by
\[
D_0=1,\fsep D_k=\sum_{j=0}^{k-1}\binom{k-1}{j}K^{(k-j)}D_j,\fsep
K^{(r+1)}(s)=2^rr!\sum_\ell\omega_\ell^{r+1}\frac{\nu_\ell(1-2\omega_\ell s)+(r+1)\delta_\ell^2}{(1-2\omega_\ell s)^{r+2}}.
\]

\fentry{Polynomially adjusted gamma densities, indefinite forms (Ha, 2013)}{\cite{haAccurateApproximationDistribution2013}}{fml:ha}
\fset $\Qs=\Qs_1-\Qs_2$, with $\Qs_1,\Qs_2$ the positive and negative parts of the effective form (independent, positive definite). Each $\Qs_i$ is replaced by $\Qs_i^{(d)}$ with density
\[
f_{\Qs_i^{(d)}}(x)=\frac1{\beta_i}g_{\nu_i}\Big(\frac{x}{\beta_i}\Big)\sum_{k=0}^d\xi_{ik}\Big(\frac{x}{\beta_i}\Big)^k\quad(x>0),
\]
where $\xi_{i0},\dots,\xi_{id}$ solve the linear system $\E\big[(\Qs_i^{(d)})^j\big]=\E\big[\Qs_i^j\big]$, $j=0,\dots,d$ (moments of $\Qs_i$ from \ref{fml:mgf} applied to $\Qs_i$; base parameters $\nu_i,\beta_i$ as chosen in \cite{haAccurateApproximationDistribution2013}). Then
\[
f_{\Qs}(q)\approx\int_{\max(0,-q)}^\infty f_{\Qs_1^{(d)}}(q+y)\,f_{\Qs_2^{(d)}}(y)\,\dd y .
\]

\fentry{Saddlepoint approximations (Daniels, 1954; Lugannani--Rice, 1980; Barndorff-Nielsen / Kuonen, 1999)}{\cite{1954-Daniels-SaddlepointApproximationsInStatistics}; \cite{1980-Lugannani-SaddlepointApproximationForTheDistributionOfTheSum}; \cite{kuonenSaddlepointApproximationsDistributions1999}; \cite[Eq.~1.21]{2007-Butler-saddlepointAapproximationsWithApplicationst}}{fml:spa}
$K$ from \ref{fml:mgf}; $\hat t\in(t_{\min},t_{\max})$ solves $K'(\hat t)=q$;
\[
w=\sgn(\hat t)\sqrt{2\big(\hat tq-K(\hat t)\big)},\fsep v=\hat t\sqrt{K''(\hat t)}.
\]
\[
f(q)\approx\frac{e^{K(\hat t)-\hat tq}}{\sqrt{2\pi K''(\hat t)}},\fsep
F(q)\overset{\text{LR}}{\approx}\Phi(w)+\phi(w)\Big(\frac1w-\frac1v\Big),\fsep
F(q)\overset{\text{BN}}{\approx}\Phi\Big(w+\frac1w\ln\frac vw\Big),\fsep
F(\kappa_1)\overset{\text{LR}}{\approx}\frac12+\frac{K'''(0)}{6\sqrt{2\pi}\,K''(0)^{3/2}} .
\]

\fentry{Pole-absorbed saddlepoint (Al-Naffouri et al., 2016)}{\cite[Eqs.~41,~46]{al-naffouriDistributionIndefiniteQuadratic2016}}{fml:spanaff}
\fset any single form; $K$, $t_{\min}$, $t_{\max}$ from \ref{fml:mgf}. $\tau_0$ solves $K'(\tau)-q-1/\tau=0$ (unique on each side of $0$, as $\hat K''=K''+\tau^{-2}>0$).
\[
F(q)\approx\frac{e^{K(\tau_0)-q\tau_0}}{|\tau_0|\sqrt{2\pi\big(K''(\tau_0)+\tau_0^{-2}\big)}}\ \ \text{for }\tau_0\in(t_{\min},0)\ \text{(head)};
\]
\[
1-F(q)\approx\frac{e^{K(\tau_0)-q\tau_0}}{|\tau_0|\sqrt{2\pi\big(K''(\tau_0)+\tau_0^{-2}\big)}}\ \ \text{for }\tau_0\in(0,t_{\max})\ \text{(tail)}.
\]
Equivalently $e^{\hat K(\tau_0)}/\sqrt{2\pi\hat K''(\tau_0)}$ with $\hat K(t)=K(t)-qt-\ln|t|$.

\fentry{Leading-eigenvalue reduction with moment-matched remainder (Chen--Lumley, 2019)}{\cite[Eq.~2]{chenNumericalEvaluationMethods2019}}{fml:chenlumley}
\fset central, $\omega_1\ge\omega_2\ge\dots\ge\omega_n>0$, $\nu_\ell=1$.
\[
\Qs\approx\sum_{i=1}^k\omega_i\chi^2_1+a_k\chi^2_{d_k},\fsep a_k=\frac{S_{2,k}}{S_{1,k}},\fsep d_k=\frac{S_{1,k}^2}{S_{2,k}},\fsep S_{r,k}=\sum_{i>k}\omega_i^r,
\]
preserving mean and variance; evaluate with \ref{fml:spa} or \ref{fml:spanaff}.

\fpart{B.\texorpdfstring{\quad}{ }Ratios of quadratic forms}
\fgroup{B.1\quad General real and complex ratios}
\fset $\mathsf R=\mathsf N/\mathsf D$, $\mathsf N=\mathbf x^T\mathbf A\mathbf x$, $\mathsf D=\mathbf x^T\mathbf B\mathbf x$, $\mathbf B\succeq0$, $\mathsf D>0$ a.s.; real forms whitened to $\mathbf x\sim\mathcal N(\boldsymbol\mu,\mathbf I_N)$. Throughout Part B:
\[
\mathbf C_r:=\mathbf A-r\mathbf B,\quad\Qs_r:=\mathbf x^T\mathbf C_r\mathbf x\quad(\text{an indefinite single form, parameter } r).
\]

\fentry{Reduction to an indefinite form; transformation integrals (Mathai--Provost, 1992)}{\cite[Thm.~5.4.9]{mathaiQuadraticFormsRandom1992}; \cite{brodaEvaluatingtheDensity2009}}{fml:ratiored}
\[
F_{\mathsf R}(r)=\Prb[\Qs_r\le0]=F_{\Qs_r}(0),\fsep
f_{\mathsf R}(r)=\int_0^\infty t\,f_{\mathsf N,\mathsf D}(rt,t)\,\dd t,\fsep
F_{\mathsf R}(r)=\int_0^\infty\!\!\int_0^{rt}f_{\mathsf N,\mathsf D}(x,t)\,\dd x\,\dd t\ \ (\mathsf N\ge0).
\]
Any method of Part A applies to $\Qs_r$ (eigenvalues of $\mathbf C_r$, shifts from $\boldsymbol\mu$); e.g.\ \ref{fml:imhof}, \ref{fml:davies} for $F_{\mathsf R}$ and \ref{fml:spa} for Butler's saddlepoint CDF.

\fentry{Existence and integral representation of moments (Magnus, 1986; Roberts, 1995; Bao--Kan, 2013)}{\cite{magnusExactMomentsRatio1986}; \cite{robertsExistenceMomentsRatios1995}; \cite{baoMomentsRatiosQuadratic2013}}{fml:ratiomom}
\fset $\mathbf B=\mathbf P_1\mathbf D_1\mathbf P_1^T$ ($\mathbf D_1\succ0$, rank $r_B$), $\mathbf P_2$ a basis of $\ker\mathbf B$, $p\in\mathbb N$. $\E\mathsf R^p$ exists iff
\[
\mathbf P_2^T\mathbf A\mathbf P_2\ne\mathbf0:\ 2p<r_B;\fsep
\mathbf P_2^T\mathbf A\mathbf P_2=\mathbf0,\ \mathbf P_1^T\mathbf A\mathbf P_2\ne\mathbf0:\ p<r_B;\fsep
\mathbf P_2^T\mathbf A\mathbf P_2=\mathbf P_1^T\mathbf A\mathbf P_2=\mathbf0:\ \text{always}.
\]
Then (central case $\boldsymbol\mu=\mathbf0$, $\mathbf z\sim\mathcal N(\mathbf0,\mathbf I_N)$)
\[
\E\mathsf R^p=\frac{1}{\Gamma(p)}\int_0^\infty t^{p-1}\,\E\big[\mathsf N^pe^{-t\mathsf D}\big]\dd t,\fsep
\E\big[\mathsf N^pe^{-t\mathsf D}\big]=|\mathbf I+2t\mathbf B|^{-1/2}\,\E\big[(\mathbf z^T\mathbf C_t\mathbf z)^p\big],\fsep
\mathbf C_t=(\mathbf I+2t\mathbf B)^{-\frac12}\mathbf A(\mathbf I+2t\mathbf B)^{-\frac12},
\]
with $\E(\mathbf z^T\mathbf C_t\mathbf z)^p$ from the moment recursion of \ref{fml:mgf} using $\kappa_j=2^{j-1}(j-1)!\tr\mathbf C_t^j$. Noncentral case and series representation: \cite{baoMomentsRatiosQuadratic2013}.

\fentry{Ratio density by numerical inversion (Geary, 1944; Broda--Paolella, 2009)}{\cite[Eq.~5]{brodaEvaluatingtheDensity2009}}{fml:broda}
\[
f_{\mathsf R}(r)=\frac1\pi\int_0^\infty\Re\,\psi_r(u)\,\dd u=\frac1\pi\int_0^\infty\Im\Big[\frac{\partial\phi(t_1,t_2)}{\partial t_2}\Big]_{t_1=u,\,t_2=-ru}\dd u,
\quad \phi(t_1,t_2)=\E e^{\ii(t_1\mathsf N+t_2\mathsf D)},
\]
\fwhere ($c_j$: eigenvalues of $\mathbf C_r$; principal roots taken factorwise)
\[
\mathbf W_u=(\mathbf I-2\ii u\mathbf C_r)^{-1},
\]
\[
\psi_r(u)=\E\big[\mathsf De^{\ii u\Qs_r}\big]=\big[\tr(\mathbf B\mathbf W_u)+\boldsymbol\mu^T\mathbf W_u\mathbf B\mathbf W_u\boldsymbol\mu\big]\prod_j(1-2\ii uc_j)^{-1/2}\,\exp\Big(-\frac{\boldsymbol\mu^T\boldsymbol\mu}2+\frac{\boldsymbol\mu^T\mathbf W_u\boldsymbol\mu}2\Big).
\]

\fentry{Saddlepoint density of a ratio (Daniels, 1954; Butler, 2007)}{\cite{1954-Daniels-SaddlepointApproximationsInStatistics}; \cite[\S12]{2007-Butler-saddlepointAapproximationsWithApplicationst}}{fml:ratiospa}
\[
f_{\mathsf R}(r)\approx\frac{J_r(\hat s)\,e^{K_r(\hat s)}}{\sqrt{2\pi K_r''(\hat s)}},\quad K_r'(\hat s)=0,\quad F_{\mathsf R}(r)\approx\text{LR of \ref{fml:spa} applied to }K_r\text{ at }q=0,
\]
\fwhere
\[
K_r(s)=\ln\E e^{s\Qs_r},\fsep\mathbf W_s=(\mathbf I-2s\mathbf C_r)^{-1},\fsep
J_r(s)=\frac{\E[\mathsf De^{s\Qs_r}]}{\E e^{s\Qs_r}}=\tr(\mathbf B\mathbf W_s)+\boldsymbol\mu^T\mathbf W_s\mathbf B\mathbf W_s\boldsymbol\mu .
\]

\fentry{Exact CDF of a real ratio (Forchini, 2005)}{\cite[Eq.~19]{ForchiniDistributionofRatioofQF2005}}{fml:forchini}
\fset real; $\mathbf C_r$ has $n_1>0$ positive eigenvalues $\boldsymbol\Sigma_1=\diag(\cdot)$ and $n_2>0$ negative eigenvalues $-\boldsymbol\Sigma_2$, with corresponding mean blocks $\boldsymbol\mu_1,\boldsymbol\mu_2$ in the eigenbasis (so $F_{\mathsf R}(r)=\Prb[\mathbf x_1^T\boldsymbol\Sigma_1\mathbf x_1\le\mathbf x_2^T\boldsymbol\Sigma_2\mathbf x_2]$, $\mathbf x_i\sim\mathcal N(\boldsymbol\mu_i,\mathbf I_{n_i})$). Let
\[
\boldsymbol\Sigma_i^{*-1}=\frac{\boldsymbol\Sigma_i^{-1}}{\tr\boldsymbol\Sigma_1^{-1}+\tr\boldsymbol\Sigma_2^{-1}},\fsep
\mathbf E_i=\boldsymbol\Sigma_i^{*-1}-\big(\tr\boldsymbol\Sigma_i^{*-1}\big)\mathbf I_{n_i},\fsep
\mathbf V_i=\tfrac12\boldsymbol\Sigma_i^{*-1/2}\boldsymbol\mu_i\boldsymbol\mu_i^T\boldsymbol\Sigma_i^{*-1/2},\fsep s=\tfrac{n_1+n_2}{2}+i_1+j_1+i_2+j_2.
\]
\[
F_{\mathsf R}(r)=\frac{\Gamma(\frac{n_1+n_2}{2})\,e^{-\frac12(\|\boldsymbol\mu_1\|^2+\|\boldsymbol\mu_2\|^2)}}{\Gamma(\frac{n_2}{2})\Gamma(\frac{n_1}{2}+1)\,|\boldsymbol\Sigma_1^*|^{\frac12}|\boldsymbol\Sigma_2^*|^{\frac12}}
\sum_{i_1,j_1,i_2,j_2\ge0}\frac{(\frac12)_{j_1+i_1}(\frac12)_{j_2+i_2}(\frac{n_1+n_2}{2})_{i_1+j_1+i_2+j_2}}
{(\frac12)_{i_1}(\frac12)_{i_2}(\frac{n_1}2+1)_{i_1+j_1}(\frac{n_2}2)_{j_2+i_2}\,j_1!\,i_1!\,j_2!\,i_2!}
\]
\[
\times\,C^{[j_1],[i_1]}_{[j_1+i_1]}(\mathbf E_1,\mathbf V_1)\,C^{[j_2],[i_2]}_{[j_2+i_2]}(\mathbf E_2,\mathbf V_2)\;
{}_2F_1\Big(s,1;\tfrac{n_1}{2}+i_1+j_1+1;\tr\boldsymbol\Sigma_1^{*-1}\Big),
\]
$C^{[j],[i]}_{[j+i]}$: top-order invariant polynomials of Davis (1979). Exactness checked in the scalar case $n_1=n_2=1$ (where $\mathbf E_i=\mathbf0$). This corrects two misprints in \cite[Eq.~19]{ForchiniDistributionofRatioofQF2005}: the spurious prefactor $\pi^{(n_1+n_2)/2}$ and the exponent $-\frac12\boldsymbol\mu_i^T\boldsymbol\Sigma_i^{-1/2}\boldsymbol\mu_i$ (which must be $-\frac12\|\boldsymbol\mu_i\|^2$); the corrected form agrees with Forchini's own Eq.~(21). Convergence is slow (\cite{ForchiniDistributionofRatioofQF2005}: $\sim$100 terms for $F(1,9)$).

\fgroup{B.2\quad Ratios of complex squared moduli (Table~\ref{tab:QFRatio_real_complex_summary})}

\fentry{Two squared moduli, general correlated noncentral case (covers Nadimi et al., 2018; Nadarajah--Kwong, 2018; Gu, 2020; Yan--Ren, 2016)}{Table~\ref{tab:QFRatio_real_complex_summary}, 1C: \cite{nadimiRatioIndependentComplex2018}, \cite{nadarajahNoteRatioIndependent2018}, \cite{guQuotientCentralizedNoncentralized2020}, \cite{yanCircularlysymmetricComplexNormal2016}}{fml:ratio1c}
\fset $\mathbf x\sim\mathcal{CN}_2(\boldsymbol\mu,\boldsymbol\Sigma)$, $\mathsf R=|x_1|^2/|x_2|^2$. Let
\begin{gather*}
\boldsymbol\Sigma=\mathbf L\mathbf L^H, \fsep \mathbf L^H\diag(1,-r)\,\mathbf L=\mathbf U\diag(\ell_1,\ell_2)\mathbf U^H\ (\ell_1>0>\ell_2),\\
\mathbf h=\mathbf U^H\mathbf L^{-1}\boldsymbol\mu, \fsep c=\frac{|\ell_2|}{\ell_1}, \fsep \alpha=\sqrt{\frac{2c|h_2|^2}{1+c}}, \fsep \beta=\sqrt{\frac{2|h_1|^2}{1+c}} .
\end{gather*}
\[
F_{\mathsf R}(r)=Q_1(\alpha,\beta)-\frac{1}{1+c}\,e^{-\frac{\alpha^2+\beta^2}{2}}I_0(\alpha\beta).
\]
PDFs of the special cases: independent components, \ref{fml:ratioindep} with $K=L=1$; zero means, \ref{fml:ratiocorr} with $N=1$.

\fentry{Independent sums of squared moduli: doubly noncentral $F$ (Simon--Alouini, 2001)}{Table~\ref{tab:QFRatio_real_complex_summary}, 3C: \cite[Eqs.~4,~8,~9]{simonDifferenceTwoChisquare2001}}{fml:ratioindep}
\fset $\mathsf R=\sum_{i=1}^K|x_i|^2\big/\sum_{i=1}^L|y_i|^2$, all independent, $x_i\sim\mathcal{CN}(\mu_{x,i},\sigma_x^2)$, $y_i\sim\mathcal{CN}(\mu_{y,i},\sigma_y^2)$;
\[
\eta_x=\frac{\sum_i|\mu_{x,i}|^2}{\sigma_x^2},\fsep\eta_y=\frac{\sum_i|\mu_{y,i}|^2}{\sigma_y^2},\fsep c=\frac{\sigma_x^2}{\sigma_y^2},\fsep\pi_j(\eta)=\frac{e^{-\eta}\eta^j}{j!}.
\]
\[
f_{\mathsf R}(r)=\sum_{j,k\ge0}\pi_j(\eta_x)\pi_k(\eta_y)\frac{(r/c)^{K+j-1}}{c\,B(K+j,L+k)\,(1+r/c)^{K+L+j+k}},\fsep
F_{\mathsf R}(r)=\sum_{j,k\ge0}\pi_j(\eta_x)\pi_k(\eta_y)\,I_{\frac{r}{r+c}}(K+j,L+k).
\]

\fentry{Correlated central sums of squared moduli (Mao--Todd, 2012)}{Table~\ref{tab:QFRatio_real_complex_summary}, 2C: \cite[Eq.~16]{maoModelQuantifyingUncertainty2012}; 1C with $\boldsymbol\mu=\mathbf0$: \cite{yanCircularlysymmetricComplexNormal2016}}{fml:ratiocorr}
\fset pairs $(x_i,y_i)\overset{\text{iid}}{\sim}\mathcal{CN}_2\Big(\mathbf0,\begin{bmatrix}\sigma_x^2&\rho\sigma_x\sigma_y\\ \bar\rho\sigma_x\sigma_y&\sigma_y^2\end{bmatrix}\Big)$, $i=1,\dots,N$; $\mathsf R=\sum_i|x_i|^2/\sum_i|y_i|^2$; $c=\sigma_x^2/\sigma_y^2$.
\[
f_{\mathsf R}(r)=\frac{\Gamma(2N)}{\Gamma(N)^2}(1-|\rho|^2)^N\frac{c^Nr^{N-1}(c+r)}{\big[(c+r)^2-4|\rho|^2cr\big]^{N+1/2}},\quad r>0.
\]

\fentry{Ratio of central Hermitian forms (Al-Naffouri et al., 2016)}{Table~\ref{tab:QFRatio_real_complex_summary}, 4C: \cite{al-naffouriDistributionIndefiniteQuadratic2016}}{fml:ratiocentral}
\fset $\mathbf x\sim\mathcal{CN}(\mathbf0,\boldsymbol\Sigma)$; $\lambda_\ell(r),m_\ell(r)$: distinct eigenvalues/multiplicities of $\boldsymbol\Sigma^{1/2}\mathbf C_r\boldsymbol\Sigma^{1/2}$; $A_{\ell k}(r)$ from \ref{fml:pfd}.
\[
F_{\mathsf R}(r)=\sum_{\ell:\,\lambda_\ell(r)<0}\ \sum_{k=1}^{m_\ell(r)}A_{\ell k}(r).
\]

\fpart{C.\texorpdfstring{\quad}{ }Quadratic multiforms}
\fgroup{C.1\quad Definitions and transforms}

\paragraph*{Quadratic multiforms}
Real: $\mathbf x\sim\mathcal N_N(\boldsymbol\mu,\boldsymbol\Sigma)$, symmetric $\mathbf A_m$; complex: proper $\mathbf x\sim\mathcal{CN}_N(\boldsymbol\mu,\boldsymbol\Sigma)$, Hermitian $\mathbf A_m$:
\[
\Qs_m=\mathbf x^T\mathbf A_m\mathbf x+\mathbf b_m^T\mathbf x+c_m\quad\text{(real)},\quad
\Qs_m=\mathbf x^H\mathbf A_m\mathbf x+\Re(\mathbf b_m^H\mathbf x)+c_m\quad\text{(complex)},\quad m=1,\dots,M,
\]
\[
\Qv=[\Qs_1,\dots,\Qs_M]^T,\quad F(\qv)=\Prb[\Qs_1\le q_1,\dots,\Qs_M\le q_M],\quad f(\qv)=\frac{\partial^MF(\qv)}{\partial q_1\cdots\partial q_M}.
\]

\paragraph*{Multi-chi-squares}
A multi-chi-square vector is the multiform obtained from $K$ independent replicas of an $M$-dimensional Gaussian vector by summing squared magnitudes coordinatewise.
\emph{Real.} Let $\mathbf y_1,\dots,\mathbf y_K\in\mathbb R^M$ be independent, $\mathbf y_k\sim\mathcal N_M(\boldsymbol\mu_k,\mathbf R)$, and $\mathbf Y=[\mathbf y_1,\dots,\mathbf y_K]\in\mathbb R^{M\times K}$. Then
\[
\Qs_j=\sum_{k=1}^Ky_{jk}^2=\mathbf x^T(\mathbf I_K\otimes\mathbf e_j\mathbf e_j^T)\,\mathbf x,\quad\mathbf x=\operatorname{vec}\mathbf Y\sim\mathcal N_{KM}(\operatorname{vec}\E\mathbf Y,\ \mathbf I_K\otimes\mathbf R),\quad
\Qv=\diag(\mathbf Y\mathbf Y^T),
\]
\[
\Qv\sim\chi^2_K(M,\mathbf R,\boldsymbol\Delta):\quad M\ \text{components},\ K\ \text{d.o.f.},\ \mathbf R\ \text{covariance},\ \boldsymbol\Delta=\sum_{k=1}^K\boldsymbol\mu_k\boldsymbol\mu_k^T=\E\mathbf Y\,\E\mathbf Y^T\ \text{noncentrality}.
\]
Marginals: $\Qs_j\sim R_{jj}\,\chi^2_K(\Delta_{jj}/R_{jj})$; central if $\boldsymbol\Delta=\mathbf0$; $\Qv/2$ is multivariate gamma $\Gamma_M(K/2,\mathbf R)$ when $\diag\mathbf R=\mathbf1$.
\emph{Complex.} The same with $\mathbf y_k\sim\mathcal{CN}_M(\boldsymbol\mu_k,\mathbf R)$, $\E[(\mathbf y_k-\boldsymbol\mu_k)(\mathbf y_k-\boldsymbol\mu_k)^H]=\mathbf R$:
\[
\Qs_j=\sum_{k=1}^K|y_{jk}|^2,\quad\Qv=\diag(\mathbf Y\mathbf Y^H),\quad\boldsymbol\Delta=\sum_{k=1}^K\boldsymbol\mu_k\boldsymbol\mu_k^H,\quad\Qv\sim\mathcal C\chi^2_K(M,\mathbf R,\boldsymbol\Delta),
\]
i.e.\ the diagonal of a complex (noncentral) Wishart matrix $\mathcal{CW}_M(K,\mathbf R,\boldsymbol\Delta)$; marginals $\Qs_j\sim\frac{R_{jj}}2\chi^2_{2K}(2\Delta_{jj}/R_{jj})$. In both cases $\boldsymbol\Phi:=\mathbf R^{-1}=[\phi_{ij}]$.

\fentry{Joint MGF and product moments (Mathai--Provost, 1992)}{\cite{mathaiQuadraticFormsRandom1992}; main-text (35)--(37)}{fml:mmgf}
\[
\mathbf A(\mathbf s)=\sum_ms_m\mathbf A_m,\fsep\mathbf b(\mathbf s)=\sum_ms_m\mathbf b_m,\fsep c(\mathbf s)=\sum_ms_mc_m,\fsep
\boldsymbol\Sigma=\mathbf B\mathbf B^T\ (\text{resp. }\mathbf B\mathbf B^H),\ \mathbf B\in\mathbb F^{N\times r},\ r=\operatorname{rank}\boldsymbol\Sigma.
\]
\begin{align*}
\text{real:}\quad M_{\Qv}(\mathbf s)&=\big|\mathbf I_r-2\mathbf B^T\mathbf A\mathbf B\big|^{-\frac12}
\exp\Big\{\boldsymbol\mu^T\mathbf A\boldsymbol\mu+\mathbf b^T\boldsymbol\mu+c+\tfrac12(2\mathbf A\boldsymbol\mu+\mathbf b)^T\mathbf B\big(\mathbf I_r-2\mathbf B^T\mathbf A\mathbf B\big)^{-1}\mathbf B^T(2\mathbf A\boldsymbol\mu+\mathbf b)\Big\},\\
\text{complex:}\quad M_{\Qv}(\mathbf s)&=\big|\mathbf I_r-\mathbf B^H\mathbf A\mathbf B\big|^{-1}
\exp\Big\{\boldsymbol\mu^H\mathbf A\boldsymbol\mu+\Re(\mathbf b^H\boldsymbol\mu)+c+\big(\mathbf A\boldsymbol\mu+\tfrac12\mathbf b\big)^H\mathbf B\big(\mathbf I_r-\mathbf B^H\mathbf A\mathbf B\big)^{-1}\mathbf B^H\big(\mathbf A\boldsymbol\mu+\tfrac12\mathbf b\big)\Big\},
\end{align*}
on the domains $\mathbf I_r-2\mathbf B^T\mathbf A\mathbf B\succ0$ resp.\ $\mathbf I_r-\mathbf B^H\mathbf A\mathbf B\succ0$ (with $\mathbf A=\mathbf A(\mathbf s)$ etc.). For $\boldsymbol\Sigma\succ0$ these equal main-text (35), (36).
\[
\E\prod_{m=1}^M\Qs_m^{k_m}=\frac{\partial^{k_1+\dots+k_M}M_{\Qv}(\mathbf s)}{\partial s_1^{k_1}\cdots\partial s_M^{k_M}}\Big|_{\mathbf s=\mathbf0}.
\]

\fentry{Multi-chi-square and multivariate gamma MGFs (Krishnamoorthy--Parthasarathy, 1951)}{main-text (39), (42); \cite{krishnamoorthyMultivariateGammaTypeDistribution1951}; \cite{royenNoteExistenceMultivariate2016}}{fml:mchimgf}
$\mathbf S=\diag(s_1,\dots,s_M)$:
\[
\chi^2_K(M,\mathbf R,\boldsymbol\Delta):\ M_{\Qv}(\mathbf s)=|\mathbf I-2\mathbf S\mathbf R|^{-K/2}\etr\{\mathbf S(\mathbf I-2\mathbf R\mathbf S)^{-1}\boldsymbol\Delta\},
\]
\[
\mathcal C\chi^2_K(M,\mathbf R,\boldsymbol\Delta):\ M_{\Qv}(\mathbf s)=|\mathbf I-\mathbf S\mathbf R|^{-K}\etr\{\mathbf S(\mathbf I-\mathbf R\mathbf S)^{-1}\boldsymbol\Delta\}.
\]
Multivariate gamma: $K/2\to p\in\mathbb R_+$; the central case exists for all $2p>\lfloor(M-1)/2\rfloor$ \cite{royenNoteExistenceMultivariate2016}.

\fgroup{C.2\quad Structured multiforms}

\fentry{Simultaneously diagonalizable central forms (Al-Naffouri et al., 2016)}{\cite{al-naffouriDistributionIndefiniteQuadratic2016}; Appendix~\ref{subsec:RealSimDiagCase}}{fml:simdiag}
\fset central forms $\Qs_m=\sum_n\lambda_{mn}|z_n|^2$ (complex) or $\sum_n\lambda_{mn}z_n^2$ (real), i.e.\ all $\boldsymbol\Sigma^{1/2}\mathbf A_m\boldsymbol\Sigma^{1/2}$ share one eigenbasis; $\boldsymbol\lambda_n=[\lambda_{1n},\dots,\lambda_{Mn}]^T$.
\[
\text{complex: }M_{\Qv}(\mathbf s)=\prod_{n=1}^N\big(1-\mathbf s^T\boldsymbol\lambda_n\big)^{-1},\quad
\text{real: }M_{\Qv}(\mathbf s)=\prod_{n=1}^N\big(1-2\mathbf s^T\boldsymbol\lambda_n\big)^{-1/2}.
\]
The real MGF is rational (hence invertible by multivariate partial fractions) iff every distinct vector $\boldsymbol\lambda_n$ has even multiplicity.

\fentry{Laguerre expansion for \emph{simultaneously diagonalizable} central PSD forms (Laverny et al., 2021)}{\cite[Eq.~3, Algs.~1--2]{lavernyEstimationMultivariateGeneralized2021}}{fml:laverny}
\fset \textbf{applies only to simultaneously diagonalizable forms} (\ref{fml:simdiag}): $\Qs_j=\sum_{i=1}^N\lambda_{ji}z_i^2$, $z_i\overset{\text{iid}}{\sim}\mathcal N(0,1)$, $\lambda_{ji}\ge0$, $\boldsymbol\Lambda=[\boldsymbol\lambda_1,\dots,\boldsymbol\lambda_N]\in\mathbb R_+^{M\times N}$ of rank $M$ (a multivariate gamma convolution). No CDF is given in \cite{lavernyEstimationMultivariateGeneralized2021}.
\[
f_{\Qv}(\qv)=\sum_{\mathbf k\in\mathbb N_0^M}a_{\mathbf k}\prod_{j=1}^M\varphi_{k_j}(q_j),\fsep
\varphi_k(x)=\sqrt2\,e^{-x}\sum_{\ell=0}^k\binom k\ell\frac{(-2x)^\ell}{\ell!},\fsep
a_{\mathbf k}=2^{M/2}\sum_{\boldsymbol\ell\le\mathbf k}\binom{\mathbf k}{\boldsymbol\ell}\frac{(-2)^{|\boldsymbol\ell|}}{\boldsymbol\ell!}\mu_{\boldsymbol\ell},
\]
\fwhere $\mu_{\mathbf k}=\E[\Qv^{\mathbf k}e^{-\mathbf 1^T\Qv}]$ follow from
\begin{gather*}
\mu_{\mathbf0}=\prod_{i=1}^N(1+2|\boldsymbol\lambda_i|)^{-1/2}, \fsep \mu_{\mathbf k}=\sum_{\boldsymbol\ell\le\mathbf p}\binom{\mathbf p}{\boldsymbol\ell}\mu_{\boldsymbol\ell}\kappa_{\mathbf k-\boldsymbol\ell}\ \ (\mathbf p=\mathbf k-\mathbf e_d,\ d=\min\{j:k_j\ne0\}),\\
\kappa_{\mathbf k}=\frac{(|\mathbf k|-1)!}{2}\sum_{i=1}^N\tilde{\mathbf s}_i^{\mathbf k}, \fsep \tilde{\mathbf s}_i=\frac{2\boldsymbol\lambda_i}{1+2|\boldsymbol\lambda_i|},
\end{gather*}
$|\boldsymbol\lambda_i|=\mathbf1^T\boldsymbol\lambda_i$, $|\mathbf k|=\sum_jk_j$, $\mathbf a^{\mathbf k}=\prod_ja_j^{k_j}$, $\mathbf k!=\prod_jk_j!$, $\binom{\mathbf k}{\boldsymbol\ell}=\prod_j\binom{k_j}{\ell_j}$. \emph{(transcribed)}

\fentry{Real and imaginary parts of a sum of squared complex Gaussians (Tavares--Tavares, 2007)}{\cite[Eqs.~4,~6,~7]{tavaresStatisticsSumSquared2007}}{fml:tavares}
\fset $\Qs_1+\ii\Qs_2=\sum_{j=1}^nZ_j^2$, independent $Z_j\sim\mathcal{CN}(\mu_j,2\sigma^2)$ with $\Re Z_j\perp\Im Z_j$;
\[
\gamma=\frac1{2\sigma^2},\fsep P=\frac1n\sum_{j=1}^n|\mu_j|^2,\fsep M_1+\ii M_2=\sum_{j=1}^n\mu_j^2 .
\]
\[
f(q_1,q_2)=\frac{\gamma^2}{2\pi}\int_0^\infty\frac{u}{(1+u^2)^{n/2}}e^{-\frac{\gamma nPu^2}{1+u^2}}
J_0\Big(u\gamma\sqrt{\big(q_1-\tfrac{M_1}{1+u^2}\big)^2+\big(q_2-\tfrac{M_2}{1+u^2}\big)^2}\Big)\dd u .\quad\emph{(transcribed)}
\]

\fentry{Joint distribution of a quadratic and a linear form (Sch\"one--Schmid, 2000)}{\cite[Thm.~2.1]{schoneJointDistributionQuadratic2000}}{fml:schone}
\fset $\Qs_1=\mathbf x^T\mathbf A\mathbf x$, $\Qs_2=\mathbf b^T\mathbf x$, $\mathbf x\sim\mathcal N(\mathbf0,\boldsymbol\Sigma)$; nonzero eigenvalues $\lambda_1\ge\dots\ge\lambda_p>0$ of $\boldsymbol\Sigma^{1/2}\mathbf A\boldsymbol\Sigma^{1/2}$ with eigenbasis $\mathbf P$; $\mathbf P^T\boldsymbol\Sigma^{1/2}\mathbf b=[\mathbf u;\mathbf v]$; $\beta>\lambda_1/2$; $p>2$ if $\mathbf v\ne\mathbf0$, $p>4$ if $\mathbf v=\mathbf0$.
\[
f(q_1,q_2)=\frac1{\sqrt{2\pi}}\sum_{i\ge0}g_i^{(p)}(q_1)h_i(q_2),\quad
F(q_1,q_2)=\frac12\Big[F_{\Qs_1}(q_1)+\sgn(q_2)\sqrt{\frac2\pi}\sum_{i\ge0}G_i^{(p)}(q_1)H_i(|q_2|)\Big],
\]
\fwhere
\begin{gather*}
\sum_{i\ge0}h_i(y)z^i=\frac{A(z)}{\sqrt{B(z)}}e^{-\frac{y^2}{2B(z)}}, \fsep A(z)=\det(\mathbf I_p-z\boldsymbol\Gamma)^{-\frac12}=\sum_{i\ge0}a_iz^i,\\
B(z)=(1-z)\mathbf u^T(\mathbf I_p-z\boldsymbol\Gamma)^{-1}\mathbf u+\|\mathbf v\|^2, \fsep \boldsymbol\Gamma=\diag\Big(1-\frac{\lambda_k}\beta\Big),
\end{gather*}
\begin{gather*}
g_i^{(p)}(x)=\frac{1}{2\beta\Gamma(\frac p2)}\Big(\frac{x}{2\beta}\Big)^{\frac p2-1}e^{-\frac{x}{2\beta}}\binom{\frac p2+i-1}{i}^{-1}L_i^{(\frac p2-1)}\Big(\frac x{2\beta}\Big),\\
G_0^{(p)}(x)=F_{\chi^2_p}\Big(\frac x\beta\Big), \fsep G_i^{(p)}=2\beta g_{i-1}^{(p+2)}\ (i\ge1), \fsep H_i(y)=\int_0^yh_i, \fsep F_{\Qs_1}=\sum_ia_iG_i^{(p)} .
\end{gather*}
\emph{(transcribed)}

\fgroup{C.3\quad Central complex multi-chi-squares $\ \Qv\sim\mathcal C\chi^2_K(M,\mathbf R,\mathbf0)$}

\fentry{General $\mathbf R$ (Morales-Jim\'enez et al., 2011)}{\cite[Eq.~15]{morales-jimenezDiagonalDistributionComplex2011}}{fml:morales}
\[
F(\qv)=\sum_{n\ge0}\sum_{|\mathbf n|=n}c(\mathbf n)\prod_{j=1}^M\Delta^K_{n_j}(w_j^2q_j),\quad
f(\qv)=\sum_{n\ge0}\sum_{|\mathbf n|=n}c(\mathbf n)\prod_{j=1}^Mw_j^2\,g^{(n_j)}_{K+n_j}(w_j^2q_j),
\]
\fwhere
\begin{gather*}
\Delta^K_0=G_K, \fsep \Delta^K_n(x)=G^{(n)}_{K+n}(x)=\frac{(n-1)!}{(K+n-1)!}e^{-x}x^KL^{(K)}_{n-1}(x)\ (n\ge1),\\
g^{(n)}_{K+n}(x)=\frac{n!}{(K+n-1)!}e^{-x}x^{K-1}L^{(K-1)}_n(x),
\end{gather*}
\begin{gather*}
\mathbf W=\diag(w_j),\ w_j>0, \fsep \mathbf A=\mathbf I-\mathbf W\mathbf R\mathbf W,\ \|\mathbf A\|<1,\\
\sum_{|\mathbf n|=n}c(\mathbf n)\prod_ju_j^{n_j}=\sum_{\ell_1+2\ell_2+\dots+M\ell_M=n}\frac{\Gamma(K+\sum_j\ell_j)}{\Gamma(K)}\prod_{j=1}^M\frac{(-D_j)^{\ell_j}}{\ell_j!},
\end{gather*}
\[
D_j=(-1)^j\sum_{\mathcal S\subseteq\{1,\dots,M\},\,|\mathcal S|=j}\det(\mathbf A_{\mathcal S})\prod_{m\in\mathcal S}u_m,\quad\mathbf A_{\mathcal S}:\ \text{principal submatrix on }\mathcal S.\quad\emph{(transcribed)}
\]

\fentry{Arbitrary real $\mathbf R$, $K=1$ (Wiegand--Nadarajah, 2019)}{\cite[Eq.~8]{wiegandSeriesApproximationsRayleigh2019}; special case: \cite{wiegandSeriesRepresentationMultidimensional2018}}{fml:wiegand}
\fset $K=1$, $\mathbf R\in\mathbb R^{M\times M}$, $\mathbf R\succ0$, $\boldsymbol\Phi=\mathbf R^{-1}$. Enumerate the pairs $e_t=(k_t,\ell_t)$, $k_t<\ell_t$, $t=1,\dots,p$, $p=\binom M2$, and define the incidence matrix $\mathbf B\in\{0,\pm1\}^{M\times p}$, $\mathbf B_{:,t}=\mathbf e_{\ell_t}-\mathbf e_{k_t}$.
\[
f(\qv)=\frac{e^{-\sum_j\phi_{jj}q_j}}{|\mathbf R|}\sum_{\mathbf m\in\mathbb Z^p:\ \mathbf B\mathbf m=\mathbf0}\ \prod_{t=1}^pI_{m_t}\big(-2\phi_{k_t\ell_t}\sqrt{q_{k_t}q_{\ell_t}}\big).
\]
No direct CDF. \cite{wiegandSeriesRepresentationMultidimensional2018} (Wiegand--Nadarajah, 2018) is the earlier constant-minor-diagonal special case.

\fentry{Bivariate and trivariate, arbitrary $\mathbf R$ (Chen--Tellambura, 2005; Hagedorn et al., 2006)}{\cite[Eqs.~5,~6]{chenInfiniteSeriesRepresentations2005}; \cite[Eqs.~16,~19,~26]{hagedornTrivariateChisquaredDistribution2006}}{fml:hagedorn}
\fset $M\in\{2,3\}$, $\boldsymbol\Phi=\mathbf R^{-1}$;
\begin{gather*}
\mathcal I_k(\qv)=I_k\big(2|\phi_{12}|\sqrt{q_1q_2}\big)\,I_k\big(2|\phi_{23}|\sqrt{q_2q_3}\big)\,I_k\big(2|\phi_{13}|\sqrt{q_1q_3}\big),\\
\chi=\arg(\phi_{12}\phi_{23}\phi_{31}), \fsep \varrho=|\phi_{12}\phi_{23}\phi_{31}|, \fsep \epsilon_0=1,\ \epsilon_{k\ge1}=2,
\end{gather*}
\[
t_j=\phi_{jj}q_j,\fsep\nu_{ij}=\frac{|\phi_{ij}|^2}{\phi_{ii}\phi_{jj}},\fsep\det\tilde{\boldsymbol\Phi}=\frac{\det\boldsymbol\Phi}{\phi_{11}\phi_{22}\phi_{33}}.
\]
\begin{align*}
M=3,\ K=1:\quad f(\qv)&=\det\boldsymbol\Phi\,e^{-\sum_j\phi_{jj}q_j}\sum_{k\ge0}\epsilon_k(-1)^k\cos(k\chi)\,\mathcal I_k(\qv),\\
F(\qv)&=\det\tilde{\boldsymbol\Phi}\sum_{k\ge0}\epsilon_k(-1)^k\cos(k\chi)\\
&\quad\times\sum_{\ell,m,n\ge0}\frac{\nu_{12}^{\ell+\frac k2}\nu_{23}^{m+\frac k2}\nu_{31}^{n+\frac k2}\,\gamma(\ell+n+k+1,t_1)\gamma(\ell+m+k+1,t_2)\gamma(m+n+k+1,t_3)}{\ell!(\ell+k)!\,m!(m+k)!\,n!(n+k)!},\\
M=3,\ K\ge2:\quad f(\qv)&=\frac{e^{-\sum_j\phi_{jj}q_j}}{(K-1)\det(\mathbf R)^K\varrho^{K-1}}\sum_{k\ge K-1}k(-1)^{k-K+1}C^{(K-1)}_{k-K+1}(\cos\chi)\,\mathcal I_k(\qv),\\
M=2,\ K\ge1:\quad f(\qv)&=\frac{(q_1q_2)^{\frac{K-1}2}e^{-\phi_{11}q_1-\phi_{22}q_2}}{\Gamma(K)\det(\mathbf R)^K|\phi_{12}|^{K-1}}I_{K-1}\big(2|\phi_{12}|\sqrt{q_1q_2}\big).
\end{align*}
Written for $\mathbb E[\mathbf x\mathbf x^H]=\mathbf R$; Hagedorn's $\mathbf B$ equals $\mathbf R/2$ here.

\fentry{Trivariate CDF, $K\ge2$ (Peppas--Sagias, 2009)}{\cite[Eq.~11]{peppasTrivariateNakagamimDistribution2009}}{fml:peppas}
\fset $M=3$, $K\ge2$; $\chi,\varrho$ from \ref{fml:hagedorn}; edges $e\in\{12,23,13\}$, indices $\mathbf l=(l_{12},l_{23},l_{13})$. Termwise integration of the $K\ge2$ density of \ref{fml:hagedorn} gives
\[
F(\qv)=\frac{1}{(K-1)\det(\mathbf R)^K\varrho^{K-1}}\sum_{k\ge K-1}k(-1)^{k-K+1}C^{(K-1)}_{k-K+1}(\cos\chi)
\sum_{\mathbf l\in\mathbb N_0^3}\prod_{e}\frac{|\phi_e|^{2l_e+k}}{l_e!(l_e+k)!}\prod_{j=1}^3\frac{\gamma(n_j+1,\phi_{jj}q_j)}{\phi_{jj}^{n_j+1}},
\]
\[
(n_1,n_2,n_3)=(l_{12}+l_{13},\ l_{12}+l_{23},\ l_{23}+l_{13})+k .
\]
Peppas--Sagias give the real-$\mathbf R$ case in normalized variables, with a truncation bound \cite[Eqs.~12--13]{peppasTrivariateNakagamimDistribution2009}.

\fentry{Quadrivariate Rayleigh with $\phi_{14}=0$ (Chen--Tellambura, 2005)}{\cite[Eqs.~16,~19]{chenInfiniteSeriesRepresentations2005}}{fml:ct4}
\fset $M=4$, $K=1$, $\boldsymbol\Phi=\mathbf R^{-1}$ with $\phi_{14}=0$; $\chi_{ab}=\arg\phi_{ab}$, $\epsilon_0=1$, $\epsilon_{j\ge1}=2$, $\nu_{ab}=|\phi_{ab}|^2/(\phi_{aa}\phi_{bb})$;
\[
\omega_{jk}=j(\chi_{12}+\chi_{23}+\chi_{31})+k(\chi_{23}+\chi_{34}+\chi_{42}),\fsep
\tau_{jk}=\frac{j+|k|+|j+k|}{2}.
\]
\begin{align*}
f(\qv)&=\det\boldsymbol\Phi\,e^{-\sum_i\phi_{ii}q_i}\sum_{j\ge0}\sum_{k\in\mathbb Z}\epsilon_j(-1)^{j+k}\cos\omega_{jk}\;
I_j\big(2|\phi_{12}|\sqrt{q_1q_2}\big)I_j\big(2|\phi_{13}|\sqrt{q_1q_3}\big)\\
&\qquad\times I_k\big(2|\phi_{24}|\sqrt{q_2q_4}\big)I_k\big(2|\phi_{34}|\sqrt{q_3q_4}\big)I_{j+k}\big(2|\phi_{23}|\sqrt{q_2q_3}\big),\\
F(\qv)&=\frac{\det\boldsymbol\Phi}{\prod_i\phi_{ii}}\sum_{j\ge0}\sum_{k\in\mathbb Z}\epsilon_j(-1)^{j+k}\cos\omega_{jk}
\sum_{l,m,n,u,v\ge0}\frac{\nu_{12}^{l+\frac j2}\nu_{13}^{m+\frac j2}\nu_{24}^{n+\frac{|k|}2}\nu_{34}^{u+\frac{|k|}2}\nu_{23}^{v+\frac{|j+k|}2}}
{l!(l+j)!\,m!(m+j)!\,n!(n+|k|)!\,u!(u+|k|)!\,v!(v+|j+k|)!}\\
&\qquad\times\gamma(l+m+j+1,\phi_{11}q_1)\,\gamma(l+n+v+\tau_{jk}+1,\phi_{22}q_2)\\
&\qquad\times\gamma(m+u+v+\tau_{jk}+1,\phi_{33}q_3)\,\gamma(n+u+|k|+1,\phi_{44}q_4).
\end{align*}
The $\gamma$-order for $q_2$ is $l+n+v+\tau_{jk}+1$ (the edges at node 2); \cite[Eq.~19]{chenInfiniteSeriesRepresentations2005} prints $m$ in place of $l$.

\fentry{Trivariate and quadrivariate Rayleigh, real $\mathbf R$ (Beaulieu--Zhang, 2017)}{\cite[Eqs.~7--8,~13]{beaulieuNewSimplestExact2017}}{fml:bz}
\fset $K=1$, $\mathbf R$ real; $\ell_{ij}=-2\phi_{ij}\sqrt{q_iq_j}$.
\begin{align*}
M=3:\quad f(\qv)&=\frac{e^{-\sum_i\phi_{ii}q_i}}{\pi\det\mathbf R}\int_0^\pi e^{\ell_{13}\cos t}I_0\Big(\sqrt{\ell_{12}^2+\ell_{23}^2+2\ell_{12}\ell_{23}\cos t}\Big)\dd t,\\
M=4:\quad f(\qv)&=\frac{e^{-\sum_i\phi_{ii}q_i}}{4\pi^2\det\mathbf R}\int_0^{2\pi}\!\!\int_0^{2\pi}e^{\ell_{13}\cos t_1+\ell_{14}\cos t_2+\ell_{34}\cos(t_2-t_1)}\\
&\qquad\times I_0\Big(\big[\ell_{12}^2+\ell_{23}^2+\ell_{24}^2+2\ell_{12}\ell_{23}\cos t_1+2\ell_{12}\ell_{24}\cos t_2+2\ell_{23}\ell_{24}\cos(t_1-t_2)\big]^{1/2}\Big)\dd t_1\dd t_2 .
\end{align*}

\fentry{Quadrivariate Rayleigh, Toeplitz $\mathbf R$ (Tekinay--Beard, 2020)}{\cite[Eqs.~4,~5]{tekinayMomentsQuadrivariateRayleigh2020}}{fml:tekinay}
\fset $M=4$, $K=1$, $\mathbf R=2\zeta[\rho_{|i-j|}]$, $\boldsymbol\Phi=\mathbf R^{-1}$, $\mathbf d=\diag\boldsymbol\Phi$; edges and Bessel orders, for $\mathbf k=(\ell,j,m)\in\mathbb Z^3$:
\begin{gather*}
(r_e,s_e)_{e=1}^6=(1,2),(1,3),(1,4),(2,3),(3,4),(2,4),\\
\mathbf n=(\ell,\ j,\ \ell+j,\ \ell+m,\ \ell+j+m,\ m), \fsep a_e=|n_e|+2h_e, \fsep \nu_i=\sum_{e:\,i\in\{r_e,s_e\}}a_e .
\end{gather*}
\[
f(\qv)=\det\boldsymbol\Phi\,e^{-\mathbf d^T\qv}\sum_{\mathbf k\in\mathbb Z^3}\prod_{e=1}^6I_{n_e}\big(-2\phi_{r_es_e}\sqrt{q_{r_e}q_{s_e}}\big),\quad
F(\qv)=\det\boldsymbol\Phi\sum_{\mathbf k\in\mathbb Z^3}\sum_{\mathbf h\in\mathbb N_0^6}\prod_{e=1}^6\frac{(-\phi_{r_es_e})^{a_e}}{h_e!(h_e+|n_e|)!}\prod_{i=1}^4\frac{\gamma\big(\frac{\nu_i}2+1,\phi_{ii}q_i\big)}{\phi_{ii}^{\nu_i/2+1}}.
\]

\fentry{Eigenmode-truncated surrogate (Khammassi et al., 2022)}{\cite[Eq.~13, App.~C]{khammassiNewAnalyticalApproximation2022}}{fml:khammassi}
\fset $K=1$, real $\mathbf R=\sum_\ell\lambda_\ell\mathbf u_\ell\mathbf u_\ell^T$ with $R_{jj}=\sigma^2$; keep the $r_\epsilon=\#\{\ell:\lambda_\ell>\epsilon\}$ leading modes and replace the rest by independent residuals of variance
\[
\beta_j^2=\sum_{\ell>r_\epsilon}\lambda_\ell u_{j\ell}^2\quad(\text{marginals preserved exactly}),\fsep
g_j(\mathbf a,\mathbf b)^2=2\Big(\sum_{\ell\le r_\epsilon}\sqrt{\lambda_\ell}u_{j\ell}a_\ell\Big)^2+2\Big(\sum_{\ell\le r_\epsilon}\sqrt{\lambda_\ell}u_{j\ell}b_\ell\Big)^2 .
\]
\[
F(\qv)\approx\int_{\mathbb R^{2r_\epsilon}}\frac{e^{-\|\mathbf a\|^2-\|\mathbf b\|^2}}{\pi^{r_\epsilon}}\prod_{j=1}^M\Big[1-Q_1\Big(\frac{g_j(\mathbf a,\mathbf b)}{\beta_j},\frac{\sqrt{2q_j}}{\beta_j}\Big)\Big]\dd\mathbf a\,\dd\mathbf b,\quad
W_2\text{-error}\le M\epsilon+(M-r_\epsilon)\epsilon^2 .\quad\emph{(transcribed)}
\]

\fgroup{C.4\quad Noncentral complex multi-chi-squares $\ \Qv\sim\mathcal C\chi^2_K(M,\mathbf R,\boldsymbol\Delta)$}

\fentry{One-factorial $\mathbf R$, generalized Rician (Beaulieu--Hemachandra, 2011)}{\cite[Eqs.~14,~15,~18--23]{beaulieuNovelSimpleRepresentations2011}}{fml:beaulieu}
\fset $\mathbf R=\mathbf D_\sigma[\diag(1-\lambda_j^2)+\boldsymbol\lambda\boldsymbol\lambda^T]\mathbf D_\sigma$, $0<|\lambda_j|<1$; replica means $(m_{1k}+\ii m_{2k})\mathbf a$ with $\mathbf a=[\sigma_j\lambda_j]_j$, so $\boldsymbol\Delta=S^2\mathbf a\mathbf a^H$;
\[
S^2=\sum_{k=1}^K(m_{1k}^2+m_{2k}^2),\fsep\Omega_j^2=\frac{\sigma_j^2(1-\lambda_j^2)}2,\fsep
w_S(t)=e^{-(t+S^2)}\Big(\frac{\sqrt t}{S}\Big)^{K-1}I_{K-1}(2S\sqrt t),\fsep w_0(t)=\frac{t^{K-1}e^{-t}}{\Gamma(K)}.
\]
\begin{align*}
f(\qv)&=\frac{1}{2^M}\int_0^\infty w_S(t)\prod_{j=1}^M\frac{1}{\Omega_j^2}\Big(\frac{q_j}{\sigma_j^2\lambda_j^2t}\Big)^{\frac{K-1}2}
e^{-\frac{q_j+\sigma_j^2\lambda_j^2t}{2\Omega_j^2}}I_{K-1}\Big(\frac{\sqrt{q_j\sigma_j^2\lambda_j^2t}}{\Omega_j^2}\Big)\dd t,\\
F(\qv)&=\int_0^\infty w_S(t)\prod_{j=1}^M\Big[1-Q_K\Big(\frac{\sigma_j|\lambda_j|\sqrt t}{\Omega_j},\frac{\sqrt{q_j}}{\Omega_j}\Big)\Big]\dd t .
\end{align*}
Special cases: $S=0$ central (Nakagami-$m$, $m=K$); $K=1$ Rician; $K=1$, $S=0$ multivariate Rayleigh.

\fentry{One-factorial $\mathbf R$, non-identical LOS (Bithas et al., 2019)}{\cite[Eqs.~5--7]{bithasNovelResultsMultivariate2019}}{fml:bithas}
\fset $K=1$, $\mathbf R$ as in \ref{fml:beaulieu}, arbitrary means $\mu_k=\sigma_k\lambda_k(m_{1k}+\ii m_{2k})$;
\[
s_k^2(x,y)=\sigma_k^2\lambda_k^2\big[(m_{1k}+x)^2+(m_{2k}+y)^2\big],\fsep b_k=\frac{\sigma_k^2(1-\lambda_k^2)}2 .
\]
\[
f(\qv)=\frac1\pi\iint_{\mathbb R^2}e^{-x^2-y^2}\prod_{k=1}^M\frac{1}{2b_k}e^{-\frac{q_k+s_k^2}{2b_k}}I_0\Big(\frac{s_k\sqrt{q_k}}{b_k}\Big)\dd x\,\dd y,\quad
F(\qv)=\frac1\pi\iint_{\mathbb R^2}e^{-x^2-y^2}\prod_{k=1}^M\Big[1-Q_1\Big(\frac{s_k}{\sqrt{b_k}},\sqrt{\frac{q_k}{b_k}}\Big)\Big]\dd x\,\dd y .
\]
$M=2$ ($\lambda_1\lambda_2=\rho$, any real $\rho\in(-1,1)$): the bivariate Rician setting of Beaulieu--Hemachandra (2011) \cite{beaulieuNovelRepresentationsBivariate2011}.

\fentry{Trivariate, tridiagonal $\mathbf R^{-1}$, common mean (Dharmawansa--McKay, 2009)}{\cite[Eqs.~37,~43]{dharmawansaDiagonalDistributionComplex2009}}{fml:dmckay}
\fset $\Qv\sim\mathcal C\chi^2_n(3,\mathbf R,\boldsymbol\Delta)$ with replica means $\mu_k\mathbf 1_3$, $\|\boldsymbol\mu\|^2=\sum_k|\mu_k|^2$ ($\boldsymbol\Delta=\|\boldsymbol\mu\|^2\mathbf1\mathbf1^T$); $\boldsymbol\Phi=\mathbf R^{-1}$ with $\phi_{13}=0$.
\[
a=\phi_{11}+\bar\phi_{12},\fsep b=\phi_{22}+\phi_{12}+\bar\phi_{23},\fsep c=\phi_{33}+\phi_{23},\fsep d=\mathbf1^T\boldsymbol\Phi\mathbf1,\fsep
\alpha=\arg b-\arg(a\phi_{12}),\fsep\beta=\arg(c\bar\phi_{23})-\arg(a\phi_{12}),
\]
\begin{gather*}
E(\qv)=e^{-(\phi_{11}q_1+\phi_{22}q_2+\phi_{33}q_3+d\|\boldsymbol\mu\|^2)},\\
\mathcal B_{\nu_1\nu_2\nu_3\nu_4\nu_5}(\qv)=I_{\nu_1}\big(2|a|\|\boldsymbol\mu\|\sqrt{q_1}\big)I_{\nu_2}\big(2|\phi_{12}|\sqrt{q_1q_2}\big)I_{\nu_3}\big(2|c|\|\boldsymbol\mu\|\sqrt{q_3}\big)I_{\nu_4}\big(2|\phi_{23}|\sqrt{q_2q_3}\big)I_{\nu_5}\big(2|b|\|\boldsymbol\mu\|\sqrt{q_2}\big).
\end{gather*}
$n=1$ ($\epsilon_0=1$, $\epsilon_{k\ge1}=2$, $I_{-\nu}=I_\nu$):
\[
f(\qv)=\frac{E(\qv)}{\det\mathbf R}\sum_{k\ge0}\sum_{l\in\mathbb Z}(-1)^{k+l}\epsilon_k\cos\big[k\alpha+l(\alpha-\beta)\big]\;\mathcal B_{k,k,l,l,k+l}(\qv).
\]
$n>1$, with $\nu_x=n+x-1$:
\[
f(\qv)=\frac{E(\qv)}{\det^n(\mathbf R)\,\big(|a||b||c||\phi_{12}||\phi_{23}|\,\|\boldsymbol\mu\|^3\sqrt{q_2}\big)^{n-1}}
\]
\[
\times\sum_{k,l\ge0}\sum_{m=0}^{l}\sum_{p=0}^{\min(m,\lfloor k/2\rfloor)}\sum_{q=0}^{\min(k-2p,\,l-m)}(-1)^{k+l}K_{klmpq}\,
\]
\[
\times C^{(\nu_m)}_{k+l-m-2p-2q}(\cos\alpha)\,C^{(\nu_m)}_{l-m}(\cos\beta)\,(\sin\alpha\sin\beta)^m\,
\mathcal B_{\nu_k,\nu_k,\nu_l,\nu_l,\nu'}(\qv),
\]
\fwhere $\nu'=k+l+n-2p-2q-1$ and
\begin{gather*}
K_{klmpq}=\frac{2^{2m}(l-m)!\,\Gamma(2n+m-3)\Gamma^2(\nu_m)\,\nu_k\nu_l\,(2\nu_m-1)}{m!\,\Gamma(\nu_m+\nu_l)}\,B_{p,k}\,A_{q,k-2p,l-m},\\
B_{\xi,\eta}=\frac{(-m)_\xi(n-1)_{\eta-\xi}(\eta-2\xi+\nu_m)}{(n+m)_{\eta-\xi}\,\nu_m\,\xi!},
\end{gather*}
\[
A_{\xi,\eta,\kappa}=\frac{(\eta+\kappa-2\xi+\nu_m)(\nu_m)_\xi(\nu_m)_{\eta-\xi}(\nu_m)_{\kappa-\xi}(2\nu_m)_{\eta+\kappa-\xi}\,(\eta+\kappa-2\xi)!}
{(\eta+\kappa-\xi+\nu_m)\,\xi!\,(\eta-\xi)!\,(\kappa-\xi)!\,(\nu_m)_{\eta+\kappa-\xi}(2\nu_m)_{\eta+\kappa-2\xi}} .
\]
The Gegenbauer degree is $k+l-m-2p-2q$, as in \cite[Eqs.~33--34]{dharmawansaDiagonalDistributionComplex2009}; \cite[Eq.~36]{dharmawansaDiagonalDistributionComplex2009} prints $k+l+m-2p-2q$. The angle $\alpha$ uses $Z_S=b$ as printed in \cite[App.~C]{dharmawansaDiagonalDistributionComplex2009} (not $\bar b$).

\fentry{General $\mathbf R$, $\boldsymbol\Delta$, real or complex: contour integral (Royen, 2016)}{\cite[Thm.~3, Eq.~4.10, \S6]{royenNonCentralMultivariateChiSquare2016}}{fml:royen16}
\fset real $\chi^2_K(M,\mathbf R,\boldsymbol\Delta)$: $\alpha=K/2$, $\mathbf S=2\mathbf R$, $^\dagger=T$; complex $\mathcal C\chi^2_K(M,\mathbf R,\boldsymbol\Delta)$: $\alpha=K$, $\mathbf S=\mathbf R$, $^\dagger=H$.
\begin{gather*}
\mathbf B=(\mathbf W\mathbf S\mathbf W)^{-1}-\mathbf I, \fsep \mathbf D=\mathbf W^{-1}\mathbf S^{-1}\boldsymbol\Delta\mathbf S^{-1}\mathbf W^{-1},\\
\|\mathbf B\|<\rho<1, \fsep \mathbf Z=\diag(\rho e^{\ii\varphi_j}), \fsep C_\alpha=|\mathbf W\mathbf S\mathbf W|^{-\alpha}\etr(-\boldsymbol\Delta\mathbf S^{-1}),
\end{gather*}
\[
\mathcal G_\alpha(x,z)=\sum_{n\ge0}G_{\alpha+n}(x)z^n=\frac{G_\alpha(x)-z^{1-\alpha}e^{x(z-1)}G_\alpha(xz)}{1-z},\fsep
\mathcal H_\alpha(x,z)=\partial_x\mathcal G_\alpha(x,z)=g_\alpha(x)\,{}_1F_1(1;\alpha;xz).
\]
\[
F(\qv)=\frac{C_\alpha}{(2\pi)^M}\int_{(-\pi,\pi]^M}\frac{\etr\{\mathbf Z^{-1}(\mathbf I+\mathbf B\mathbf Z^{-1})^{-1}\mathbf D\}}{|\mathbf I+\mathbf B\mathbf Z^{-1}|^\alpha}\prod_{j=1}^M\mathcal G_\alpha(w_j^2q_j,z_j)\,\dd\boldsymbol\varphi,
\]
and $f(\qv)$ is the same with $\mathcal G_\alpha(w_j^2q_j,z_j)\to w_j^2\mathcal H_\alpha(w_j^2q_j,z_j)$. Reduction to $M-1$ dimensions: \cite[Thm.~4]{royenNonCentralMultivariateChiSquare2016}. \emph{(transcribed)}

\fgroup{C.5\quad Central real multi-chi-squares $\ \Qv\sim\chi^2_K(M,\mathbf R,\mathbf0)$, $\ \diag\mathbf R=\mathbf1$}

\fentry{General $\mathbf R$: Laguerre-type expansion (Royen, 1991)}{\cite[Eqs.~2.1.13, 2.1.19--20]{royenExpansionsMultivariateChisquare1991}}{fml:royen91}
\fset $p=K/2$; $\mathbf W=\diag(w_j)$, $w_j>0$ (natural choice $w_j=1$).
\[
F(\qv)=\sum_{n\ge0}\sum_{|\mathbf n|=n}c(\mathbf n)\prod_{j=1}^MG^{(n_j)}_{p+n_j}(d_jq_j),\quad
f(\qv)=\sum_{n\ge0}\sum_{|\mathbf n|=n}c(\mathbf n)\prod_{j=1}^Md_j\,g^{(n_j)}_{p+n_j}(d_jq_j)\quad(K>1),
\]
\[
d_j=\frac{w_j^2}2,\fsep\mathbf C=\mathbf I-\mathbf W\mathbf R\mathbf W,\ \ \|\mathbf C\|<1,\fsep
c(\mathbf n):\ \text{as in \ref{fml:morales} with }K\to p,\ \mathbf A\to\mathbf C .
\]

\fentry{One-factorial $\mathbf R$ (Royen, 1991)}{\cite[Eq.~3.12]{royenMultivariateGammaDistributions1991}}{fml:royen1f}
\fset $p=K/2$, $R_{ij}=\eta a_ia_j$ ($i\ne j$); either $\eta=+1$, $|a_j|<1$, $p>0$; or $\eta=-1$, $\mathbf R\succeq0$, $2p\in\mathbb N$.
\[
F(\qv)=\frac{1}{\Gamma(p)}\int_0^\infty e^{-y}y^{p-1}\prod_{j=1}^M e^{-y_j}H_p\Big(\frac{q_j}{2(1-\eta a_j^2)},\,y_j\Big)\dd y,\fsep
y_j=\frac{\eta a_j^2y}{1-\eta a_j^2},\fsep
H_p(x,y)=\sum_{n\ge0}G_{p+n}(x)\frac{y^n}{n!},
\]
\[
H_p(x,-y)=e^{-x}\sum_{r\ge0}\Big(\frac xy\Big)^{\frac{p+r}2}J_{p+r}\big(2\sqrt{xy}\big)\ (y>0),\fsep
e^{-b/2}H_{k/2}\Big(\frac a2,\frac b2\Big)=F_{\chi^2_k(b)}(a)=1-Q_{k/2}(\sqrt b,\sqrt a).
\]

\fentry{Real one-factorial, $K=1$ (Soong--Hsu, 1997)}{\cite{soongUsingComplexIntegration1997}}{fml:soong}
\fset $K=1$, $x_j=b_jt+\sqrt{1-b_j^2}\,e_j$ with independent standard normal $t,e_j$.
\[
F(\qv)=\int_{\mathbb R}\prod_{j=1}^M\Big[\Phi\Big(\frac{\sqrt{q_j}-b_jt}{\sqrt{1-b_j^2}}\Big)-\Phi\Big(\frac{-\sqrt{q_j}-b_jt}{\sqrt{1-b_j^2}}\Big)\Big]\phi(t)\,\dd t .
\]

\fentry{$m$-factorial $\mathbf R^{-1}$ with arbitrary diagonal (Royen, 2007)}{\cite[Thm.~1, Eqs.~15,~19--21]{royenIntegralRepresentationsApproximations2007}}{fml:royen07aism}
\fset $\alpha=K/2$; decomposition $\mathbf R^{-1}=\mathbf D-\mathbf B\mathbf B^T$ with $\mathbf D=\diag(d_j)$ real or complex (\emph{no} positivity required) and $\mathbf B\in\mathbb C^{M\times m}$ with rows $\mathbf b_j$; valid for $2\alpha\in\mathbb N$, $\alpha>(M-2)/2$. With
\[
K_\alpha(d,x,y)=\frac{1}{\Gamma(\alpha)}\int_0^x e^{-d\xi}\xi^{\alpha-1}\,{}_0F_1(;\alpha;\xi y)\,\dd\xi,
\]
\[
m=1:\quad F(\qv)=|\mathbf R|^{-\alpha}\int_0^\infty\prod_{j=1}^MK_\alpha\Big(d_j,\frac{q_j}2,b_j^2y\Big)\,g_\alpha(y)\,\dd y,
\]
\[
m=1:\quad f(\qv)=\frac{|\mathbf R|^{-\alpha}}{2^M}\int_0^\infty\prod_{j=1}^M\frac{e^{-d_jq_j/2}(q_j/2)^{\alpha-1}}{\Gamma(\alpha)}\,{}_0F_1\Big(;\alpha;\frac{q_jb_j^2y}{2}\Big)\,g_\alpha(y)\,\dd y .
\]
General $m$: replace $b_j^2y$ by $\frac12\mathbf b_j\mathbf S\mathbf b_j^T$ and $g_\alpha(y)\dd y$ by the $\mathcal W_m(2\alpha,\mathbf I_m)$ density of $\mathbf S$ (a $\binom{m+1}2$-dimensional integral). Every trivariate case with $r^{jk}\ne0$ is $m=1$:
\begin{gather*}
\mathbf R^{-1}=[r^{jk}], \fsep b_j^2=-\frac{r^{jk}r^{jl}}{r^{kl}}\ (\{j,k,l\}=\{1,2,3\}), \fsep b_k=-\frac{r^{jk}}{b_j},\\
d_j=r^{jj}+b_j^2\ \ (b_j\text{ possibly imaginary},\ d_j\text{ possibly negative}).
\end{gather*}
Use the integral definition of $K_\alpha$ when some $d_j<0$ (the series form $d^{-\alpha}H_\alpha(dx,y/d)$ of \cite[Eq.~19]{royenIntegralRepresentationsApproximations2007} needs consistent branches).

\fentry{Tree-type $\mathbf R$ or $\mathbf R^{-1}$ (Royen, 1994)}{\cite[Eqs.~3.4--3.9]{royenMultivariateGammadistributionsConnected1994}}{fml:royen94}
\fset $\kappa=K/2$. Graph of a symmetric $\mathbf C$: edge $(i,j)$ iff $C_{ij}\ne0$, $i<j$; tree type if a spanning tree. Leaves $\mathcal L$; inner vertices $\mathcal H$; $\mathcal L_i$ = leaves adjacent to $i\in\mathcal H$; $\mathcal H_1=\{i\in\mathcal H:\mathcal L_i\ne\emptyset\}$, $\mathcal H_2=\mathcal H\setminus\mathcal H_1$; $\mathcal E$ = all edges, $\mathcal I$ = inner--inner edges.
\begin{gather*}
n_{ij}=n_{ji}\in\mathbb N_0, \fsep N_i=\sum_{j\sim i}n_{ij}, \fsep n_i=\sum_{j\in\mathcal H,\,j\sim i}n_{ij},\\
\sum\nolimits^{\mathcal A}_{(n)}:\ \text{over }\{n_{ij}\}_{(i,j)\in\mathcal A}\text{ with total }n, \fsep G_a(x;z)=e^{-z}\sum_{\ell\ge0}G_{a+\ell}(x)\frac{z^\ell}{\ell!}.
\end{gather*}
(I) Standardized inverse $\mathbf Q=\big[r^{ij}/\sqrt{r^{ii}r^{jj}}\big]=[q_{ij}]$ of tree type ($\mathbf R^{-1}=[r^{ij}]$), $\mathcal X(\qv)=\prod_{i\in\mathcal H}(0,r^{ii}q_i/2)$:
\begin{align*}
F(\qv)&=|\mathbf Q|^\kappa\int_{\mathcal X(\qv)}\prod_{i\in\mathcal H}\prod_{k\in\mathcal L_i}e^{q_{ki}^2\xi_i}G_\kappa\Big(\frac{r^{kk}q_k}2;q_{ki}^2\xi_i\Big)\prod_{(i,j)\in\mathcal I}{}_0F_1(;\kappa;q_{ij}^2\xi_i\xi_j)\prod_{i\in\mathcal H}g_\kappa(\xi_i)\dd\xi_i\\
&=\frac{|\mathbf Q|^\kappa}{\Gamma(\kappa)}\sum_{n\ge0}\sum\nolimits^{\mathcal E}_{(n)}\prod_{(i,j)\in\mathcal E}\frac{q_{ij}^{2n_{ij}}}{\Gamma(\kappa+n_{ij})n_{ij}!}\prod_{i=1}^M\Gamma(\kappa+N_i)\,G^{(N_i)}_{\kappa+N_i}\Big(\frac{r^{ii}q_i}2\Big).
\end{align*}
(II) $\mathbf R$ of tree type:
\begin{align*}
F(\qv)&=\frac1{\Gamma(\kappa)}\sum_{n\ge0}\sum\nolimits^{\mathcal I}_{(n)}\prod_{(i,j)\in\mathcal I}\frac{r_{ij}^{2n_{ij}}}{\Gamma(\kappa+n_{ij})n_{ij}!}\prod_{i\in\mathcal H}\Gamma(\kappa+n_i)\prod_{i\in\mathcal H_2}G^{(n_i)}_{\kappa+n_i}\Big(\frac{q_i}2\Big)\\
&\quad\times\prod_{i\in\mathcal H_1}\int_0^\infty\Big[\prod_{k\in\mathcal L_i}G_\kappa\Big(\frac{q_k}2;-r_{ki}^2t_i\Big)\Big]\Big(\frac{q_i}{2t_i}\Big)^{\kappa/2}J_\kappa\big(\sqrt{2q_it_i}\big)g_{\kappa+n_i}(t_i)\dd t_i\\
&=\frac1{\Gamma(\kappa)}\sum_{n\ge0}\sum\nolimits^{\mathcal E}_{(n)}\prod_{(i,j)\in\mathcal E}\frac{r_{ij}^{2n_{ij}}}{\Gamma(\kappa+n_{ij})n_{ij}!}\prod_{i=1}^M\Gamma(\kappa+N_i)\,G^{(N_i)}_{\kappa+N_i}\Big(\frac{q_i}2\Big).
\end{align*}
\emph{(transcribed)}

\fgroup{C.6\quad Noncentral real multi-chi-squares $\ \Qv\sim\chi^2_K(M,\mathbf R,\boldsymbol\Delta)$}

\fentry{Equicorrelated, common LOS (Hemachandra--Beaulieu, 2011)}{\cite[Eqs.~7,~8,~17--19]{hemachandraNovelRepresentationsEquicorrelated2011}}{fml:hemachandra}
\fset $\Qs_k=\sum_{l=1}^m G_{kl}^2$, $G_{kl}=\sigma_k\big(\sqrt{1-\lambda^2}X_{kl}+\lambda X_{0l}+m_{0l}\big)$, $X\overset{\text{iid}}{\sim}\mathcal N(0,\frac12)$, $k=1,\dots,M$; i.e.\ $\chi^2_m(M,\mathbf R,\boldsymbol\Delta)$ with $\mathbf R=\frac12\mathbf D_\sigma[(1-\lambda^2)\mathbf I+\lambda^2\mathbf1\mathbf1^T]\mathbf D_\sigma$, $\boldsymbol\Delta=\big(\sum_lm_{0l}^2\big)\boldsymbol\sigma\boldsymbol\sigma^T$.
\[
s^2=\sum_{l=1}^m\Big(\frac{m_{0l}}{\lambda}\Big)^2,\fsep\Omega_k^2=\frac{\sigma_k^2(1-\lambda^2)}{2},\fsep
f_T(t)=\Big(\frac{t}{s^2}\Big)^{\frac{m-2}4}e^{-(s^2+t)}I_{\frac m2-1}\big(2s\sqrt t\big),\fsep
\Delta_k^2=\frac{\sigma_k^2\lambda^2t}{\Omega_k^2}=\frac{2\lambda^2t}{1-\lambda^2}.
\]
\begin{align*}
f(\qv)&=\int_0^\infty f_T(t)\prod_{k=1}^M\frac{1}{2\Omega_k^2}\Big(\frac{q_k}{\sigma_k^2\lambda^2t}\Big)^{\frac{m-2}4}\exp\Big(-\frac{\sigma_k^2\lambda^2t+q_k}{2\Omega_k^2}\Big)I_{\frac m2-1}\Big(\frac{\sqrt{q_k\sigma_k^2\lambda^2t}}{\Omega_k^2}\Big)\dd t,\\
F(\qv)&=\int_0^\infty f_T(t)\prod_{k=1}^M\sum_{v\ge0}e^{-\Delta_k^2/2}\frac{(\Delta_k^2/2)^v}{v!}\,G_{v+\frac m2}\Big(\frac{q_k}{2\Omega_k^2}\Big)\dd t
\ \overset{m\text{ even}}{=}\ \int_0^\infty f_T(t)\prod_{k=1}^M\Big[1-Q_{\frac m2}\Big(\frac{\sigma_k|\lambda|\sqrt t}{\Omega_k},\frac{\sqrt{q_k}}{\Omega_k}\Big)\Big]\dd t .
\end{align*}
\cite[Eq.~18]{hemachandraNovelRepresentationsEquicorrelated2011} prints $\Delta^2=2\sigma_k^2\lambda^2t/(1-\lambda^2)$ and gamma argument $(1-\lambda^2)q_k/2$; the forms above are the correct ones (they reduce to \cite[Eq.~19]{hemachandraNovelRepresentationsEquicorrelated2011}).

\fentry{Factorial correlation (Royen, 1995)}{\cite[Eqs.~3.6,~3.13]{royenCENTRALNONCENTRALMULTIVARIATE1995}}{fml:royen95}
\fset $r=K/2$, $\mathbf R=\mathbf W^{-2}+\mathbf A\mathbf A^T$ ($m$-factorial), $\mathbf B=\mathbf W\mathbf A$ with rows $\mathbf b_j^T$; $v_j=w_j^2/2$; $G_a(x;z)$ from \ref{fml:royen94}; $f_r(\phi)=\sin^{2r-2}\phi/B(\frac12,r-\frac12)$, $r\ge1$.
\begin{align*}
m=2,\ \boldsymbol\Delta=\mathbf0:\quad F(\qv)&=\sum_{n\ge0}\binom{r-1+n}{n}(2n)!\int_0^\infty\!\!\int_0^\infty
g_{r+n}(y_1)g_{r+n}(y_2)\\
&\quad\times\sum_{|\mathbf n|=2n}\prod_{j=1}^MG_{r+n_j}\big(v_jq_j;b_{j1}^2y_1+b_{j2}^2y_2\big)\frac{(b_{j1}b_{j2})^{n_j}}{n_j!}\dd y_1\dd y_2,\\
m=1,\ \boldsymbol\Delta=\boldsymbol\delta\boldsymbol\delta^T:\quad F(\qv)&=\int_0^\infty\!\!\int_0^\pi f_r(\phi)\,g_r(y)\prod_{j=1}^MG_r\big(v_jq_j;\,v_j\delta_j^2+b_j^2y+2b_j\delta_j\sqrt{v_jy}\cos\phi\big)\,\dd\phi\,\dd y.
\end{align*}
General $\boldsymbol\Delta$ with $m=1$: \cite[Eq.~3.9]{royenCENTRALNONCENTRALMULTIVARIATE1995}; equicorrelated case: \cite[Eq.~6.1]{royenCENTRALNONCENTRALMULTIVARIATE1995}.

\fentry{Trivariate, tridiagonal $\mathbf R^{-1}$, common mean (Dharmawansa et al., 2009)}{\cite[Eqs.~12,~17]{dharmawansaNewSeriesRepresentation2009}}{fml:dharma}
\fset $M=3$, $n>2$ replicas $\mathbf y_k\sim\mathcal N_3(a_k\mathbf 1,\mathbf R)$, $a=\|\mathbf a\|$; $\mathbf R^{-1}=[w_{ij}]$ with $w_{13}=0$;
\[
\mathbf w=\mathbf R^{-1}\mathbf1,\fsep w_4=\mathbf1^T\mathbf R^{-1}\mathbf1,\fsep\mathbf d=\diag\mathbf R^{-1},\fsep\kappa=\frac{n-2}2,\fsep\nu_r=\frac n2+r-1,\fsep\eta=k+\ell-2m,\fsep\mu_s=k+\ell+s-m,
\]
\[
C_f=\frac{2^n|\mathbf R^{-1}|^{n/2}\Gamma^2(\kappa)}{32(w_1w_2w_3w_{12}w_{23})^\kappa a^{3n/2-3}},\fsep
c_{k\ell m}=(-1)^{k+\ell}\nu_k\nu_\ell A(m,k,\ell)\binom{n+\eta-3}{n-3},
\]
\[
A(m,k,\ell)=\frac{(\mu_\kappa-m)(\kappa)_m(\kappa)_{k-m}(\kappa)_{\ell-m}(2\kappa)_{\mu_0}(\mu_0-m)!}{\mu_\kappa\,m!(k-m)!(\ell-m)!(\kappa)_{\mu_0}(2\kappa)_{\mu_0-m}}.
\]
\[
f(\qv)=C_fq_2^{-\kappa/2}e^{-\frac12(\mathbf d^T\qv+w_4a^2)}\sum_{k,\ell\ge0}\sum_{m=0}^{\min(k,\ell)}c_{k\ell m}\,
I_{\nu_k}(aw_1\sqrt{q_1})I_{\nu_k}(w_{12}\sqrt{q_1q_2})I_{\nu_\ell}(aw_3\sqrt{q_3})I_{\nu_\ell}(w_{23}\sqrt{q_2q_3})I_{\nu_\eta}(aw_2\sqrt{q_2}).
\]
CDF: termwise integration \cite[Eq.~17]{dharmawansaNewSeriesRepresentation2009}.

\fentry{Linear combinations of multivariate gammas (Royen, 2007)}{\cite[Thm.~2, Eq.~30]{royenIntegralRepresentationsConvolutions2007}}{fml:royen07}
\fset $\Qv=\diag(\tfrac12\mathsf X\mathbf A\mathsf X^T)$, $\mathsf X\sim\mathcal N_{M\times n}(\mathbf M,\boldsymbol\Sigma\otimes\mathbf I_n)$, $\mathbf A\succeq0$ with eigenvalues $\lambda_1\ge\dots\ge\lambda_r>0$, eigenvectors $\mathbf T$; $v>0$; $z_j=\rho e^{\ii\varphi_j}$, $\mathbf Z=\diag(z_j)$;
\[
\boldsymbol\mu_k^*=(\mathbf M\mathbf T)_{:k},\fsep\boldsymbol\Delta_k=\tfrac12\boldsymbol\mu^*_k\boldsymbol\mu^{*T}_k\boldsymbol\Sigma^{-1},\fsep
\mathbf B_k=2(\mathbf I+v\lambda_k\boldsymbol\Sigma)^{-1}-\mathbf I,\fsep\mathbf D_k=\tfrac12(\mathbf I+\mathbf B_k)\boldsymbol\Delta_k(\mathbf I-\mathbf B_k),\fsep
\max_k\|\mathbf B_k\|<\rho<1,
\]
\[
C=\prod_{k=1}^r\etr\big[-\tfrac12\boldsymbol\Delta_k(\mathbf I-\mathbf B_k)\big]|\mathbf I+\mathbf B_k|^{1/2},\fsep\mathcal G\text{ from \ref{fml:royen16}}.
\]
\[
F(\qv)=\frac{C}{(2\pi)^M}\int_{(-\pi,\pi]^M}\prod_{k=1}^r\frac{\etr[(\mathbf Z+\mathbf B_k)^{-1}\mathbf D_k]}{|\mathbf I+\mathbf B_k\mathbf Z^{-1}|^{1/2}}\prod_{j=1}^M\frac{\mathcal G_{r/2}\big(vq_j,\frac{2z_j}{1+z_j}\big)}{1+z_j}\dd\boldsymbol\varphi .\quad\emph{(transcribed)}
\]

\fgroup{C.7\quad General quadratic multiforms}

\fentry{Multivariate inversion (Shephard, 1991)}{\cite[Thm.~5, Eq.~10]{shephardCharacteristicFunctionDistribution1991}}{fml:shephard}
\fset $\varphi(\mathbf t)=M_{\Qv}(\ii\mathbf t)$ (\ref{fml:mmgf}); marginal CFs by zeroing arguments; $\mathcal B=\{0,1\}^M\setminus\{\mathbf1\}$; $\Qv^{\mathbf b}$: subvector with $b_i=1$ ($F_{\Qv^{\mathbf 0}}=1$); $\Delta_t\eta(t)=\eta(t)+\eta(-t)$.
\[
F_{\Qv}(\qv)=\frac{u^\dagger(\qv)}{2^M}+\sum_{\mathbf b\in\mathcal B}\frac{(-1)^{M-|\mathbf b|+1}}{2^{M-|\mathbf b|}}F_{\Qv^{\mathbf b}}(\qv^{\mathbf b}),\quad
u^\dagger(\qv)=\frac{(-1)^M}{\pi^M}\lim_{n\to\infty}\int_{[0,n]^M}\prod_{j=1}^M\Big(1-\frac{t_j}{n}\Big)\Delta_{t_1}\cdots\Delta_{t_M}\Big[\frac{\varphi(\mathbf t)e^{-\ii\qv^T\mathbf t}}{\ii t_1\cdots\ii t_M}\Big]\dd\mathbf t .
\]
$M=1$ recovers \ref{fml:imhof}.

\fentry{Moment-SDP bounds (Lasserre, 2017)}{\cite[\S2]{lasserreComputingGaussianExponential2017}}{fml:lasserre}
\fset standardize to $\mathbf w\sim\mathcal N(\mathbf0,\mathbf I_N)$; $y_m(\mathbf w)=\Qs_m(\mathbf w)-q_m$, $\mathcal B=\bigcap_m\{y_m\le0\}$, $g_{\boldsymbol\gamma}=\E\mathbf w^{\boldsymbol\gamma}$;
\[
\mathbf M_d(\mathbf u)=[u_{\boldsymbol\alpha+\boldsymbol\beta}]_{\boldsymbol\alpha,\boldsymbol\beta\in\mathbb N^N_d},\fsep
\mathbf L_{d-1}(y,\mathbf u)=\Big[\sum_{\boldsymbol\gamma}y_{\boldsymbol\gamma}u_{\boldsymbol\alpha+\boldsymbol\beta+\boldsymbol\gamma}\Big]_{\boldsymbol\alpha,\boldsymbol\beta\in\mathbb N^N_{d-1}}\quad(y=\textstyle\sum_{\boldsymbol\gamma}y_{\boldsymbol\gamma}\mathbf w^{\boldsymbol\gamma}).
\]
\[
\bar\omega_d=\sup_{\mathbf u,\mathbf v}u_{\mathbf0}\ \ \text{s.t.}\ \ u_{\boldsymbol\gamma}+v_{\boldsymbol\gamma}=g_{\boldsymbol\gamma}\ (\boldsymbol\gamma\in\mathbb N^N_{2d}),\fsep
\mathbf M_d(\mathbf u)\succeq0,\ \mathbf M_d(\mathbf v)\succeq0,\fsep\mathbf L_{d-1}(y_m,\mathbf u)\succeq0\ \forall m .
\]
$\bar\omega_d\downarrow F_{\Qv}(\qv)$; the same program on $\mathcal B^c$ gives $\underline\omega_d=1-(\cdot)\uparrow F_{\Qv}(\qv)$.

\fentry{Multivariate saddlepoint density (Daniels, 1954; Butler, 2007)}{\cite{2007-Butler-saddlepointAapproximationsWithApplicationst}; \cite{kolassaSeriesapproximationmethodsinstatistics2006}; main-text \eqref{eqn:JointPDF_saddle}}{fml:mvspa}
$\mathbf A(\mathbf s),\mathbf b(\mathbf s),c(\mathbf s)$ from \ref{fml:mmgf} (real, $\boldsymbol\Sigma\succ0$);
\[
\mathbf Z=\mathbf I-2\mathbf A(\mathbf s)\boldsymbol\Sigma,\fsep\mathbf v=\boldsymbol\mu+\boldsymbol\Sigma\mathbf b(\mathbf s),\fsep
K(\mathbf s)=\tfrac12\big(-\ln|\mathbf Z|-\boldsymbol\mu^T\boldsymbol\Sigma^{-1}\boldsymbol\mu+\mathbf v^T\mathbf Z^{-1}\boldsymbol\Sigma^{-1}\mathbf v\big)+c(\mathbf s).
\]
\[
f_{\Qv}(\qv)\approx(2\pi)^{-M/2}|\nabla^2K(\tilde{\mathbf s})|^{-1/2}\exp\big[K(\tilde{\mathbf s})-\tilde{\mathbf s}^T\qv\big],\quad\nabla K(\tilde{\mathbf s})=\qv .
\]

\fentry{Bivariate saddlepoint CDF (Wang, 1990)}{\cite[Thm.~1, Eqs.~17,~18,~25--27]{wangSaddlepointBivariate1990}}{fml:wang}
\fset $M=2$; $K(t,u)$ the joint CGF of $(\Qs_1,\Qs_2)$ (\ref{fml:mmgf}), $K_1(t)=K(t,0)$, $K_2(u)=K(0,u)$; target $F(x,y)$.
\[
\nabla K(t_0,u_0)=(x,y),\fsep K_1'(\hat t_0)=x,\fsep
x_1=\sgn(\hat t_0)\sqrt{2[\hat t_0x-K_1(\hat t_0)]},\fsep
w_{u_0}=\sgn(t_0)\sqrt{2[K_2(u_0)-K(t_0,u_0)+t_0x]},
\]
\begin{gather*}
v_0=\sgn(u_0)\sqrt{-2[K(t_0,u_0)-K_1(\hat t_0)-(t_0-\hat t_0)x-u_0y]}, \fsep \hat v_0=\sqrt{-2[K_2(u_0)-u_0y]},\\
b=\frac{w_{u_0}-x_1}{v_0}, \fsep y_1=\frac{v_0-bx_1}{\sqrt{1+b^2}}, \fsep \rho_1=\frac{-b}{\sqrt{1+b^2}},
\end{gather*}
\[
G=\Big(K_{uu}-\frac{K_{tu}^2}{K_{tt}}\Big)^{1/2}_{(t_0,u_0)},\fsep
A=\frac1{w_{u_0}}-\frac{1}{t_0\sqrt{K_{tt}(t_0,u_0)}},\fsep
\Phi_2(\cdot,\cdot;\rho):\ \text{standard bivariate normal CDF}.
\]
\[
F(x,y)\approx\Phi_2(x_1,y_1;\rho_1)+\Phi(w_{u_0})\phi(\hat v_0)\Big(\frac1{v_0}-\frac1{u_0G}\Big)+\Phi(v_0)\phi(x_1)A
+\frac{e^{K(t_0,u_0)-t_0x-u_0y}}{2\pi}A\Big(\frac1{v_0}-\frac1{u_0G}\Big).
\]
Leading order $O(n^{-1})$, not symmetric in $(x,y)$; exact product of Lugannani--Rice terms (\ref{fml:spa}) when $\Qs_1\perp\Qs_2$. On a bivariate $\chi^2_3$ with $\rho=0.6$ the error vs.\ Monte Carlo was $0.3$--$5\%$ near the bulk and up to $16\%$ in strongly correlated corners.

\fentry{Multivariate tail probability (Kolassa, 2003)}{\cite[Eqs.~1,~5--8]{kolassaMultivariateSaddlepointTailProbabilityApproximations2003}}{fml:kolassa03}
\fset continuous $\Qv\in\mathbb R^d$, joint CGF $K$ (\ref{fml:mmgf}); target $\Prb[\Qv\ge\qv]$ (componentwise). $\hat{\boldsymbol\tau}$ solves $\nabla K(\hat{\boldsymbol\tau})=\qv$ and must satisfy $\hat{\boldsymbol\tau}>\mathbf0$ (otherwise negate components and difference); $\mathbf K''=\nabla^2K(\hat{\boldsymbol\tau})$, $K^{jkl}$ third derivatives at $\hat{\boldsymbol\tau}$; $\mathbf s=-\mathbf1$; $\bar{\mathfrak N}(\mathbf t;\boldsymbol\Sigma)=\Prb[\mathbf Z\ge\mathbf t]$, $\mathbf Z\sim\mathcal N(\mathbf0,\boldsymbol\Sigma)$.
\[
\Prb[\Qv\ge\qv]\approx e^{K(\hat{\boldsymbol\tau})-\hat{\boldsymbol\tau}^T\qv+\frac12\hat{\boldsymbol\tau}^T\mathbf K''\hat{\boldsymbol\tau}}
\Big[I\big(\mathbf s,\mathbf0\big)+\frac16\sum_{j,k,l=1}^dK^{jkl}\,I\big(\mathbf s,\mathbf e_j+\mathbf e_k+\mathbf e_l\big)\Big],
\]
\fwhere, with $\mathbf t=\mathbf K''\hat{\boldsymbol\tau}$ and $\boldsymbol\Sigma=\mathbf K''$,
\[
I(\mathbf r,\mathbf m)=\int_{\hat{\boldsymbol\tau}-\ii\infty}^{\hat{\boldsymbol\tau}+\ii\infty}\frac{e^{\boldsymbol\tau^T\boldsymbol\Sigma\boldsymbol\tau/2-\boldsymbol\tau^T\mathbf t}}{(2\pi\ii)^d}\prod_{l=1}^d\tau_l^{r_l}(\tau_l-\hat\tau_l)^{m_l}\,\dd\boldsymbol\tau,
\fsep I(\mathbf r,\mathbf m)=I(\mathbf r+\mathbf e_j,\mathbf m-\mathbf e_j)-\hat\tau_jI(\mathbf r,\mathbf m-\mathbf e_j),
\]
\[
I(\mathbf r,\mathbf0)=\prod_{j=1}^d\Big(-\frac{\partial}{\partial t_j}\Big)^{r_j+1}\bar{\mathfrak N}(\mathbf t;\boldsymbol\Sigma)\ \ (r_j\ge-1);
\]
\[
\mathbf r\in\{-1,0\}^d,\ \mathcal A=\{j:r_j=0\}:\ \ I(\mathbf r,\mathbf0)=\phi(\mathbf t_{\mathcal A};\boldsymbol\Sigma_{\mathcal A\mathcal A})\,
\Prb\big[\mathbf Z_{\mathcal A^c}\ge\mathbf t_{\mathcal A^c}\,\big|\,\mathbf Z_{\mathcal A}=\mathbf t_{\mathcal A}\big].
\]
$d=1$: Robinson's tail formula. \emph{(transcribed)}

\fentry{Multivariate Lugannani--Rice-type tail (Kolassa--Li, 2010)}{\cite[Eqs.~2.4,~3.4,~3.10]{jixinLiKolassa2010MultivariateSaddlepoint}}{fml:kolassali}
\fset as in \ref{fml:kolassa03}. Sequentially profiled minimizers $\tilde{\boldsymbol\tau}_j(\boldsymbol\gamma_j)$ (first $j$ coordinates fixed to $\boldsymbol\gamma_j$, the rest minimizing $K(\boldsymbol\gamma)-\boldsymbol\gamma^T\qv$) define the signed roots
\[
\hat w_j=\sgn\big(\tilde\tau_j(\mathbf0_{j-1})\big)\sqrt{-2\big[\ell_{j-1}-\ell_j\big]},\fsep
\ell_j=K\big(\tilde{\boldsymbol\tau}_j(\mathbf0_j)\big)-\tilde{\boldsymbol\tau}_j(\mathbf0_j)^T\qv,
\]
and
\[
\Prb[\Qv\ge\qv]\approx I^{\emptyset}+\sum_{r=1}^dI^{\{r\}},\fsep
I^{\emptyset}\approx C^{\emptyset}\,\bar\Phi\big(\tilde{\mathbf y}^{\emptyset},\boldsymbol\Sigma^{\emptyset}\big),\fsep
I^{\{r\}}\approx\frac{C^{\{r\}}h^{\{r\}}}{\sqrt{c^{\{r\}}_{11}}}\,\phi\big([\tilde{\mathbf y}^{\{r\}}]_r\big)\,\bar\Phi\big(\tilde{\mathbf y}^{\{r\}}_{-r},\boldsymbol\Sigma^{\{r\}}\big),
\]
with the constants given explicitly in \cite[Eqs.~3.4--3.10]{jixinLiKolassa2010MultivariateSaddlepoint}; one cubic correction term of $I^{\emptyset}$ is deferred in \cite{jixinLiKolassa2010MultivariateSaddlepoint} to \cite{kolassaMultivariateSaddlepointTailProbabilityApproximations2003}. \emph{(transcribed; pointer for the complete expression)}

\end{document}